\documentclass[fleqn,usenatbib]{mnras}

\usepackage{txfonts}
\usepackage{graphicx}
\usepackage{xspace}
\usepackage{xcolor}	% for \tbd and \ap

\DeclareRobustCommand{\VAN}[3]{#2}
\let\VANthebibliography\thebibliography
\def\thebibliography{\DeclareRobustCommand{\VAN}[3]{##3}\VANthebibliography}

\def \MSUN{\,M$_{\odot}$\xspace}

\def \MSUNPC{\,M$_{\odot}$\,pc$^{-2}$\xspace}
\def \PC{\,pc\xspace}
\def \KPC{\,kpc\xspace}
\def \MYR{\,Myr\xspace}
\def \GYR{\,Gyr\xspace}
\newcommand{\Mstars}{$M_{\rm stars}$\xspace}
\newcommand{\Mtwoc}{$M_{\rm 200c}$\xspace}
\newcommand{\MNSC}{$M_{\rm NSC}$\xspace}
\newcommand{\rNSC}{$r_{\rm NSC}$\xspace}
\newcommand{\Reone}{$R_{\rm e,1}$\xspace}
\newcommand{\rhalf}{$r_{\rm NSC,half}$\xspace}
\newcommand{\Retwo}{$R_{\rm e,2}$\xspace}
\newcommand{\SigmaE}{$\Sigma_{\rm e}$\xspace}
\newcommand{\dBIC}{$\Delta{\rm BIC}$\xspace}

\newcommand{\Tvir}{$T_{\rm 200c}$\xspace}

\title[VESTRAL and nuclear star clusters at $z>5$]{Nuclear star clusters in the first billion years with VESTRAL}

\author[A. Pillepich et al.]{Annalisa Pillepich,$^{1}$\thanks{E-mail: pillepich@mpia.de}
Dylan Nelson,$^{2,3}$
Matthew C. Smith,$^{4}$
Ravishankar Anirudh,$^{1,5}$
\newauthor
Simon C.O. Glover,$^{2}$
and Ralf S. Klessen,$^{2,3}$
\\
$^{1}$Max-Planck-Institut f\"{u}r Astronomie, K\"{o}nigstuhl 17, 69117 Heidelberg, Germany\\
$^{2}$Universit\"{a}t Heidelberg, Institut f\"{u}r Theoretische Astrophysik, Zentrum f\"{u}r Astronomie, AU-Str. 2, 69120 Heidelberg, Germany\\
$^{3}$Universität Heidelberg, Interdisziplinäres Zentrum für Wissenschaftliches Rechnen, INF 205, 69120 Heidelberg, Germany\\
$^{4}$Max-Planck-Institut f\"{u}r Astrophysik, Karl-Schwarzschild-Str. 1, 85741 Garching, Germany\\
$^{5}$Fakult{\"a}t f{\"u}r Physik und Astronomie, Universit{\"a}t Heidelberg, Im Neuenheimer Feld 226, 69120 Heidelberg, Germany
}
\begin{document}
\label{firstpage}
\pagerange{\pageref{firstpage}--\pageref{lastpage}}
\maketitle

\begin{abstract}
Nuclear star clusters (NSCs) are among the densest stellar systems in the Universe, yet when and how they first form is unknown. We show that NSCs emerge naturally within the first billion years in VESTRAL, cosmological zoom-in simulations at $z \geq 5.5$ with a multiphase interstellar medium, individual stars and sub-parsec resolution. Without being seeded, NSCs appear as compact central components a few parsecs across already by $z \approx 15$. At $z = 5.5$, about half of the galaxies with $\geq 10^4$\MSUN in stars are nucleated, and nearly all above $10^7$\MSUN: hosts orders of magnitude less massive than nucleated galaxies today. Massive VESTRAL NSCs reach stellar surface densities of $10^{5-6}$\MSUN\,pc$^{-2}$: denser than local NSCs of the same mass, comparable to the star clusters observed by JWST at $z \sim 6$--10 and, in one fifth of the cases, above the maximum proposed for local stellar systems. NSCs form in the major starbursts of their hosts, once these have reached $10^{4-5}$\MSUN in stars, at any redshift, as the galaxy's stellar mass grows up to a hundredfold within tens of Myr. They appear to form alike but grow differently: low-mass NSCs ($\lesssim 10^5$\MSUN) are metal-poor relics of a single starburst, in hosts that barely grow afterwards; massive NSCs ($\gtrsim 10^6$\MSUN) are enriched, multi-generation cores containing about half of their hosts' stars, rebuilt by further starbursts and mergers. Once formed, NSCs can persist for hundreds of Myr. In VESTRAL, nuclei are hence in place from the earliest stages of galaxy assembly, often before an extended host has grown around them.
\end{abstract}

\begin{keywords}
methods: numerical -- galaxies: formation -- galaxies: evolution -- galaxies: high-redshift -- galaxies: nuclei -- galaxies: star clusters: general -- galaxies: starburst
\end{keywords}

%%%%%%%%%%%%%%%%% BODY OF PAPER %%%%%%%%%%%%%%%%%%

\section{Introduction}

Nuclear star clusters (NSCs) are among the densest stellar systems in the local Universe. With masses of $10^{5-8}$\MSUN and effective radii of a few parsecs, they sit at the dynamical centres of the majority of galaxies with stellar masses of $10^{8-10}$\MSUN, of both early and late types, and often coexist with a massive black hole \citep[see][for a review]{Neumayer.2020}. Their stellar populations are complex: nearby NSCs typically host old stars together with younger ones, with spreads in age and metallicity that have been interpreted as the outcome of two non-exclusive formation channels: the inspiral and merger of globular clusters, thought to dominate at low galaxy masses, and the in-situ formation of stars from gas funnelled to the centre, thought to dominate above $\sim10^{9}$\MSUN \citep[][and references therein]{Neumayer.2020}. The oldest stars of nearby NSCs formed many billions of years ago, e.g. about 80 per cent of the stellar mass of the Milky Way NSC is more than 10\GYR old \citep{Schodel.2020}. As a result, the details of when and where NSCs first assembled cannot be read from their present-day populations alone.

Observational constraints on dense stellar systems at earlier cosmic epochs have long been difficult to obtain. Strong gravitational lensing, combined with high-resolution imaging with the Hubble Space Telescope (HST), has enabled the identification of individual compact stellar systems in distant galaxies, including young massive star clusters with inferred masses approaching $10^{7}$\MSUN and sizes of only a few parsecs. A striking example is the Sunburst Arc at $z=2.37$, which hosts several compact young stellar systems, including a massive star cluster with properties comparable to those of the most massive globular clusters of the local Universe \citep{Vanzella.2020,Vanzella.2022}.

The James Webb Space Telescope \citep[JWST;][]{Gardner.2023} is now opening a new window on the formation of dense stellar systems in the first billion years of cosmic history. In gravitationally lensed galaxies at $z\sim4-10$, it has revealed individual compact stellar systems with inferred masses of $10^{5-7}$\,\MSUN, parsec-scale effective radii and exceptionally high stellar surface densities. These are consistent with young massive clusters and candidate proto-globular clusters \citep[e.g.][]{Vanzella.2023,Adamo.2024,Mowla.2024}, and many galaxies at $z\gtrsim7$ are themselves remarkably compact \citep[e.g.][]{Baggen.2023}. Spatially resolved JWST imaging at $z=7.43$ has even revealed a compact, dense stellar core (half-light radius $\lesssim 100$ pc) situated at the centre of an extended, star-forming disc \citep{Baker.2025}.
These observations provide compelling evidence that massive, dense stellar systems were already forming during the epoch of reionization, and earlier. However, whether and when such systems become associated with the dynamical centres of their host galaxies, i.e. when the first NSCs form, and how they assemble thereafter, remain open questions.

On the theoretical side, idealised simulations of isolated galaxies have addressed the formation of NSCs and nuclear stellar disks from bar-driven inflows \citep[SMUGGLE-Ring:][]{Kwak.2026a, Kwak.2026b}, the assembly of NSCs via the inspiral of globular clusters in $N$-body models \citep{Antonini.2012, Khan.2026}, and the interplay between in-situ star formation and mergers in live dwarf galaxies \citep[Enzo-Abyss:][]{Jo.2026}. More recently, the central regions of galaxies have also been investigated in cosmological simulations, both statistically at low and intermediate redshifts without resolving the parsec-scale nuclei themselves \citep[e.g. TNG50 at $z=0$ and $z=3$:][]{Boecker.2023, Luo.2026}, and in zoom-in simulations tracking nuclear star cluster assembly at $z \lesssim 1.5$ \citep[e.g.][]{Brown.2018} and down to $z=0$ \citep[e.g. EDGE:][]{Gray.2025}. In particular, the LYRA simulations of six dwarf galaxies—resolving individual stars down to $z=0$—have shown NSCs emerging within the first billion years as compact cores around which their hosts assemble, subsequently growing primarily via in-situ star formation with mergers as a secondary channel \citep{Sureda.2026}.

At high redshift, cosmological zoom-in simulations have resolved the formation of dense star cluster populations across the turbulent interstellar medium at cosmic dawn and during the epoch of reionization, including feedback-free clusters at $z\geq 12$ \citep{Williams.2025}, compact star clusters forming down to $z=10.5$ at sub-parsec resolution with individual-star feedback and high star formation efficiency \citep[SIEGE:][]{Calura.2025}, ultracompact clusters formed via galactic disc fragmentation at $z\sim 7.6$ \citep{Mayer.2025}, self-regulated sink-particle cluster populations down to $z=6$ \citep{Thompson.2026}, and off-centre proto-globular clusters forming at $5 \lesssim z \lesssim 11$ in dwarf galaxy progenitors \citep[FIRE:][]{Sameie.2023}. By contrast, only a few high-redshift studies have explicitly followed the central regions of galaxies and early NSC assembly, investigating the seeding of NSCs by bound star clusters within the first billion years \citep{Garcia.2025}, and the hybrid assembly of an NSC via cluster accretion and in-situ star formation in a Milky Way progenitor at $z>4$ \citep[GigaEris:][]{vanDonkelaar.2024}.
% add Deng+ and RIGEL as soon as the paper is out (from BUGS2026)

Thus far, NSC formation has been studied either in idealised galaxy models, in large cosmological volumes that do not resolve parsec-scale nuclei, or in cosmological zoom-in simulations restricted to individual systems or small samples of low-mass galaxies. How NSCs emerge and assemble within the first billion years across a cosmological sample of galaxies spanning a few orders of magnitude in stellar mass -- with a resolved multiphase interstellar medium and individual stars -- remains to be explored.

In this paper, we use VESTRAL, a new suite of cosmological zoom-in simulations of galaxies in the first billion years with a resolved multiphase interstellar medium and individual stars \citep{Nelson.2027a, Smith.2027}, to study the NSCs of a sample of galaxies with $10^{4}$--$10^{9}$\MSUN in stars at $z=5.5$--15. VESTRAL galaxies at $z\sim6$ form stars with stellar-to-halo mass efficiencies of about 10 per cent or below, follow a star-forming main sequence with a large scatter and with bursty star-formation histories, and are compact in their stars, with sizes of about 100\PC, but extended in their gas, out to about 1\KPC \citep{Nelson.2027a}. Their star formation is extraordinarily clustered: dense star clusters form from the collapse of the gas and expel their residual gas within $\lesssim10$\MYR \citep{Nelson.2027b}. Gaseous and stellar disks appear as transient phases of a cycle of gas inflow, disk formation, starburst and feedback-driven disruption \citep{Anirudh.2027}. Supernovae explode individually, about 10 per cent of them clustered in space and time, and drive the warm and hot gas at hundreds of km\,s$^{-1}$ both within \citep{Saha.2027} and outside the galaxy bodies \citep{Smith.2027}; the galaxies enrich their surrounding intergalactic medium early on \citep{Kapahtia.2027}; and their massive black holes grow little through Bondi accretion \citep{Kurinchi-Vendhan.2027}. 

VESTRAL does not seed or impose any central stellar component. With VESTRAL, we can therefore ask whether galaxies in the first billion years are nucleated and how common NSCs are, what their structural properties and stellar populations are, and when and how NSCs form and grow, across different assembly histories. Because the simulations end at $z=5.5$, we can only study the early phases of NSC formation: a direct comparison with the NSCs of the Milky Way and of nearby galaxies is beyond the scope of this paper.

The paper is organised as follows. In Section~\ref{sec:methods} we summarise the simulations and describe how we identify and characterise NSCs. In Section~\ref{sec:results_geography} we present the population of VESTRAL NSCs, i.e. their demographics, densities and stellar populations, and in Section~\ref{sec:results_history} we follow their formation and evolution along the histories of their hosts, from individual cases to the whole population. In Section~\ref{sec:discussion}, we discuss how far this picture can be trusted, given the resolution and the model of VESTRAL, what physics it reflects, from the rapid starbursts in which NSCs form, to their multiple origins, and the opportunities that such dense nuclei open for the study of chemical signatures, stellar remnants and black holes. We summarise in Section~\ref{sec:summary}.

\begin{figure*}
\centering
\includegraphics[width=0.95\textwidth]{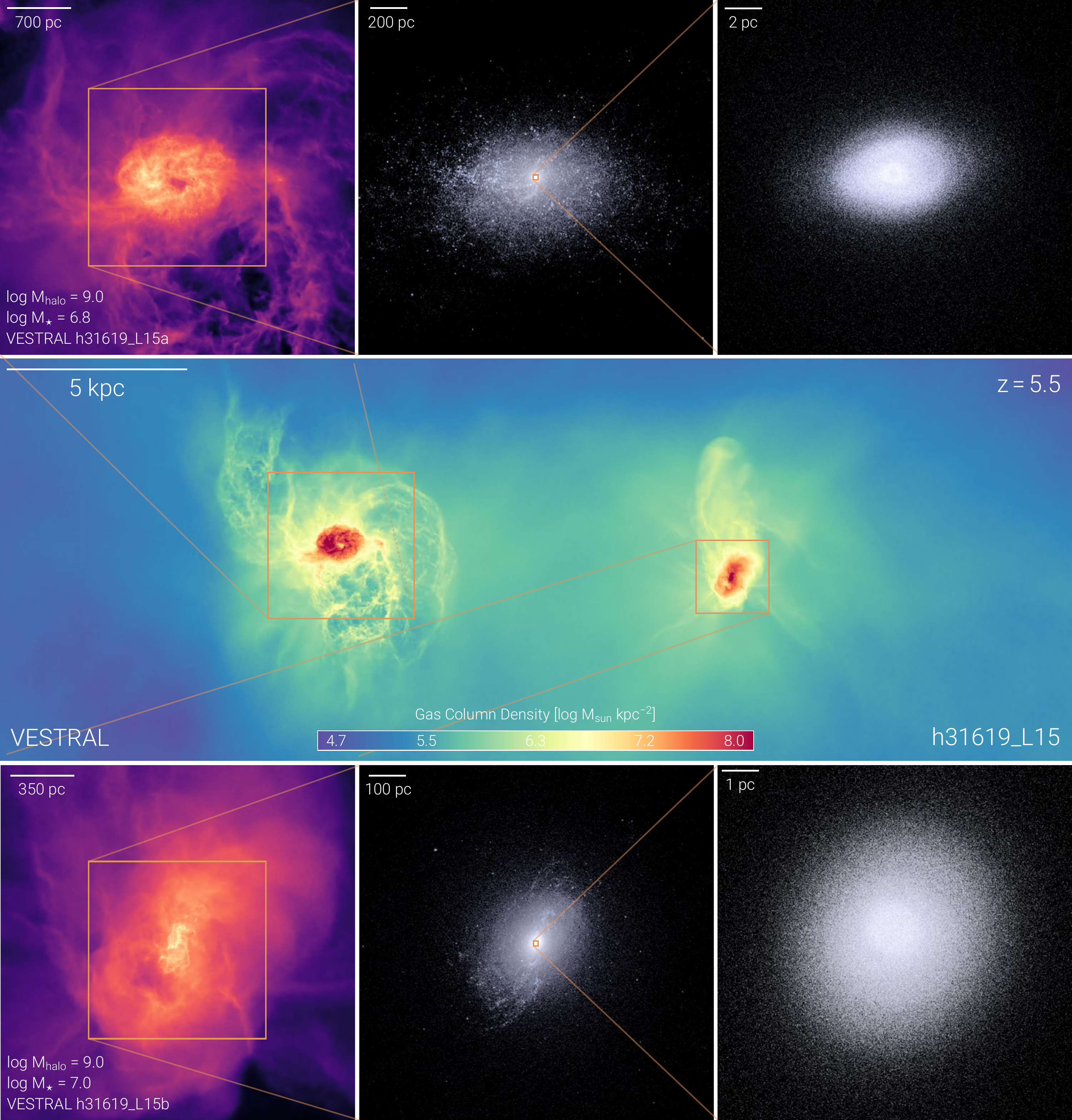}
\caption{\textbf{VESTRAL captures galaxies in the first billion years from tens of kpc down to their parsec-scale stellar nuclei.} We show a zoom-in sequence from the gas distribution of the inner region (30\KPC across) of the h31619 simulation at $z=5.5$, where two galaxies of similar mass are close neighbours (centre panel). The top row zooms further onto the galaxy h31619a, the bottom row onto its companion h31619b. In each row, from left to right: the gas surface density on the scale of the galaxy body (a few kpc across), the stellar light of the same galaxy as a mock, three-band, JWST-like image without dust (about 0.5--1\KPC across), and the ultra-compact stellar structure in its centre (about 5--10\PC across); scale bars in each panel give the physical sizes. Halo masses are $M_{\rm 200c}$, galaxy stellar masses are within twice the stellar half-mass radius.}
\label{fig:overview}
% https://github.com/dnelson/temet/blob/master/temet/projects/vestral.py#L2452
\end{figure*}

\section{Simulations and methods}
\label{sec:methods}

\subsection{The VESTRAL simulations}
\label{sec:methods_sims}
VESTRAL \citep{Nelson.2027a, Smith.2027} is a suite of 12 cosmological zoom-in simulations of galaxies in the first billion years, run with the moving-mesh code \textsc{arepo} \citep{Springel.2010} and the Imladris model for the interstellar medium (ISM), star formation and stellar feedback \citep{Smith.2026Imladris}, and including massive BH physics \citep{Nelson.2027a}. Here we summarise only the aspects that are most relevant for nuclear star clusters (NSCs hereafter); the simulations and their galaxies are presented in \citet{Nelson.2027a}.

The zoom-in regions are evolved down to $z=5.5$, i.e. to the end of the epoch of reionization, when the target haloes have total masses of $10^{8-10}$\MSUN and their central, i.e. main, galaxies have stellar masses of $10^{5-9}$\MSUN. They are run at three resolution levels, L14, L15 and L16, with baryonic mass resolutions of about 190, 24 and 3\MSUN. The gravitational softening of the stars is comoving, i.e. 0.03--3 physical \PC over $z=15$--5.5 depending on the level, whereas the gas cells are adaptive and, in the dense ISM, reach typical sizes of 0.3--2\PC\footnote{Throughout this paper, lengths in pc and kpc are physical, whereas we denote comoving lengths by cpc and ckpc.} (Table~\ref{tab:resolution}). VESTRAL hence resolves the innermost parsecs of galaxies at all three levels: as we will see, this is a necessary condition for the formation of NSCs, whose sizes are of a few parsecs (Section~\ref{sec:results_props_struct}).

\begin{table}
\centering
\caption{\textbf{Resolution details of the VESTRAL simulations of this paper.} We provide baryonic and dark-matter particle masses; gravitational softening lengths of the stars and of the dark matter, and minimum softening of the gas cells, in comoving pc and in physical pc at $z=15$, 10 and 5.5, i.e. $\epsilon_{\rm c}/(1+z)$. Finally, we quote the typical size (radius) of the gas cells in the dense ISM ($n_{\rm H}>100$\,cm$^{-3}$) and the size of the smallest gas cells.}
\label{tab:resolution}
\small
\begin{tabular}{lccc}
\hline
 & L14 & L15 & L16\\
\hline
$m_{\rm baryon}$ [M$_\odot$] & 190 & 24 & 3\\
$m_{\rm DM}$ [M$_\odot$] & 1040 & 130 & 16\\
$\epsilon_{\rm stars}$ [cpc] & 18 & 9 & 0.4\\
\quad [pc] at $z=15$ & 1.1 & 0.56 & 0.025\\
\quad [pc] at $z=10$ & 1.6 & 0.82 & 0.036\\
\quad [pc] at $z=5.5$ & 2.8 & 1.4 & 0.062\\
$\epsilon_{\rm DM}$ [cpc] & 72 & 36 & 18\\
\quad [pc] at $z=15$ & 4.5 & 2.3 & 1.1\\
\quad [pc] at $z=10$ & 6.5 & 3.3 & 1.6\\
\quad [pc] at $z=5.5$ & 11 & 5.5 & 2.8\\
$\epsilon_{\rm gas,min}$ [cpc] & 1.3 & 0.7 & 0.3\\
\quad [pc] at $z=15$ & 0.08 & 0.04 & 0.02\\
\quad [pc] at $z=10$ & 0.12 & 0.06 & 0.03\\
\quad [pc] at $z=5.5$ & 0.20 & 0.11 & 0.05\\
Gas cell size, dense ISM [pc] & 2.0 & 0.9 & 0.26\\
Minimum Gas cell size [pc] & 0.58 & 0.19 & 0.05\\
\hline
\end{tabular}
\end{table}

The gas follows a non-equilibrium primordial chemical network including molecular hydrogen, and can cool down to the temperature of the cosmic microwave background, and in practice down to $20-60$ K at our redshifts, so that a multiphase ISM develops. Stars form in gas that is gravitationally unstable, i.e. where the local Jeans mass falls below $N_{\rm J}=8$ times the mass of the gas cell, with an efficiency of unity per free-fall time. Gas cells that reach densities of $10^6$\,cm$^{-3}$ are converted into stars immediately. Stars are hence born close to the densities at which the collapse of the gas is no longer resolved: the birth configuration of dense stellar systems depends on the star-formation model, the cooling channels, the resolution of the gas, and the softening of the stars (Sections~\ref{sec:disc_robustness} and \ref{sec:disc_physics}).

The non-equilibrium chemistry follows nine primordial species, including H$_2$, which forms both in the gas phase and on dust grains, whose abundance scales as a broken power-law function of metallicity \citep{RemyRuyer.2014}. Metal-line cooling is tabulated as a function of the total metallicity with custom calculations based on CLOUDY \citep[v23;][]{Chatzikos.2023} for collisional and photo-ionization processes and assuming ionization equilibrium, and the gas is exposed to a uniform, time-dependent ultraviolet background \citep{Faucher-Giguère.2020}, with self-shielding, and to the far-ultraviolet and ionising radiation of local stars. VESTRAL includes no radiation pressure. Stars return the yields of 27 individual elements, which we use for the abundances of the NSCs; all gas starts from a metallicity floor of $10^{-4}$\,Z$_\odot$, with no dedicated model for Population III stars \citep{Smith.2026Imladris, Nelson.2027a}.

Individual stars are sampled from a \citet{Kroupa.2001} initial mass function (IMF) between 0.08 and 150\MSUN, and all stars more massive than 3\MSUN at L16 (5\MSUN at L15) are tracked individually: at L15 and L16 each is represented by its own particle, whereas at L14 they are discrete members of more massive stellar particles; less massive stars are grouped into stellar particles \citep{Smith.2026Imladris, Nelson.2027a}. All stars return mass and metals at the end of their lives; in addition, every individually tracked star emits radiation according to its own evolutionary track and explodes as a resolved supernova \citep[SN;][]{Saha.2027} and/or leaves a compact remnant, according to the non-rotating stellar models of \citet{Costa.2025}, computed with the PARSEC~v2.0 code \citep{Nguyen.2022}. No natal kicks are imparted to the remnants. Star particles keep their unique identifiers throughout, so that individual stars and remnants can be followed in time. Massive black holes are seeded with $10^3$\MSUN in all haloes more massive than $10^8$\MSUN \citep[see][]{Kurinchi-Vendhan.2027}.

Importantly for this paper, the dynamics of stars is collisionless and softened. VESTRAL hence captures the gas collapse that forms dense stellar systems and the prompt expulsion of the gas around newborn clusters on time-scales of $\lesssim10$\MYR, but not two-body relaxation, mass segregation and evaporation, which drive the longer-term evolution of real star clusters \citep[Section~\ref{sec:disc_robustness}; ][]{Nelson.2027b}.

\begin{table*}
\centering
\caption{\textbf{Properties of the twelve showcase galaxies of VESTRAL at $z=5.5$, and of their nuclei.} We list the name of the zoom-in simulation and the resolution level available at $z=5.5$. For the host galaxies, we list the halo mass, the galaxy stellar mass and the 3D stellar half-mass radius, all from \textsc{subfind}, and the nucleation flag (S: secure, T: tentative, --: not nucleated). For the NSCs, we list three size estimates, the fiducial NSC mass \MNSC (in 3D, within \rNSC) and the NSC-to-galaxy stellar mass ratio (definitions in Table~\ref{tab:quantities}). All galaxies are the central of the target halo of their simulation (\textsc{subfind} index 0), except h31619b (\textsc{subfind} index 1891). All values are at $z=5.5$, at the highest resolution level available at this redshift: for the zooms listed at L14, the L15 and L16 runs, still in progress, enter our analysis at higher redshifts and in our resolution tests (Section~\ref{sec:methods_selection} and Appendix~\ref{app:resolution}). These are the same galaxies showcased by \citet{Nelson.2027a}, and we call the twin galaxies of the h31619 simulation of Fig.~\ref{fig:overview} h31619a (the central of the target halo) and h31619b (the central of the neighbouring halo).}
\label{tab:showcase}
\small\setlength{\tabcolsep}{4pt}
\begin{tabular}{lcccccccccc}
\hline
Zoom & Level & $\log M_{\rm 200c}$ & $\log M_{\rm stars}$ & $r_{1/2,\star}$ & NSC & $r_{\rm NSC}$ & $R_{\rm e,1}$ & $r_{\rm NSC,half}$ & $\log M_{\rm NSC}$ & $M_{\rm NSC}/M_{\rm stars}$\\
 & & [M$_\odot$] & [M$_\odot$] & [pc] & & [pc] & [pc] & [pc] & [M$_\odot$] & \\
\hline
h1958 & L14 & 10.1 & 8.6 & 325 & S & 16.0 & 3.5 & 4.7 & 8.0 & 0.21\\
h5072 & L14 & 10.0 & 8.5 & 175 & S & 10.2 & 3.0 & 3.5 & 7.9 & 0.27\\
h15581 & L15 & 9.6 & 7.5 & 35 & S & 6.1 & 1.2 & 2.0 & 7.1 & 0.43\\
h23908 & L15 & 9.5 & 7.7 & 36 & S & 5.1 & 1.7 & 2.4 & 7.2 & 0.34\\
h31619a & L15 & 9.0 & 7.1 & 5 & T & 18.4 & 0.2 & 2.1 & 6.9 & 0.59\\
h31619b & L15 & 9.0 & 7.3 & 4 & S & 4.1 & 1.5 & 1.9 & 7.0 & 0.50\\
h73172 & L15 & 9.1 & 7.7 & 18 & T & 31.0 & 0.8 & 2.8 & 7.4 & 0.53\\
h219612 & L16 & 8.7 & 6.7 & 29 & -- & & & & & \\
h311384 & L16 & 8.5 & 6.3 & 5 & S & 20.6 & 3.1 & 2.5 & 6.2 & 0.74\\
h446076 & L16 & 8.2 & 5.3 & 67 & T & 2.2 & 0.2 & 0.3 & 4.4 & 0.12\\
h539722 & L16 & 8.4 & 5.6 & 120 & -- & & & & & \\
h844537 & L16 & 8.0 & 4.9 & 5 & -- & & & & & \\
\hline
\end{tabular}
\end{table*}

The simulations store snapshots every few Myr. These are `full' at $z=20$, 15, 14, 13, 12, 11.5 and then every $\Delta z=0.5$ down to $z=5.5$, and `mini', without e.g. chemical abundances, in between. Galaxies are identified with the FoF and \textsc{subfind} algorithms \citep{Springel.2001}, and followed in time with stellar-based merger trees that we construct for this paper (Section~\ref{sec:methods_props}). 
%(e.g. $\sim2.8$\MYR along the main progenitors of h31619 at L15).

\subsection{Galaxy sample}
\label{sec:methods_selection}

Each of the VESTRAL zoom-in regions is centred on a target halo, but the simulations also follow, self-consistently, many other haloes and galaxies within the high-resolution regions. We use 11 of the 12 zoom-in regions of VESTRAL (Table \ref{tab:showcase}), and within each consider all galaxies that, at any of the snapshots that we analyse, are:
\begin{itemize}
    \item central galaxies, i.e. the main \textsc{subfind} object of their FoF group;
    \item more massive than $10^4$\MSUN in stars;
    \item hosted by gravitationally-bound dark matter;
    \item not contaminated by low-resolution dark matter.
\end{itemize}
For each zoom-in region and redshift, we use the best available resolution level, i.e. L16, L15 or L14, as not all our simulations have reached $z=5.5$ at all levels at the time of writing (Table~\ref{tab:sample}).

We consider only central galaxies because the profiles of satellites are affected by interactions with their hosts, e.g. due to tidal stripping; satellites enter only the histories of Section~\ref{sec:results_history}. The minimum galaxy stellar mass, which corresponds to about 50, 400 and 3300 star particles at L14, L15 and L16, is motivated by the nucleated fraction, which is essentially zero below it (Section~\ref{sec:results_demographics}): we lower it to $10^2$\MSUN only for the nucleated fractions and for the earliest phases of the galaxy histories. The requirement of bound dark matter removes compact, dark-matter-free star clusters \citep{Nelson.2027b}, none of which would be classified as nucleated, as they lack a host component (Appendix~\ref{app:sample}). A galaxy is uncontaminated if no low-resolution dark matter particle is bound to it and its FoF group has a low-resolution dark matter particle fraction of $10^{-5}$ or less. Throughout, the stellar mass of a galaxy, \Mstars, is the total stellar mass bound to it according to \textsc{subfind}, without any aperture.

\begin{figure*}
\centering
\includegraphics[width=0.33\textwidth]{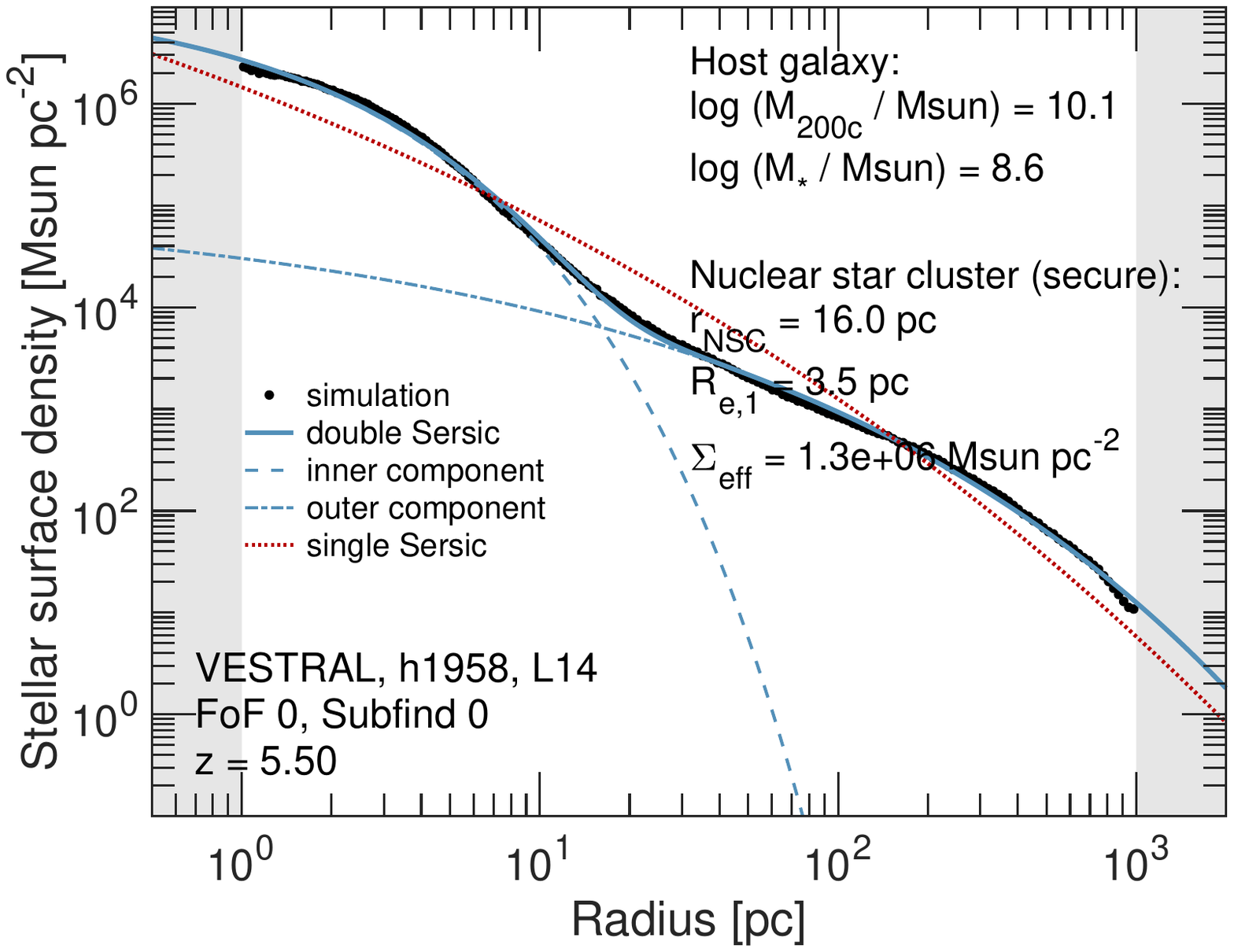}
\includegraphics[width=0.33\textwidth]{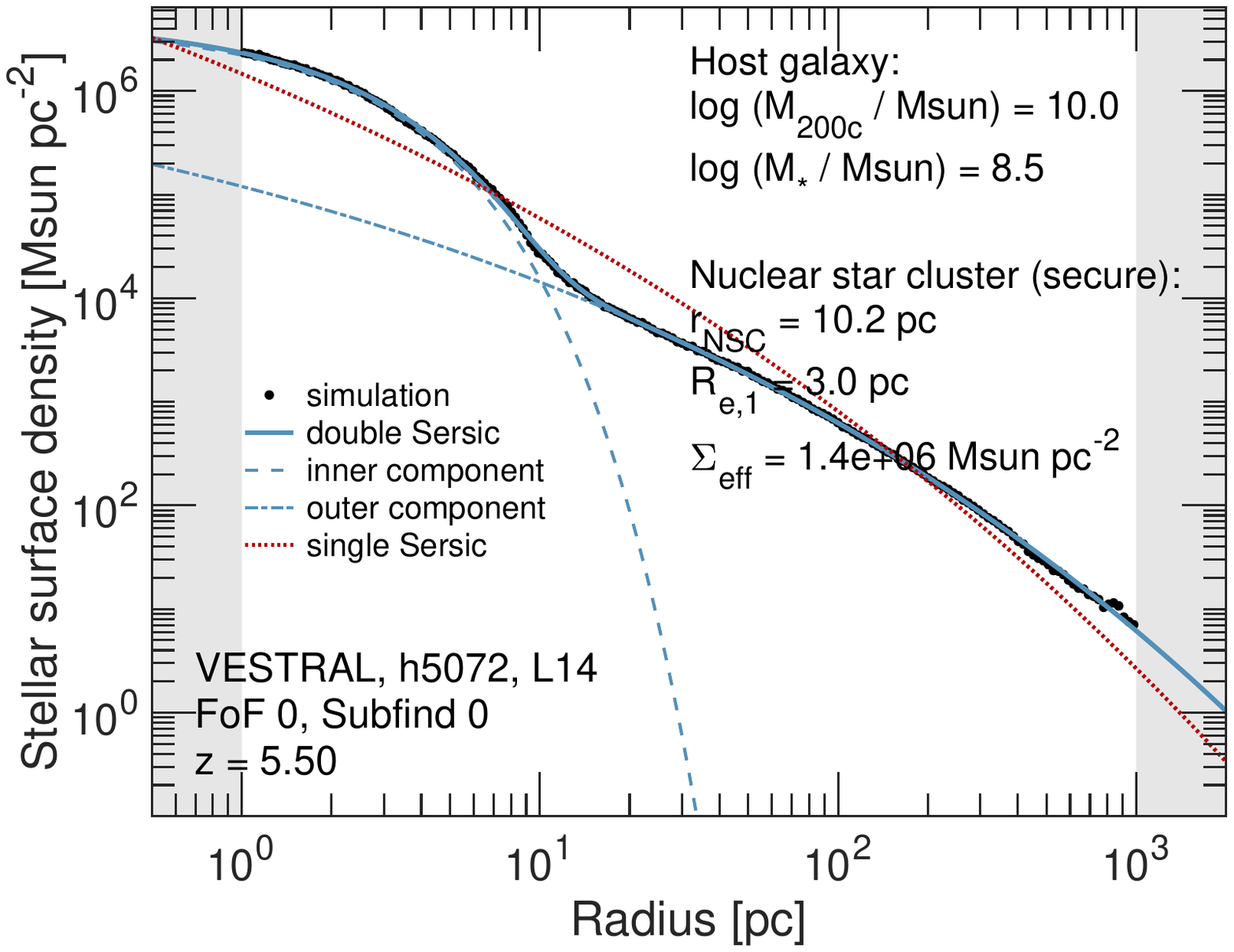}
\includegraphics[width=0.33\textwidth]{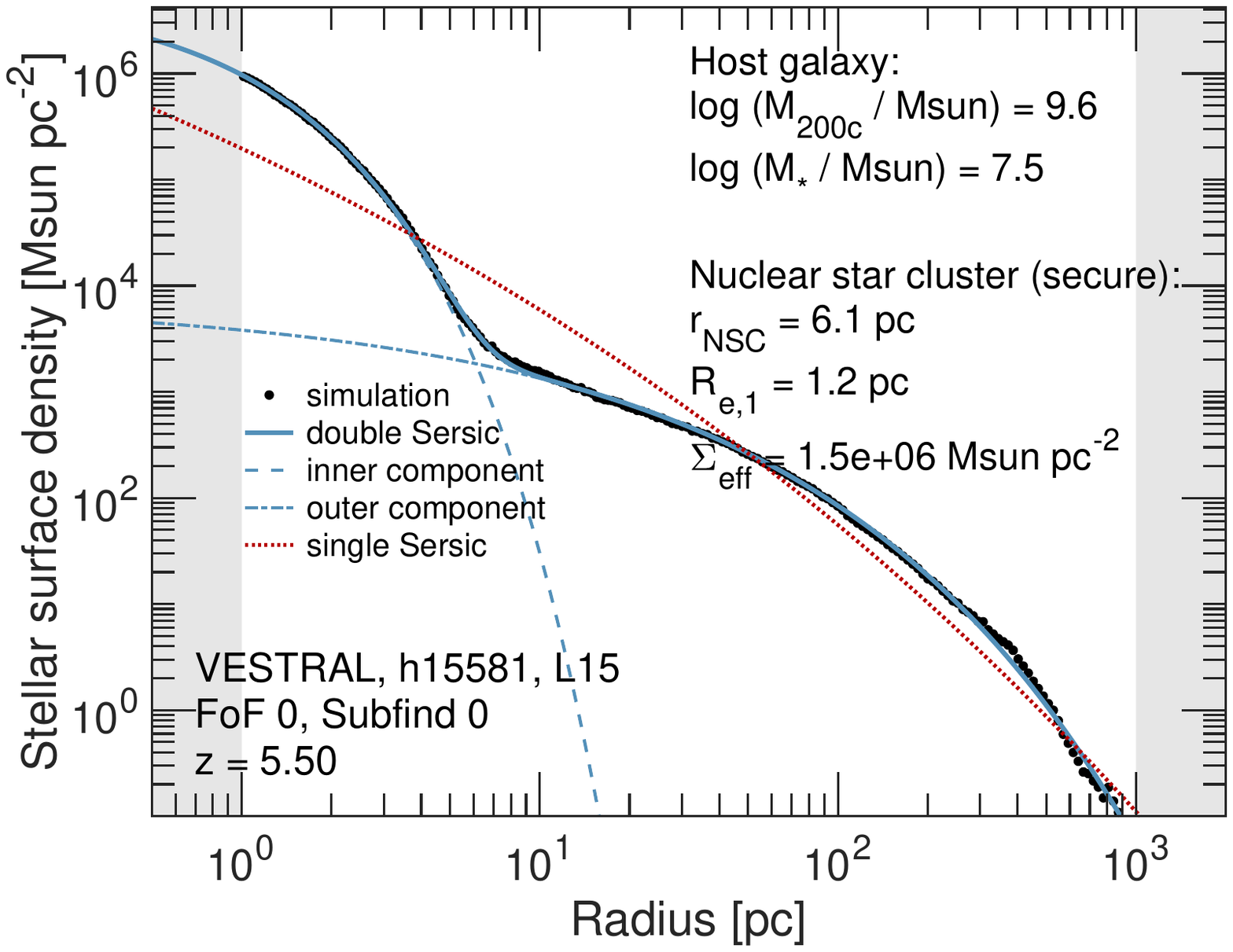}\\
\includegraphics[width=0.33\textwidth]{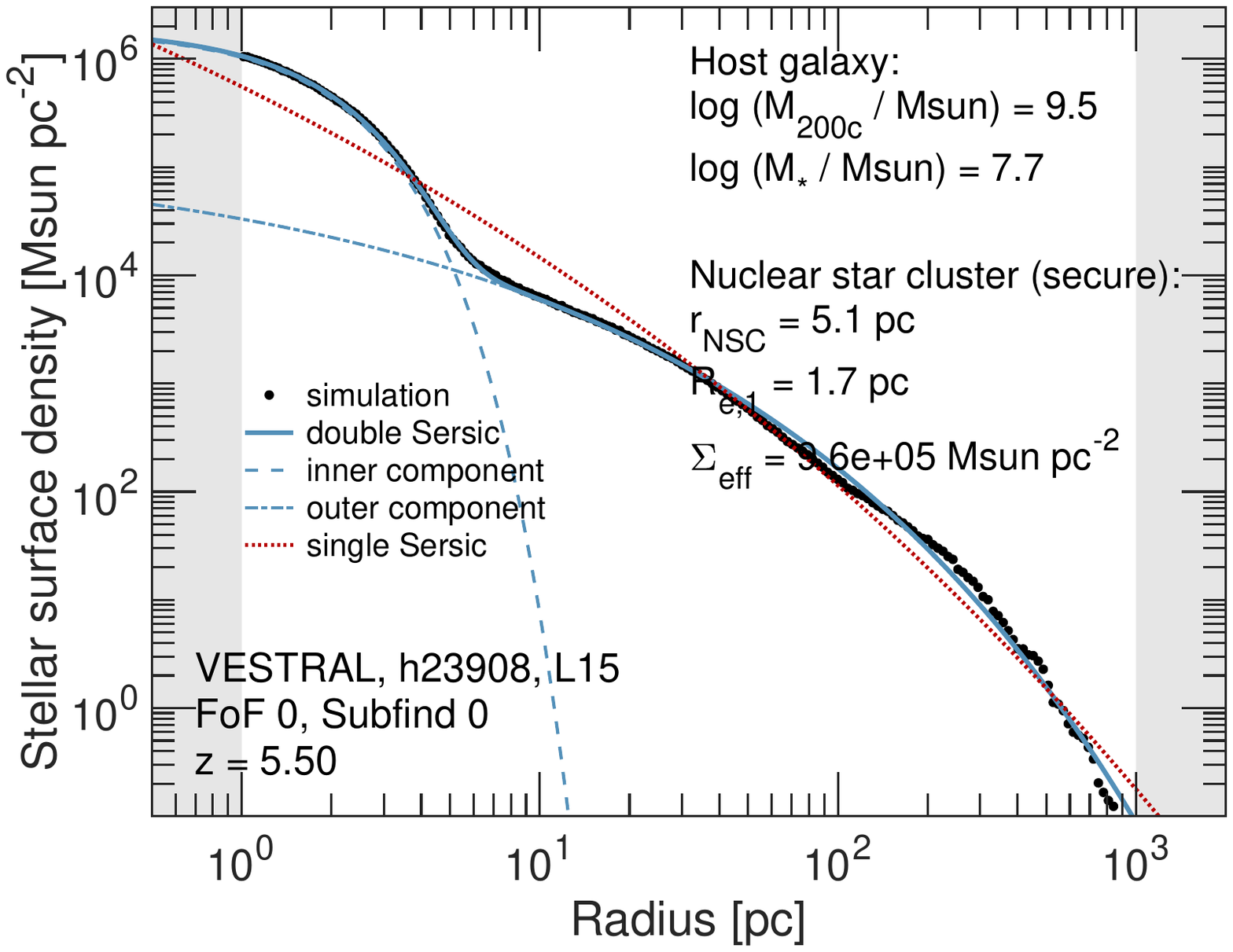}
\includegraphics[width=0.33\textwidth]{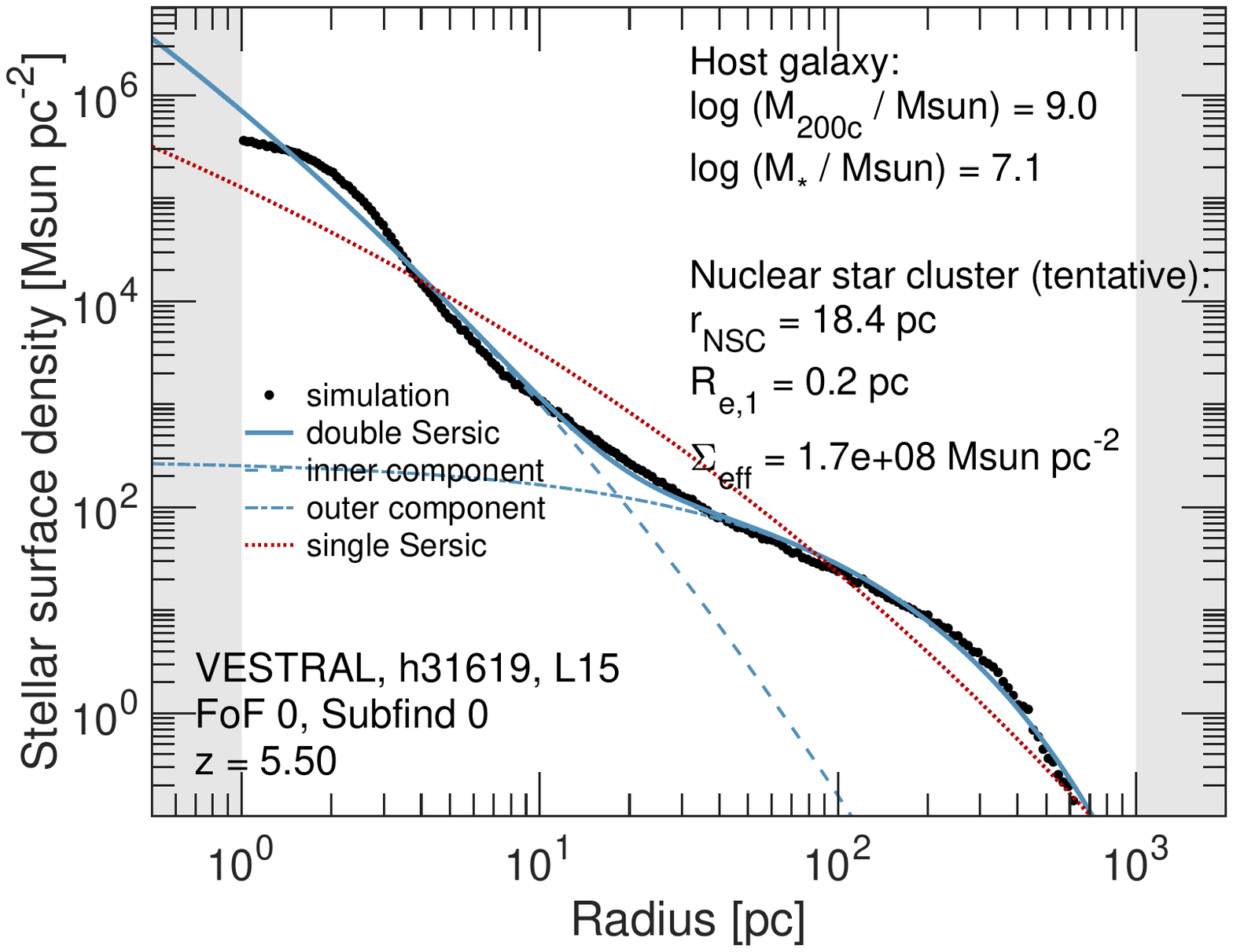}
\includegraphics[width=0.33\textwidth]{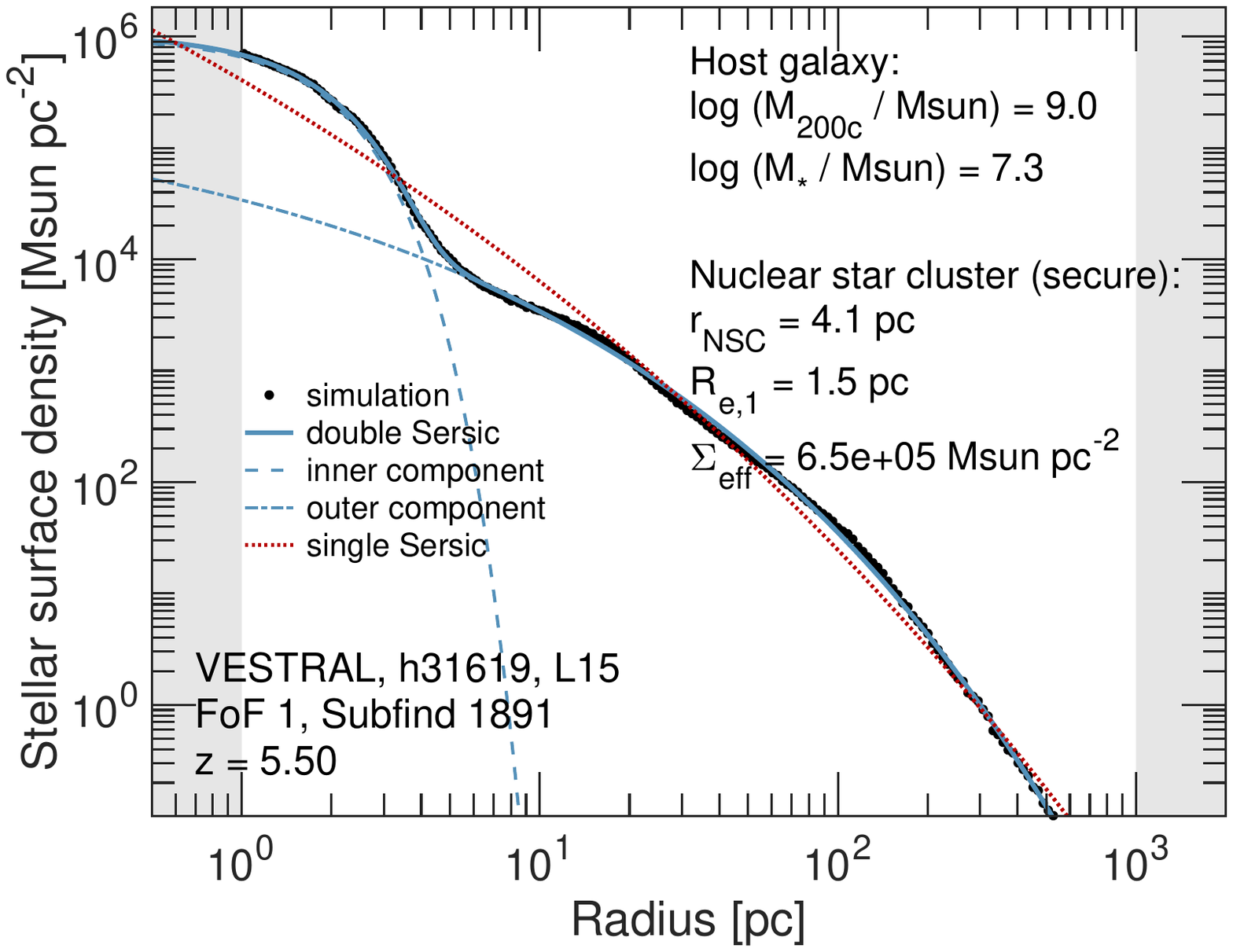}\\
\includegraphics[width=0.33\textwidth]{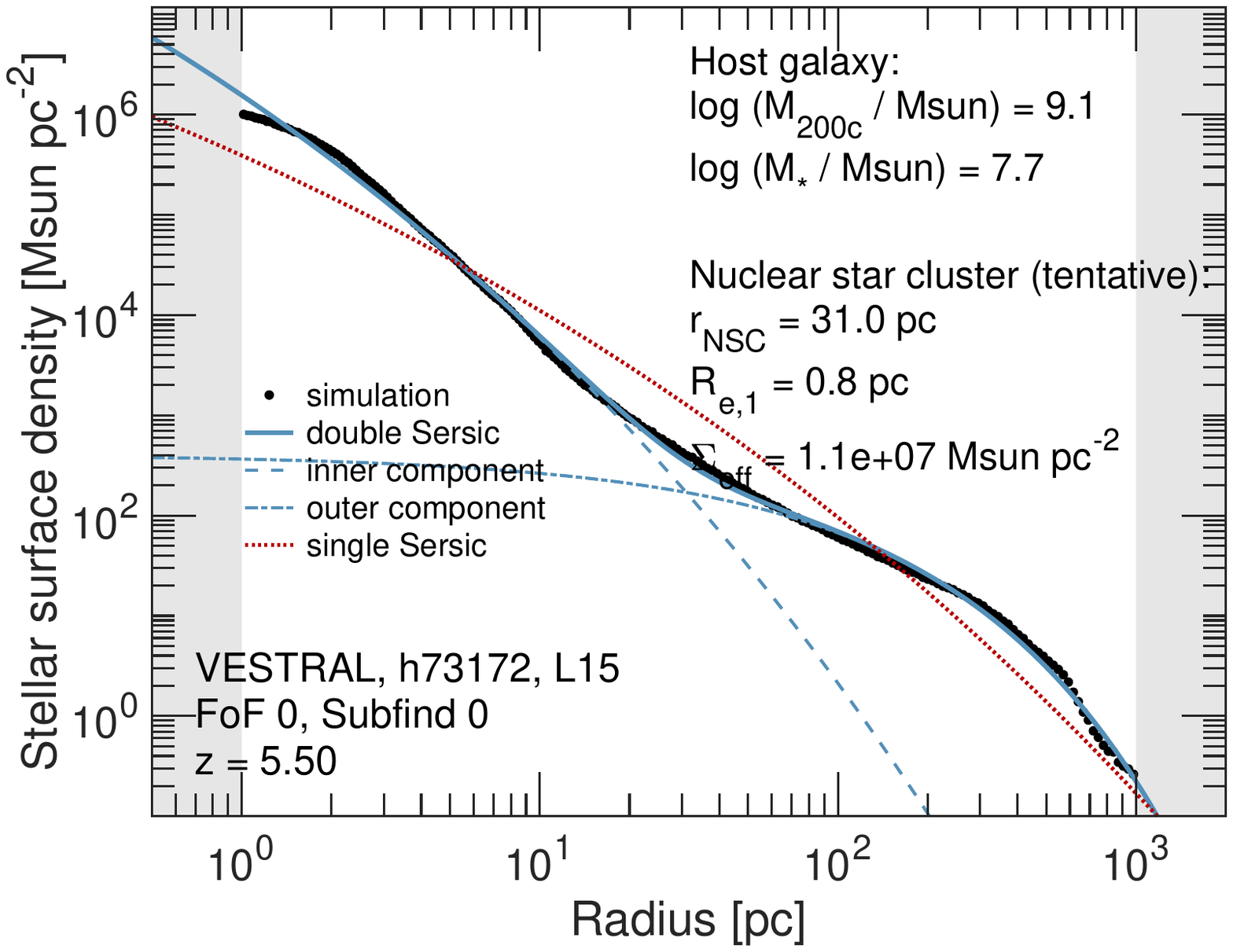}
\includegraphics[width=0.33\textwidth]{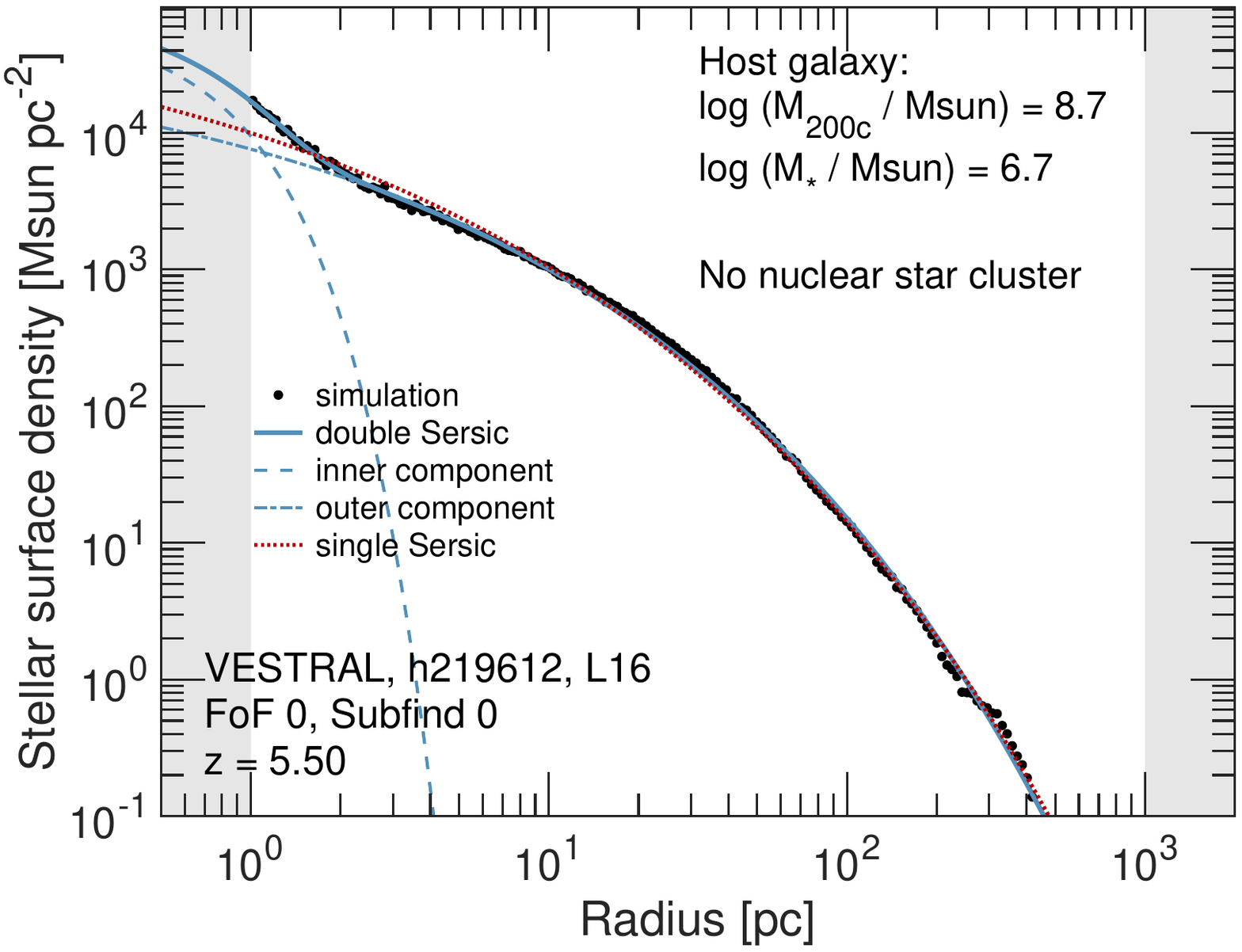}
\includegraphics[width=0.33\textwidth]{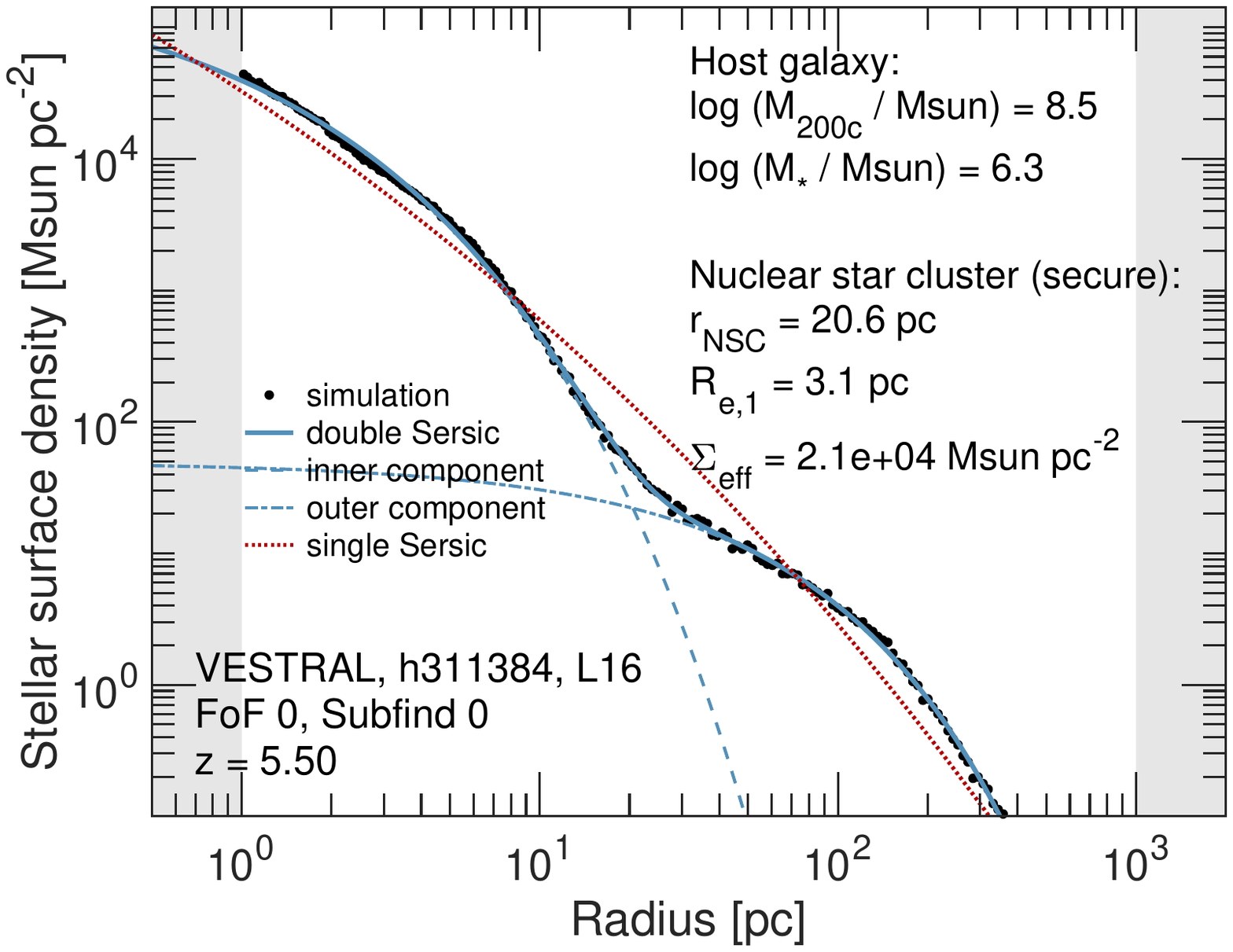}\\
\includegraphics[width=0.33\textwidth]{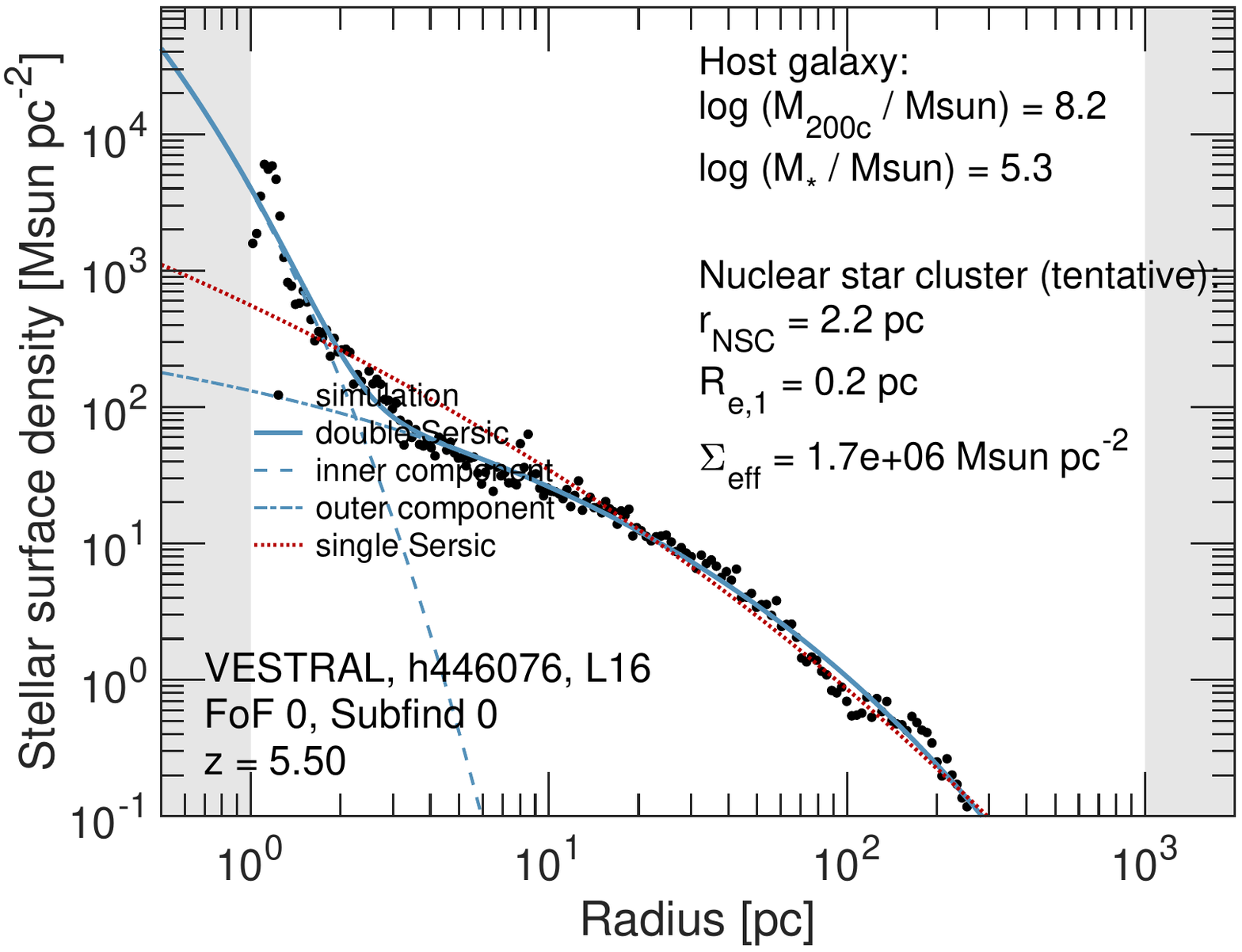}
\includegraphics[width=0.33\textwidth]{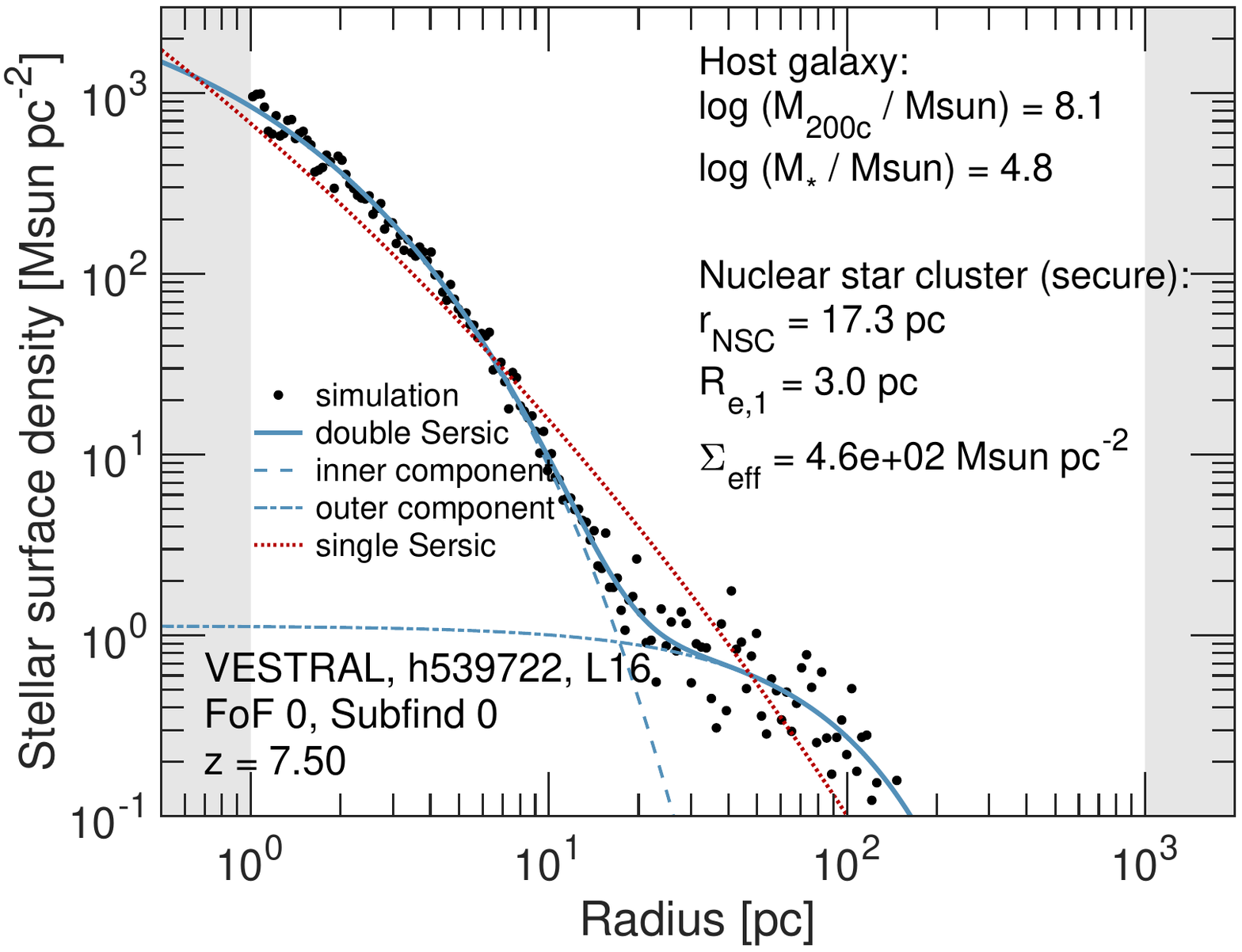}
\includegraphics[width=0.33\textwidth]{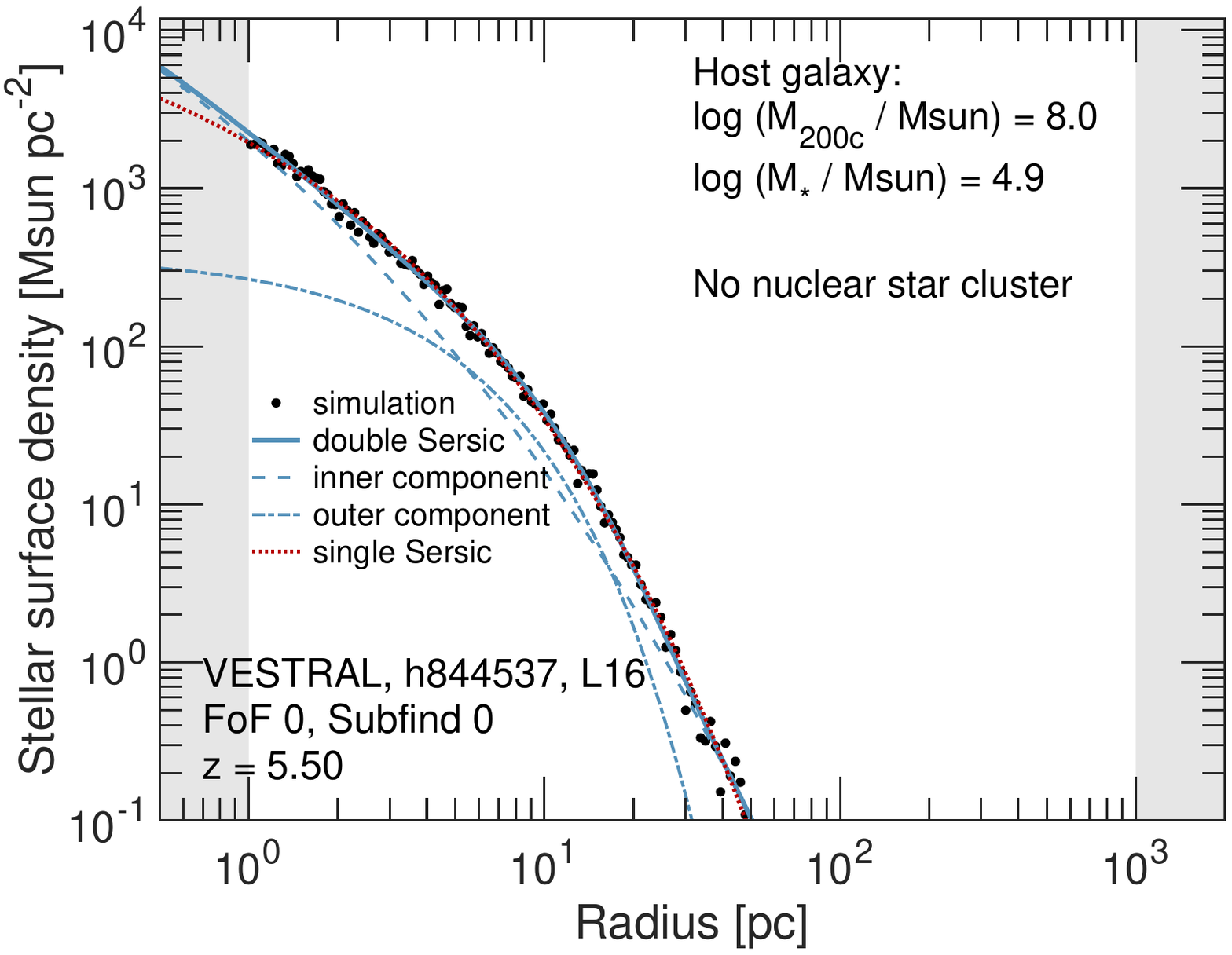}
\caption{\textbf{Nine of the twelve showcase VESTRAL galaxies host a stellar nucleus at $z\simeq5.5$: a compact component of a few parsecs that stands out from the inward extrapolation of the host.} Here we show azimuthally averaged, projected stellar mass surface density profiles of the 11 target galaxies of the VESTRAL zoom-in regions (Table~\ref{tab:showcase}) and of the neighbouring galaxy of h31619 (Section~\ref{sec:methods_selection}), at $z=5.5$, except for h539722, which is shown at $z=7.5$ (snapshot 305): at $z\lesssim7$, its nucleus becomes a separate \textsc{subfind} object, orbiting tens of parsecs away from the centre of its host. Panels are shown approximately from higher to lower host halo masses from top left to bottom right -- and hence ordered by the best resolution level available at $z=5.5$ at the time of writing, from L14 (top left) to L16 (bottom right). Black dots show the simulated profiles, i.e. the \textsc{subfind}-bound stars within a cylinder of 1\KPC radius and depth (Section~\ref{sec:fitting}), in a random projection. Blue curves denote the best-fit double S\'ersic model (solid), with its inner (dashed) and outer (dot-dashed) components; red curves denote the best-fit single S\'ersic model. Grey shaded areas mark the radii excluded from the fits, i.e. below 1\PC and beyond 1\KPC. In each panel, labels give the zoom simulation name, resolution level and \textsc{subfind} index of the galaxy, the total mass of its host halo, \Mtwoc, and its stellar mass, \Mstars. For nucleated galaxies, we also give whether the NSC is secure or tentative (Section~\ref{sec:methods_nucleated}), its fiducial size, i.e. the crossing radius of the two S\'ersic components, \rNSC, its secondary size, \Reone, and its effective surface density, \SigmaE (Section~\ref{sec:methods_props}).}
\label{fig:profiles}
\end{figure*}

Together with the second most massive galaxy of h31619 (h31619b in \citealt{Nelson.2027a}, depicted in Fig.~\ref{fig:overview}), the 11 target galaxies are the 12 showcase galaxies of Fig.~\ref{fig:profiles} and Table~\ref{tab:showcase}.

For the population analyses of Section~\ref{sec:results_geography}, we stack all the galaxies of all zooms at eight redshifts, $z=5.5$, 6.5, 7.5, 8.5, 10, 11.5, 13 and 15, i.e. at cosmic times from about 1040 to 270\MYR after the Big Bang. They are chosen among the full snapshots to be nearly equally spaced in logarithmic cosmic time, from the end of the simulations to beyond $z\sim14.5$, where the existence of galaxies detectable by JWST is debated \citep[e.g.][]{Carniani.2024, Naidu.2026}. As the time-scales of haloes, galaxies and nuclei are a roughly fixed fraction of the age of the Universe, this samples their evolution evenly, while limiting the number of times the same galaxy enters the stacks at a similar stage.

This yields 363 galaxies in total across the eight chosen snapshots (Table~\ref{tab:sample}), 68 of which have more than $10^6$\MSUN in stars. Most of them are neighbours of the targets of the two most massive zooms, h1958 and h5072 (251 entries, mostly at L14). The stacks hence sample all central galaxies at each epoch, not only the main progenitors of the $z=5.5$ galaxies, which we follow in Section~\ref{sec:results_history}; because the same galaxy can enter the stacks at more than one redshift, the stacked data points are not all independent.

\subsection{Identifying nuclear star clusters, i.e. nucleated galaxies}
\label{sec:methods_nucleated}
\label{sec:fitting}

We identify NSCs from the stellar surface density profiles of their hosts. For each galaxy, we measure the azimuthally averaged, projected stellar mass surface density profile of the star particles bound to it according to \textsc{subfind}, within a cylinder of 1\KPC radius and 1\KPC depth centred on the \textsc{subfind} position of the galaxy, i.e. on its most bound particle (Section~\ref{sec:methods_props}). Restricting the profiles to the bound stars removes nearby galaxies and unbound debris projected along the line of sight, as well as the many star clusters that \textsc{subfind} identifies as objects of their own \citep{Nelson.2027b}. Unless otherwise stated, we project along the $z$ axis of the simulation box, i.e. along a random direction with respect to the galaxies (more on this in Section~\ref{sec:disc_labs}).

We bin the profiles logarithmically between 1\PC and 1\KPC, more finely within 20\PC, and fit the bins above 0.1\MSUNPC with a single and with a double S\'ersic model \citep{Sersic.1968}. Each S\'ersic component is described by its effective radius, $R_{\rm e}$, the surface density at that radius, $\Sigma_{\rm e}$, and its S\'ersic index, $n$. In the double S\'ersic model, the component with the smaller effective radius is the inner one, with subscript 1, and the other the outer one, with subscript 2. Binning and fitting choices are detailed in Appendix~\ref{app:robustness}.

We consider a galaxy nucleated, i.e. hosting an NSC, if its profile requires a compact central component in addition to a more extended one. Operationally, we require that: both fits converge and the double S\'ersic model is statistically preferred, with a well-constrained inner component; the inner component is compact, as NSCs in the local Universe, clearly smaller than the outer one, and the two cross within the fitted range, which defines the NSC radius, \rNSC; and each component is supported by the data, i.e. the inner one dominates the central bins and the outer one, which is not a flat floor of scattered particles, a substantial range of radii. The nine conditions that implement these requirements, their thresholds and their motivation are given in Appendix~\ref{app:robustness}.
%
%We consider a galaxy nucleated, i.e. hosting an NSC, if its profile requires a compact central component in addition to a more extended one. Operationally, a galaxy is nucleated if all of the following conditions are met (thresholds and their motivation in Appendix~\ref{app:robustness}):
%\begin{enumerate}
%    \item \textit{Usable fits:} both the single and the double S\'ersic fits converge.
%    \item \textit{Well-defined inner shape:} the size and shape of the inner component are constrained by the data, i.e. not at the bounds of the fit.
%    \item \textit{Double S\'ersic preferred:} the double S\'ersic model is statistically preferred over the single one.
%    \item \textit{Compact inner component:} the inner component is compact, as for NSCs in the local Universe.
%    \item \textit{Separated components:} the two components have clearly different sizes.
%    \item \textit{Defined nuclear radius:} the two components cross within the fitted range, from inner to outer dominance; the outermost such crossing defines the NSC radius, \rNSC.
%    \item \textit{An inner component that dominates the centre:} over a minimum number of fitted bins.
%    \item \textit{An outer component that describes the host:} over a larger minimum number of fitted bins.
%    \item \textit{A non-flat host:} the outer component is not a flat floor of scattered particles.
%\end{enumerate}
Galaxies whose profiles cannot be fit count as non-nucleated. We further label an NSC as tentative if its decomposition is only loosely constrained, e.g. if the effective radius of the inner component lies below the innermost fitted radius, where its parameters are extrapolated, and as secure otherwise. This flag does not change the classification, and we report results for all NSCs as well as for the secure ones only.

Our classification takes the profiles at face value: we classify a galaxy as nucleated if its stellar profile looks nucleated, as an observer would with a sufficiently resolved image, and assess the effects of resolution separately (Appendix~\ref{app:resolution}). Our definition is hence purely structural and anchored to the centre of the galaxy, as the broad, observationally motivated definition of NSCs as an excess of stellar light above the inward extrapolation of the host profile on scales below 50\PC \citep{Neumayer.2020}. It involves neither a minimum NSC mass nor a minimum number of star particles, nor any comparison with the gravitational softening. It also excludes the many off-centre star clusters that form in VESTRAL galaxies \citep[the topic of ][]{Nelson.2027b}.
We set the innermost radius of the profiles and fits to 1\PC at all resolution levels, so that a single number marks the regions that may be affected by resolution: this is optimistic at L14, where the stellar gravitational softening is 1--3\PC, and conservative at L16, where it is more than ten times smaller: there, two of the three tentative NSCs are tentative only because their \Reone falls below 1\PC, and could be considered secure. The classification is robust against reasonable variations of all these choices, which change the nucleation of individual, marginal galaxies but not the nucleated fractions (Appendix~\ref{app:robustness}).

% Stellar surface density profiles: one panel per galaxy, z=5.5 (snap 397), except h539722 at snap 305
%\newcommand{\profdir}{figures/profiles}

\subsection{Measurements of nuclear star clusters and their hosts}
\label{sec:methods_props}

All profiles and NSC properties are measured around the \textsc{subfind} position of each galaxy, which agrees with independent stellar centres to within a few tenths of a parsec for nearly all galaxies (Appendix~\ref{app:definitions}). As the fiducial size of an NSC we use its crossing radius, \rNSC (Section~\ref{sec:methods_nucleated}), and as the fiducial mass, \MNSC, the mass of the \textsc{subfind}-bound stars within a 3D sphere of radius \rNSC. For the comparison with observed systems, more appropriate structural measures are the projected effective radius of the inner S\'ersic component, \Reone, and the effective surface density \SigmaE$\equiv M_{\rm 2D}(<R_{\rm e,1})/(\pi R_{\rm e,1}^2)$, i.e. the mean projected surface density within \Reone, measured on the particles (see Appendix~\ref{app:definitions} and Table~\ref{tab:quantities} for details). Other definitions of size and mass are possible; these are discussed in more detail in Appendix~\ref{app:definitions}. The differences in the values of these different definitions of size and mass bracket the uncertainty that is intrinsic to the separation of a nucleus from its host, and their range is shown where relevant. The stellar populations and stellar contents of the NSCs are those of the stars within \rNSC, mass weighted.

We characterise the host galaxies by their stellar mass, \Mstars (Section~\ref{sec:methods_selection}), and their haloes by the total mass of their FoF group within the radius enclosing 200 times the critical density, \Mtwoc, and the corresponding virial temperature, \Tvir = $\mu m_{\rm p} G M_{\rm 200c} / (2 k_{\rm B} R_{\rm 200c})$, with $\mu = 1.22$, i.e. for neutral primordial gas, so that $T_{\rm 200c} = 10^4\,$K marks the atomic-cooling limit. For NSC-to-host comparison of stellar-populations properties, the host galaxy of an NSC comprises the stars bound to the galaxy outside \rNSC. 

Along the main progenitor branches of the galaxies (Appendix~\ref{app:trees}), we date the formation of a host with its first star, and the birth of an NSC with the start of the first stretch of at least 20\MYR during which the galaxy is nucleated at every snapshot; we also record the first nucleated snapshot, or first identification. All these quantities are defined in Table~\ref{tab:quantities}, and discussed in Appendix~\ref{app:definitions}.

%%%%%%%%%%%%%%%%%%%%%%%%%%%%%%%%%%%%%%%%%%%%%%%%%%%%%%%%%%%%%%%%%%%%%%%%%%%%%
\section{Nuclear star clusters at $z\geq5.5$ in VESTRAL}
\label{sec:results_geography}

With VESTRAL, we resolve the innermost parsecs of the stellar distributions across a cosmological sample of galaxies within the first billion years. There, we find frequent, compact stellar nuclei that form self consistently, without any seeding or imposed central component. The Sections below present the quantitative analysis supporting these results.

Fig.~\ref{fig:overview} shows the zoom-in region of the VESTRAL simulation h31619 at $z=5.5$, which hosts two neighbouring galaxies of similar mass, each with \Mtwoc$\sim10^9$\MSUN and \Mstars$\sim10^7$\MSUN. Galaxies at these masses and epochs are compact in the stars, yet embedded in gaseous structures that extend to kpc scales and that are, at times, disky \citep{Nelson.2027a, Anirudh.2027}. While their stellar bodies extend to $\sim$100\PC, their \textsc{subfind} stellar half-mass radii are only 4--5\PC \citep[Table~\ref{tab:showcase} and][]{Nelson.2027a}, indicating that most of their stars are in the centre. Indeed, as Fig.~\ref{fig:overview} shows, both galaxies of h31619 host central, dense, parsec-scale stellar structures that stand out from the rest of the stellar body: nuclear star clusters.

\begin{figure*}
\centering
\includegraphics[width=0.45\textwidth]{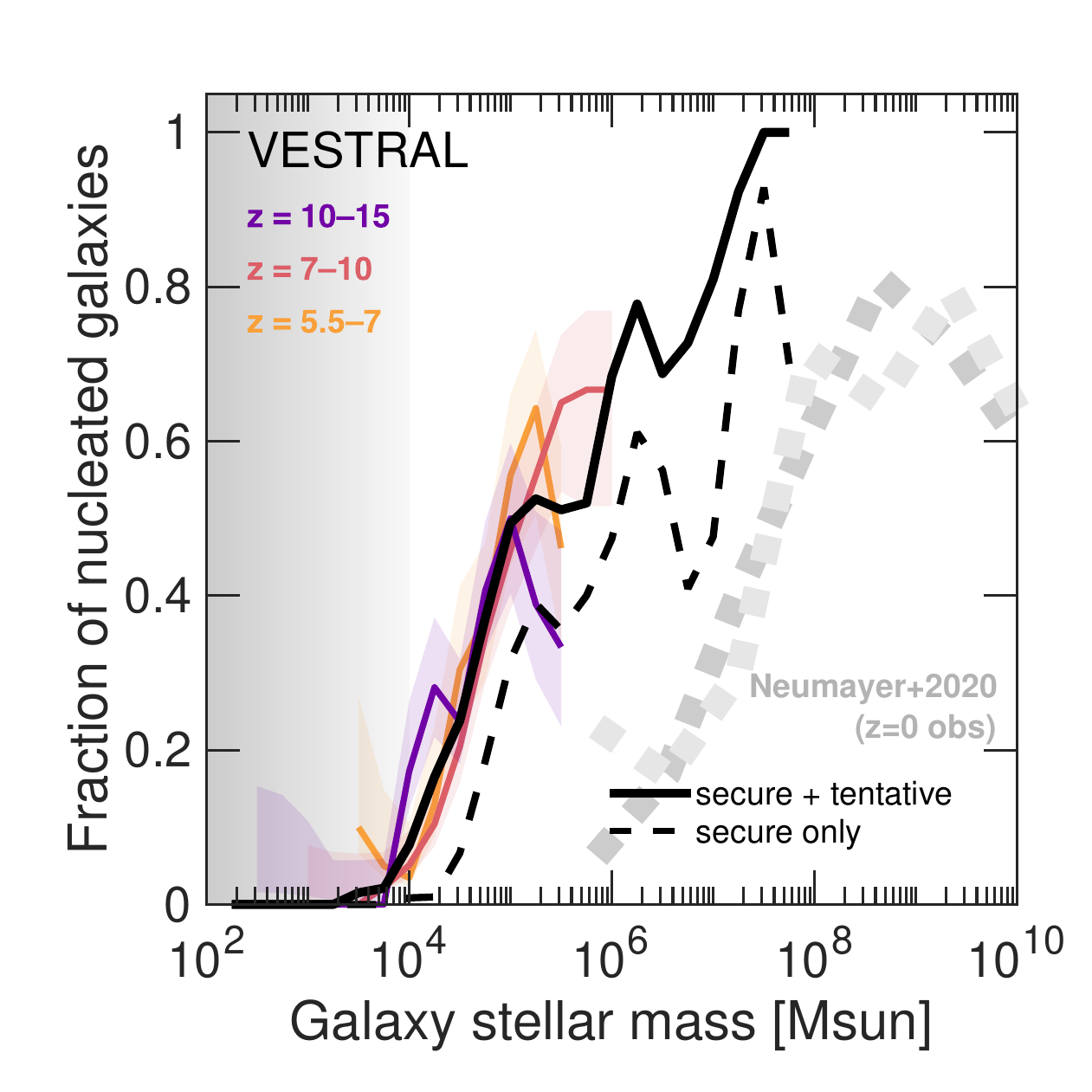}
\includegraphics[width=0.45\textwidth]{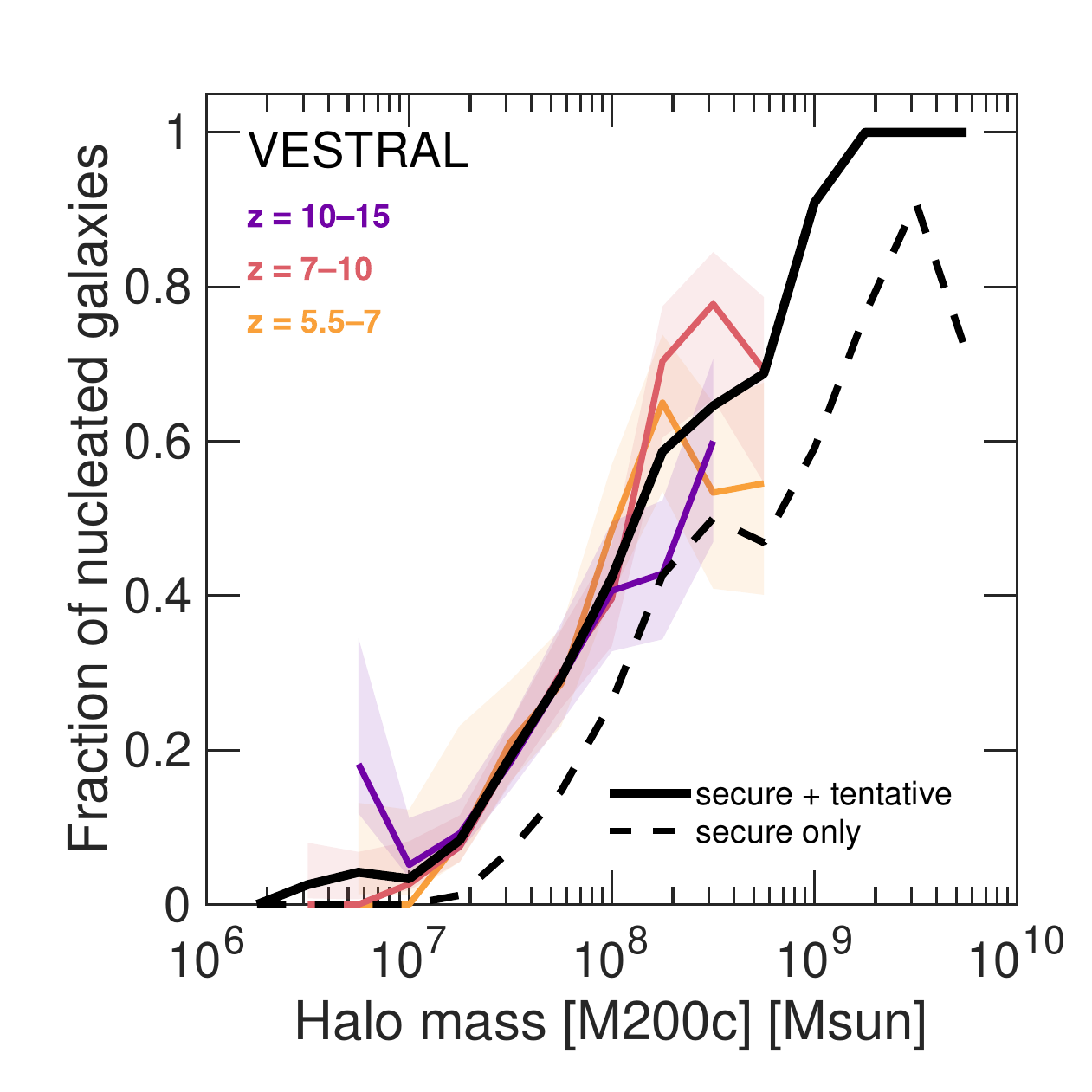}
\includegraphics[width=0.45\textwidth]{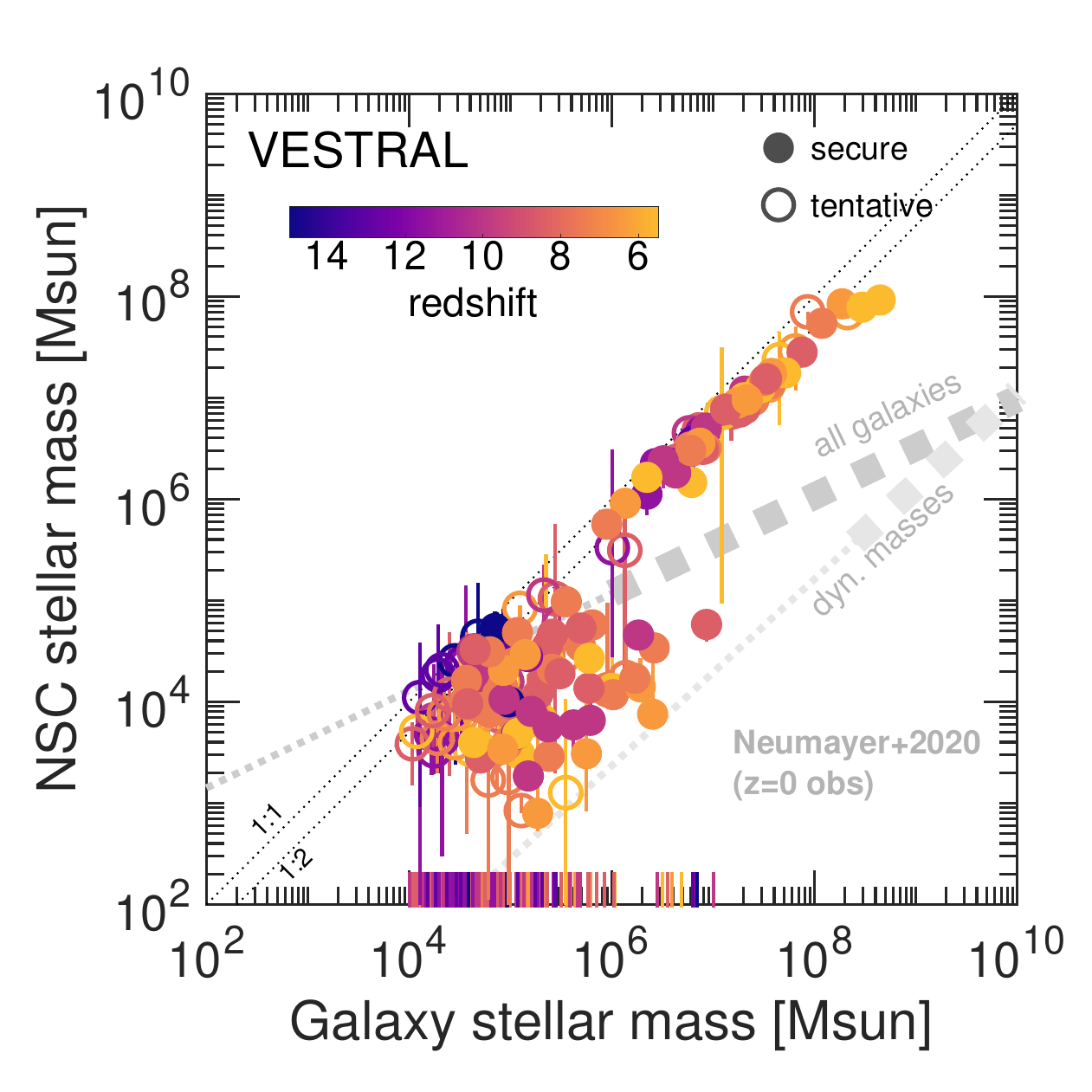}
\includegraphics[width=0.45\textwidth]{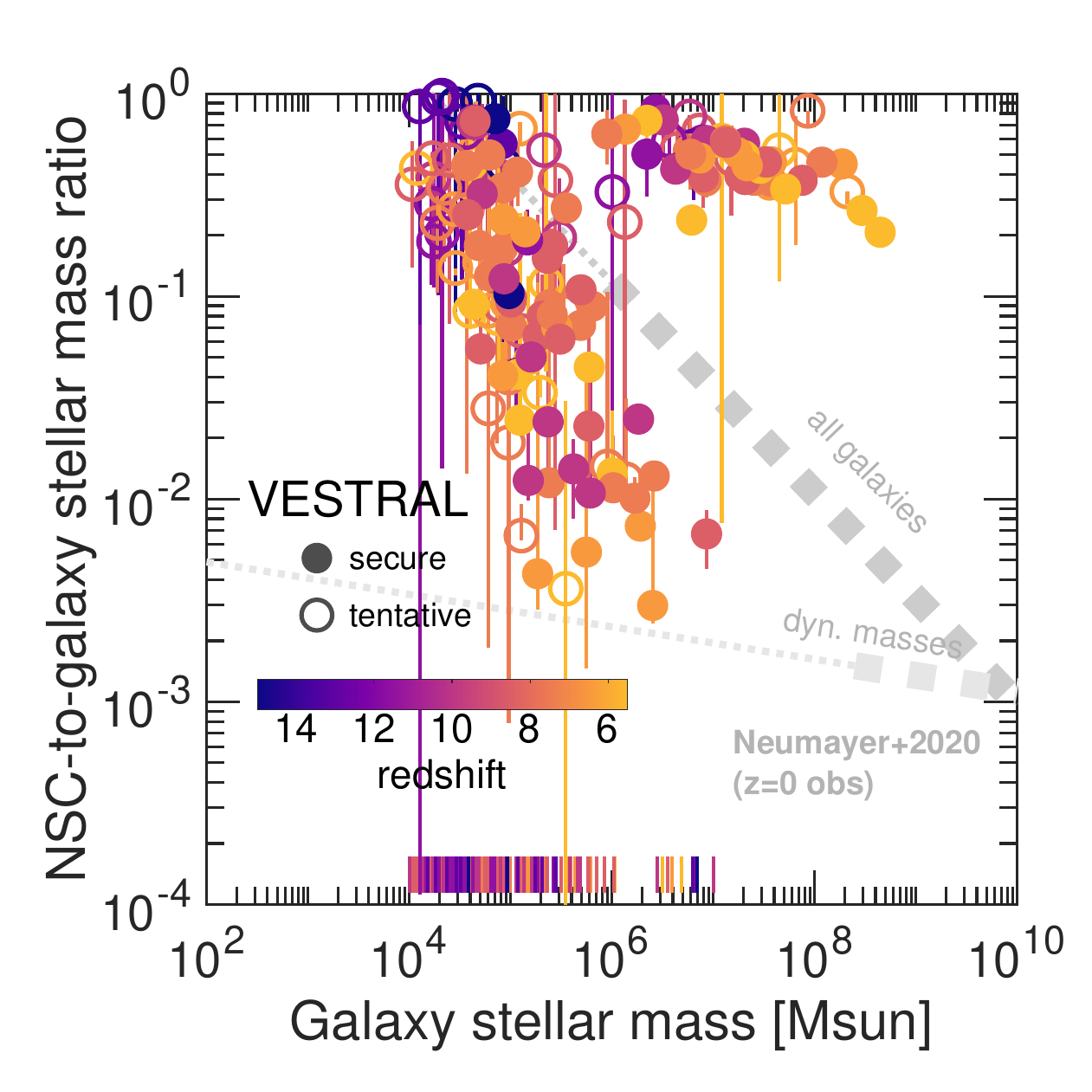}\\
\caption{\textbf{Nucleated galaxies are common in the first billion years: the nucleated fraction rises from essentially zero below $10^4$\MSUN in stars to unity above $10^7$\MSUN, at all redshifts, and NSCs contain up to about half of the stars of their hosts.}
In the top left and right panels, we show the fraction of nucleated galaxies vs. host galaxy stellar mass and vs. halo mass, respectively. In both top panels, solid (dashed) curves include secure and tentative (secure only) NSCs, for all redshifts together (black) and for $z=5.5$--7, 7--10 and 10--15 separately (coloured, secure and tentative); fractions are computed in sliding windows of 1\,dex, so adjacent points are not independent; shaded bands show the 68 per cent binomial uncertainty on the fractions \citep{Cameron.2011}. These panels include all central galaxies down to $10^2$\MSUN in stars (554 galaxies across the sampled snapshots); the grey region in the top left panel marks the galaxies below $10^4$\MSUN, which we exclude from all other analyses (Section~\ref{sec:methods_selection}).
Bottom left: NSC stellar mass vs. galaxy stellar mass; dotted lines mark NSC masses equal to the galaxy stellar mass (1:1) and to half of it (1:2). Bottom right: NSC-to-galaxy stellar mass ratio vs. galaxy stellar mass. In both bottom panels, each symbol is one NSC of a galaxy with \Mstars$\geq10^4$\MSUN, from all the eight redshifts of our stacks, $z=5.5$--15, colour-coded by redshift; filled (open) symbols denote secure (tentative) NSCs, i.e. those whose double-S\'ersic decomposition is (is not) robustly constrained (Section~\ref{sec:methods_nucleated}). The fiducial NSC mass is the stellar mass within a 3D sphere of radius \rNSC; vertical bars span the range of our three NSC mass estimates. Ticks at the bottom mark the non-nucleated galaxies of the sample.
Grey dotted curves and thick dashed bands show the $z=0$ observations of \citet{Neumayer.2020}, for context: the nucleation fractions of early- and late-type galaxies (top left), which are lower limits, and the NSC-to-galaxy mass relations for all galaxies (their eq.~1) and for the subsample with accurate, mostly dynamical NSC masses, mostly in late types (their eq.~2; bottom panels).}
\label{fig:demographics}
\end{figure*}

The NSCs of Fig.~\ref{fig:overview} are just two examples of the many that naturally emerge in VESTRAL.
At $z=5.5$, the end of our simulations, VESTRAL returns 40 central  galaxies with \Mstars~$\geq10^4$\MSUN, about half of which (22) are nucleated. Half a billion years earlier, at $z=10$, already 20 of 47 galaxies host an NSC.
%: 13 with a secure and 9 with a tentative NSC. 
%Over all the eight redshifts of our stacks (Section~\ref{sec:methods_selection}), 158 of the 363 galaxies (44 per cent) are nucleated, 95 of them securely. At $z = 10$, 20 of 47 VESTRAL galaxies host an NSC; at $z=15$, five of eight.

\subsection{The case for nucleated galaxies in the first billion years}
\label{sec:results_presentation}

Fig.~\ref{fig:profiles} shows the stellar mass surface density profiles of the 12 showcase galaxies at $z=5.5$ (Section~\ref{sec:methods_selection}), nine of which are nucleated at $z=5.5$, six of them securely (Table~\ref{tab:showcase}); a tenth, the target galaxy of h539722, is shown at $z=7.5$, when it hosts a clear nucleus. In the nucleated systems, profiles exhibit a clear excess at radii $\lesssim10$--20\PC above the inward extrapolation of the host component, which the double S\'ersic fit describes as an inner contribution with \Reone$\simeq1$--4\PC and \SigmaE$\sim3\times10^4$--$10^6$\MSUNPC, and crossing radii \rNSC of $\sim4$--20\PC for the secure NSCs.

For contrast, the profiles of the two galaxies that are not nucleated at the time shown, the target galaxies of h219612 and h844537, are well described by a single component. In the former, which is extended, a hint of a cuspier inner component is too limited in extent to satisfy our conditions. The latter, instead, is itself a very compact stellar system, with a stellar half-mass radius of only about 5\PC: a galaxy that is, so to speak, all nucleus, with no extended host around it -- we get back to this in Sections~\ref{sec:results_history} and \ref{sec:discussion}.

Not all nuclei are equally simple. The NSCs of the target galaxies of the h73172 and h31619 simulations are classified as tentative only because they are very compact: the effective radius of their inner component, of 0.8 and 0.2\PC, falls below the innermost fitted radius of 1\PC. Their nuclear excess is nevertheless clear (although much more extended in h73172 than in other examples; Appendix~\ref{app:robustness}), and their 3D half-mass radii, of about 2--3\PC, are measured directly from the star particles and resolved.
The target galaxy of h31619 (FoF 0, \textsc{subfind} 0) exhibits, moreover, three components rather than two: a cored nucleus with an edge at 4--6\PC, perhaps disky in shape as Fig.~\ref{fig:profiles} suggests, a shoulder at $5$--20\PC, and the extended stellar body. Its profile would be better described by a triple S\'ersic model; the double S\'ersic fit attributes both the core and the shoulder to the inner component, so that its \rNSC of $\sim18$\PC reflects this choice rather than the size of the core, which has been in place, with a radius of about 5\PC, since $z\sim9.3$ (Section~\ref{sec:results_formation}). We do not attempt to fit more than two components in this paper, as it would complicate the classification for the whole sample. 

The target galaxy of the h539722 simulation is an interesting case on its own. We show its profile at $z=7.5$, when it hosts a clear NSC, embedded in a more diffuse host than the other examples (with a stellar mass of $10^{4.7}$\MSUN). The subsequent evolution of this galaxy is chaotic: from $z\simeq7$ the NSC drifts away from the centre of the galaxy (the minimum of the potential), and by $z=5.5$ it sits tens of parsecs away from it, as a separate bound object identified by \textsc{subfind} as its own subhalo, wandering within the potential well of a clumpy and fragmented galaxy. Because we measure profiles around the potential minimum and with the stars bound to the galaxy (Section~\ref{sec:methods_nucleated}), we classify this galaxy as not nucleated at $z=5.5$, even though it still hosts an off-centre NSC (perhaps a proto-globular cluster!).

Indeed, nucleated galaxies are not limited to the end of the simulated period: many of the galaxies of our stacks are nucleated already at much higher redshifts. We discuss the demographics and densities of all VESTRAL NSCs next.

\subsection{Relatively frequent phenomena of the high-$z$ Universe}
\label{sec:results_demographics}
According to VESTRAL, nucleated galaxies are not rare in the first billion years of cosmic history. Across the range $z=5.5-$15, between 32 and 63 per cent of the studied galaxies are nucleated, albeit with small numbers at $z\geq11.5$. 

The nucleated fraction is a steep function of galaxy stellar mass (Fig.~\ref{fig:demographics}, top left): it is essentially zero below $10^{4}$\MSUN and rises to about 50 per cent at $10^{5-6}$\MSUN and 75 per cent at $10^{6-7}$\MSUN, while all but one galaxy above $10^{7}$\MSUN are nucleated. At fixed stellar mass, the nucleated fractions of the three redshift intervals are consistent with each other within the uncertainties. Secure NSCs are found only in galaxies with \Mstars$\gtrsim10^{4.1}$\MSUN, and restricting the sample to them shifts the relation towards higher masses by about 0.5\,dex, but leaves its shape unchanged. At $10^{4-5}$\MSUN, the fractions of Fig.~\ref{fig:demographics} are lower limits: they are set mostly by galaxies simulated at our lowest resolution, L14, which returns fewer nuclei than L15 and L16 at these masses, whereas the three levels agree above $\sim10^5$\MSUN (Appendix~\ref{app:resolution}). 
On the other hand, galaxies below $10^4$\MSUN in stars, which we include explicitly for this analysis of the nucleated fraction, are hardly ever nucleated: of the 191 such galaxies, only two host an NSC, and none below $10^{3.5}$\MSUN.
This absence of nuclei is the same at L15 and L16 (Appendix~\ref{app:resolution}), where these galaxies consist of hundreds to thousands of star particles, and hence it is not a matter of particle number or of selection. Rather, as we have checked (albeit do not show), VESTRAL galaxies of these masses are typically themselves single, compact stellar systems: they are as compact as the NSCs of more massive galaxies, and no distinct nucleus can stand out, similar to the case of the main galaxy of h844537 in Fig.~\ref{fig:profiles} (bottom right).

In terms of halo mass, the occupation of haloes by NSCs is similarly independent of redshift (Fig.~\ref{fig:demographics}, top right) and steep: at all epochs, about 7 per cent of the galaxies in haloes below $10^{7.5}$\MSUN are nucleated, in comparison to all galaxies in haloes above $10^{9}$\MSUN being nucleated (26 in our stacks). This is a description of how haloes are occupied by NSCs at a given time, and not necessarily a threshold for their formation.

VESTRAL NSCs have stellar masses in the $10^{3-8}$\MSUN range, which increase with the stellar mass of the host (Fig.~\ref{fig:demographics}, bottom left). The NSCs make up a substantial fraction of their galaxies (bottom right): NSC-to-galaxy stellar mass ratios range from about 1 to 76 per cent (5th--95th percentiles), with medians of about 7--27 per cent in galaxies below $10^6$\MSUN and of about 45 per cent above. At fixed host mass, the relation between NSC and host galaxy stellar mass shows little evolution, with one exception: at \Mstars$\sim10^{4-5}$\MSUN, the earliest NSCs ($z\gtrsim11$) would seem to contain a larger share of their host's stars than those identified later. 
This is consistent with the earliest nuclei being, in practice, most of the stellar body of their hosts: in our highest-resolution simulations (L16), most NSCs contain more than half of the stars of their galaxies, at all redshifts. In turn, this would seem consistent with a simple picture in which the compact, non-nucleated galaxies below $10^4$\MSUN discussed above are the earlier stages of nucleated ones: once a more extended host builds up around such a compact stellar system, the latter stands out as its nucleus, initially containing a larger fraction of the stars of the galaxy, and its share decreases as the host keeps growing.
%(more on this in Sections~\ref{sec:results_formation} and \ref{sec:disc_physics}).

Compared to the relations measured in the local Universe \citep{Neumayer.2020}, shown in grey for context, VESTRAL NSCs are found in galaxies of much lower stellar mass, and contain a larger fraction of their stellar mass. This does not necessarily point to a tension with the $z=0$ data. Galaxies of $10^{5-8}$\MSUN at $z\gtrsim6$ reside in haloes of $10^{8-10.5}$\MSUN, which are expected to grow into haloes of $10^{11-12}$\MSUN by $z=0$, i.e. into the hosts of the galaxies with the highest nucleation fractions today. 
Moreover, the NSC-to-host mass ratios are expected to decrease with time, if the host galaxies grow more and faster than their nuclei. Yet the comparison suggests something more: in the very young Universe, galaxies of a given mass concentrate a much larger fraction of their stars into a compact, central structure than they do today. This is in line with the highly clustered star formation that VESTRAL returns at these epochs \citep{Nelson.2027b} and that JWST observations are starting to reveal \citep[e.g.][]{Adamo.2024, Mowla.2024}. Why this is so is the topic of Sections~\ref{sec:results_history} and \ref{sec:discussion}.

\begin{figure*}
\centering
\includegraphics[width=\textwidth, trim=0 0.9cm 0 0, clip]{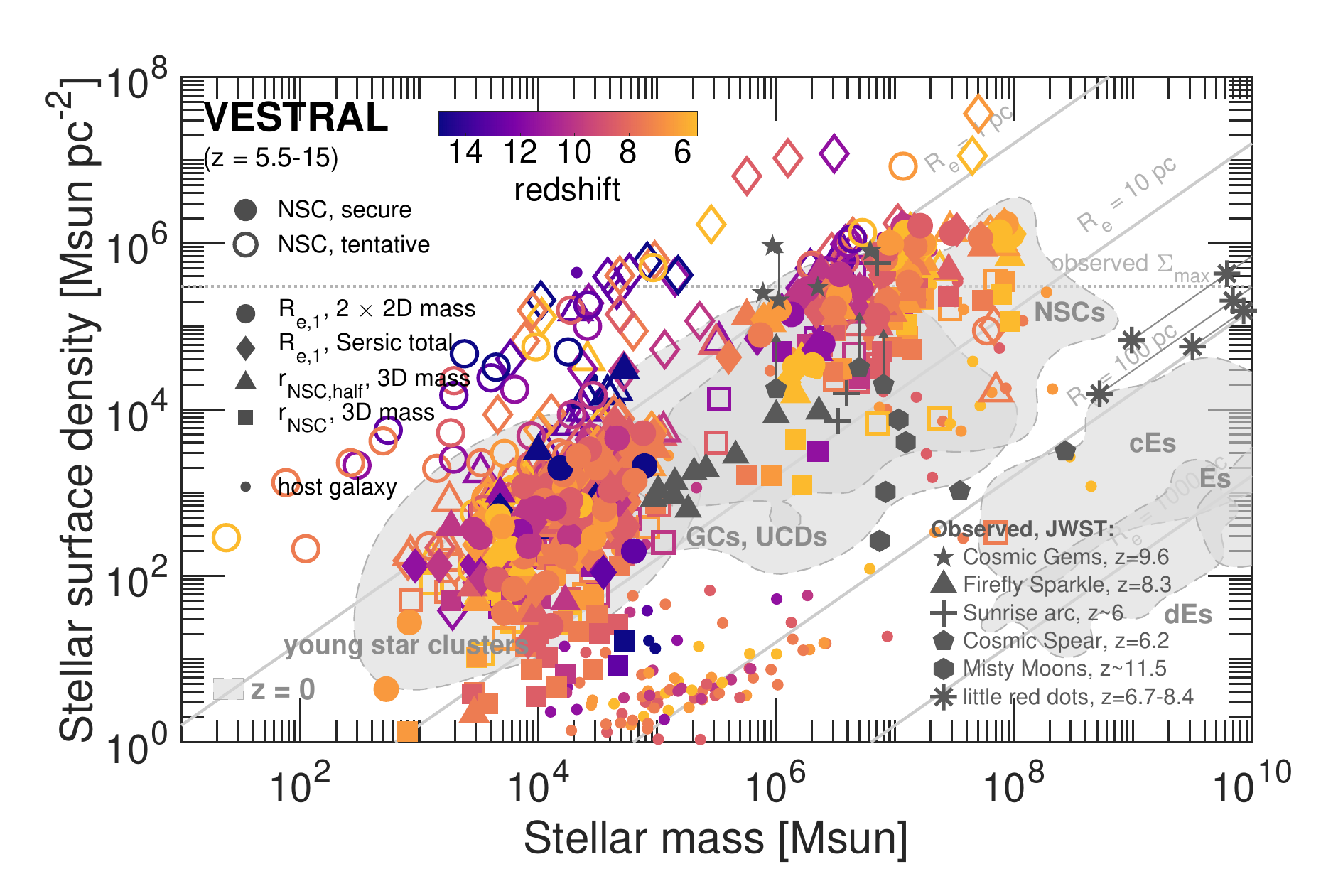}
\caption{\textbf{VESTRAL NSCs are extremely dense: the massive ones reach $10^{5-6}$\MSUNPC, more than local NSCs of the same mass and as much as the compact stellar objects observed by JWST at $z\gtrsim6$.}
We show the stellar surface density vs. stellar mass of all VESTRAL NSCs at $z=5.5$--15 (stacked sample, 158 NSCs; colours denote redshift; filled and open symbols denote secure and tentative NSCs; see Sections~\ref{sec:methods_selection} and ~\ref{sec:methods_nucleated}) and of their host galaxies (small dots). Each NSC is shown four times, once per definition of its size and mass (as per the legend;  Section~\ref{sec:methods_props}, Appendix~\ref{app:definitions}, and Table~\ref{tab:quantities}).  
The spread among the four symbols of an NSC quantifies the systematic uncertainty intrinsic to the separation of a nucleus from its host; the particle-based mass within \Reone ($2\,M_{\rm 2D}(<R_{\rm e,1})$) and related surface density may be considered closer to those observed. VESTRAL host galaxies (small colored dots) comprise all their bound stars, NSC included, as an observer would see them, and are plotted with $0.75\,r_{1/2,\star}$, the latter being their 3D stellar half-mass radius (Tables~\ref{tab:showcase} and \ref{tab:quantities}). Grey symbols denote JWST observations of lensed systems at $z\gtrsim6$ (Section~\ref{sec:results_props_struct} for details): surface densities of the Firefly Sparkle clusters (triangles) and arrows are lower limits; Sunrise-arc masses are upper limits; the three masses of each little red dot (SED fits with different AGN contributions; \citealt{Wang.2024}) are joined by thin lines. Shaded regions enclose 90 per cent of the dense stellar systems at $z=0$, as labelled (Section~\ref{sec:results_props_struct} for details). Solid grey lines mark constant effective radii and the dotted line the maximum surface density proposed for local stellar systems, $\Sigma_{\rm max}\simeq3\times10^{5}$\MSUNPC \citep{Hopkins.2010, Grudic.2019}, which the densest local NSCs exceed \citep{Neumayer.2020}. VESTRAL quantities are mass weighted, whereas observed masses and sizes are inferred from the light, which at high redshift is dominated by the youngest stars.}
% \tbd: add Dylan's star clusters (shaded)
\label{fig:jwst}
\end{figure*}

\begin{figure*}
\centering
\includegraphics[width=\textwidth, trim=0 0.9cm 0 0, clip]{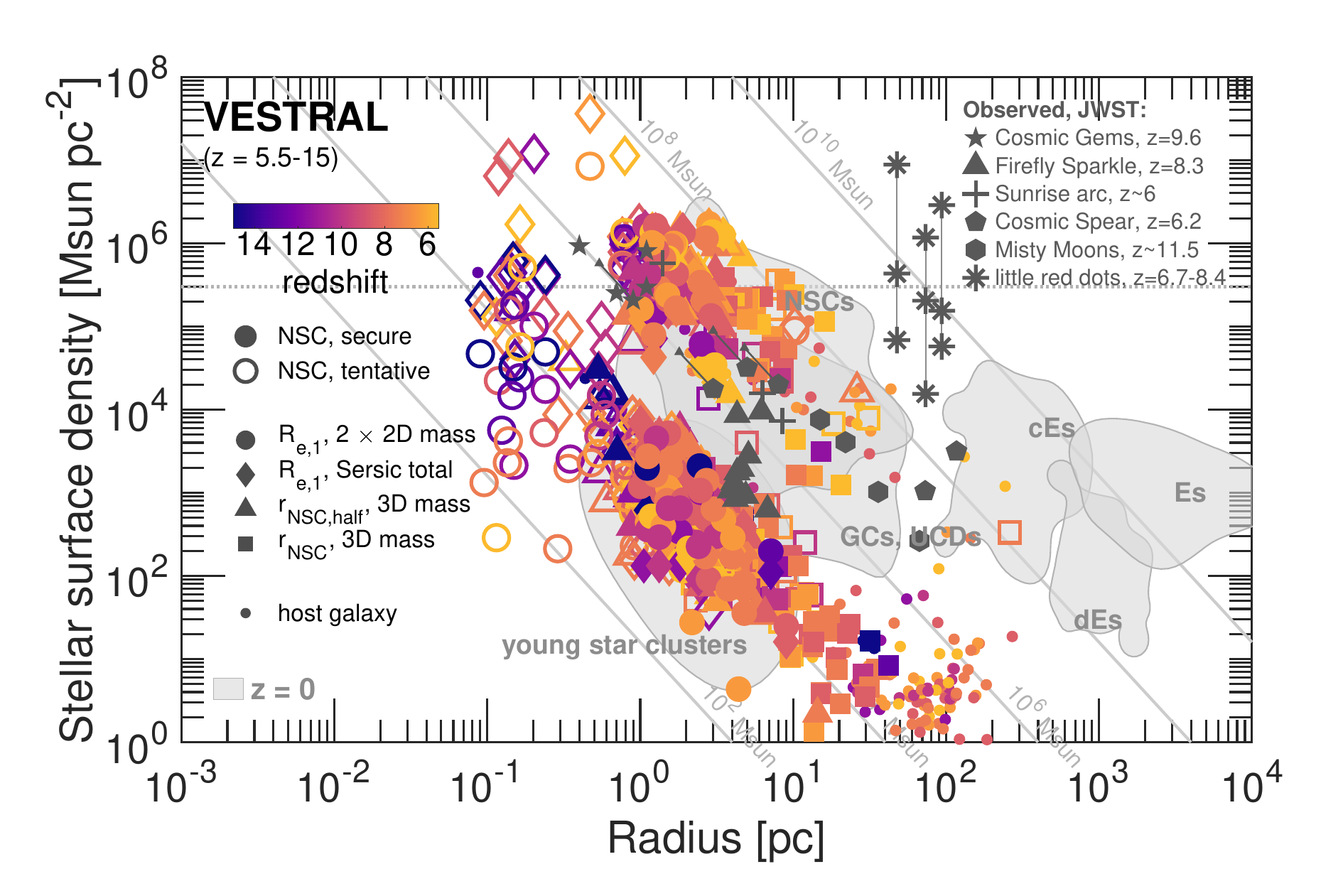}
\caption{\textbf{VESTRAL NSCs are as compact as the densest star clusters observed by JWST: sizes of $\sim1$--$3$\PC at surface densities of up to $\sim10^{6}$\MSUNPC.}
As Fig.~\ref{fig:jwst}, but vs. radius, as in fig.~3b of \citet{Mowla.2024}: stellar surface density vs. size of VESTRAL NSCs, for each of the four definitions of their size and mass, and of their host galaxies, compared to the same observed systems as in Fig.~\ref{fig:jwst}. Solid grey lines mark constant stellar masses, from $10^{2}$ to $10^{10}$\MSUN; arrows (and the Firefly Sparkle triangles) denote size upper limits, i.e. lower limits on the surface density. Symbols, colours and shaded regions are as in Fig.~\ref{fig:jwst}.}
% \tbd: add Dylan's star clusters (shaded)
\label{fig:jwst_radius}
\end{figure*}

\paragraph*{Two groups of NSCs.} 
The bottom panels of Fig.~\ref{fig:demographics} also clearly show that the distribution of VESTRAL NSC masses is not continuous: only 6 of the 158 NSCs have \MNSC in the intermediate range of $10^{5-6}$\MSUN. That is, NSCs separate naturally into two distinct groups: low-mass NSCs ($M_{\rm NSC}<10^{5}$\MSUN; 107 NSCs in our stacks), found in galaxies of $10^{4-7}$\MSUN, and massive NSCs ($M_{\rm NSC}>10^{6}$\MSUN; 45 NSCs), found in galaxies of $10^{6.3-8.7}$\MSUN, where they typically contain 30 to 60 per cent of the stars, i.e. galaxies dominated by a single, central stellar structure. The gap is not a feature of the galaxy sample, whose stellar and halo masses are continuously distributed across it, and it is present at all our resolution levels separately (Appendices~\ref{app:definitions} and \ref{app:resolution}).

\subsection{Compact and dense: structural properties of high-z nuclear star clusters}
\label{sec:results_props_struct}

How compact and dense are VESTRAL NSCs? And how do they compare with dense stellar systems in the local Universe and at high redshift? Fig.~\ref{fig:jwst} places VESTRAL NSCs and their hosts in the plane of stellar surface density vs. stellar mass, as done e.g. by \citet{Baggen.2024} for little red dots, and Fig.~\ref{fig:jwst_radius} in the plane of surface density vs. size, as done e.g. by \citet{Mowla.2024}. 

We compare VESTRAL NSCs to the dense stellar systems of the local Universe, i.e. young star clusters in nearby star-forming galaxies \citep{Brown.2021}, globular clusters, ultra-compact dwarfs and compact, dwarf and giant ellipticals \citep{Norris.2014}, and NSCs \citep{Neumayer.2020}, of which the shaded regions of Fig.~\ref{fig:jwst} enclose 90 per cent; and to the systems observed by JWST in lensed fields: the star clusters of the Cosmic Gems arc at $z=9.6$ \citep{Adamo.2024, Messa.2026}, of the Firefly Sparkle at $z=8.3$ \citep{Mowla.2024} and of the Sunrise arc at $z\sim6$ \citep{Vanzella.2023}, the clusters and clumps of the Cosmic Spear at $z=6.2$ \citep{Abdurrouf.2026} and of the Misty Moons at $z\sim11.5$ \citep{Nakane.2026}, and the little red dots of \citet{Baggen.2024}. For the VESTRAL NSCs, we show results for all four pairings of our definitions of NSC size and mass (Section~\ref{sec:methods_props} and Appendix~\ref{app:definitions}), whose spread quantifies the systematic uncertainty inherent in separating a nucleus from its host and in defining its size and mass.

\paragraph*{Surface densities.} VESTRAL NSCs are dense (Fig.~\ref{fig:jwst}, large coloured symbols, filled or open). The effective surface densities of the low-mass NSCs are of $10^{2-4}$\MSUNPC, similar to those of local globular clusters and NSCs of the same mass, whereas those of the massive NSCs are of $10^{5-6}$\MSUNPC: the massive VESTRAL NSCs are denser than the majority of $z=0$ NSCs of the same mass, and as dense as the densest systems known. Their hosts (coloured small dots), as a whole, are two to four orders of magnitude less dense than their NSCs and seem to extend to lower masses and densities the locus of the local dwarf ellipticals.

Remarkably, VESTRAL NSCs overlap with the star clusters that JWST observes at $z\sim6$--10, in particular those of the Cosmic Gems arc at $z=9.6$ \citep{Adamo.2024, Messa.2026}, in mass, size and surface density.
Of the 95 secure NSCs of our stacks, 20 exceed the maximum surface density proposed for local stellar systems, $\Sigma_{\rm max}\simeq3\times10^{5}$\MSUNPC \citep{Hopkins.2010, Grudic.2019}, as do the densest local NSCs \citep{Neumayer.2020}: all of them are  massive ($\gtrsim10^{6.4}$\MSUN) and they reach surface densities of about $2\times10^6$\MSUNPC with our fiducial, particle-based masses. Surface densities from the total masses of the inner S\'ersic components are higher still, but rely on the extrapolation of the best fits below the innermost radius of the profiles, and should not be used for this comparison. We return to this in Section~\ref{sec:disc_physics}.

\paragraph*{Sizes.} VESTRAL NSCs are as compact as the densest star clusters known (Fig.~\ref{fig:jwst_radius}). The effective radii of their inner S\'ersic components (\Reone, circle and diamond markers) are of 0.1--4\PC (5th--95th percentiles), their 3D half-mass radii (\rhalf, triangles) of 0.6--4.7\PC, and their crossing radii (\rNSC, squares) of 2--24\PC: they are comparable to, or smaller than, those of $z=0$ NSCs of the same mass, and similar to those of the star clusters that JWST observes in lensed fields at $z\sim6$--10 \citep{Vanzella.2023, Adamo.2024, Mowla.2024, Messa.2026}. 

Clearly, the actual values for the extent of NSCs depend on the definition (see also Appendix~\ref{app:definitions}). The effective radius of the inner component can be as small as the best fit requires, below the innermost fitted radius, which is why we label NSCs with \Reone$<1$\PC as tentative (open symbols); the 3D half-mass radii have similar medians but no such small-size tail, and reflect the sampling of the stellar mass by the particles more directly. Within the massive group, larger NSCs are also more massive, for all our definitions of size and mass, and at all our resolution levels (Appendix~\ref{app:resolution}).
Within the low-mass group, instead, sizes depend little on mass: the correlation that appears for these NSCs when the mass is measured within the size itself, i.e. $M(<R)=\pi R^2\Sigma$, largely disappears with the independent, fiducial mass, and should not be read as a size--mass relation; the two groups, and the size--mass relation of the massive NSCs, are present for all our definitions of size and mass and resolution (Appendix~\ref{app:definitions}). % \tbd{Any trend with redshift: at fixed mass, are NSCs at higher redshift more / less compact?}

What sets the sizes of the NSCs is a question of its own, as it is for the sizes of galaxies: here we can offer only partial insights, and arguments for the robustness of the sizes of VESTRAL NSCs against numerical resolution. 

Indeed, the sizes of VESTRAL NSCs may depend to some degree on the resolution of the gas from which their stars form, on the star-formation recipe, on the lack of collisional stellar dynamics in the simulations (Section~\ref{sec:disc_robustness}), and overall on how they actually form and grow (if at all). The $z=0$ systems, in particular, have been shaped by billions of years of two-body relaxation, which VESTRAL captures only to a reduced degree: our comparison is between young, unrelaxed nuclei and old, relaxed ones. Even conceding that at L14 and L15 the sizes of VESTRAL (massive) NSCs may be overestimated by up to a factor of about two (Appendix~\ref{app:resolution}), the surface densities of Figs.~\ref{fig:jwst} and \ref{fig:jwst_radius} would correspondingly be underestimated, which would only strengthen the conclusion that VESTRAL NSCs are denser than local systems of the same mass.

\begin{figure*}
\centering
\includegraphics[width=0.33\textwidth]{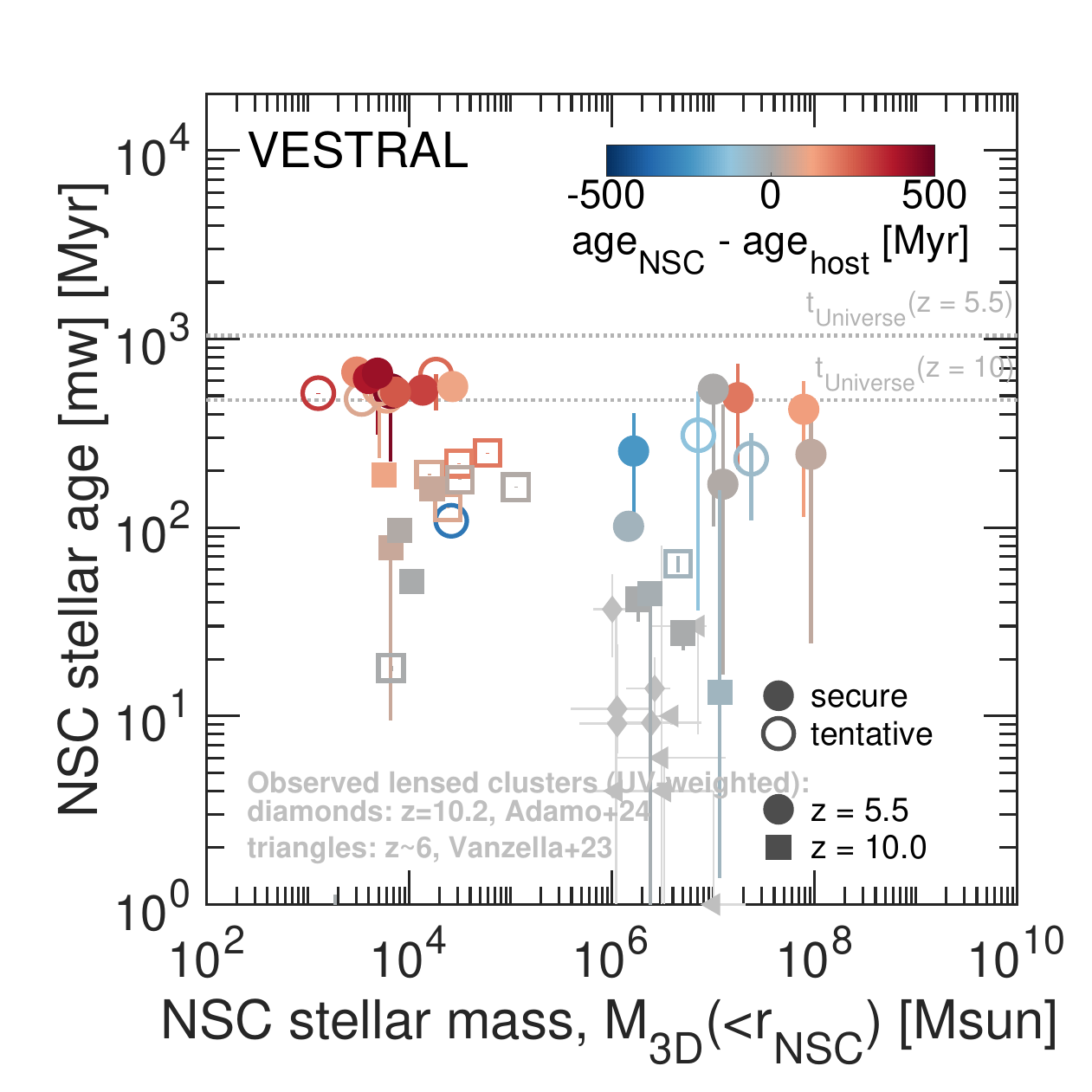}
\includegraphics[width=0.33\textwidth]{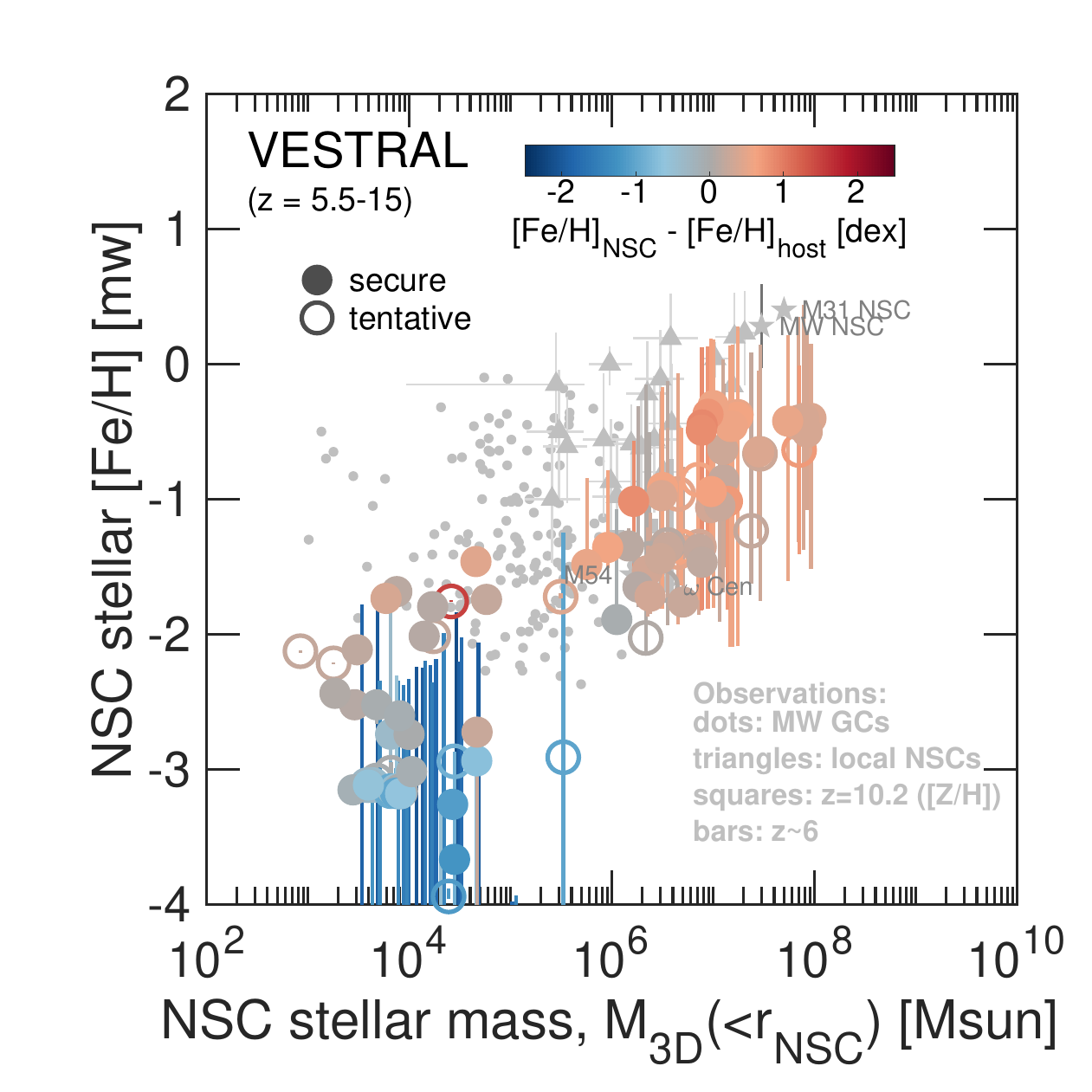}
\includegraphics[width=0.33\textwidth]{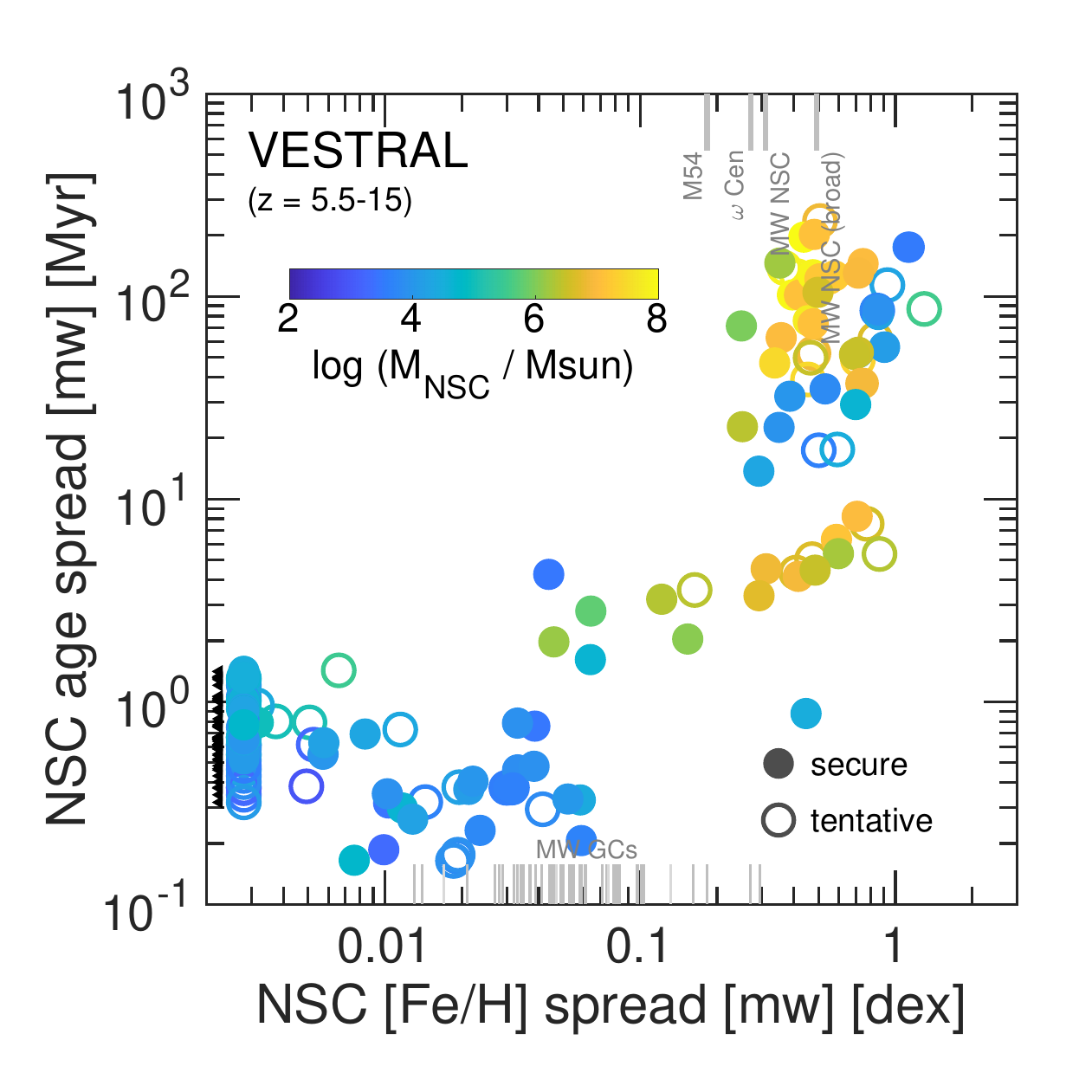}
\caption{\textbf{Stellar populations in VESTRAL NSCs: low-mass NSCs are old, iron-poor, single-age populations; massive NSCs are enriched and contain several stellar generations.}
Left: median stellar ages of NSCs vs. NSC stellar mass at $z=5.5$ (circles) and $z=10$ (squares); dotted lines mark the age of the Universe at the two redshifts, $t_{\rm Universe}(z)$. Middle: median stellar [Fe/H] vs. NSC stellar mass, for all NSCs at $z=5.5$--15. In both panels, the NSC stellar mass is the stellar mass within the 3D sphere of radius \rNSC, bars span the 5th--95th percentiles of the distributions of the stars within \rNSC, and colours denote the NSC-minus-host offset of the medians, where the host comprises the stars bound to the galaxy but outside \rNSC; black symbols denote NSCs whose host has too few stars outside \rNSC for a median. Bars reaching the bottom of the middle panel denote NSCs whose lower [Fe/H] percentiles reach the metallicity floor of the model. Right: age spread vs. [Fe/H] spread within NSCs, for all NSCs at $z=5.5$--15, colour-coded by NSC stellar mass; spreads are half of the 16th--84th percentile ranges, i.e. comparable to a standard deviation.
All VESTRAL quantities are mass weighted. Filled (open) symbols denote secure (tentative) NSCs. [Fe/H] is relative to the photospheric solar abundances of \citet{Asplund.2009}.
Grey symbols denote observations, for context (see text for details). The stellar populations of VESTRAL NSCs mix stars born in situ and stars accreted through mergers and the inspiral of star clusters (see text) and yet clearly show also largely evolved NSCs already in the first billion years.}
\label{fig:pops}
\end{figure*}

\subsection{Stellar populations of high-z nuclear star clusters}
\label{sec:results_props_pops}

The stellar populations of NSCs may provide the first qualitative glimpse into their formation and evolution pathways\footnote{A word of caution applies to all the diagnostics of this Section. The ages and metallicities we measure are those of all the stars within \rNSC at the time of inspection, irrespective of where and when they formed: they mix stars born in situ, in the nucleus itself, with stars brought in by mergers with other NSCs and by the inspiral of star clusters formed elsewhere in the galaxy. Moreover, an extended age distribution does not imply a late formation of the NSC: an NSC born in the very first starburst of its host and growing thereafter, in situ or by accretion, would also show a broad range of stellar ages. The birth of NSCs is addressed directly in Section~\ref{sec:results_history}, by following the main progenitors of the galaxies through time.}. We characterise the stellar populations of VESTRAL NSCs by the mass-weighted distributions of the ages and iron abundances of the stars within \rNSC, and compare them to those of the rest of their host galaxies, i.e. of the stars bound to the host but outside \rNSC (Fig.~\ref{fig:pops}). All VESTRAL quantities are mass weighted, whereas those of observed clusters and nuclei are light weighted (integrated spectra and SED fits) or number weighted (resolved stars): light-weighted ages in particular are biased towards the youngest stars.

\paragraph*{Ages.} The two groups of NSCs of Section~\ref{sec:results_demographics} have distinct stellar populations (Fig.~\ref{fig:pops}, left). The low-mass NSCs are old: their median ages are of about 540\MYR at $z=5.5$ (circles), i.e. their stars formed at $z\sim9.5$--10. They are older than the rest of their hosts in 80 per cent of the cases and did not form recently. The massive NSCs have median ages more comparable to those of their hosts (grey colours). The lensed young clusters observed by JWST at $z\sim10$ \citep[grey diamond markers:][]{Adamo.2024} and $z\sim6$ \citep[grey triangles:][]{Vanzella.2023} have masses of $10^{6}$--$10^{7}$\MSUN and light-weighted ages of a few to a few tens of Myr, i.e. they are, at face value, younger than VESTRAL NSCs of similar mass, keeping in mind that light weighting biases the observed ages towards the youngest stars -- the masses of the observed clusters at $z\sim6$ are upper limits, as their magnifications are lower limits.

\paragraph*{Iron abundances.} VESTRAL returns a trend of higher iron abundances for more massive NSCs, as expected. Therefore, the low-mass NSCs are iron poorer than their more massive counterparts, often hitting the metallicity floor of the model. They also tend to be more metal poor than the rest of their hosts, by a median of 1.4\,dex (Fig.~\ref{fig:pops}, middle). They possibly formed from gas that had been barely enriched, before or away from most of the star formation of their hosts. The massive NSCs have a median [Fe/H] of $-1.0$, with a scatter of 0.5\,dex, overlapping with the globular clusters of the Milky Way \citep[masses from][{[Fe/H]} from \citealt{Harris.1996}]{Baumgardt.2018}, M54 and $\omega$~Cen, and reaching the metal-poor end of local NSCs with spectroscopic metallicities, i.e. those of Virgo early-type dwarfs and of NGC~5102 and NGC~5206 \citep{Spengler.2017, Kacharov.2018, Nguyen.2018} and the nuclei of the Milky Way \citep[metal-rich component, {[M/H]};][]{NoguerasLara.2022} and of M31 \citep[{[Z/H]};][]{Saglia.2010}. They are more metal rich than their hosts, by a median of 0.4\,dex. We note that [Fe/H] need not increase monotonically with time: inflows of pristine gas, especially abundant at these early epochs, may dilute the central gas, outflows remove SN ejecta, and accreted or inspiralled populations can add metal-poor stars (Section~\ref{sec:results_evolution}).

\paragraph*{Spreads: single starbursts vs repeated star formation.} The spreads of the age and iron distributions within each NSC can serve as a preliminary diagnostic of its origin \citep[Sect.~9 of][]{Neumayer.2020}: no spread points to a single cluster or starburst, whereas a spread in metallicity only can be associated with the merger of old clusters, and spreads in both to repeated, in-situ star formation from gas enriched by earlier generations. 

In VESTRAL, NSCs populate a sequence in this plane, ordered by NSC stellar mass (Fig.~\ref{fig:pops}, right\footnote{The NSCs whose [Fe/H] distributions sit at the metallicity floor of the model have no measurable [Fe/H] spread and are not shown in the right panel (53 of 158 across our stacks).}). The typical low-mass NSCs have [Fe/H] spreads $\lesssim0.1$\,dex and age spreads of about 1\MYR: they are essentially single stellar populations, formed in a single starburst, like the globular clusters of the Milky Way (ticks at the bottom). The massive NSCs have [Fe/H] spreads of 0.3--0.7\,dex (16th--84th percentiles) and a median age spread of $\sim50$\MYR: they contain several stellar generations, with [Fe/H] spreads comparable to those of M54, $\omega$~Cen and the Milky Way NSC \citep{Bailin.2019, NoguerasLara.2022}. Interestingly, a few massive NSCs, of $10^{6.5-7}$\MSUN, combine large [Fe/H] spreads (0.3--0.5\,dex) with age spreads of only 3--5\MYR: it is plausible that these NSCs assembled most of their stars within a few Myr, either through a rapid self-enrichment within a single episode or by gathering stars of similar ages but different enrichment, e.g. in a merger-triggered starburst (Section~\ref{sec:results_formation}). 

The sequence of the right-hand panel of Fig.~\ref{fig:pops} does not depend on redshift (checked but not shown): NSCs of similar mass at $z\simeq15$ and at $z=5.5$ occupy the same locus, i.e. the spreads seem to be set by the mass of the NSC rather than by the epoch; the same holds when the spreads are measured as 5th--95th percentile ranges.

Finally, we have inspected but do not show that the structural and stellar-population properties of VESTRAL NSCs are connected: the low-mass NSCs with single-starburst populations and the multi-generation massive NSCs occupy distinct loci in the size--mass plane (Appendix~\ref{app:definitions}), and, within the low-mass group, NSCs with larger 3D half-mass radii are older and have broader age distributions.
Overall, the two groups of VESTRAL NSCs differ markedly in their stellar populations. Whether this reflects two formation channels, e.g. single starbursts in the shallow potential wells of mini-haloes vs. long-lived, repeatedly star-forming cores in haloes above $\sim10^{9}$\MSUN, or a single channel followed by a different growth, in situ and by accretion, cannot be decided from the populations at the time of inspection alone: we address some of this next, by following the evolutionary pathways of the galaxies.

%%%%%%%%%%%%%%%%%%%%%%%%%%%%%%%%%%%%%%%%%%%%%%%%%%%%%%%%%%%%%%%%%%%%%%%%%%%%%
\section{Formation and persistence of VESTRAL nuclear star clusters}
\label{sec:results_history}

In this Section, we follow individual galaxies through time, backwards from the end of our simulations, at $z=5.5$, along their main progenitor branches, with the stellar-based merger trees of galaxies (not of NSCs) of Appendix~\ref{app:trees}. We evaluate the quantities and nucleation criteria of Section~\ref{sec:methods} and Appendix~\ref{app:definitions} at every available snapshot, i.e. every few Myr ($\sim3$\MYR on average).
% 40 gals at  $z = 5.5$ (Section~\ref{sec:methods_selection}), whose main progenitor branches comprise a few thousands of galaxy-snapshots in total, from the first stars of each galaxy to $z = 5.5$. 
%Of these 40 galaxies, 31 host an NSC at some time along their branches, 22 of which still at $z = 5.5$, whereas 9 are never nucleated. 
We focus on when and how NSCs first form, relative to the first stars of their hosts, and then on their persistence and growth, to which a dedicated study will return.

\begin{figure*}
\centering
% trims: left bottom right top [bp]; column 1: 0 0 25 0, column 2: 12 0 28 0, column 3: 12 0 20 0 (13 Dec: 60 -> 20, larger colorbar fonts)
\includegraphics[height=0.2738\textwidth,trim=0 0 25 0,clip]{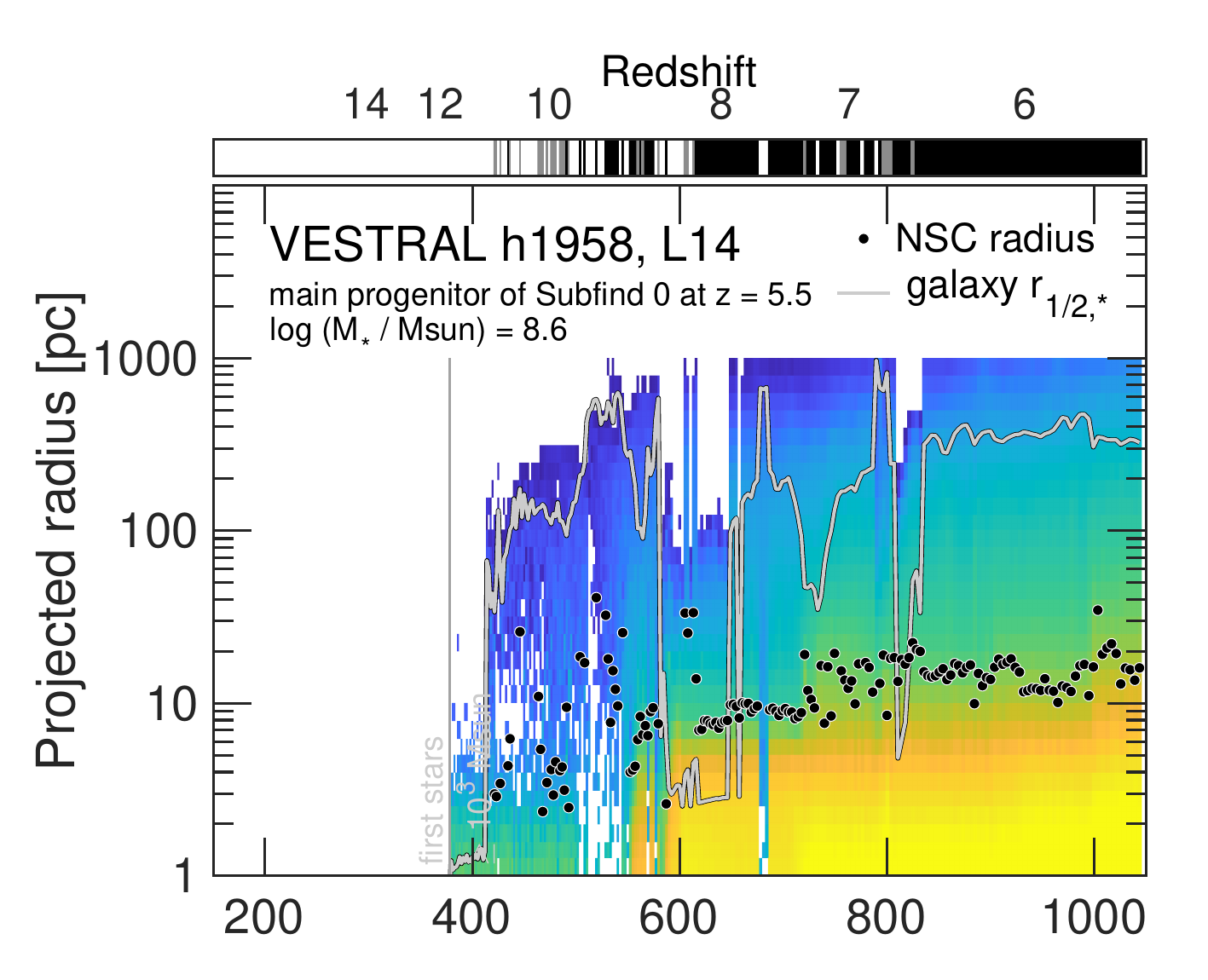}%
\includegraphics[height=0.2738\textwidth,trim=12 0 28 0,clip]{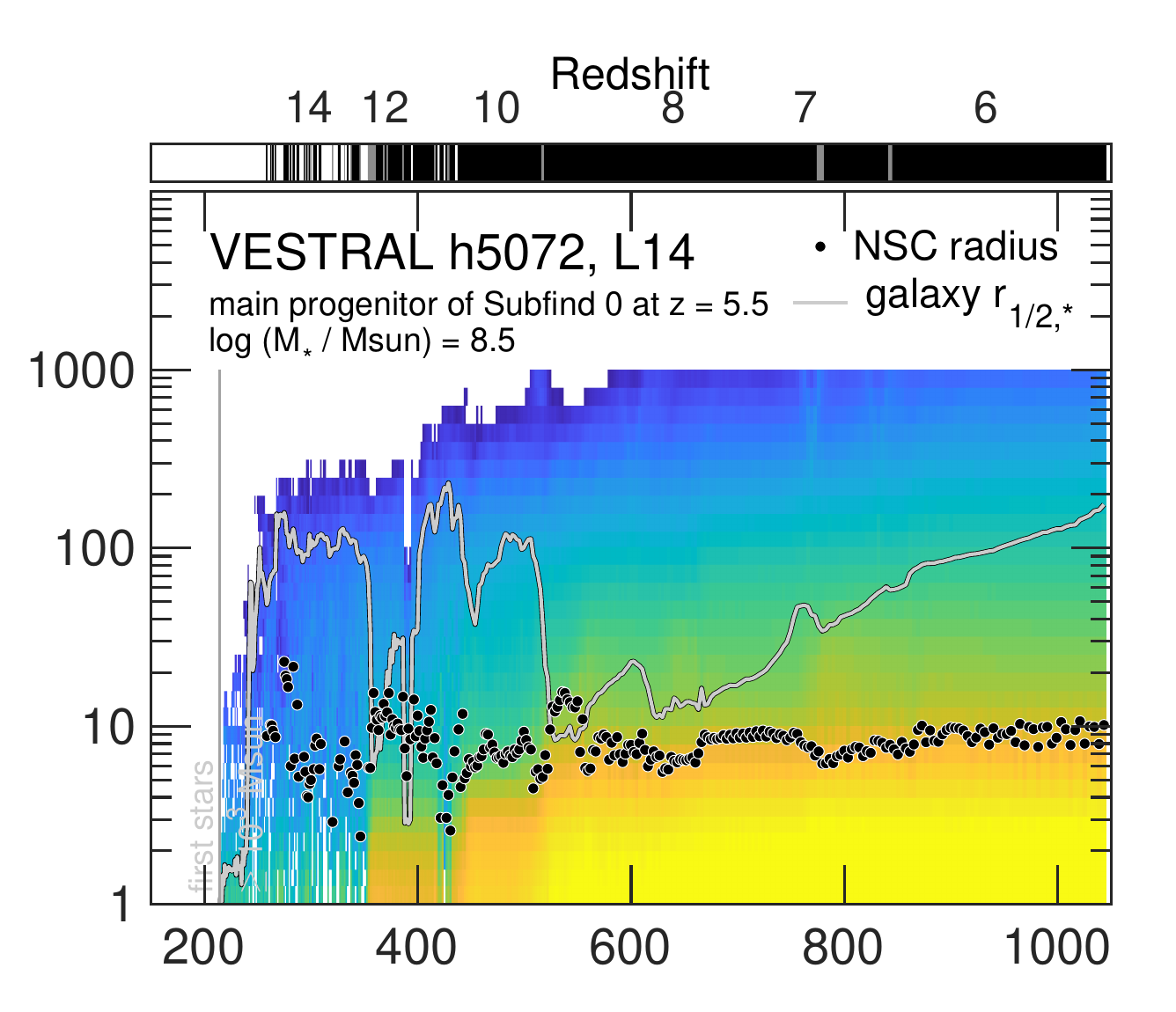}%
\includegraphics[height=0.2738\textwidth,trim=12 0 20 0,clip]{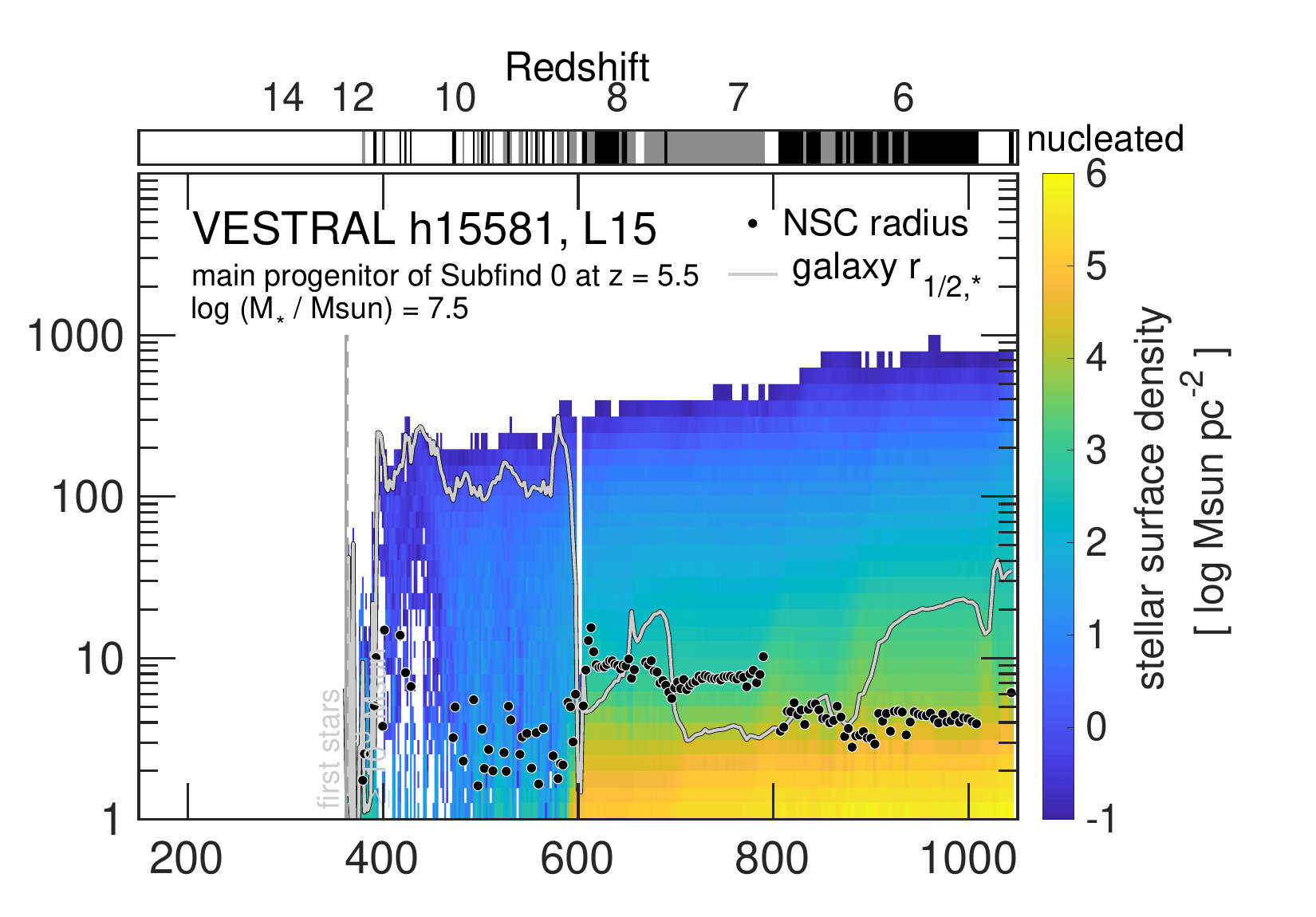}\\
\includegraphics[height=0.2604\textwidth,trim=0 0 25 0,clip]{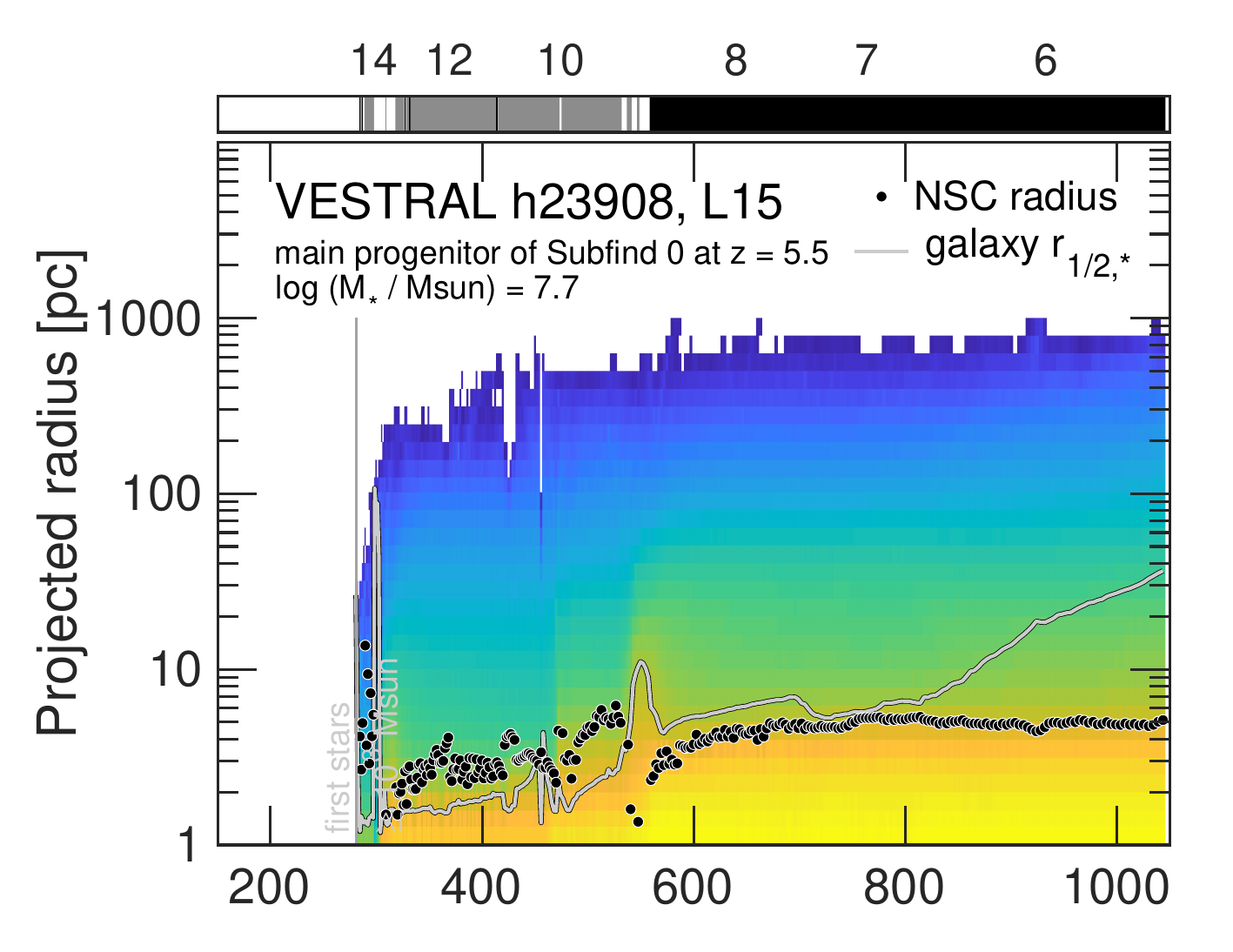}%
\includegraphics[height=0.2604\textwidth,trim=12 0 28 0,clip]{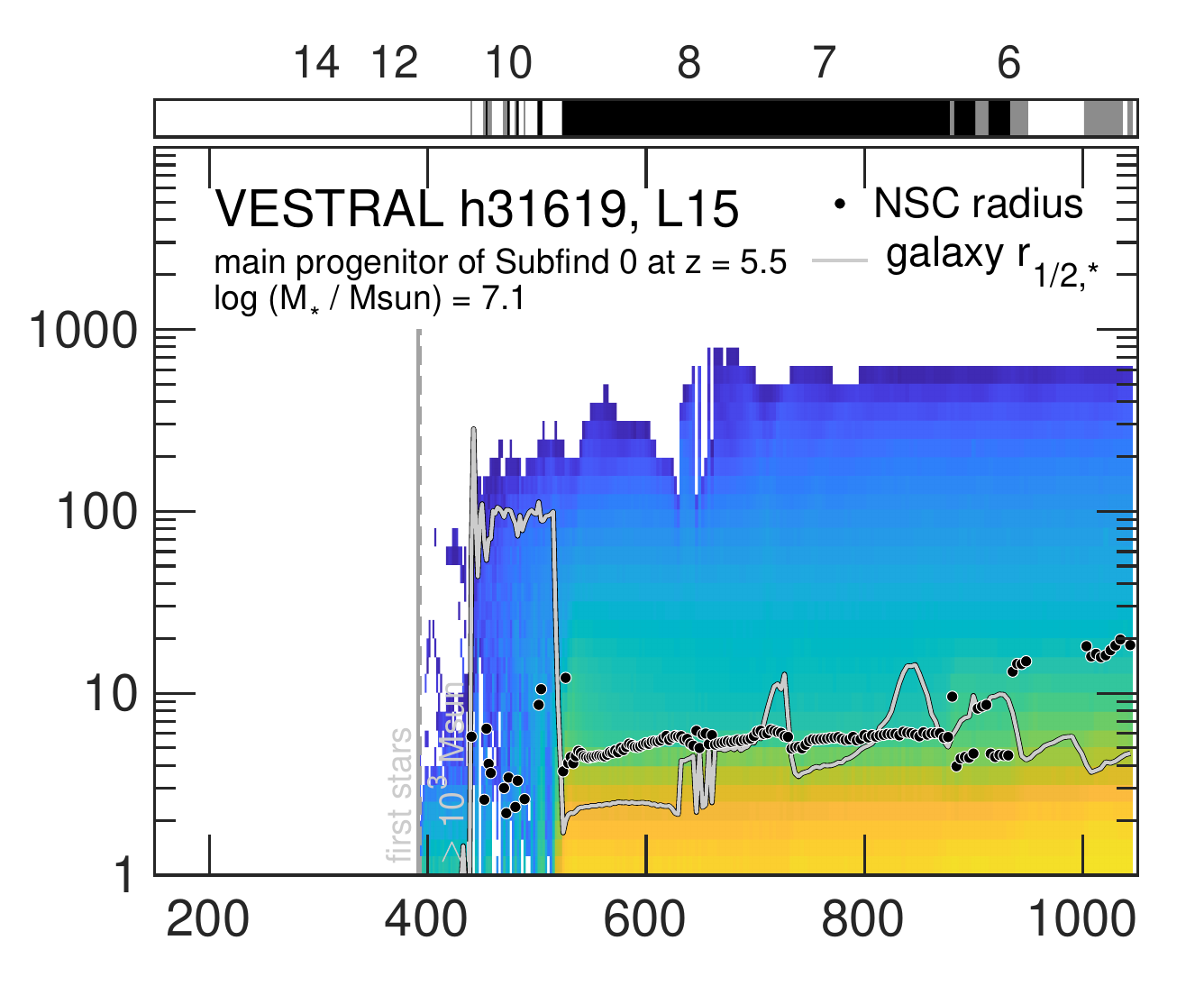}%
\includegraphics[height=0.2604\textwidth,trim=12 0 20 0,clip]{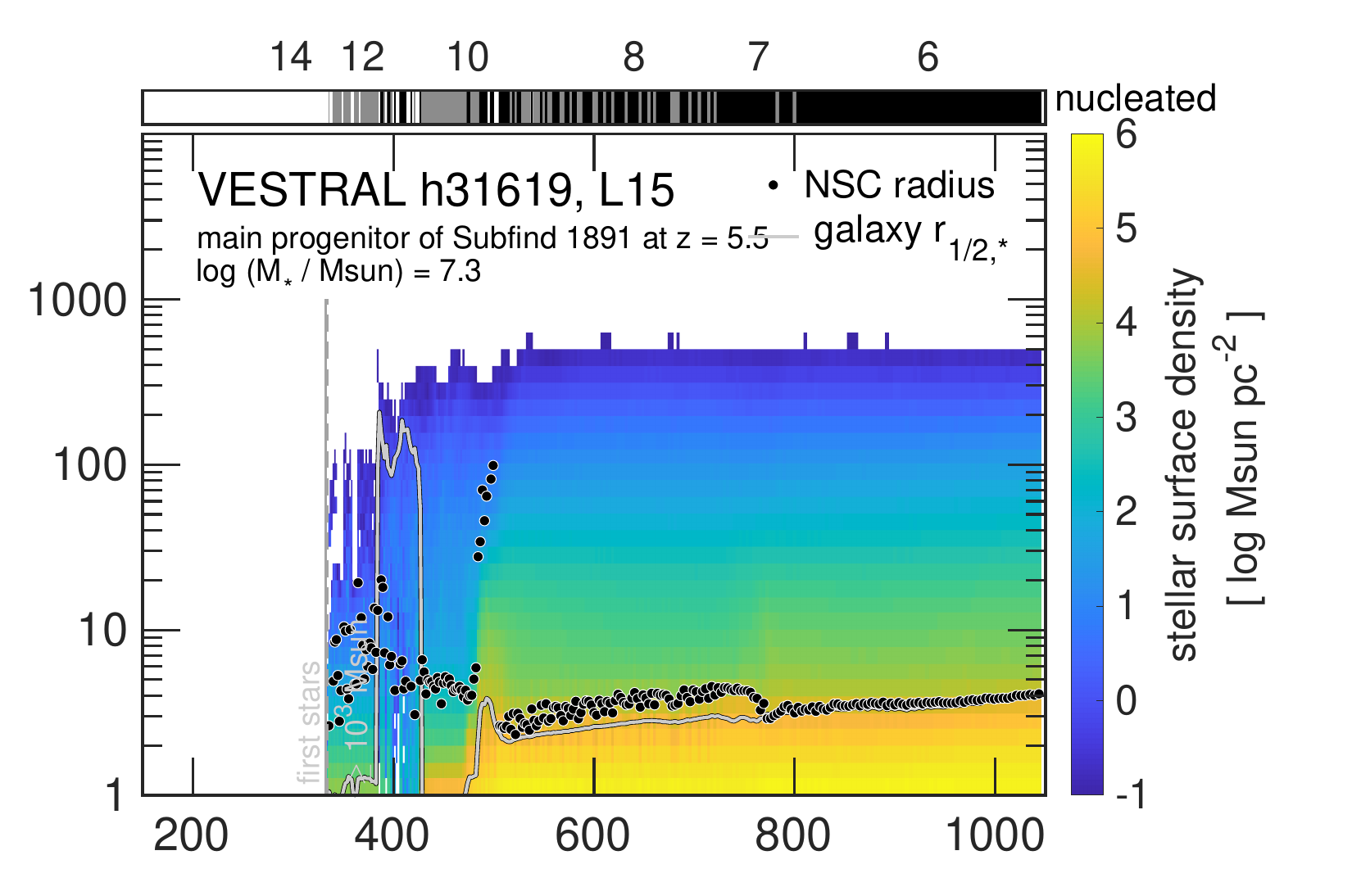}\\
\includegraphics[height=0.2604\textwidth,trim=0 0 25 0,clip]{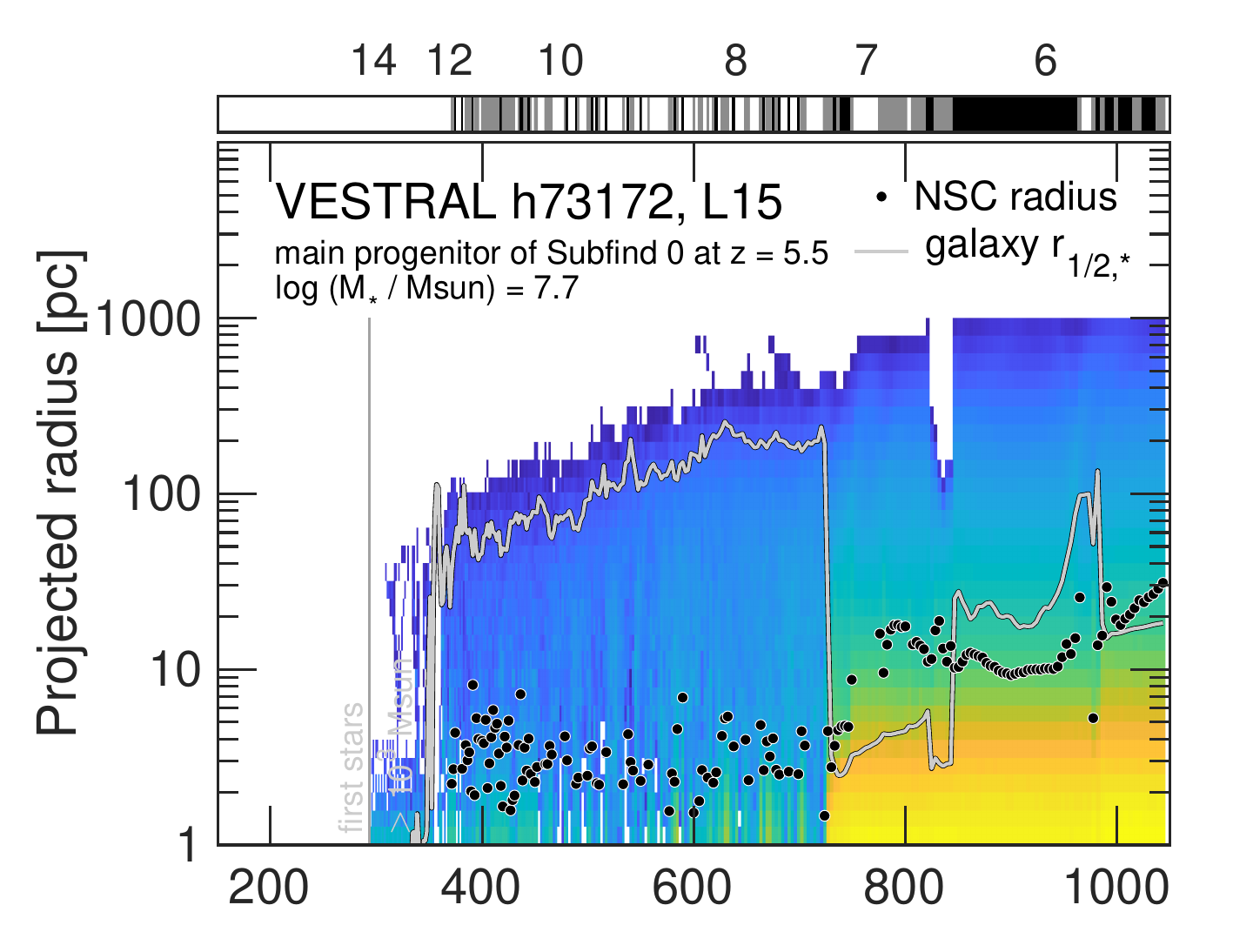}%
\includegraphics[height=0.2604\textwidth,trim=12 0 28 0,clip]{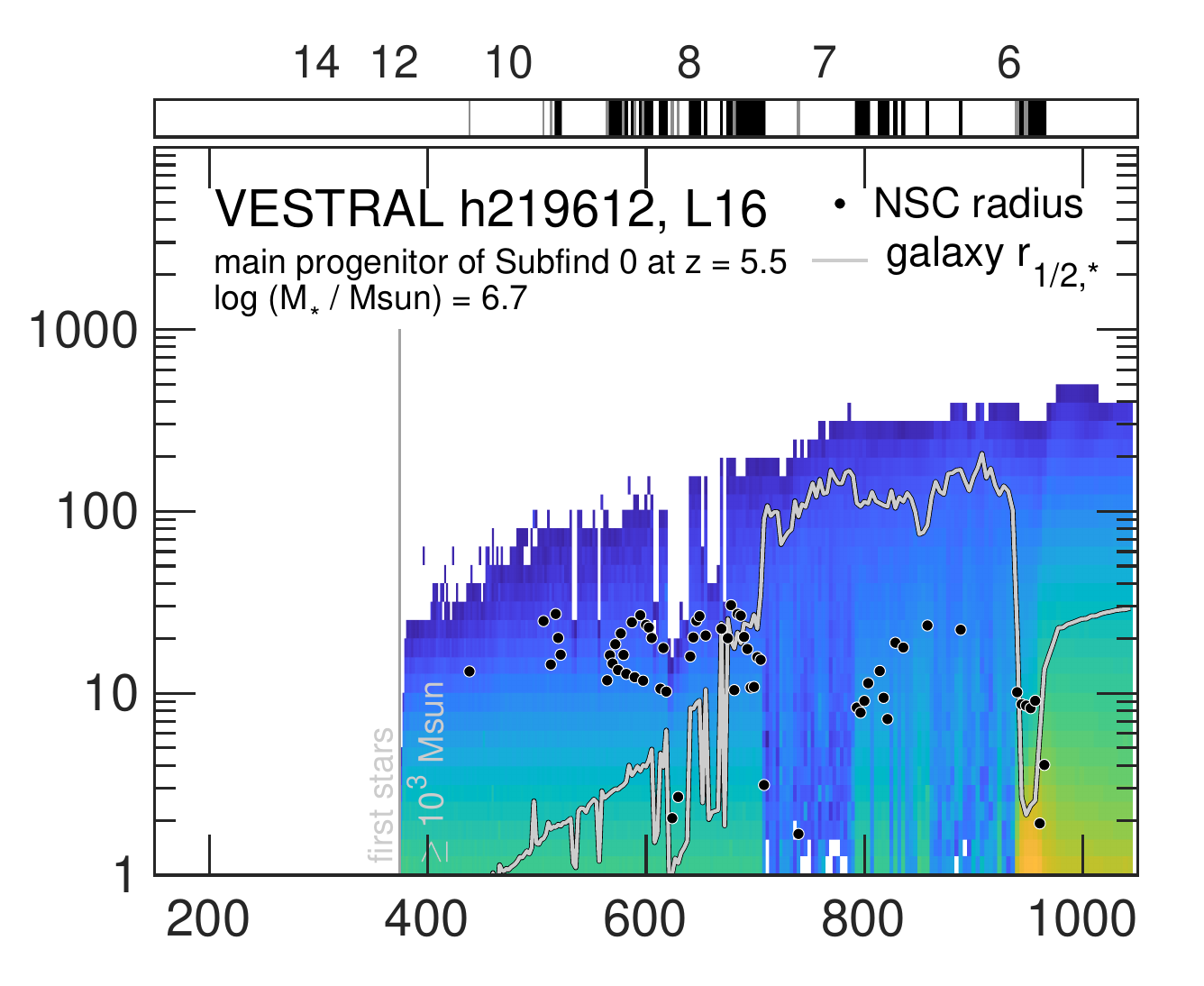}%
\includegraphics[height=0.2604\textwidth,trim=12 0 20 0,clip]{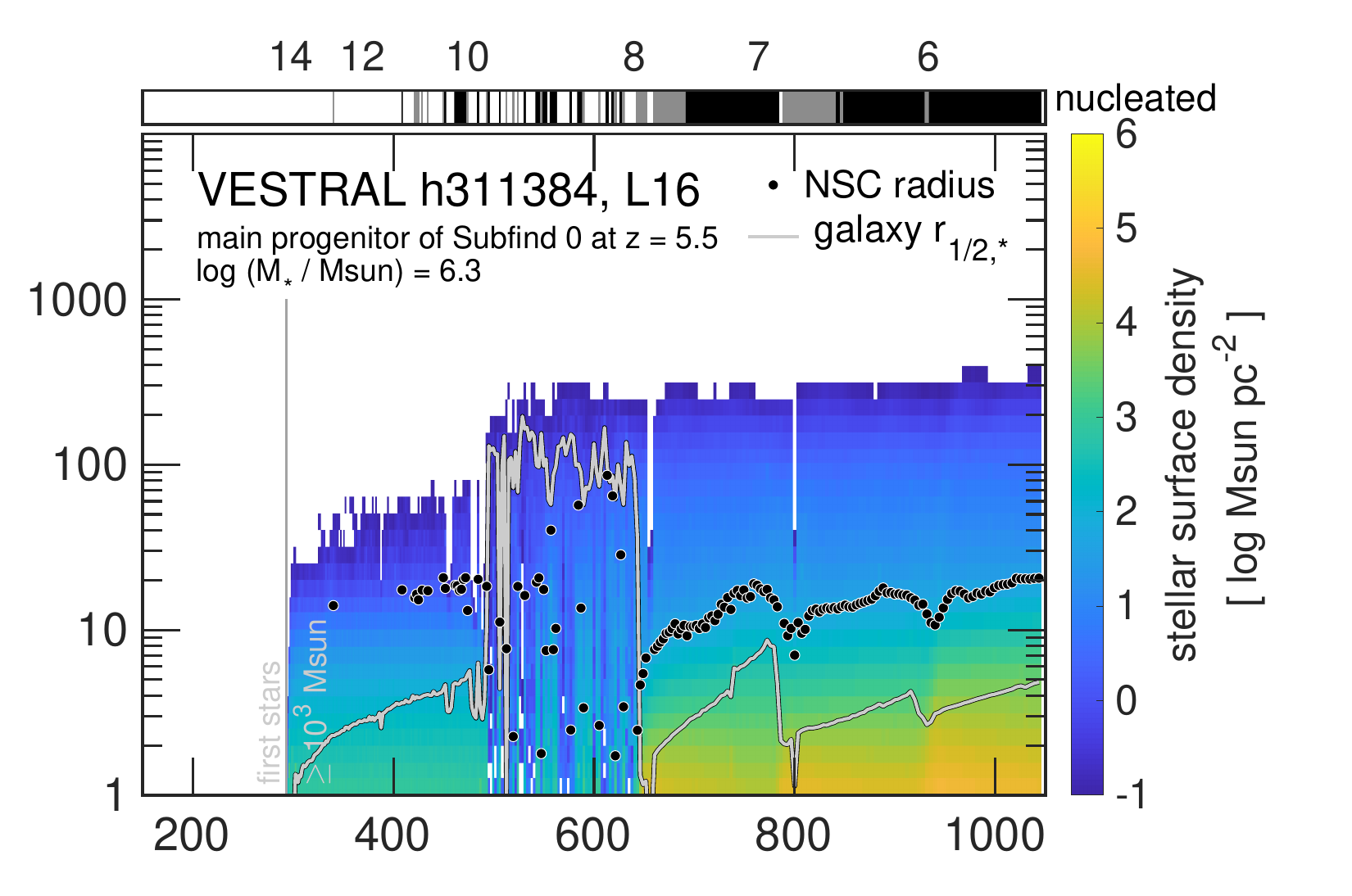}\\
\includegraphics[height=0.2783\textwidth,trim=0 0 25 0,clip]{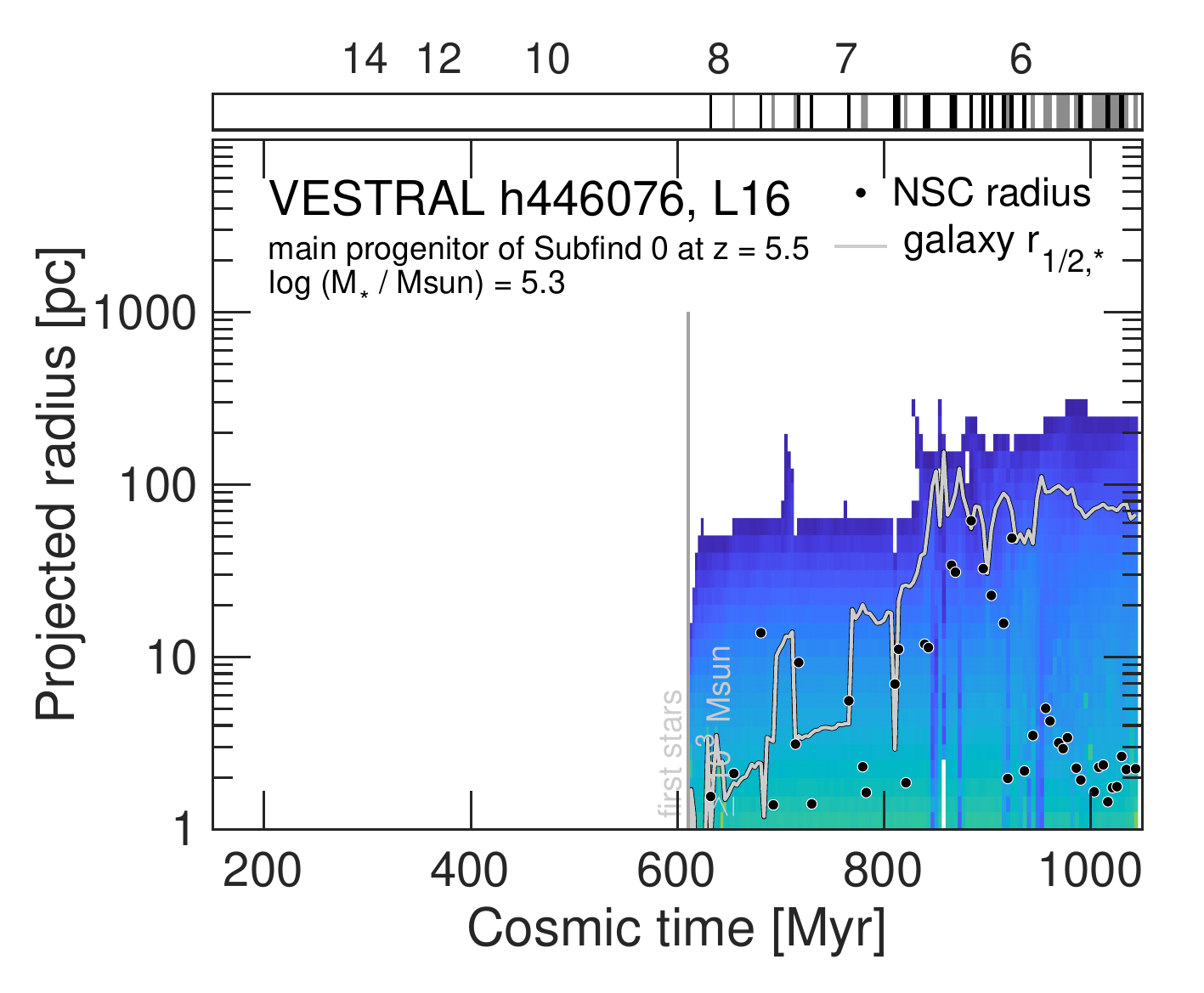}%
\includegraphics[height=0.2783\textwidth,trim=12 0 28 0,clip]{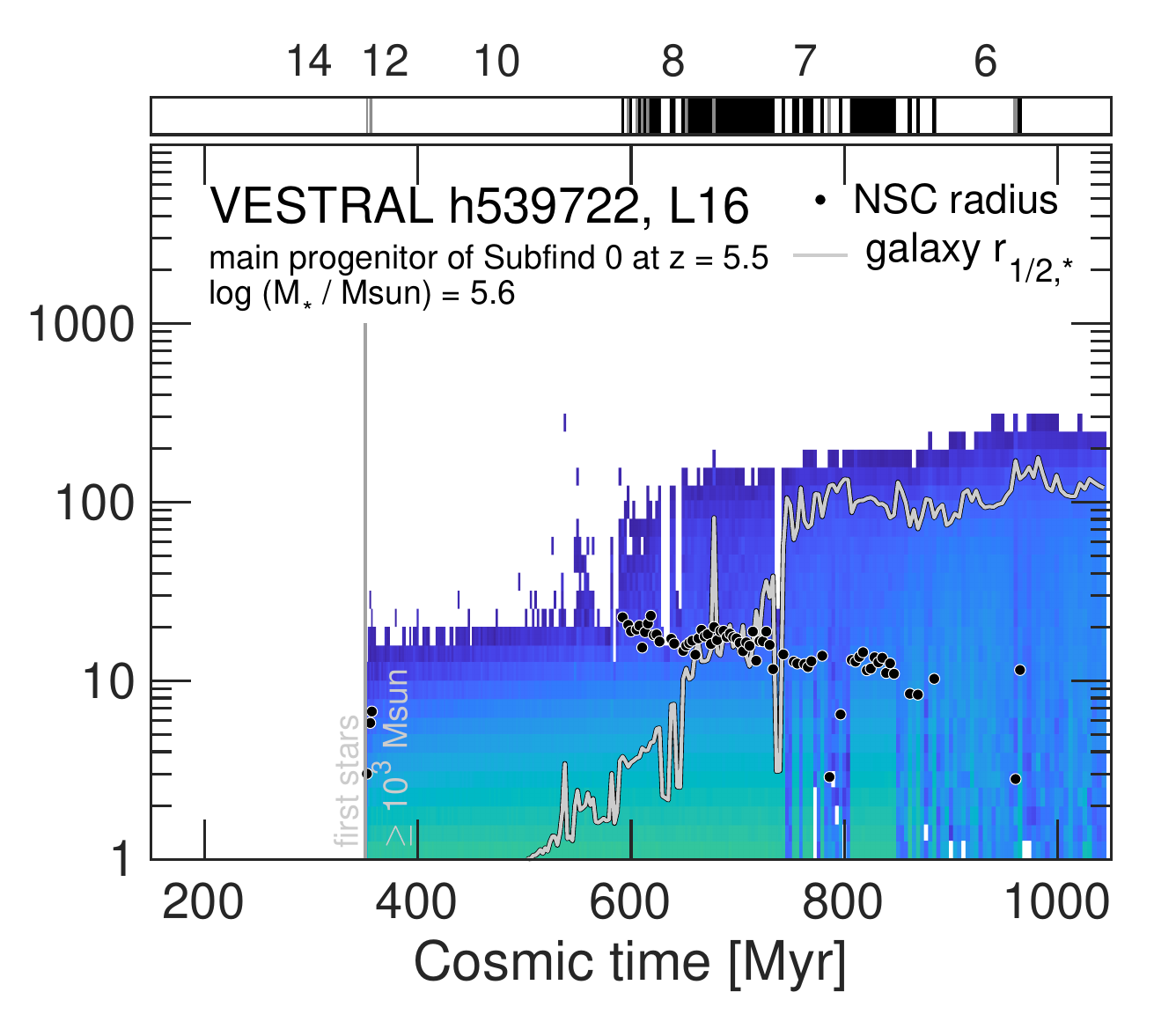}%
\includegraphics[height=0.2783\textwidth,trim=12 0 20 0,clip]{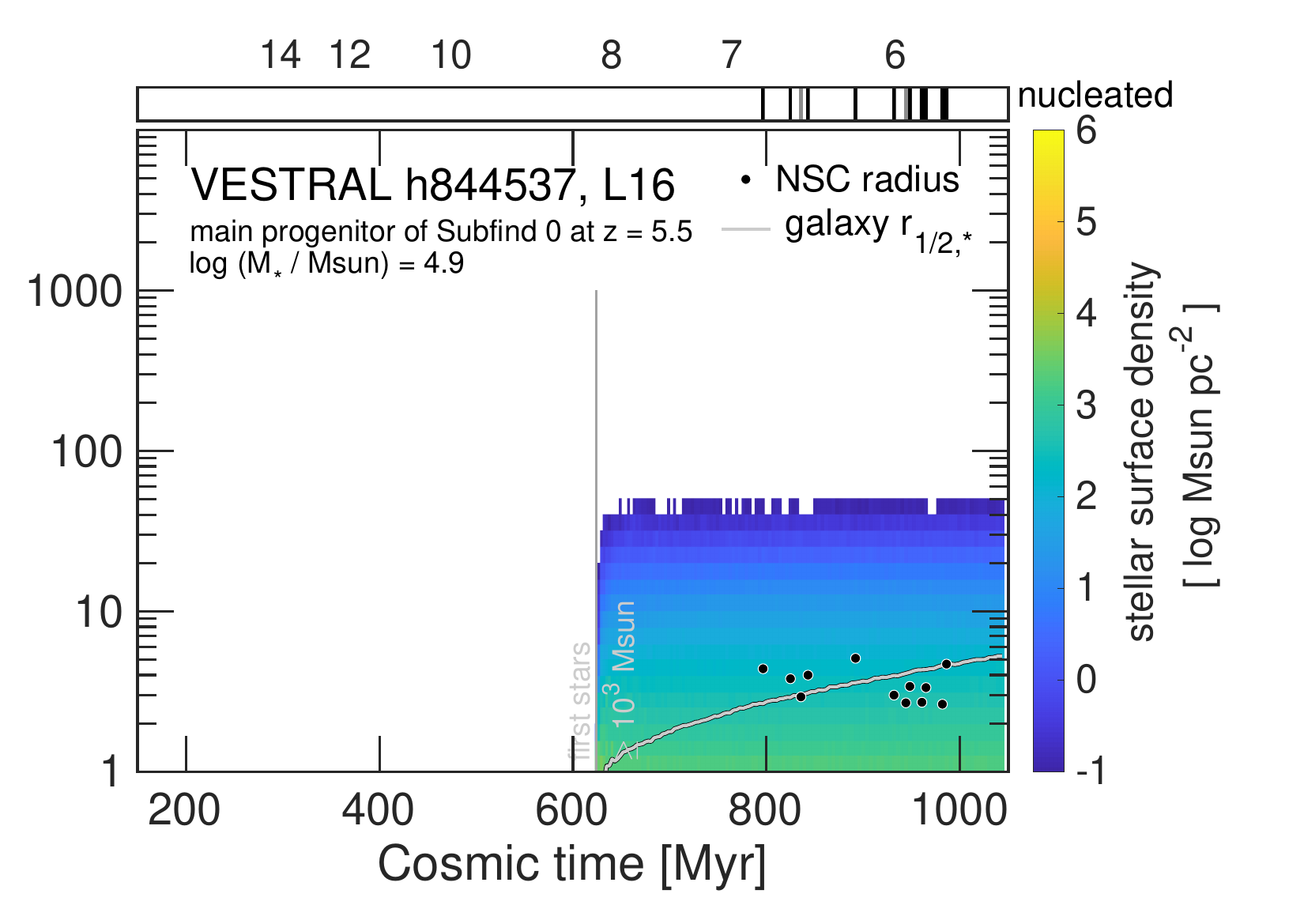}
\caption{\textbf{Histories of the stellar surface density profiles of the 12 showcase $z=5.5$ galaxies of Fig.~\ref{fig:profiles}: in the more massive VESTRAL galaxies, NSCs appear in galaxy-wide events and then persist for hundreds of Myr, whereas the low-mass galaxies are at most intermittently nucleated.} The 12 showcase galaxies of Fig.~\ref{fig:profiles} are shown in the same order, each panel following one main progenitor branch from its first stars to $z=5.5$: the colour encodes the projected stellar mass surface density, on a common scale, as a function of radius (vertical axis) and cosmic time (horizontal axis; redshift on top), with the same time axis in all panels; black dots mark \rNSC at the snapshots at which the galaxy is nucleated, and grey curves with black thin contours represent the 3D half-mass radius of all the stars bound to the host galaxy; short dips during mergers reflect how \textsc{subfind} assigns stars to subhaloes. The strip above each panel records the NSC classification at each snapshot. Within a few Myr, the stellar surface density rises at all radii and a dense nucleus of a few parsecs emerges, as a sudden jump of the central surface density and a shoulder in the profile that then persists, either soon after the first stars of the host (e.g. the targets of the h23908 simulation and the second galaxy of h31619) or hundreds of Myr later (e.g. the targets of h15581 and h73172). The lower-mass galaxies (bottom row and h219612) form their first stars later and show a variety of behaviours: nucleated phases that come and go (h219612), a nucleus that appears only late (h446076), an NSC that leaves the centre of its host and becomes a separate \textsc{subfind} object (h539722), and no NSC at all (h844537).}
\label{fig:profiles_histories}
\end{figure*}

\begin{figure*}
\centering
\includegraphics[width=\textwidth, trim=0 1.3cm 0 0, clip]{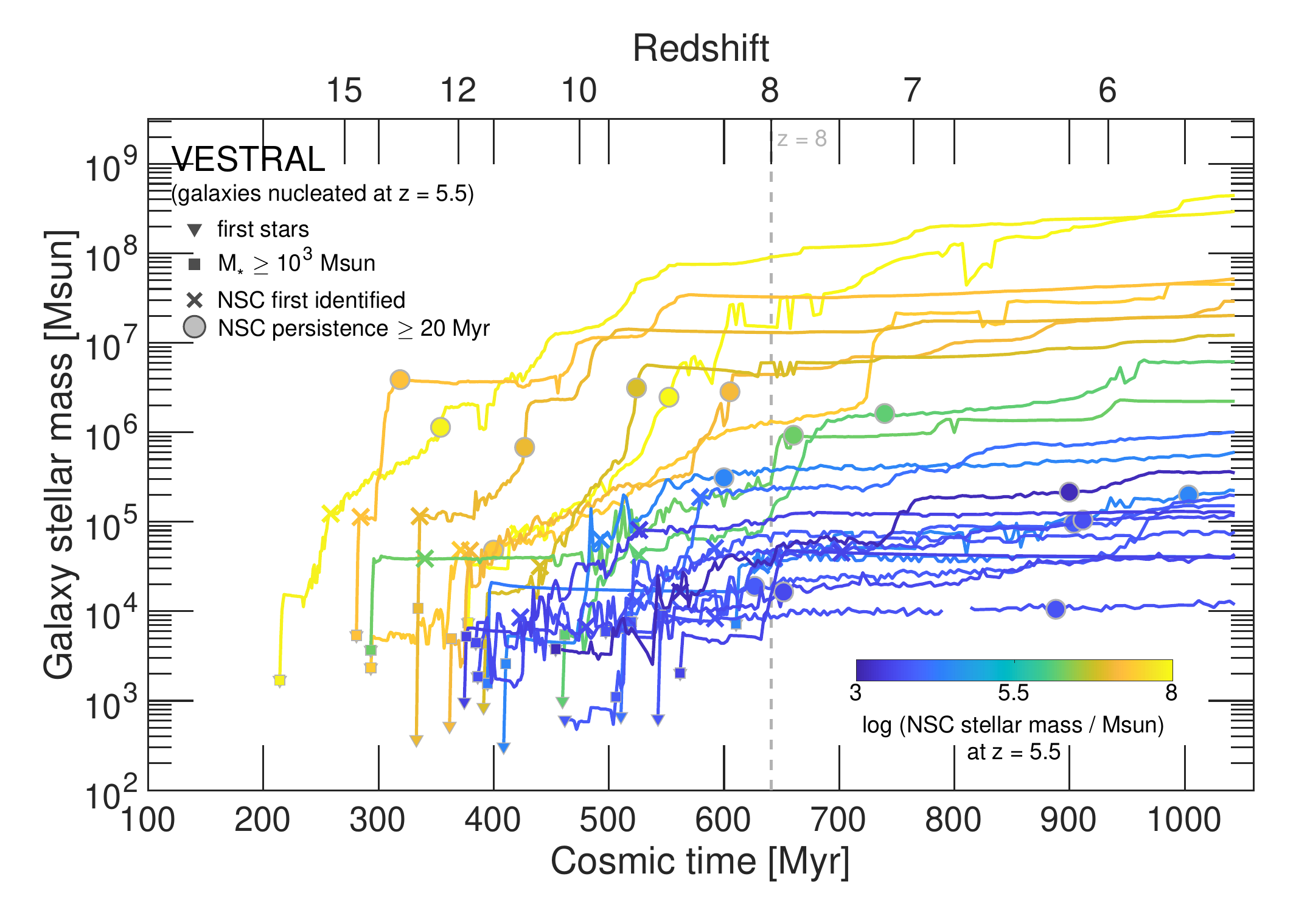}
\caption{\textbf{VESTRAL galaxies grow in steps, through major starbursts, and their NSCs appear with them.}
We show the stellar mass of the host galaxy vs. cosmic time (bottom axis; redshift on top) along the main progenitor branches of the 22 galaxies nucleated at $z=5.5$, from their first stars (downward triangles) to $z=5.5$, colour-coded by the stellar mass of their NSC at $z=5.5$. Squares mark the first snapshot with \Mstars$\geq10^3$\MSUN, crosses the first identification of the NSC and big circles its persistent birth, i.e. the start of the first nucleated phase lasting at least 20\MYR (Section~\ref{sec:methods_props}). 
%Transient dips of the \textsc{subfind} stellar mass by more than 0.5\,dex are not shown. 
The vertical dashed line marks $z=8$, around which the ultraviolet background of the model rises \citep{Faucher-Giguère.2020}. 
 The stellar mass of the galaxies grows in steps: plateaus lasting tens to hundreds of Myr are broken by major starbursts, in which the stellar mass of the whole galaxy grows by 0.5--2\,dex within a few to a few tens of Myr. The NSCs of the massive galaxies appear at or right after such starbursts; those of the low-mass galaxies, whose hosts barely grow after $z\sim8$, are first identified around their last major starburst, when their stars form, but are classified as persistent only long after it, as their classification flickers.}
\label{fig:mstars_vs_time}
\end{figure*}

\subsection{The appearance of nuclear star clusters along the histories of their hosts}
\label{sec:results_appearance}

VESTRAL lets us watch nuclei appear in the histories of their hosts, snapshot by snapshot, from the first stars of a galaxy to $z=5.5$. 

Fig.~\ref{fig:profiles_histories} shows such histories for the 12 showcase galaxies of Table~\ref{tab:showcase} and Fig.~\ref{fig:profiles}, along their main progenitor branches. In particular, for each galaxy we show the stellar surface density (colour bar) as a function of cosmic time (x axis) and galactocentric distance (y axis), marking at every point in time whether the galaxy is nucleated or not (upper bar): grey for tentative and black for secure classifications, with corresponding NSC sizes as black markers. The axis ranges are the same in all panels, to ease comparisons. Vertical grey lines denote the appearance of the first star in a galaxy as well as the time when the galaxy has formed $10^3$\MSUN of stars.

NSCs can be clearly identified in Fig.~\ref{fig:profiles_histories} as part of their host galaxies: when a nucleus appears, the stellar surface density in the innermost parsecs jumps, and the profile develops a shoulder at a few parsecs, which then persists as a band of high density at the centre of the galaxy, at different levels of stellar surface density depending on the galaxy.

In the more massive galaxies, the nucleus appears in galaxy-wide events: within a few Myr, the stellar surface density rises at all radii at once, out to 100--300\PC, and in the centre it reaches $10^{5-6}$\MSUNPC within 3--5\PC; in between such events, the maps are smooth and the size of the nucleus is steady.    
In some galaxies, the nucleus appears with the first stars and persists: in the target galaxy of h23908, it is in place, with a size of 2--3\PC, within $\sim40$\MYR of the first stars, at $z\sim14.5$, and survives a merger at $480$--560\MYR, after which it settles into a nucleus of $\sim5$\PC. In most of the massive targets, instead, the dense nucleus of $z=5.5$ is built in a single, later event, hundreds of Myr after the first stars: at $z=9-10$ in h31619 and h5072 (in the former, as the galaxy becomes the central of its halo after a merger), at $z\sim8.4$ in h15581 and at $z\sim7.3$ in h73172. In some of these, a smaller, lower-density nucleus precedes the main event.

The lower-mass galaxies, instead, form their first stars typically later, at lower redshifts, and show a variety of behaviours: nucleated phases that come and go (the target of h219612), a nucleus that appears only late (h446076), an NSC that drifts away from the centre of its host (h539722; Section~\ref{sec:results_presentation}), and no NSC at all (h844537).

Fig.~\ref{fig:mstars_vs_time} extends these notions to all the 22 galaxies that are nucleated at $z=5.5$, through the growth of their stellar mass. VESTRAL galaxies do not grow smoothly. Their first episode of star formation is rapid: the almost vertical tracks show that, in most galaxies, $10^{3-4}$\MSUN of stars are produced within 4--5\MYR of the first star \citep[see][their fig.~7]{Nelson.2027a}; these are visible as vertical lines in Fig.~\ref{fig:profiles_histories}. Their stellar mass then grows in steps: long plateaus are broken by major starbursts, in which the stellar mass of the whole galaxy increases by 0.5--2\,dex within a few to a few tens of Myr. The first starburst of a galaxy is hence not necessarily its largest: the one that builds most of the galaxy, and often its nucleus, comes tens to hundreds of Myr later, presumably once the host has gathered a much larger reservoir of gas. These first starbursts are a topic of their own, relevant for the birth times of NSCs, to which we return in Section~\ref{sec:disc_physics}.

As the classification of profiles that are noisy in their innermost parsecs can vary from one snapshot to the next, in particular in low-mass galaxies and at early times (Appendix~\ref{app:trees}), we mark both the first identification of each NSC (crosses in Fig.~\ref{fig:mstars_vs_time}) and its persistent birth (circles; Section~\ref{sec:methods_props}). The picture of this Section, however, rests on the evolution of the profiles themselves rather than on their classification at any single time.

The NSCs of the massive and intermediate-mass galaxies are first identified, and born, at the top of the steps in the stellar mass growth of their hosts. The low-mass galaxies, instead, stop growing after their last major starburst, at $600$--650\MYR after the Big Bang ($z\sim8$). Their NSCs are first identified close to the time at which their stars formed, about $400$--600\MYR after the Big Bang (Section~\ref{sec:results_props_pops}), but their classification then flickers, at all resolution levels, so that they persist only hundreds of Myr later, on flat tracks, or never. For the low-mass NSCs, the first identification is hence a better estimate of the formation of the nucleus than the persistent birth, which rather marks when its classification becomes stable.

\begin{figure*}
\centering
\includegraphics[width=0.9\textwidth, trim=0 1cm 0 0, clip]{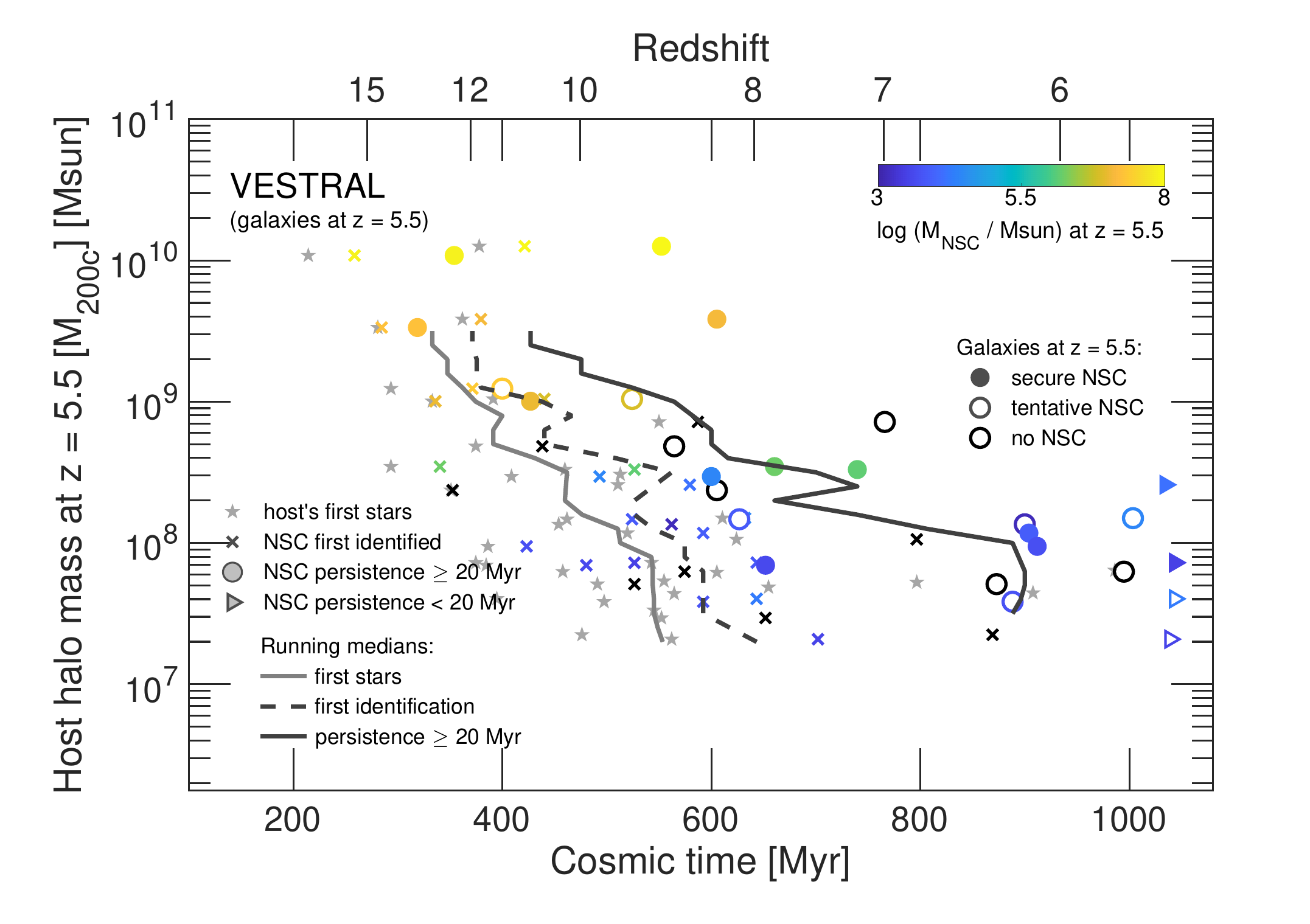}
\includegraphics[width=\columnwidth]{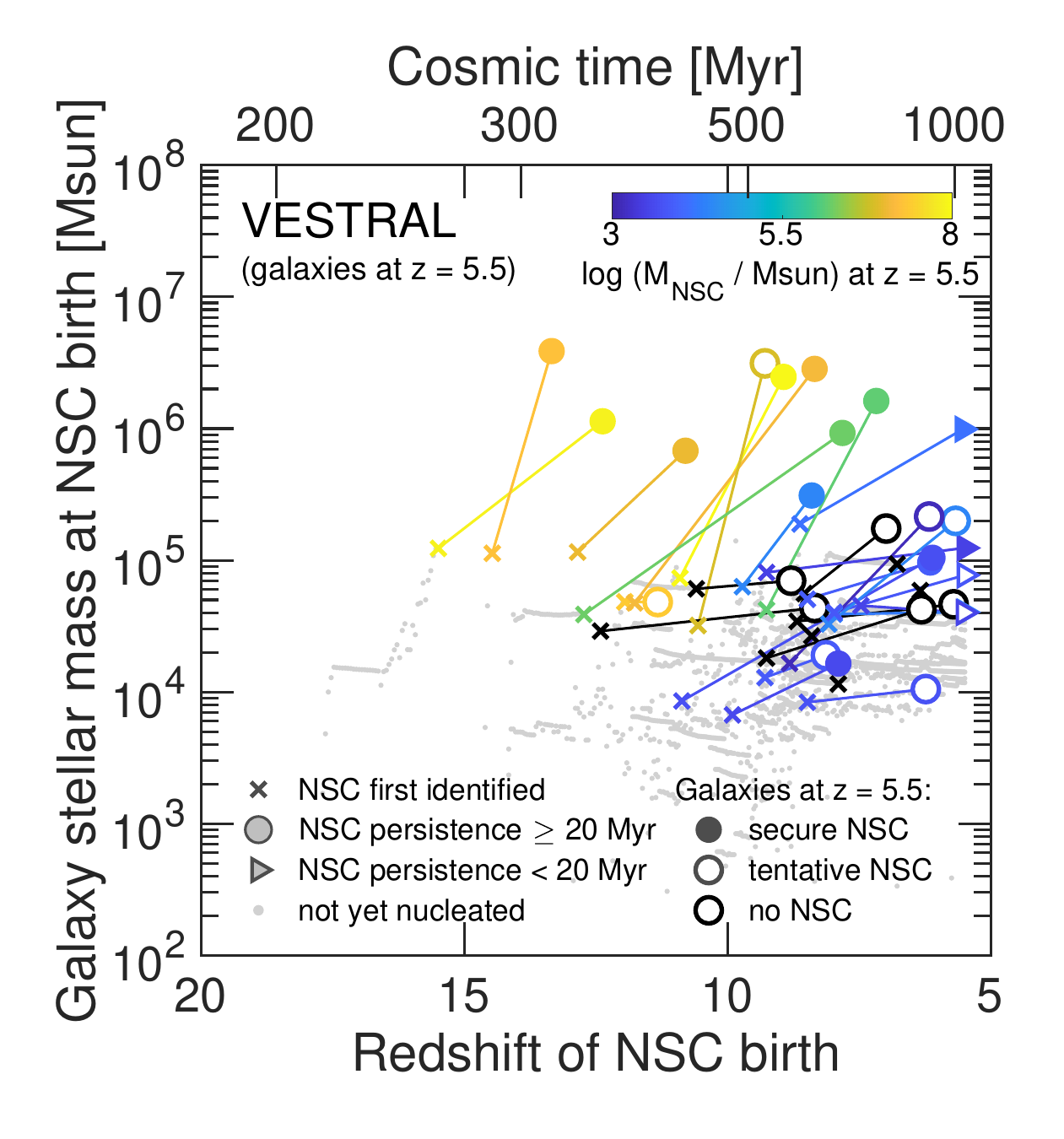}
\includegraphics[width=\columnwidth]{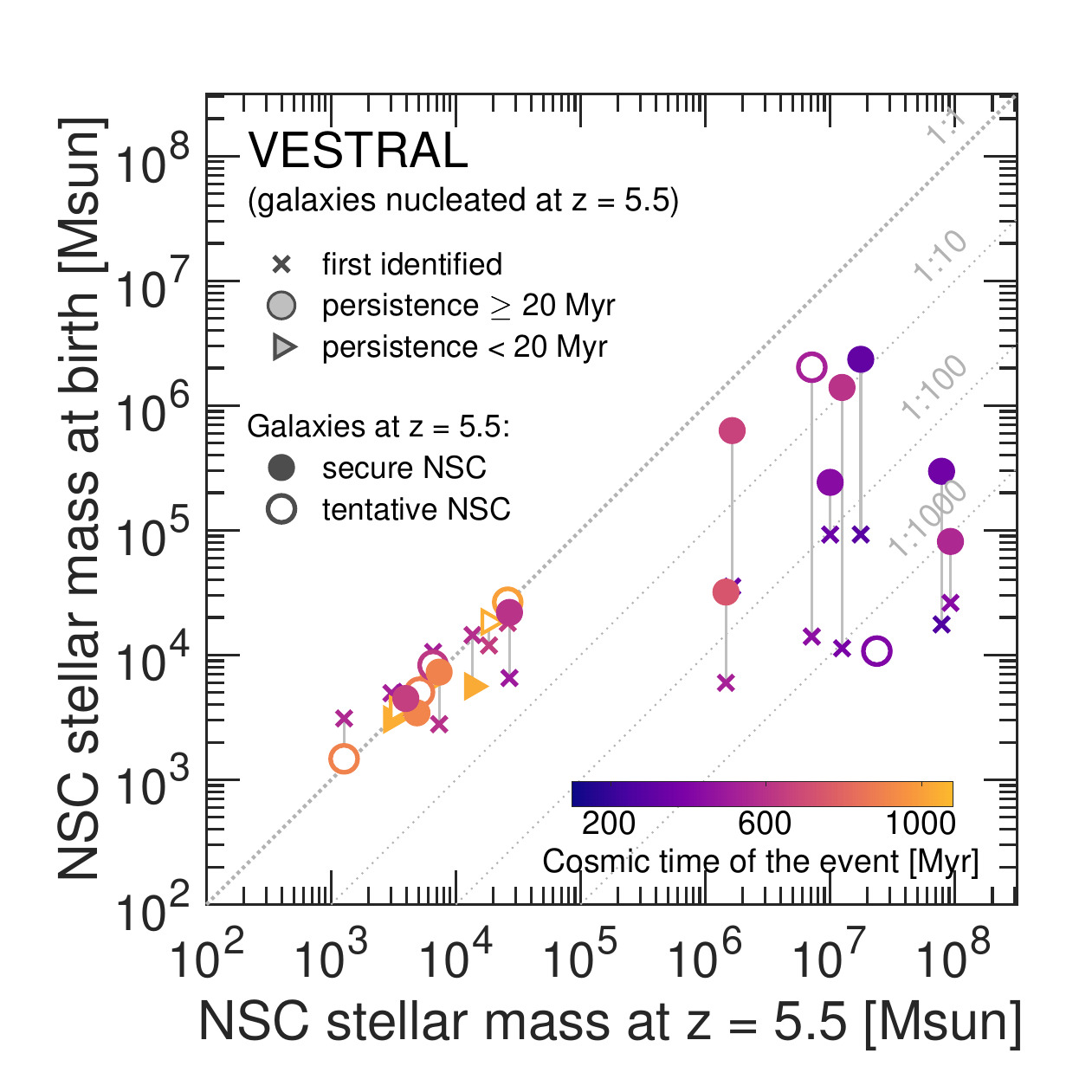}
\caption{\textbf{According to VESTRAL, the more massive the host at $z=5.5$, the earlier its first stars and its NSC appear, with NSCs being first identified once the host reaches $10^{4-5}$\MSUN in stars, at any redshift between $z\simeq15.5$ and 7.5.} In the top panel, we show halo mass of the host at $z=5.5$ vs. cosmic time (bottom axis; redshift on top) of the first stars of the host (grey), of the first identification of its NSC (crosses) and of its persistent birth (circles; `persistence $\geq20$\MYR'), for the 40 galaxies of our sample at $z=5.5$, followed back along their main progenitor branches; triangles denote NSCs nucleated at $z=5.5$ whose classification never holds for 20\MYR (`persistence $<20$\MYR'), drawn at the start of their last nucleated phase. 
Curves show running medians of the three times in windows of 1\,dex in halo mass, where they contain at least five galaxies. Irrespective of the precise definition of birth, the total halo mass (but also stellar mass) of the host at a given time is a rather good predictor of NSC formation: more massive hosts, earlier appearance. In the bottom left, we hence correlate the stellar mass of the host galaxy at the birth of its NSC vs. the redshift (bottom, or time, top) of NSC birth. On the bottom right, we contrast the stellar mass of the NSCs at their birth vs. at $z=5.5$, with the dotted line marking the one-to-one relation and with NSCs below it having grown since formation. In the top and bottom left panels, colours denote the NSC stellar mass at $z=5.5$, with black symbols highlighting galaxies that are nucleated at some time along their branch but not at $z=5.5$; everywhere, as per usual, filled (open) symbols indicate NSCs classified as secure (tentative) at $z=5.5$.}
\label{fig:birthtimes}
\end{figure*}

\subsection{When do nuclear star clusters form?}
\label{sec:results_when}

Fig.~\ref{fig:birthtimes} collects the birth times of the NSCs, moving from individual histories to a population-wide picture.

We consider all the 40 galaxies at $z=5.5$ (top of Section~\ref{sec:results_history}), whether nucleated or not at $z=5.5$. Of the 22 galaxies that are nucleated at $z=5.5$ (see Section~\ref{sec:results_geography}), 17 host long-lived NSCs, with births between $z\sim13$ and 5.7; the remaining 5 (triangles, mostly low-mass galaxies) are nucleated at $z=5.5$, but their classification never holds for 20\MYR in a row. A further 9 galaxies host an NSC at some earlier time, but not at $z=5.5$ (black symbols), 5 of them persistently. 

The top panel of Fig.~\ref{fig:birthtimes} shows that the birth of an NSC is ordered by the mass of its host: the more massive the halo at $z=5.5$, as shown, and the galaxy, as we have verified and as can be seen in Fig.~\ref{fig:mstars_vs_time} for a smaller sample, the earlier its NSC appears. NSCs are first identified, on average, about 20--70\MYR after the first stars of their hosts in haloes of $\gtrsim10^8$\MSUN at $z=5.5$, and about 100\MYR after them in less massive ones. The wait until the NSC persists, instead, grows towards lower masses, with exceptions: e.g. the NSC of the target galaxy of h15581, first identified about 20\MYR after the first stars of its host, persists only about 230\MYR later. The NSCs of the hosts with \Mtwoc$\gtrsim10^9$\MSUN at $z=5.5$, which mostly end up among the massive NSCs, are hence first identified at $z\sim10$--16, and those of the hosts with \Mtwoc$\lesssim3\times10^8$\MSUN, mostly low-mass NSCs, at $z\sim7.5$--11. The NSC sequence runs parallel to that of the first stars of the hosts, and later than it: this ordering reflects the assembly of the hosts, rather than two cosmic epochs, as we cannot identify any ``break'' in the NSC formation times.

Along the main progenitor branches of the $z=5.5$ galaxies, the earliest NSC is first identified at $z=15.5$, about 260\MYR after the Big Bang, in the progenitor of the target galaxy of the h5072 simulation, at L14 (the earliest of the yellow curves and markers of Figs.~\ref{fig:mstars_vs_time} and \ref{fig:birthtimes}). In fact, VESTRAL also returns even earlier nuclei, in other galaxies of the zoom-in regions and at higher resolution, as we discuss in Section~\ref{sec:disc_physics}.

\subsection{How do nuclear star clusters form?}
\label{sec:results_formation}
The histories of Figs.~\ref{fig:profiles_histories} and \ref{fig:mstars_vs_time} point to a common origin: VESTRAL NSCs appear in the major starbursts of their hosts. The lower panels of Fig.~\ref{fig:birthtimes} add that NSCs are born (strictly speaking, are first identified) when their host galaxy reaches $10^{4-5}$\MSUN in stars, with masses of about $10^{4}$\MSUN. 

\paragraph*{A characteristic host mass, not a characteristic epoch.}
VESTRAL NSCs are not identified at a characteristic redshift, but at a characteristic stellar mass of their hosts (Fig.~\ref{fig:birthtimes}, bottom left): at all redshifts, from $z\simeq15.5$ to 7.5, they first appear in galaxies of $\gtrsim10^{4-5}$\MSUN in stars, and never in less massive ones (grey dots), with NSC masses of typically one fifth of the stellar mass of their hosts, i.e. a median of $1.1\times10^4$\MSUN (Fig.~\ref{fig:birthtimes}, bottom right). 
This is a minimum mass rather than a threshold: crossing it makes a nucleus possible, not certain, as the gradual rise of the nucleated fraction with stellar mass shows. It coincides with the lower edge of the nucleated fraction and, as there, it reflects the compactness of the smallest galaxies, with stellar half-mass radii of about a parsec or less, from which a nucleus can stand out only once an extended stellar body has grown around them (Section~\ref{sec:results_demographics}). 

Correspondingly, VESTRAL NSCs are first identified in haloes of $10^{7-8}$\MSUN (checked, but not shown), again with no trend with time from $z\simeq15$ to 6. Again, this is not a threshold: progenitors with similar or larger halo masses but no NSC yet exist at all times. Both ranges rather reflect that nuclei appear at a similar stage of the assembly of their hosts, soon after their first stars (Section~\ref{sec:results_when}), whenever that happens. 

At their first identification, the hosts of all NSCs also have similar virial temperatures, of $1-3\times10^4\,$K, i.e. around or above the atomic-cooling limit (Section~\ref{sec:disc_physics} and Fig.~\ref{fig:tvir}): NSCs appear in haloes that can already cool their gas via atomic hydrogen, but not as soon as the haloes cross this limit, and we cannot tell whether halo mass, stellar mass or neither plays a causal role.

\paragraph*{In major starbursts, or compaction events.}
The galaxy-wide events of the profile maps of Fig.~\ref{fig:profiles_histories}, i.e. the major starbursts of Fig.~\ref{fig:mstars_vs_time}, can be thought of as compaction events, by analogy with the wet compaction of galaxies at Cosmic Noon \citep{Dekel.2014, Zolotov.2015, Tacchella.2016b}, in which an intense inflow of gas, triggered e.g. by mergers or streams, contracts dissipatively into a central starburst that builds a dense stellar core, around which the rest of the galaxy keeps growing. In VESTRAL, the outcome is similar, but at $z\gtrsim6$ rather than $z=1$--4, on parsec rather than kiloparsec scales, in hosts of $10^{4-8}$ rather than $\sim10^{10}$\MSUN in stars, and within a few Myr rather than a sizeable fraction of a Hubble time.

These compaction events appear as sudden drops of the stellar half-mass radii of VESTRAL galaxies \citep[][fig.~11]{Nelson.2027a}, which also recur, albeit less pronounced, during their disky phases \citep[][fig.~A1]{Anirudh.2027}. In many, but not all, of the galaxies of Fig.~\ref{fig:profiles_histories}, the major starburst that builds or rebuilds the nucleus coincides with such a drop, by one to two orders of magnitude within a few Myr and down to a few parsecs (grey curves); in others, the nucleus appears within an already extended host (e.g. h1958), or the galaxy is compact from its first stars onwards (e.g. h23908). Where the drop occurs, the stars formed in the starburst outweigh the rest of the galaxy, which in practice becomes a compact stellar system that later regrows around its nucleus. 

Above $\sim10^5$\MSUN in stars, every VESTRAL galaxy of $z=5.5$ has hosted an NSC, which appears early in this sequence of starbursts (Section~\ref{sec:results_when}): in some galaxies the nucleus persists from then on; in others, it becomes persistent only with a later major starburst, up to a few hundred Myr afterwards, which rebuilds it within a few Myr. This picture is not biased towards the galaxies that survive to $z=5.5$. We have also checked, although do not show for brevity, what happens to all the higher-redshift galaxies that merge before $z=5.5$ into those we have focused on, along their own descendant branches, from their first stars until they merge: they host NSCs too, first identified at the same host stellar masses of $10^{4-5}$\MSUN\ and with similar masses, although in most of them the nucleus is not yet persistent when they merge.

What brings the gas to the centre in these starbursts differs from galaxy to galaxy. The histories of Fig.~\ref{fig:profiles_histories} point qualitatively to three paths: the first collapse of the gas that a young halo has gathered from the cosmic web, once it can cool; mergers of galaxies or of their haloes; and the renewed collapse of the central gas once a host has recovered from the feedback of a previous starburst. Telling them apart, and understanding why some starbursts leave no nucleus behind, requires following the gas, which we leave to future work.

Whatever the path, the nuclei that form are similar at birth, with masses of about $10^4$\MSUN when first identified, whether they end up among the low-mass or the massive NSCs of $z=5.5$. Why the starbursts in which they form outpace feedback, and what sets the masses and densities of the nuclei they leave behind, we discuss in Section~\ref{sec:disc_physics}.

\begin{figure}
\centering\offinterlineskip
\includegraphics[width=\columnwidth]{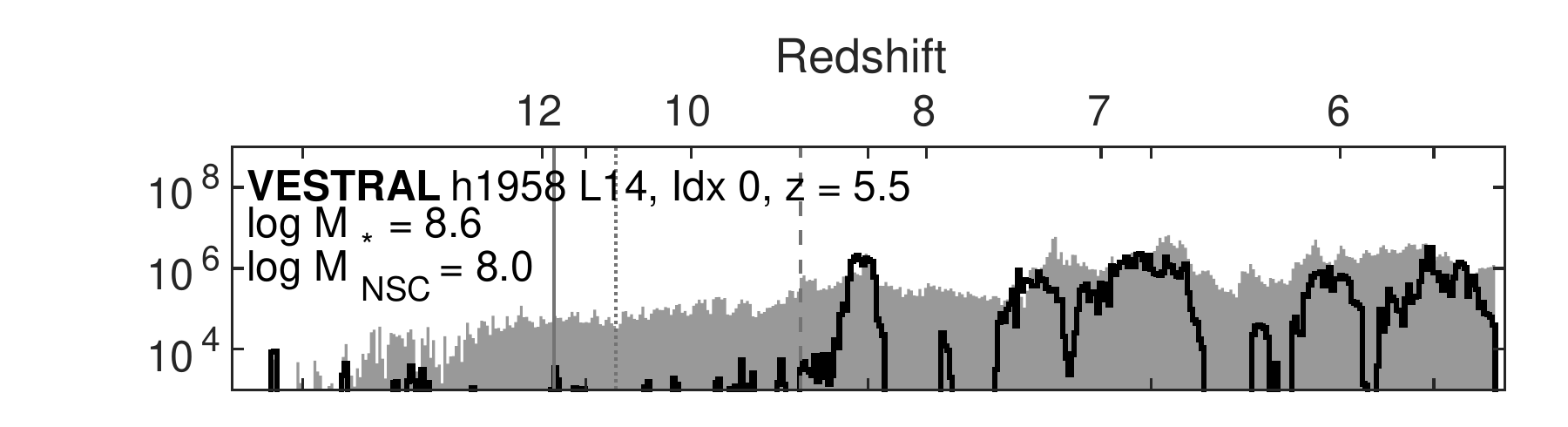}\\
\includegraphics[width=\columnwidth]{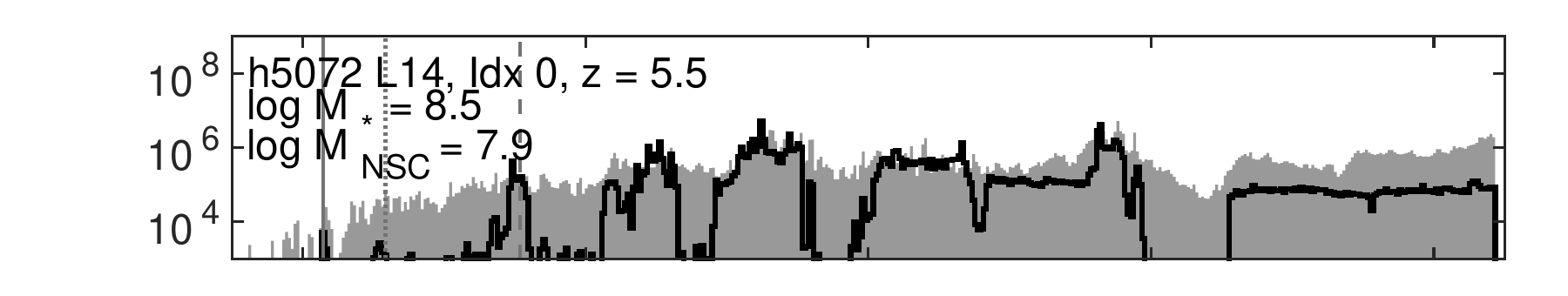}\\
\includegraphics[width=\columnwidth]{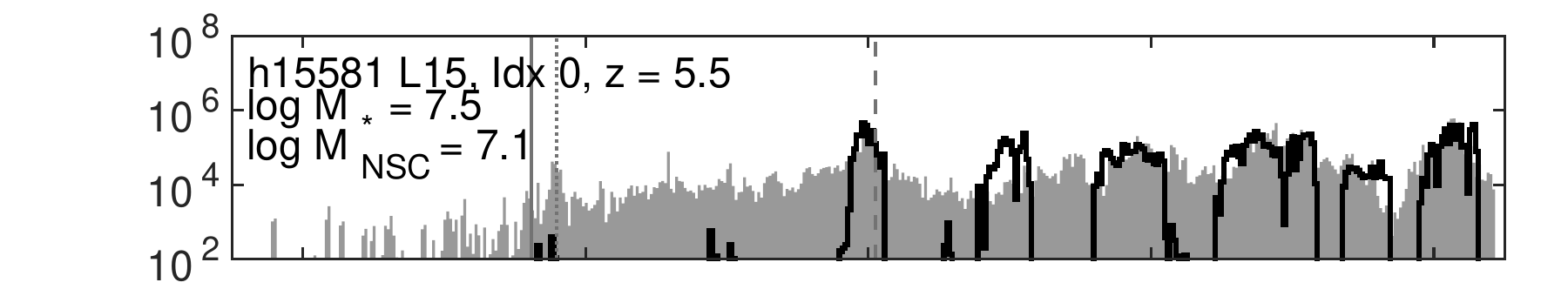}\\
\includegraphics[width=\columnwidth]{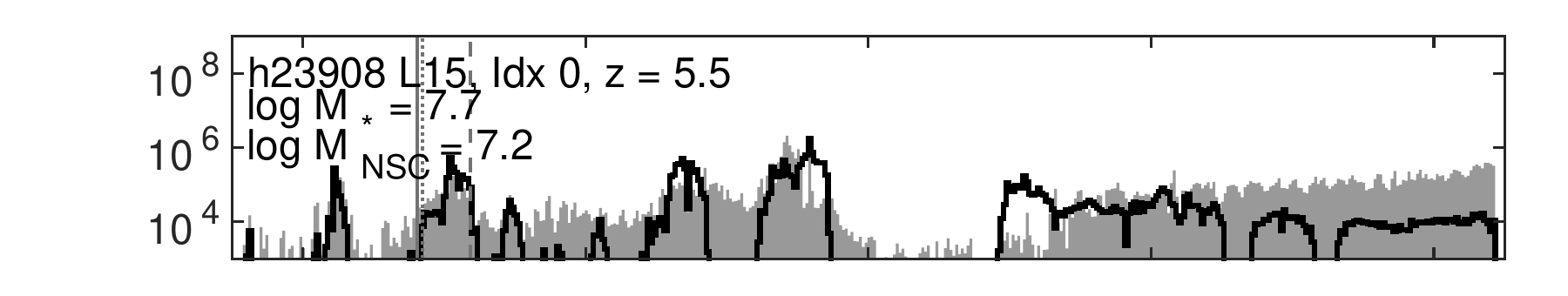}\\
\includegraphics[width=\columnwidth]{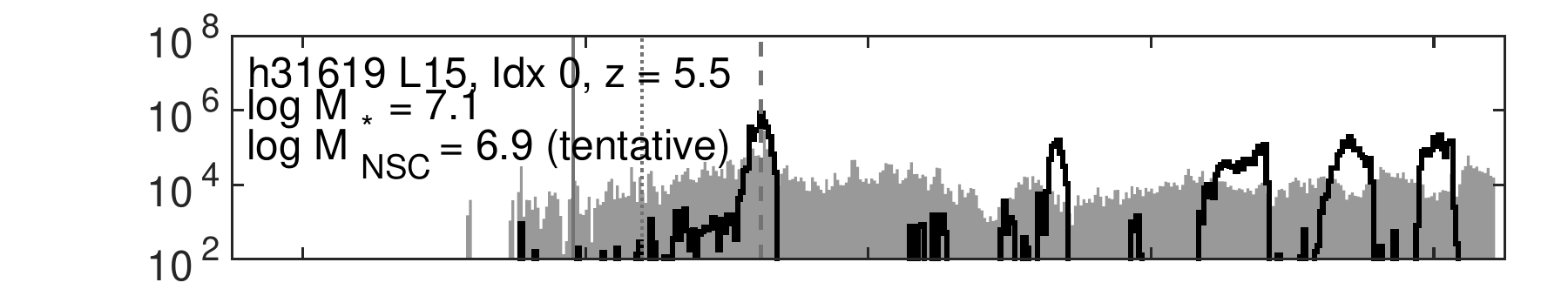}\\
\includegraphics[width=\columnwidth]{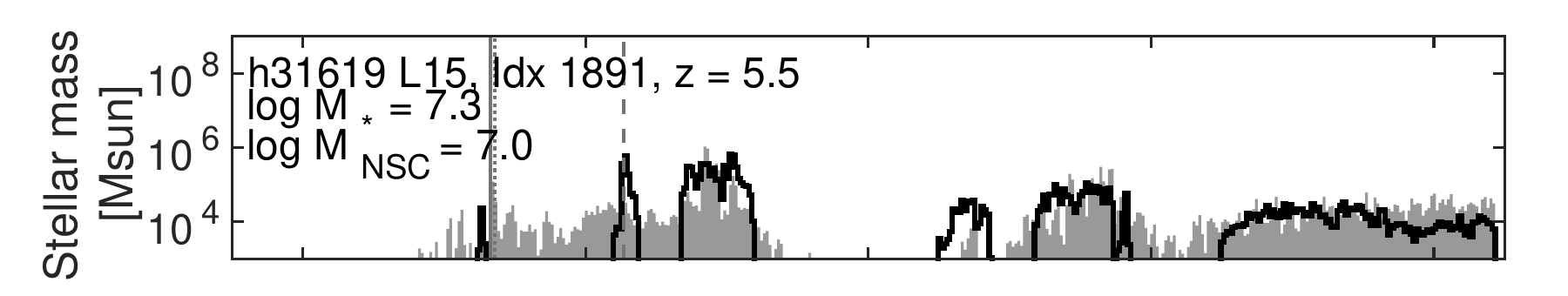}\\
\includegraphics[width=\columnwidth]{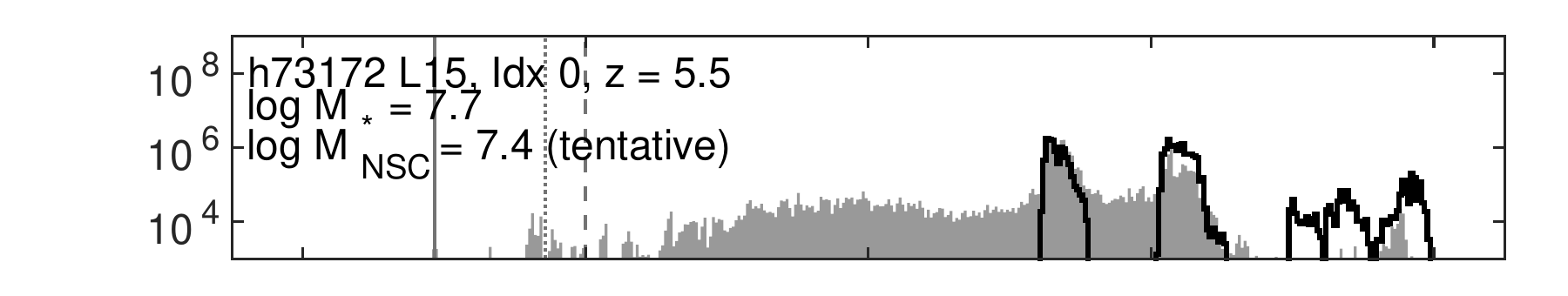}\\
\includegraphics[width=\columnwidth]{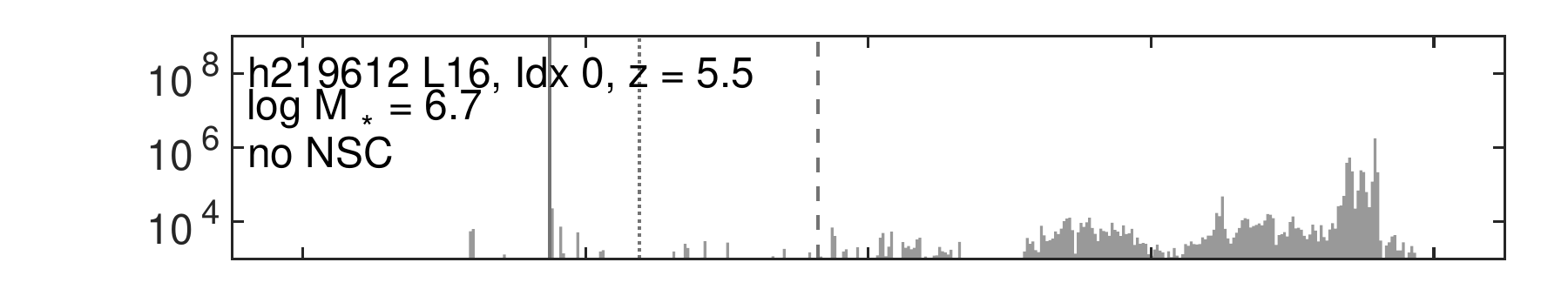}\\
\includegraphics[width=\columnwidth]{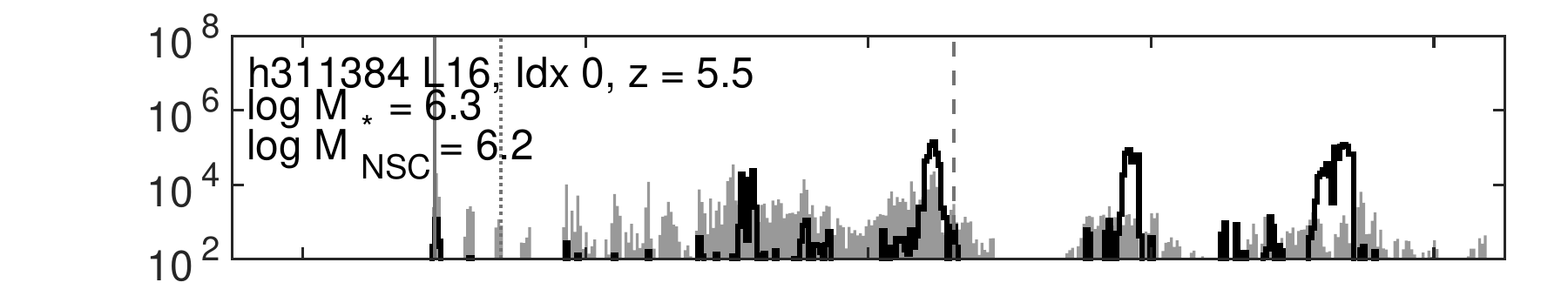}\\
\includegraphics[width=\columnwidth]{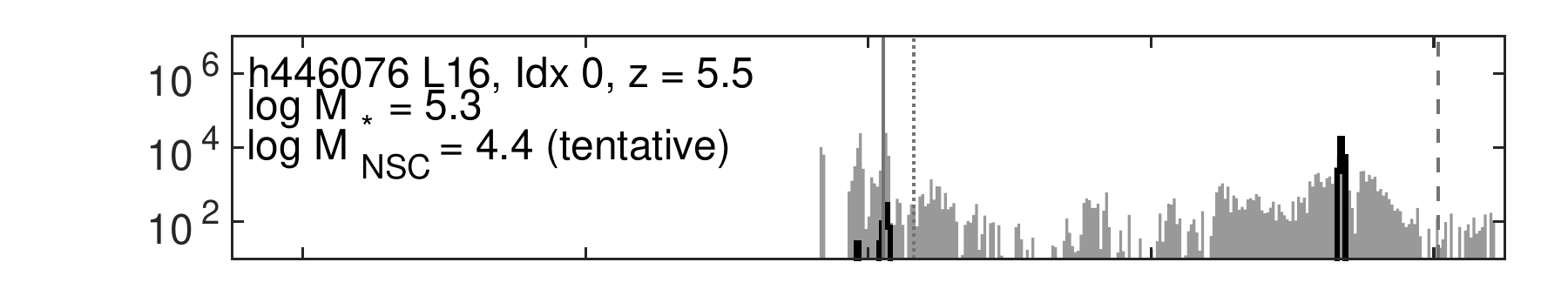}\\
\includegraphics[width=\columnwidth]{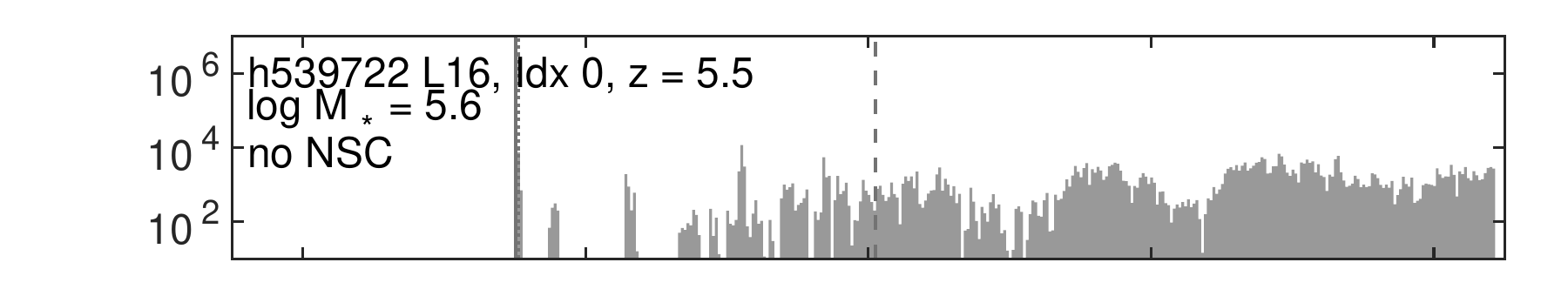}\\
\includegraphics[width=\columnwidth]{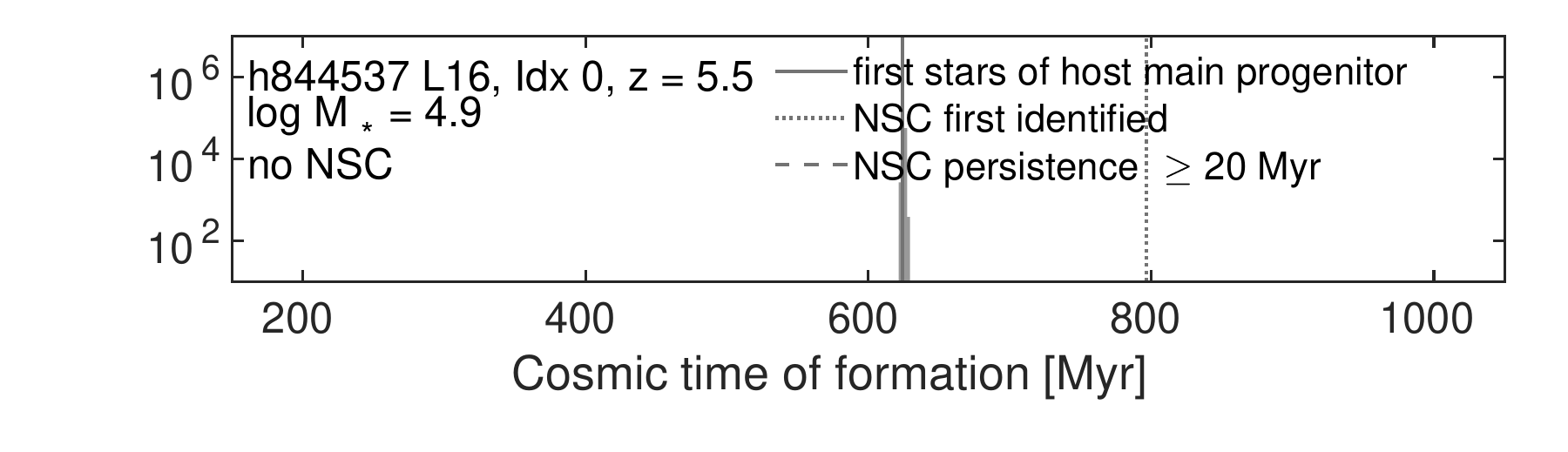}\\
\caption{\textbf{The stellar ages of massive VESTRAL NSCs reveal multiple, distinct generations.}
We show stellar mass per 2\MYR bin of stellar age vs. the corresponding cosmic time (redshift on top), of the stars bound to the host galaxy at $z=5.5$ (current masses): within the 3D sphere of radius \rNSC (black, the NSC) and outside it (grey). The panels here represent the 12 galaxies of Figs.~\ref{fig:profiles} and \ref{fig:profiles_histories}, in the same order and time range. Vertical lines denote the times of the first stars of the host main progenitor (solid) and the first identification (dotted) and persistent birth (dashed; Section~\ref{sec:methods_props}) of the NSC. Stars older than the first stars of the main progenitor were accreted. Vertical ranges differ between panels.}
\label{fig:nsc_ages}
\end{figure}

\subsection{Long-lived structures, amid recurring starbursts, mergers and the inspiral of star clusters}
\label{sec:results_evolution}

Once formed, VESTRAL NSCs can be, and often are, long lived. At $z=5.5$, the more massive an NSC, the longer it has been in place, because the earlier its host formed and the earlier the NSC appeared (Fig.~\ref{fig:birthtimes}). The profile histories of Fig.~\ref{fig:profiles_histories} show how long the nuclei persist: the target galaxy of the h31619 simulation acquires its nucleus in a single, galaxy-wide event at $z\simeq9.3$ and the resulting nucleus survives for at least 500\MYR, i.e. to $z=5.5$, with a stable size, while a shoulder at 5--20\PC builds up around it (Section~\ref{sec:results_presentation}). In its neighbour, a central clump is in place since $z\sim13$, and its surface density grows in steps and is temporarily flattened by two major mergers, before the NSC settles to a stable size. 

After their persistent birth, the low-mass NSCs lie close to the one-to-one relation of Fig.~\ref{fig:birthtimes}, bottom right: born with $10^{3-4}$\MSUN, they hardly grow afterwards, as their hosts stop forming stars after their last major starburst, at $z\sim8$ (Section~\ref{sec:results_appearance}), and remain frozen relics of that starburst. The massive NSCs, instead, are mostly already of $10^{5-6}$\MSUN at their persistent birth, and grow by factors of a few to about a thousand afterwards, as their hosts keep growing through further major starbursts and mergers. Tentatively, the two groups of Section~\ref{sec:results_demographics} hence share their formation channel but not their growth (more on this in Section~\ref{sec:disc_physics}).

% ---- Set B (other low-mass NSCs) ----
\begin{figure}
\centering\offinterlineskip
\includegraphics[width=\columnwidth]{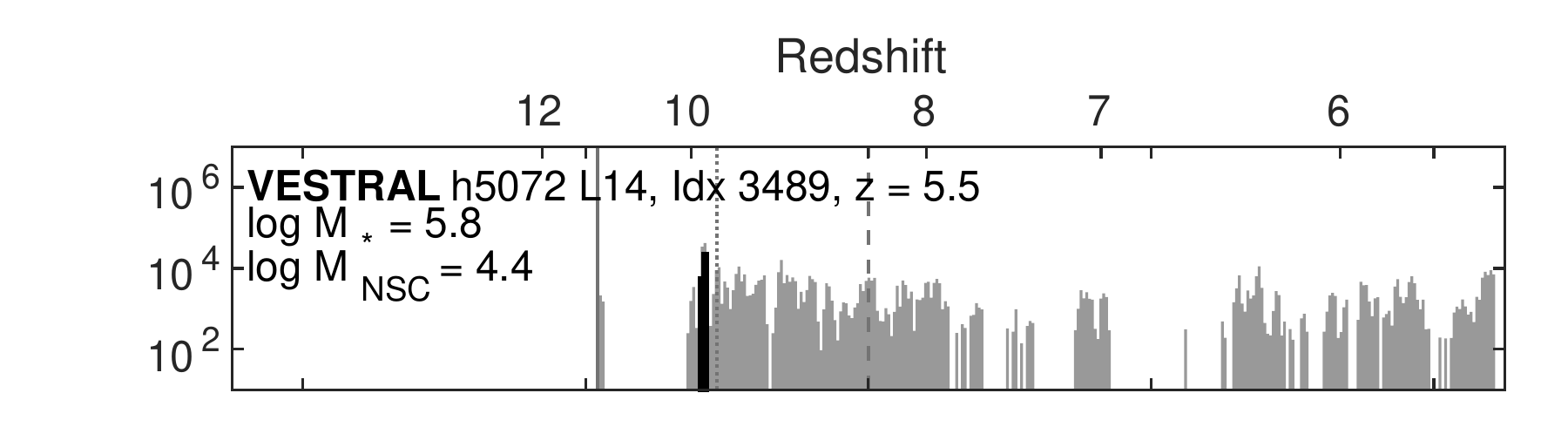}\\
\includegraphics[width=\columnwidth]{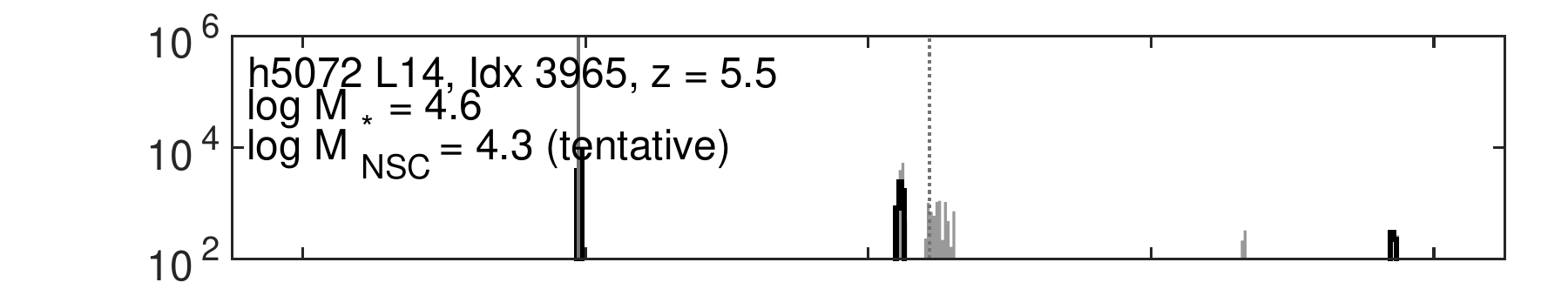}\\
\includegraphics[width=\columnwidth]{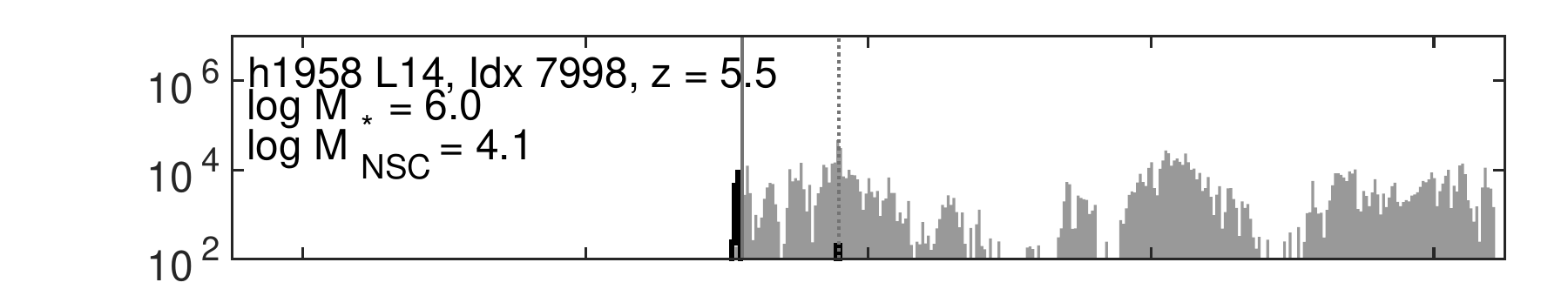}\\
\includegraphics[width=\columnwidth]{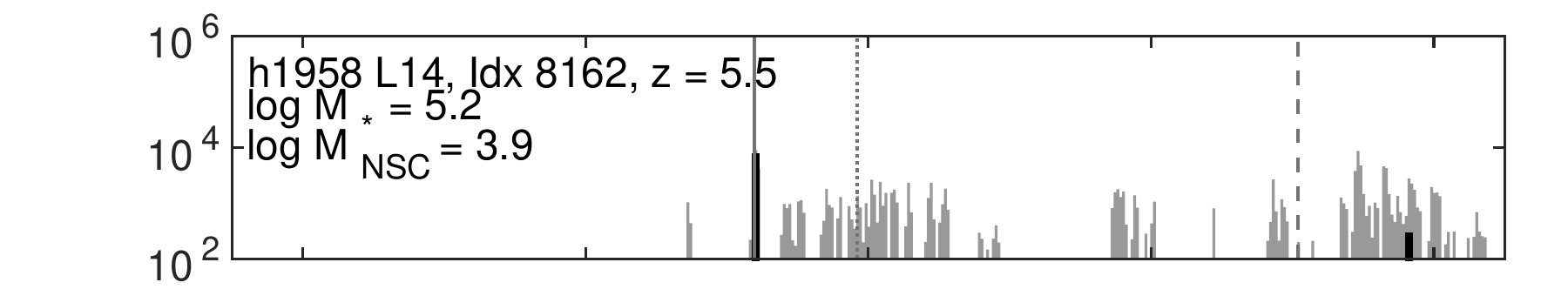}\\
\includegraphics[width=\columnwidth]{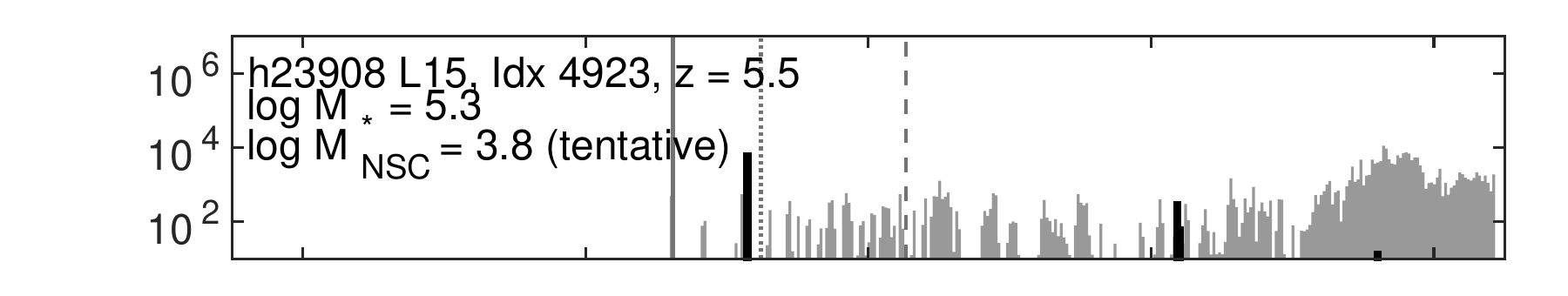}\\
\includegraphics[width=\columnwidth]{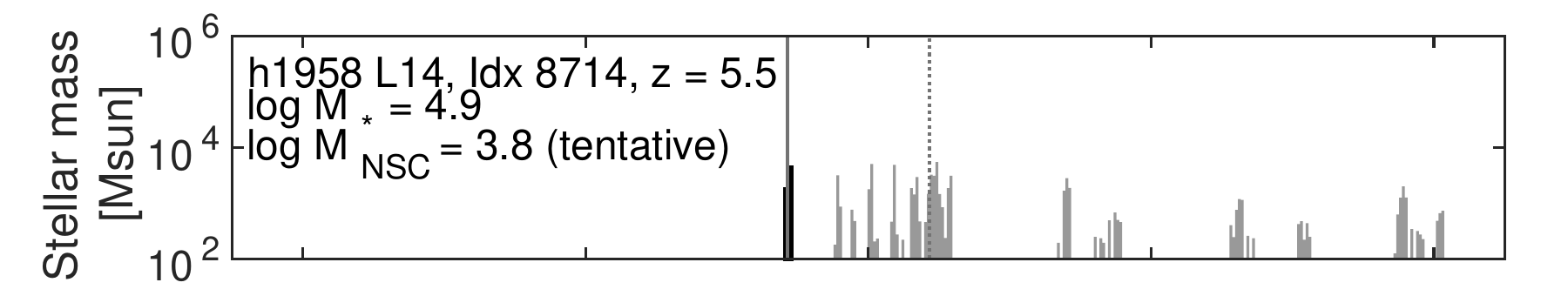}\\
\includegraphics[width=\columnwidth]{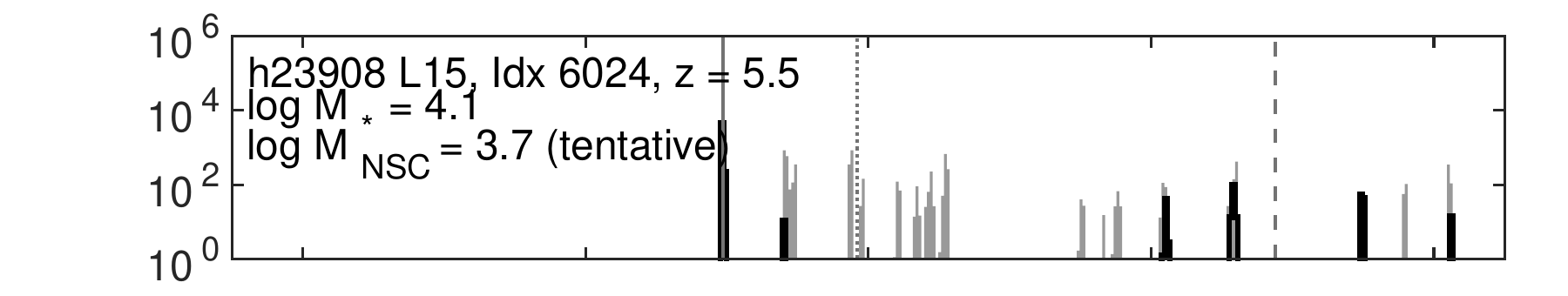}\\
\includegraphics[width=\columnwidth]{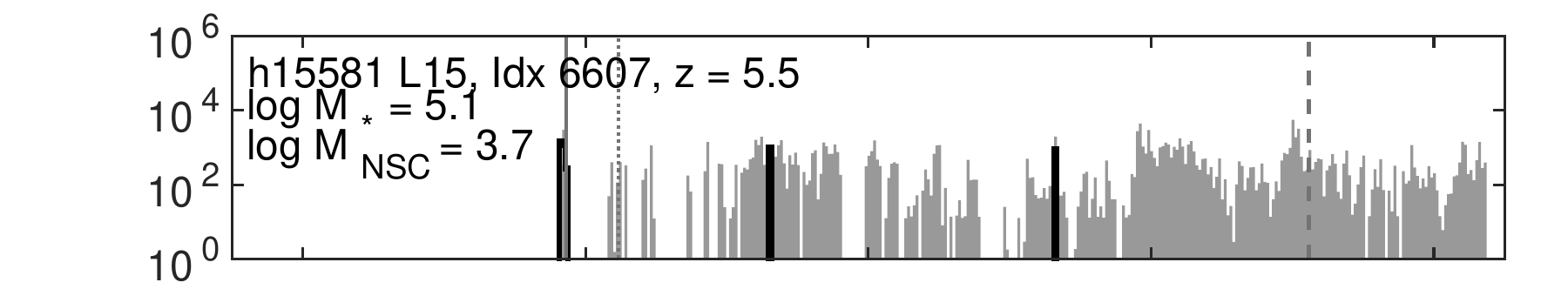}\\
\includegraphics[width=\columnwidth]{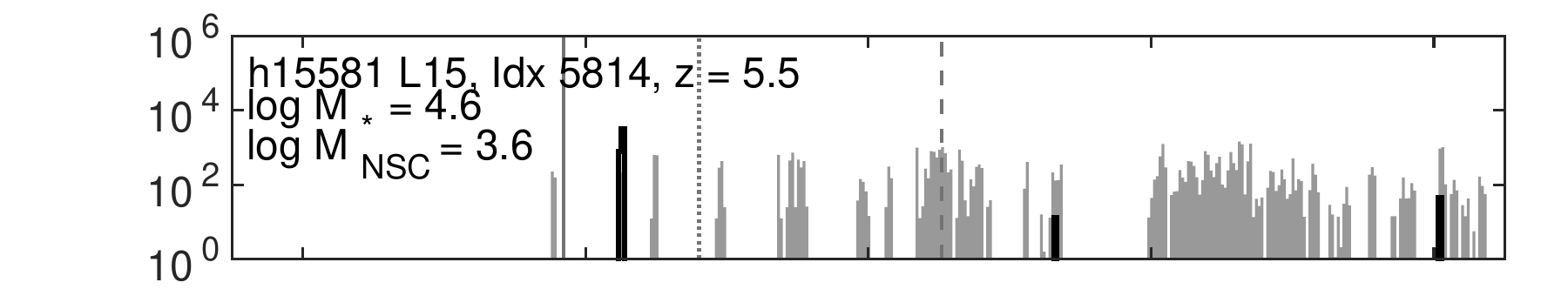}\\
\includegraphics[width=\columnwidth]{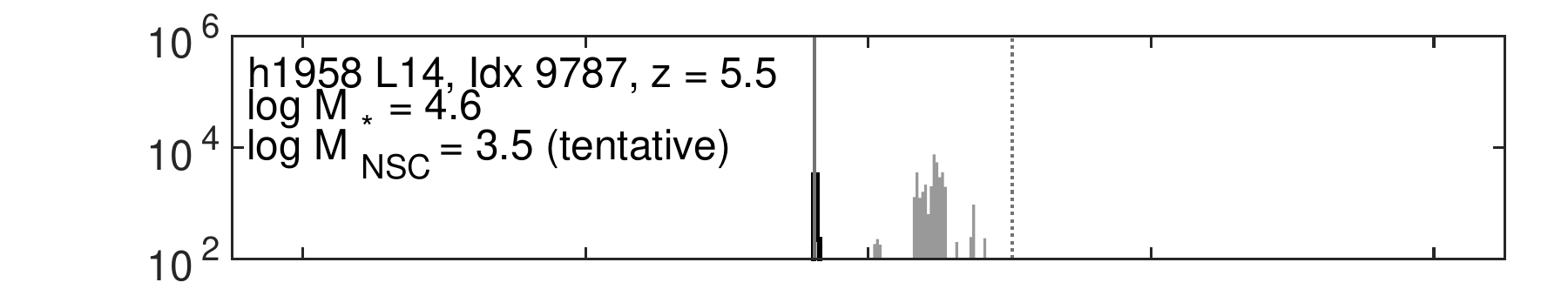}\\
\includegraphics[width=\columnwidth]{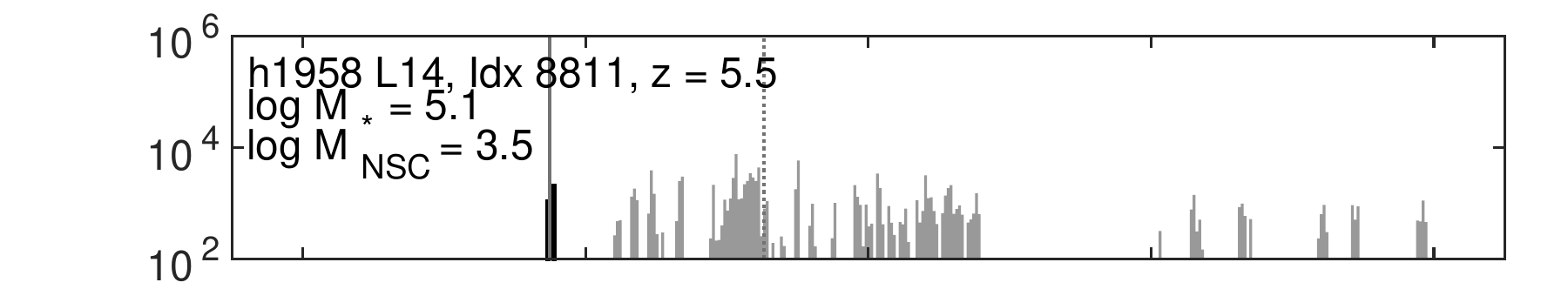}\\
\includegraphics[width=\columnwidth]{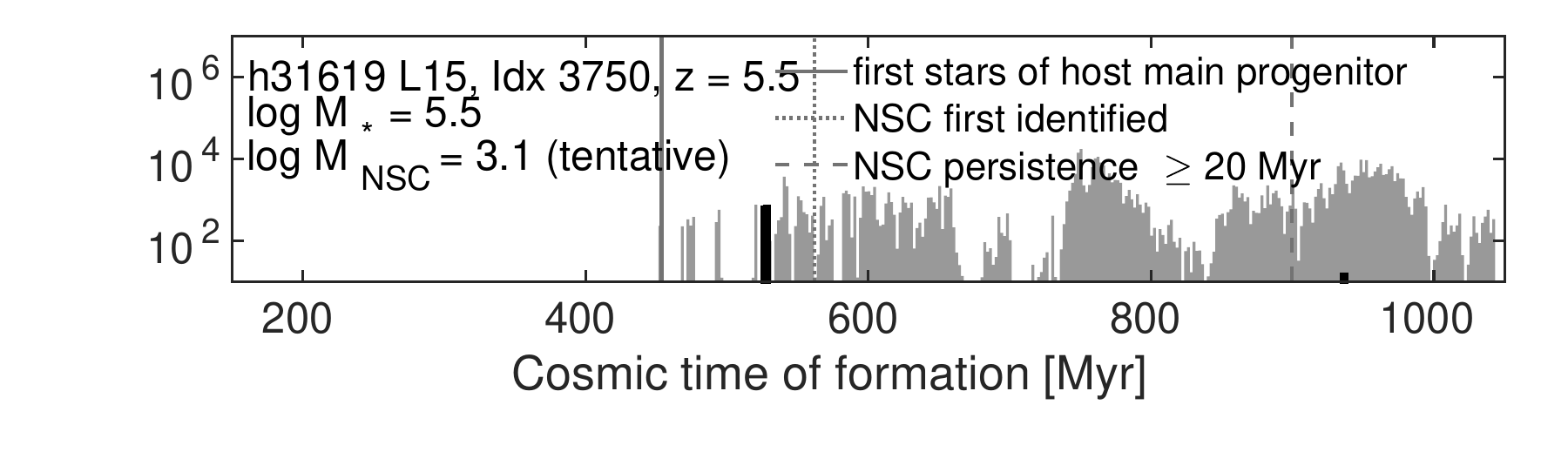}\\
\caption{\textbf{Low-mass VESTRAL NSCs are single, short starbursts, often as old as their hosts, and are identified as nuclei only later.} We show the stellar age distributions of a selection of NSCs at $z=5.5$, as in Fig.~\ref{fig:nsc_ages}, but here for 12 other galaxies with a low-mass NSC ($M_{\rm NSC}<10^5$\MSUN) at $z=5.5$, sorted by NSC mass. 
The stars of each low-mass NSC have ages within a few Myr of each other, often close to those of the oldest stars of the host; the classification identifies the nucleus, and finds it persistent, only tens to hundreds of Myr later.}
\label{fig:nsc_ages_lowmass}
\end{figure}

They do so mostly in the recurring starbursts of their hosts. The stellar age distributions of the NSCs at $z=5.5$ (Fig.~\ref{fig:nsc_ages}, black curves) show that most of their stars formed in the galaxy-wide events visible in the profile maps of Fig.~\ref{fig:profiles_histories}. The stars of the massive NSCs formed in several distinct starbursts, each standing out above the star formation of the rest of their host (grey curves), from the first appearance of the nucleus to $z=5.5$: the NSC of the h31619 target, for instance, forms most of its stars in the event at $z\simeq9.3$, and adds smaller generations in at least four later starbursts, down to $z=5.5$. In one of the most massive galaxies (h5072), they span the whole history of the host, and in some galaxies (e.g. h73172) the NSC of $z=5.5$ is much younger than the first stars of the host. The low-mass NSCs, on the other hand, consist of a single starburst (Fig.~\ref{fig:nsc_ages_lowmass}).
As a result, the stellar ages of the NSCs do not follow the order of their birth times (Section~\ref{sec:results_props_pops}): the low-mass NSCs, frozen relics of a single starburst, are older than the rest of their hosts, whereas the massive NSCs, although they appeared earlier, keep adding younger stars and are about as old as their hosts. The ages of the NSC stars record the growth of a nucleus, not its birth. 

In addition to forming stars in situ, NSCs are expected to grow by merging with the NSCs of other galaxies and by accreting star clusters that form off-centre and sink to the centre: some generations of NSC stars have no counterpart in the rest of their host (grey curves of Fig.~\ref{fig:nsc_ages}), and may have formed in starbursts confined to the centre, or elsewhere, and been brought in. How much of the growth of VESTRAL NSCs happens in situ, and how much by accretion, requires tracing each NSC star back to its birth place along the merger trees, and we defer it to future work.

Finally, because the stellar dynamics of VESTRAL is softened and collisionless, the survival and sizes of NSCs over hundreds of Myr, and their growth through mergers and the inspiral of star clusters, cannot be taken at face value, unlike where and when their stars form: this matters little for the massive NSCs, but more for the frozen, low-mass ones (Section~\ref{sec:disc_robustness}).

%%%%%%%%%%%%%%%%%%%%%%%%%%%%%%%%%%%%%%%%%%%%%%%%%%%%%%%%%%%%%%%%%%%%%%%%%%%%%
\section{Discussion, context and implications}
\label{sec:discussion}

The nuclei of galaxies are where stars are packed most densely in the Universe and, according to VESTRAL, they are in place from the earliest stages of galaxy assembly, often before an extended host has grown around them. In the previous Sections, we have shown that they emerge in a cosmological setting without being seeded or imposed: within tens to about a hundred Myr of the first stars of their hosts, in the major starbursts of the first galaxies, compact nuclei appear at the centres of the vast majority of the galaxies that are massive enough to host them, and many persist, and grow, through hundreds of Myr of starbursts and mergers. That such objects arise naturally from the gas dynamics, star formation and feedback of the first billion years, rather than from imposed prescriptions, is the central result of this paper.

It also prompts three questions, which we address in turn: how much of this picture we can trust, given that it is made possible by the resolution of VESTRAL in the first place (Section~\ref{sec:disc_robustness}); what physics it reflects, i.e. what makes the NSC-forming starbursts nearly feedback free, what sets the masses of nuclei at birth, why only some of them keep growing, and what the earliest nuclei imply for the compact sources observed by JWST at high redshift (Section~\ref{sec:disc_physics}); and what such dense nuclei, already rich in stellar remnants within the first billion years, offer for the study of chemical signatures and the formation of black holes (Section~\ref{sec:disc_labs}).

\subsection{Nuclear star clusters as a natural outcome of resolved galaxy formation, and modelling limitations}
\label{sec:disc_robustness}

The emergence of NSCs in VESTRAL is made possible by its exquisite resolution. VESTRAL NSCs have 3D half-mass radii of a few parsecs or less (Section~\ref{sec:results_props_struct}): at the resolution of state-of-the-art cosmological volumes, with gravitational softening lengths of tens to hundreds of parsecs at these redshifts, an entire nucleus would be contained within a single softening length. In VESTRAL, instead, the gas can collapse to sub-parsec scales in galaxy centres, and the resulting stellar populations are sampled star by star. It is the combination of the two that lets nuclei form as distinct stellar structures.

The main results of this paper are robust against resolution, as we show in Appendix~\ref{app:resolution} by comparing the same galaxies and the same galaxy populations across the three resolution levels, i.e. across a factor of about 50 in stellar softening. At all resolution levels, nucleated galaxies are common at $z\gtrsim6$, NSCs form in the major starbursts of their hosts, and they split into the same two groups, separated by the same gap in NSC mass. The masses of the NSCs, integrated over several softening lengths, depend little on resolution. Their sizes are also similar across levels, with an uncertainty of up to a factor of about two in size, and hence of about four in surface density, mostly for the most massive NSCs, which are not yet available at the highest resolution. What resolution does change is the smallest galaxy in which an NSC can be identified: about $10^{5}$\MSUN in stars at our lowest resolution level, and about $10^{4}$\MSUN at the two higher ones (Appendix~\ref{app:resolution}); and how early, and how compact, the first nuclei are (Section~\ref{sec:disc_physics}). Resolution tests of individual galaxies are complicated by the chaotic nature of galaxy formation, i.e. by the butterfly effect; the population-wide comparisons are the more meaningful ones.

Beyond resolution, one aspect of the simulations limits what VESTRAL can predict for NSCs: the stellar dynamics of VESTRAL are softened and collisionless. This may affect the survival and sizes of NSCs over hundreds of Myr and their growth through mergers and the inspiral of star clusters, which cannot be taken at face value. However, it should not impact when and where their stars form, which is set by the gas collapse, star formation and feedback that VESTRAL follows explicitly.

An order-of-magnitude estimate shows for which NSCs collisional dynamics would matter. The NSC stars within \rNSC have mass-weighted, one-dimensional velocity dispersions $\sigma$ of about $1.5$\,km\,s$^{-1}$ (1--3\,km\,s$^{-1}$, 16th--84th percentiles) in the low-mass NSCs and about $30$\,km\,s$^{-1}$ (20--60\,km\,s$^{-1}$) in the massive ones, measured from the 3D velocities and around their mean rotation, which is of comparable amplitude (see below and Table~\ref{tab:quantities}), i.e. 3D velocities consistent with virial equilibrium within about 25 per cent. Their crossing times, \rhalf$/\sigma$, are hence about 1 and 0.06\MYR, and their half-mass relaxation times \citep{Spitzer.1987} 30--300\MYR and $0.5$--5\GYR, respectively.
%\footnote{$t_{\rm rh}=0.138\,N^{1/2}$\rhalf$^{3/2}/(\langle m\rangle^{1/2}G^{1/2}\ln\Lambda)$, with $N=$\MNSC$/\langle m\rangle$, a mean stellar mass $\langle m\rangle=0.6$\MSUN for our IMF and $\Lambda=0.11N$; we compare it with the mass-weighted median stellar age of each NSC.}. 
The massive NSCs have hence lived only a small fraction of their relaxation times, and their evolution over the simulated period is well captured without collisional dynamics; moreover, they are rebuilt in situ by the recurring starbursts of their hosts (Section~\ref{sec:results_evolution}), which makes them even less sensitive to it. The frozen, low-mass NSCs, instead, have lived one to a few relaxation times, in a regime closer to that of the star clusters of \citet{Nelson.2027b}: in reality, mass segregation, expansion, stronger tidal forces, and evaporation would already have shaped them, so that their sizes and survival over hundreds of Myr should be taken with caution. 

In the simulations, an additional, spurious relaxation arises from encounters between star particles, which are heavier than individual stars below 3\MSUN (5\MSUN at L15; Section~\ref{sec:methods_sims}). At L16, where the NSCs span tens of softening lengths, it acts on time-scales similar to the physical relaxation times above; at L14 and L15, where \rhalf is comparable to the softening, it is strongly suppressed, as most encounters within the NSCs are softened.

Overall, resolution and collisional dynamics point in the same direction. The results of this paper that rest on the most massive hosts, above $\sim10^{6}$\MSUN in stars, are also the most robust: in these galaxies, NSCs form in all cases, early, and in a way that does not depend on resolution. The low-mass NSCs are more delicate, for both numerical and physical reasons: their hosts are sampled by fewer particles, their identification varies more in time, and they form in the first starbursts of small galaxies, from nearly pristine gas. Yet they are also among the most distinctive predictions of VESTRAL: NSCs that consist of a single, iron-free starburst, frozen in place by SN feedback and reionization (Section~\ref{sec:disc_physics}). How far their formation, and that of all VESTRAL NSCs, depends on how the model treats the densest and most pristine gas, we discuss next.

\subsection{Feedback-free starbursts, nuclear masses at birth and the earliest nuclei}
\label{sec:disc_physics}

Taken together, our results identify conditions for the appearance of NSCs that are necessary, or nearly so, but not sufficient: a host galaxy of $\gtrsim10^4$\MSUN\ in stars, a halo around or above the atomic-cooling limit, and a major starburst. Not every major starburst leaves a nucleus behind, and about half of the galaxies of $10^{5-6}$\MSUN\ are not nucleated at any given time. Yet all but one of the VESTRAL galaxies above $10^7$\MSUN\ in stars are nucleated (Section~\ref{sec:results_demographics}), and every galaxy above $\sim10^5$\MSUN\ at $z=5.5$ has hosted an NSC at some point (Section~\ref{sec:results_formation}). We speculate that nucleation becomes nearly certain as galaxies grow, for three reasons. First, galaxies grow in steps (Fig.~\ref{fig:mstars_vs_time}): a galaxy of $10^7$\MSUN\ has gone through several major starbursts, each a chance to build, or rebuild, a nucleus. Second, the deeper the potential well of the host, the more of the gas of a starburst may collapse to its very centre, rather than into off-centre clumps that, in low-mass galaxies, can drift away, as in h539722 (Section~\ref{sec:results_presentation}). Third, once massive, a nucleus is hard to destroy: its relaxation time is of Gyr (Section~\ref{sec:disc_robustness}), it survives mergers (Fig.~\ref{fig:profiles_histories}) and it is rebuilt by further starbursts, whereas the nuclei of low-mass galaxies flicker, wander or are not rebuilt. What decides whether a given starburst builds a nucleus requires following the gas, which we leave to future work.

\paragraph*{Feedback-free starbursts.} The low-mass NSCs are single stellar populations with age spreads of about a Myr (Section~\ref{sec:results_props_pops}), shorter than the lifetimes of the most massive stars. At the densities of $10^{4-6}$\,cm$^{-3}$ at which much of the star formation in the centres of VESTRAL galaxies occurs \citep[][]{Nelson.2027a}, the free-fall time is of a fraction of a Myr: once the central gas of a galaxy collapses, it is turned into stars before the first SNe can stop it, and in VESTRAL no other feedback acts in the meantime, as stellar winds are returned only at the end of the lives of the stars and ionising radiation cannot create H\,{\sc ii} regions in such a large mass of dense gas. In real systems, radiation pressure, which VESTRAL does not include, may act before the first SNe \citep[e.g.][]{Krumholz.2009, Murray.2010f1n, Skinner.2015, Menon.2026}, whereas stellar winds are expected to matter less \citep{Lancaster.2021}, all the more at the low metallicities of these systems \citep{Vink.2001}. This is reminiscent of the feedback-free starbursts proposed for galaxies at cosmic dawn \citep[e.g.][]{Dekel.2023}, whose star clusters may also migrate to the centre and merge into a nucleus \citep{Dekel.2026, Chen.2026}. 

How much of this is built into the model? VESTRAL converts gas above $10^6$\,cm$^{-3}$, i.e. $\sim3\times10^4$\MSUN\,pc$^{-3}$, into stars immediately (Section~\ref{sec:methods_sims}): on its own, this would give NSCs of $10^{6-8}$\MSUN surface densities of $10^{5-5.7}$\MSUNPC. The massive VESTRAL NSCs, however, are 7--20 times denser than this gas within their half-mass radii: whatever sets their densities, it is not the star-formation recipe alone, but also how the stars gather in the centre once formed, e.g. through the continued collapse of gas and the merging of star clusters. The low-mass NSCs, which form from nearly pristine gas, depend more on the treatment of its cooling and chemistry, on the metallicity floor and on the absence of a model for Population III stars.

\paragraph*{What sets the mass of nuclei at birth?} If nuclei form in such starbursts, the stellar mass of a nucleus is close to the mass of dense gas that has accumulated in the centre of its host before the collapse. At their first identification, VESTRAL NSCs have masses of about $10^4$\MSUN at all redshifts, about a fifth of the stars of their hosts (Section~\ref{sec:results_formation}). This is not the smallest nucleus that our method could identify, as at L16 an NSC of $10^3$\MSUN would be sampled by hundreds of star particles: the limit lies with the host, as smaller galaxies are themselves single, compact systems from which no nucleus can stand out (Section~\ref{sec:results_demographics}). This mass is also comparable to that of the most massive star clusters formed in the first starbursts \citep{Nelson.2027b}. At their persistent birth, instead, NSC masses differ by orders of magnitude in hosts of similar mass, and amount to only 0.03--6 per cent of the baryons of their haloes: the mass of a nucleus is not limited by the baryon budget of its halo, but by how much gas cools and collapses in the centre of the galaxy before the first SNe of the starburst. What gathers the gas in the centre for up to a few hundred Myr and then lets it collapse within a few Myr, i.e. what triggers the major starbursts, is a question we leave to future work.

\paragraph*{An upper limit to the stellar surface density?} Local dense stellar systems appear to share a maximum effective surface density of $\sim10^{5}$\MSUNPC, as first noted by \citet{Hopkins.2010} in a compilation of observed systems (see also \citealt{Norris.2014, Grudic.2019}). This envelope is empirical and approximate: the most massive local NSCs reach $\sim10^{6}$\MSUNPC, even with spectroscopic masses, which led \citet{Neumayer.2020} to suggest that it may need to be revised upward. Its interpretations are theoretical, based on analytic arguments and on simulations of isolated clouds. It has been attributed to radiation pressure reaching an Eddington-like limit during the formation of the system \citep{Hopkins.2010}, possibly on dust and hence weaker at low metallicity \citep{Crocker.2018}, or to the failure of feedback to moderate star formation above a critical surface density, so that the gas is turned into stars before the system can contract further \citep{Grudic.2019}. About one fifth of the secure VESTRAL NSCs exceed it (Fig.~\ref{fig:jwst}), all of them massive, as do some of the lensed clusters observed by JWST \citep{Adamo.2024, Messa.2026}. VESTRAL does not model radiation pressure, and the outcome invoked by \citet{Grudic.2019} is built into its star-formation recipe: its massive NSCs exceed the envelope because they are denser than the gas from which they formed (see above). Moreover, the local systems that define the envelope have expanded through billions of years of dynamical evolution, whereas VESTRAL NSCs and the lensed clusters are seen within a few hundred Myr of their formation. The local envelope is hence not a physical ceiling for (dynamically-)young systems: surface densities inferred for compact sources at high redshift should not be questioned on the sole ground that they exceed it.

\begin{figure}
\centering
\includegraphics[width=\columnwidth]{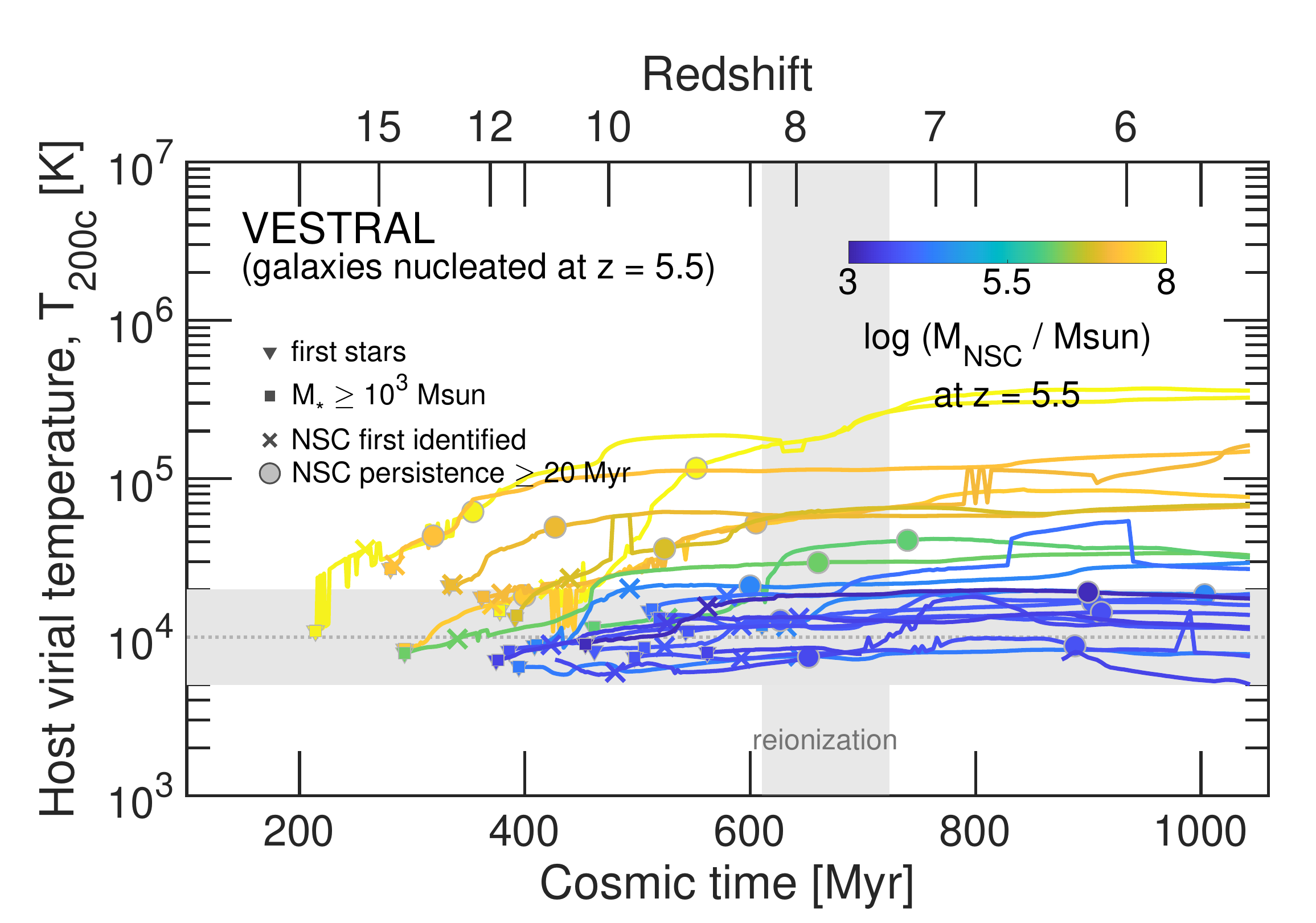}
\caption{\textbf{The NSCs of both groups appear in haloes around the atomic-cooling limit, but only the hosts of the massive NSCs keep growing: those of the low-mass NSCs remain at the temperature of the gas they accrete after reionization.} We show the virial temperature of the host halo, $T_{\rm 200c}$ (with $\mu = 1.22$; Table~\ref{tab:quantities}), vs. cosmic time (bottom axis; redshift on top) along the main progenitor branches of the 22 galaxies nucleated at $z = 5.5$, colour-coded by the stellar mass of their NSC at $z = 5.5$. Symbols are as in the previous figures. The dotted line marks $T_{\rm 200c} = 10^4$\,K, i.e. the atomic-cooling limit; the grey horizontal band marks the temperatures of most of the gas accreted by VESTRAL haloes after the rise of the ultraviolet background, $0.8-2\times10^4$\,K \citep{Smith.2027}; the grey vertical region marks the reionization of hydrogen in the ultraviolet background of the model, at $z \simeq 8.3-7.3$ \citep{Faucher-Giguère.2020}. Where a galaxy is a satellite, $T_{\rm 200c}$ is that of its host halo; short-lived jumps in \Tvir reflect changes in the identification of the host group between neighbouring snapshots, either in the merger trees or in \textsc{subfind}, not changes in the halo. According to VESTRAL, the first identifications of the NSCs (crosses) occur at $T_{\rm 200c} =1-3\times10^4$\,K, irrespective of $z=5.5$ mass; afterwards, the haloes of the massive NSCs grow to $T_{\rm 200c} \sim 10^5$\,K by $z = 5.5$, whereas those of the low-mass NSCs remain at $1-2\times10^4$\,K, where they cannot accrete the gas photoheated by the ultraviolet background. }
\label{fig:tvir}
\end{figure}

\paragraph*{Why do only some nuclei keep growing?} The split of VESTRAL NSCs into a low-mass and a massive group is robust against how we measure it (Section~\ref{sec:results_demographics} and Appendices~\ref{app:definitions} and \ref{app:resolution}). It is not a feature of the galaxy sample, whose stellar and halo masses are continuously distributed across it (Section~\ref{sec:results_demographics}). Nor is it an artefact of the eight redshifts of our stacks: across all the snapshots at $z=5.5$--20, the dex of $10^{5-6}$\MSUN contains $5-10$ times fewer NSCs than each of its neighbours. Tentatively, the two groups do not reflect two formation channels: in both, the nucleus appears in a major starburst, with a similar mass, in hosts of similar stellar mass and virial temperature (Section~\ref{sec:results_formation} and Fig.~\ref{fig:tvir}). They rather part ways afterwards, depending on whether the host keeps growing: by $z=5.5$, the haloes of the massive NSCs reach virial temperatures of $\sim{10^5}$\,K, whereas those of the low-mass NSCs remain at $1-2\times10^4$\,K (Fig.~\ref{fig:tvir}). The gas flows of VESTRAL haloes suggest why the latter stop growing after $z\sim8$ \citep{Smith.2027}: the SNe of their last major starburst expel most of their gas and, once the ultraviolet background rises, at $z\sim7$--8 in our model \citep{Faucher-Giguère.2020}, the gas they accrete is photoheated to about their virial temperature and can no longer collapse into their centres \citep[see also][]{Gnedin.2000, Okamoto.2008, Noh.2014}. 
On its own, this does not quench most VESTRAL galaxies, which still hold a reservoir of gas; but a galaxy whose reservoir has just been blown out by a starburst cannot rebuild it. The target galaxy of h844537 is the clearest example: it forms all its stars in a single starburst at $z\sim8$, after which it never forms stars again \citep{Smith.2027}. The hosts of the low-mass NSCs appear to share this fate, as their last major starburst also occurs at $z\sim8$ (Fig.~\ref{fig:mstars_vs_time}); and as nuclei grow only in the starbursts of their hosts, their nuclei remain relics of that last starburst. In VESTRAL, the ultraviolet background is spatially uniform and acts only below $z\simeq8$, i.e. it describes the mean environment: in a patchy reionization, galaxies closer to (farther from) massive sources would experience the same physics earlier (later), so that the stall of their growth would set in over a range of redshifts rather than at a single one. 

Feedback and reionization, however, do not appear to create the two groups of VESTRAL NSCs, which are already in place at $z\gtrsim8.5$ (and in fact as early as at $z\gtrsim 12-15$), but only to preserve them. We speculate that the gap between them may reflect that NSCs grow in a few discrete starbursts, the largest of which raise their mass by an order of magnitude or more (Figs.~\ref{fig:profiles_histories} and \ref{fig:nsc_ages}), rather than gradually.

\begin{figure}
\centering
\includegraphics[width=0.45\textwidth]{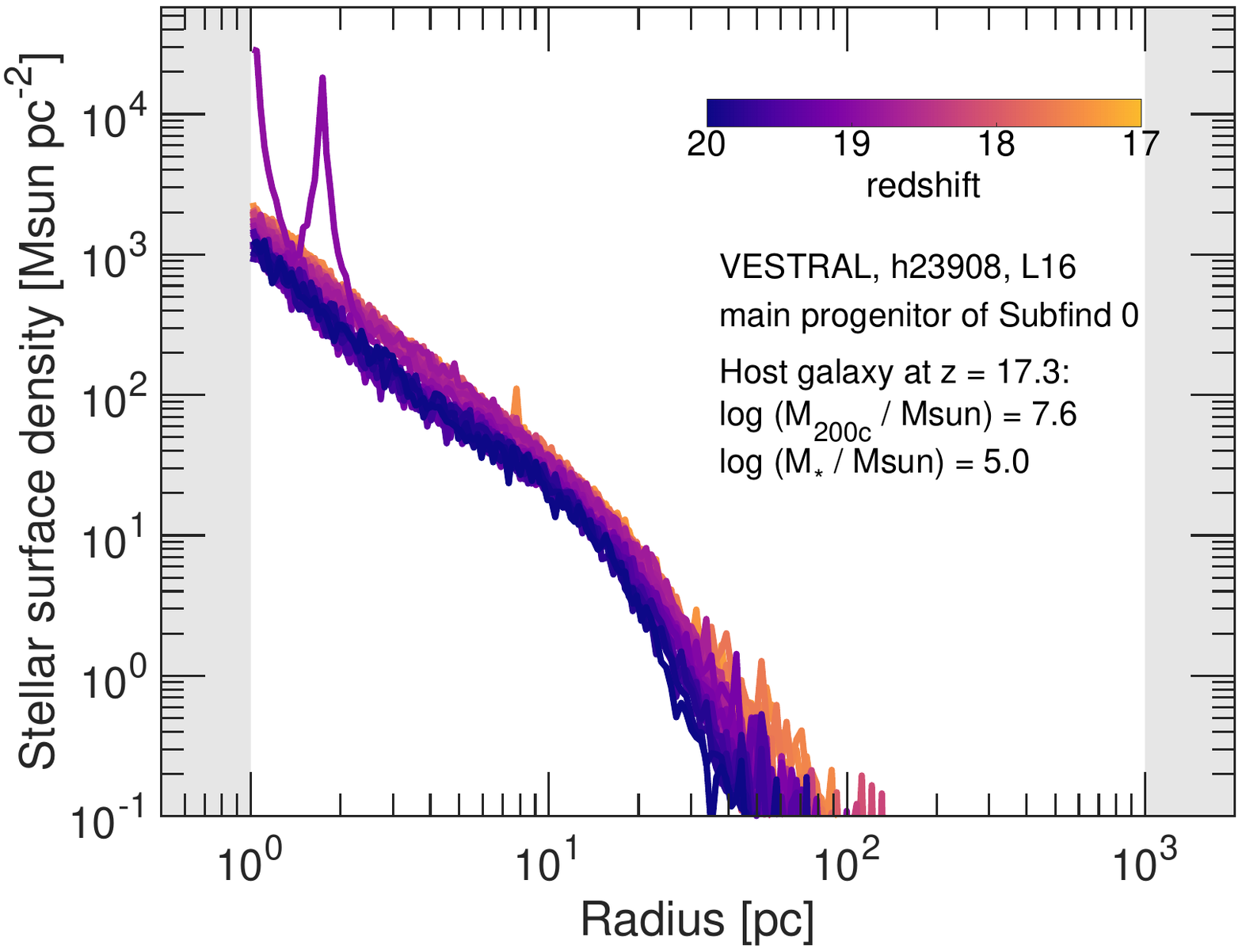}
\includegraphics[width=0.45\textwidth]{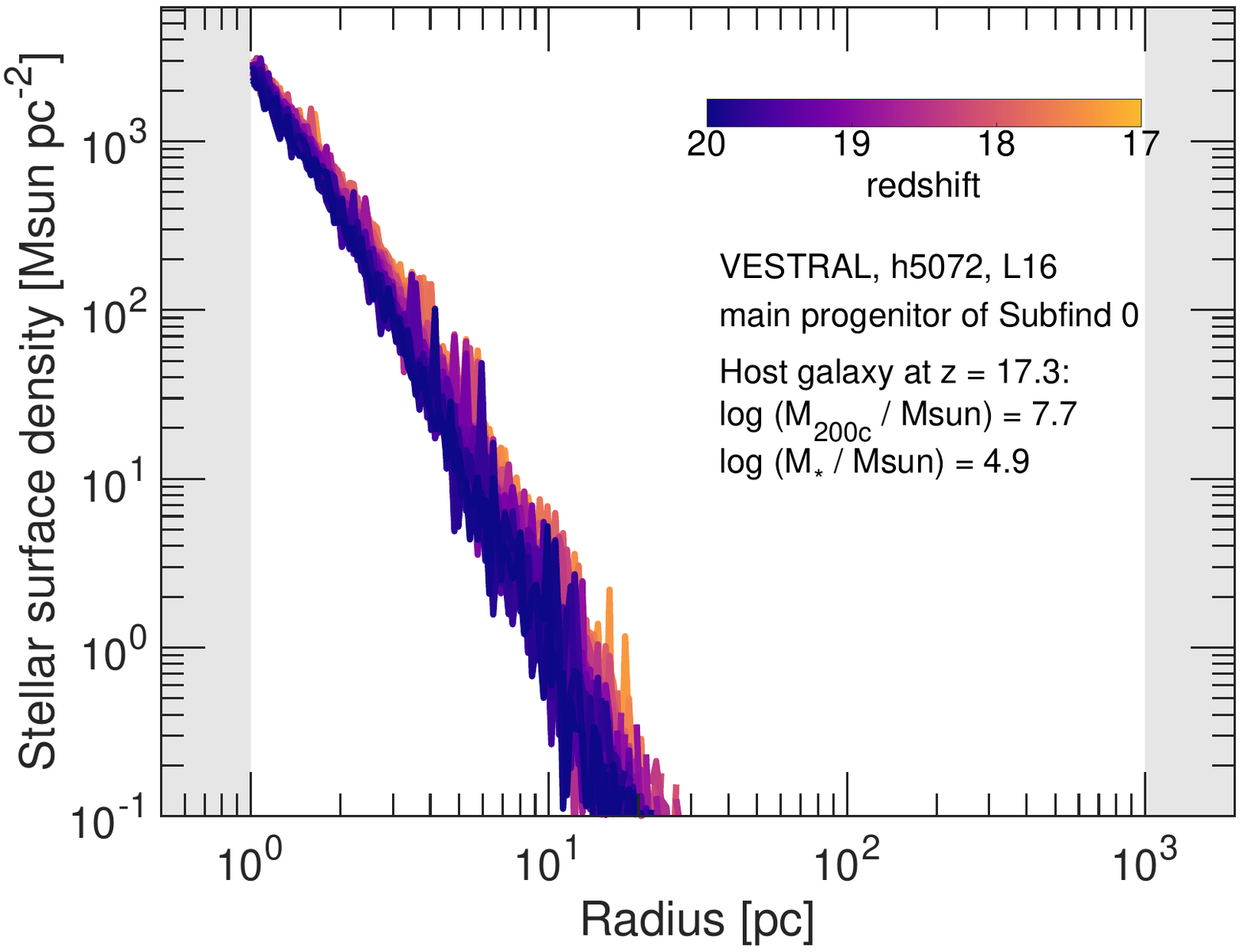}
\caption{\textbf{At the highest resolution, the most massive VESTRAL galaxies are compact stellar systems already at $z\simeq20$--17, and some of them already have a complex structure.} We plot projected stellar mass surface density profiles along the main progenitor branch of the central galaxy at $z\simeq17$ of the h23908 (top) and h5072 (bottom) runs at L16, at all snapshots from $z=20$, our first snapshot, colour-coded by redshift. 
Grey shading marks the radii below 1\PC, excluded from the profiles and the fits throughout this paper. In h23908 (top), a dense centre, an extended stellar envelope and transient clumps near the centre are already in place. In h5072 (bottom), the stars follow a single, steep profile: the galaxy is, so to speak, all nucleus. At these early epochs, the classification of such galaxies as nucleated may depend on small features of their profiles, and so we do not attempt a census.}
\label{fig:earliest}
\end{figure}

\paragraph*{The earliest nuclei and the earliest phases of galaxy formation.} Along the main progenitor branches of the $z=5.5$ galaxies, the earliest NSC is first identified at $z=15.5$, about 260\MYR after the Big Bang, in the progenitor of the target galaxy of h5072, at L14 (Section~\ref{sec:results_when}). At our highest resolution (L16), nuclei appear even earlier. 

At L16, the most massive galaxies of the zoom-in regions are compact stellar systems already at $z\simeq20$, i.e. less than 200\MYR after the Big Bang, and remain so for tens of Myr (Fig.~\ref{fig:earliest}). The main galaxy of the h23908 region (top) has already a complex structure: a dense centre, an extended stellar envelope around it, and dense clumps that form near the centre and dissolve within a few Myr. Based on our tests, it appears that at higher resolution the gas collapses to higher densities before forming stars. This is partly by design: at fixed temperature, the Jeans-mass criterion for star formation corresponds to a higher threshold density at higher resolution, while the immediate conversion of gas above $10^6$\,cm$^{-3}$ (Section~\ref{sec:methods_sims}) adds an absolute density on top of this trend. As a result, the first starbursts are more concentrated and the first nuclei appear earlier, but at the same host stellar masses of $10^{4-5}$\MSUN (Section~\ref{sec:results_formation}). In the target galaxy of h5072, on the other hand, the stars follow a single, steep, centrally concentrated profile: the galaxy is, so to speak, all nucleus (bottom).  In VESTRAL, the earliest stages of galaxy formation resemble more frequently the case of h5072: galaxies are not extended stellar bodies with a nucleus at their centre, but compact central systems around which a host grows only later: the nucleus comes first, as found for the dwarf galaxies of the LYRA simulations \citep{Sureda.2026} and as suggested by recent observations \citep{Baker.2025}; the gaseous disks of VESTRAL galaxies, too, seem to appear only around a large central concentration of stellar mass \citep{Anirudh.2027}. This is what JWST should see at these epochs, as we discuss next.

\paragraph*{Compact sources at high redshift.} VESTRAL makes three predictions for JWST observations of the first billion years. First, VESTRAL NSCs overlap in mass, size and surface density with the star clusters observed in lensed fields at $z \sim 6-10$ (Section~\ref{sec:results_props_struct}), with two caveats: the observed systems may be somewhat younger, even though their light-weighted ages are naturally biased towards the youngest stars, and most of them are not known to sit at the centres of their hosts. Some of them may hence be nuclei, or proto-nuclei, caught shortly after a major starburst of their hosts. Second, without lensing, i.e. at a resolution of a few hundred parsecs at these redshifts, VESTRAL NSCs would be unresolved: a nucleated VESTRAL galaxy would appear as a compact source with a point-like component that contains, for the massive NSCs, about half of its stars. The compactness of many galaxies observed at $z \gtrsim 7$ \citep[e.g.][]{Baggen.2023} may hence, at least in part, reflect such nuclei, and the dense stellar core observed at the centre of an extended disc at $z = 7.43$ \citep{Baker.2025} may be a more massive analogue of the VESTRAL nuclei. Third, at the earliest epochs, most VESTRAL galaxies are single, compact stellar systems, i.e. nuclei in all but name (see above). With $10^{3-5}$\MSUN in stars at $z \gtrsim 15$, they lie well below the detection limits of JWST in blank fields, beyond the current spectroscopic frontier at $z \simeq 14.4$ \citep{Naidu.2026}, and would be within reach only during a starburst and under extreme magnification. If our picture holds, the first galaxies to be confirmed at $z \gtrsim 15$ may be compact and dominated by a central, unresolved stellar component, akin to the population of very compact, strong-line emitters already found at $z > 10$, rather than to the more extended, luminous systems also observed at $z \simeq 14$ \citep[e.g.][]{Donnan.2026}.

\subsection{Dense nuclei as laboratories}
\label{sec:disc_labs}

Nuclei that are dense, remnant rich and in place within the first billion years open a number of opportunities, which VESTRAL is well placed to pursue or enable.

\paragraph*{Chemical signatures.} JWST spectroscopy has revealed high-redshift galaxies with N/O abundance ratios well above those of local galaxies at the same O/H, starting with GN-z11 \citep{Cameron.2023, Isobe.2023, Senchyna.2024}. The nitrogen-rich ones appear to be compact, and their N/O ratios are comparable to those of the second-population stars of globular clusters, which has suggested that they host forming, dense star clusters \citep{Charbonnel.2023, Senchyna.2024}. As the massive VESTRAL NSCs form several stellar generations in successive starbursts (Section~\ref{sec:results_evolution}), their later generations could form from gas enriched by the earlier ones. Unlike in most globular clusters, these generations also differ in their iron abundances (Section~\ref{sec:results_props_pops}), as in M54 and $\omega$~Cen: VESTRAL, which follows the enrichment of individual elements star by star, can tell whether they also carry the light-element signatures seen in these systems and in the nitrogen-rich galaxies at high redshift. The N/O ratios of VESTRAL NSCs can be measured directly, but their comparison with the nebular, emission-weighted ratios observed by JWST depends on the stellar models adopted for nitrogen production, e.g. non-rotating massive stars and no stars above 150\MSUN, and deserves a dedicated study (Wang et al., in prep.).

\paragraph*{Stellar remnants.} Because VESTRAL samples and follows individual massive stars to the end of their lives, it also follows their remnants, according to the end-of-life fates tabulated from the PARSEC v2 tracks (Section~\ref{sec:methods_sims}; \citealt{Nguyen.2022, Costa.2025}). Given the \citet{Kroupa.2001} IMF, an NSC of $10^5$\MSUN at $z=5.5$ hosts a few hundred stellar-mass black holes, i.e. a few per $10^3$\MSUN of stars, and the most massive NSCs ($10^{7-8}$\MSUN) can host up to a few times $10^5$. These are born from the massive stars of their starbursts and retained in the nuclei, as no natal kicks are imparted in the model: dense, black-hole-rich nuclei are thus in place within the first billion years. The masses of these black holes, however, depend on the adopted stellar evolution and remnant models \citep[see ][ fig. 7]{Nelson.2027b}.

\paragraph*{Black holes and the next generation of simulations.} Such nuclei may contribute to the growth of the first massive black holes, which VESTRAL seeds and follows in its haloes \citep{Nelson.2027a, Kurinchi-Vendhan.2027}, as NSCs may funnel gas towards them \citep{Partmann.2025, Shin.2025, Shin.2026, Shi.2026}: a channel that does not require collisional stellar dynamics, and that VESTRAL can already follow. Dense nuclei are also natural sites for the formation of intermediate-mass black holes, through runaway collisions of massive stars or the mergers of stellar-mass black holes \citep[e.g.][]{PortegiesZwart.2004, Gieles.2018, Rantala.2024, Shi.2026b}, for gravitational-wave sources and for tidal disruption events. Following these processes requires collisional stellar dynamics, which VESTRAL, with its softened gravity, does not capture. VESTRAL NSCs, with their stars, remnants, gas and cosmological environment, are however ideal initial conditions for simulations with more accurate gravity solvers, from regularised integration around massive stars and black holes within hydrodynamical galaxy simulations \citep[e.g.][]{Partmann.2026} to direct $N$-body codes \citep[e.g.][]{Rantala.2024}. The nuclei that VESTRAL forms in the first billion years could then be followed through the relaxation, mass segregation and collisions that VESTRAL cannot capture, in their cosmological context \citep[see also][]{vanDonkelaar.2026, Prole.2026}.

\paragraph*{Flattened, rotating nuclei.} Throughout this paper, we have identified and measured NSCs in a single projection, along the $z$ axis of the simulation box (Section~\ref{sec:methods_nucleated}). Repeating the whole analysis along the other two axes of the box, for all the galaxies of our stacks, changes the classification of some individual galaxies, but not our results. The nucleated fractions agree among the three projections within a few percentage points (40-45 per cent of the galaxies of our stacks are nucleated) and, of our NSCs, 89 per cent are identified in at least two projections and 63 per cent in all three, including 42 NSCs of the 45 massive ones; the others are mostly low-mass NSCs, whose classification is marginal also in a single projection (Appendix~\ref{app:robustness}). 

For the NSCs identified in all three projections, the masses and 3D half-mass radii agree to within 0.02\,dex (median), whereas the projected sizes differ more. This is due to the fact that most VESTRAL NSCs are not spherical. Within the typical VESTRAL \rNSC, stars are distributed with 3D minor-to-major axis ratios of $c/a\simeq0.55$ and rotate, with $V_{\rm rot}/\sigma\simeq0.7$, the massive NSCs somewhat more so than the low-mass ones; in projection, the median  ellipticities are of about 0.25. VESTRAL NSCs are hence flattened, rotating systems, like the NSCs of late-type galaxies and that of the Milky Way \citep{Neumayer.2020}. Interestingly, a few of the most massive ones are flattened and rotation-supported enough to resemble nuclear stellar disks: the NSC of the target galaxy of h73172, for example, has $c/a\simeq0.24$ and $V_{\rm rot}/\sigma\simeq1.1$ at $z=6.5$, and that of h15581 has remained similarly flat ($c/a\simeq0.3$--0.4) and rotating since $z\simeq10$. Whether some VESTRAL nuclei are, or become, genuine nuclear stellar disks, whether these form from the transient gaseous disks of their hosts \citep{Anirudh.2027}, and how they evolve, we leave to a dedicated study.

%%%%%%%%%%%%%%%%%%%%%%%%%%%%%%%%%%%%%%%%%%%%%%%%%%%%%%%%%%%%%%%%%%%%%%%%%%%%%

\section{Summary and conclusions}
\label{sec:summary}

In this paper we have studied the nuclear star clusters of galaxies in the first billion years with VESTRAL, a suite of cosmological zoom-in simulations with a multiphase ISM, individual stars and sub-parsec resolution. We have identified NSCs as compact central components in the stellar surface density profiles of all the central galaxies with $10^{4-8.7}$\MSUN in stars at eight redshifts between $z = 15$ and 5.5, and followed the main progenitors of the 40 galaxies at $z = 5.5$ back to their first stars, every few Myr. Our main findings are as follows.

(i) \textit{Existence.} NSCs emerge in VESTRAL galaxies without being seeded or imposed, as compact central components of their stellar surface density profiles, from at least $z\sim15$ to the end of the simulations at $z=5.5$ (Figs.~\ref{fig:overview} and \ref{fig:profiles}). Their emergence is made possible by the sub-parsec resolution of VESTRAL, and our main results are robust across a factor of about 50 in stellar gravitational softening (Section~\ref{sec:disc_robustness} and Appendix~\ref{app:resolution}).

(ii) \textit{Demographics.} About half of the galaxies with $M_{\rm stars} \geq 10^4$\MSUN are nucleated at $z = 5.5$, with the nucleated fraction rising steeply with galaxy stellar mass, from essentially zero below $10^4$\MSUN to nearly unity above $10^7$\MSUN in stars, at all redshifts, and in all three projections that we have tested (Fig.~\ref{fig:demographics}). According to VESTRAL, NSCs at high redshift hence inhabit galaxies far less massive than those that host NSCs today, and contain a larger fraction of their stars: from a few to tens of per cent in the smallest hosts, and 30 to 60 per cent in the hosts of the massive NSCs. Few NSCs have masses of $10^{5-6}$\MSUN (6 of 158 in our stacks), so that low-mass ($\lesssim 10^5$\MSUN) and massive ($\gtrsim 10^6$\MSUN) NSCs appear as two groups.

(iii) \textit{Structure.} VESTRAL NSCs have half-mass sizes of about 1--3\PC, and the massive ones surface densities of $10^{5-6}$\MSUNPC: they are denser than local NSCs of the same mass and comparable to the star clusters observed by JWST at $z\sim6$--10 (Figs.~\ref{fig:jwst} and \ref{fig:jwst_radius}). About one fifth of the secure NSCs exceed the maximum surface density proposed for local stellar systems, as do the densest local NSCs, suggesting that this is an empirical envelope rather than a physical ceiling, at least for dynamically young systems (Section~\ref{sec:disc_physics}).

(iv) \textit{Stellar populations.} Low-mass NSCs are single, iron-poor starbursts, typically older and more metal poor than the rest of their hosts; massive NSCs contain several, enriched stellar generations, with [Fe/H] spreads akin to those of M54, $\omega$~Cen and the Milky Way NSC (Fig.~\ref{fig:pops}).

(v) \textit{Birth.} NSCs appear in step with the assembly of their hosts: the more massive a galaxy at $z=5.5$, the earlier its first stars and its NSC. In all galaxies with stellar mass $\gtrsim10^5$\MSUN, NSCs are first identified within tens to about a hundred Myr of the first stars of their hosts (Fig.~\ref{fig:birthtimes}).

(vi) \textit{A characteristic host mass, not a characteristic epoch.} At any redshift between $z \simeq 15.5$ and 7.5, NSCs are first identified when their hosts reach $10^{4-5}$\MSUN in stars, in haloes of $10^{7-8}$\MSUN with virial temperatures of $1-3\times10^4$\,K, i.e. around or above the atomic-cooling limit. The nuclei then have masses of about $10^4$\MSUN, a fifth of their hosts' stars. This is a minimum rather than a threshold, and it lies with the host, not with the nucleus: smaller galaxies are themselves single, compact systems, and a nucleus becomes distinguishable only once an extended host has grown around it (Sections~\ref{sec:results_formation} and \ref{sec:disc_physics} and Fig.~\ref{fig:birthtimes}).

(vii) \textit{Formation.} NSCs appear in the major starbursts of their hosts, galaxy-wide events in which the stellar mass of a galaxy grows by up to two orders of magnitude within a few tens of Myr and a dense nucleus emerges within a few Myr (Figs.~\ref{fig:profiles_histories} and \ref{fig:mstars_vs_time}): the first major starburst for the earliest NSCs, later ones for others (Section~\ref{sec:results_formation}). In these starbursts, the central gas appears to turn into stars faster than the first SNe can stop it, as in the feedback-free starbursts proposed for galaxies at cosmic dawn (Section~\ref{sec:disc_physics}).

(viii) \textit{Two groups, one channel?} Tentatively, the low-mass and massive NSCs differ not in how they form, but in how they grow: the hosts of the massive NSCs keep growing through further starbursts and mergers, which rebuild their nuclei, whereas those of the low-mass NSCs stop growing after $z \sim 8$, in haloes of $1-2\times10^4$\,K, possibly frozen by SN feedback and reionization. These appear to preserve the two groups rather than create them, as they are already in place at $z \gtrsim 8.5$ (Fig.~\ref{fig:tvir} and Sections~\ref{sec:results_evolution} and \ref{sec:disc_physics}).

(ix) \textit{Persistence.} Once formed, VESTRAL NSCs can be long lived: they persist for hundreds of Myr amid recurring starbursts (Fig.~\ref{fig:nsc_ages}), although VESTRAL does not follow their collisional dynamics, and, by $z = 5.5$, they host many stellar-mass black holes, retained in the absence of natal kicks (Sections~\ref{sec:results_evolution} and \ref{sec:disc_labs}).\\

These predictions connect directly to JWST. VESTRAL NSCs overlap in mass, size and surface density with the star clusters observed in lensed fields at $z\sim6$--10, with two caveats: the observed systems might be somewhat younger, and most of them are not known to sit at the centres of their hosts. Without lensing, i.e. at a resolution of a few hundred pc at these redshifts, VESTRAL NSCs would be unresolved: a nucleated VESTRAL galaxy would appear as a compact source, with a point-like component that contains, for the massive NSCs, about half of its stars. The compactness of many galaxies observed at $z\gtrsim7$ may hence, at least in part, reflect such nuclei. And the surface densities inferred for compact sources at these epochs should not be questioned on the sole ground that they exceed the maximum observed for local stellar systems: VESTRAL NSCs, seen within a few hundred Myr of their formation, do too in some instances. Observations are now beginning to separate the central components of galaxies at $z>6$, revealing dense, unresolved ($<100$ pc) stellar cores in systems of a few \(10^8\,M_\odot\) \citep{Baker.2025}. VESTRAL galaxies probe the lower-mass precursors to this regime, suggesting that inside-out galaxy growth may be seeded by a compact stellar nucleus.

VESTRAL NSCs are not only dense, but also flattened and rotating, like the NSCs of nearby late-type galaxies and that of the Milky Way, whose rotation is often taken as a signature of formation from gas with net angular momentum \citep{Neumayer.2020}. In VESTRAL, where NSCs form in the starbursts of their hosts, nuclei appear to acquire their rotation at, or soon after, their formation. A few of the most massive ones are flattened enough to resemble nuclear stellar disks (Section~\ref{sec:disc_labs}): whether these are the early analogues of the nuclear stellar disks of nearby galaxies, and whether they form from the transient gaseous disks of their hosts \citep{Anirudh.2027}, is one of the most promising directions for future work.

Much remains to be done. How much of the mass of VESTRAL NSCs is formed in situ, and how much brought in by mergers and by the inspiral of star clusters (which also naturally emerge in VESTRAL, as per \citet{Nelson.2027b}), requires tracing each NSC star back to its birth place, and we postpone it to future work. The connections of VESTRAL NSCs with the clustering of supernovae \citep{Saha.2027}, with the outflows that these drive \citep{Smith.2027} and with the growth of the massive black holes that VESTRAL seeds in its haloes \citep{Kurinchi-Vendhan.2027} are also left to future work. 
And the long-term fate of VESTRAL nuclei, their relaxation, collisions and black holes, calls for follow-up simulations with collisional stellar dynamics, for which VESTRAL provides cosmological initial conditions (Section~\ref{sec:disc_labs}).

Ending with a speculation... In VESTRAL, galaxies begin their lives as compact stellar systems, nuclei in all but name, around which an extended host may then grow: by $z=5.5$, all galaxies above $\sim10^5$\MSUN in stars have hosted a nucleus, and so have many of only $10^{4-5}$\MSUN in stars, at all redshifts we probe. In the local Universe, instead, nuclei are rare in galaxies of such low masses. The conditions of the first billion years, i.e. small, dense, gas-rich galaxies, assembling quickly through inflows and mergers, in which metal-poor gas collapses to densities at which it turns into stars faster than feedback can stop it, make nuclei the norm rather than the exception in the first billion years, at least according to VESTRAL. If this picture holds, the nuclei of present-day galaxies, and some of their globular clusters, may be survivors of the earliest stages of galaxy assembly, and the dense clusters that JWST now finds in lensed galaxies at $z \sim 6$--10 may be the first glimpses of them.

\section*{Acknowledgements}

AP and RA acknowledge funding by the European Union (ERC, COSMIC-KEY, 101087822, PI: Pillepich) and DN  from the Deutsche Forschungsgemeinschaft (DFG) through an Emmy Noether Research Group (grant number NE 2441/1-1). This work is supported by the Deutsche Forschungsgemeinschaft (DFG, German Research Foundation) under Germany's Excellence Strategy EXC 2181/1 - 390900948 (the Heidelberg STRUCTURES Excellence Cluster). AP is grateful to Nadine Neumayer and her group, whose work on nuclear star clusters has inspired this paper.

The simulations presented here, and all the development and test simulations that led to this project, were run on several machines. The authors gratefully acknowledge the computing time awarded under the CosmoGASSISM project (Project ID p0024779, co-PIs: Nelson and Smith) on the HoreKa supercomputer, and made available to them on its successor HoreKa 2, at the National High-Performance Computing Center NHR@KIT. HoreKa is funded by the Ministry of Science, Research and the Arts Baden-W\"urttemberg and by the Federal Ministry of Education and Research, and HoreKa 2 by the Federal Ministry of Research, Technology and Space, both jointly with the state governments participating in the National High-Performance Computing (NHR) joint funding program. Further simulations were run on the Vera cluster of the Max Planck Institute for Astronomy (MPIA) and on the Raven and Viper clusters, all operated by the Max Planck Computational Data Facility (MPCDF). The authors also acknowledge support by the High Performance and Cloud Computing Group at the Zentrum f\"ur Datenverarbeitung of the University of T\"ubingen, by the state of Baden-W\"urttemberg through bwHPC, and by the German Research Foundation (DFG) through Project number 455787709 (bwForCluster BinAC 2).

%%%%%%%%%%%%%%%%%%%%%%%%%%%%%%%%%%%%%%%%%%%%%%%%%%
\section*{Data Availability}

The data underlying this article will be shared on request to the corresponding author. The VESTRAL simulations will be made publicly available in the future, following the model of the IllustrisTNG public data release \citep{Nelson.2019}.

%%%%%%%%%%%%%%%%%%%% REFERENCES %%%%%%%%%%%%%%%%%%

\bibliographystyle{mnras}
\bibliography{vestral}

@ARTICLE{Nelson.2027b,
   author = {{Nelson}, D. and {Pillepich}, A. and {Smith}, M.~C. and {Klessen}, R. and {Glover}, S.~C.~O.},
    title = "{The formation of dense stellar clusters in the VESTRAL star-by-star cosmological simulations of early Universe galaxies}",
  journal = {The Open Journal of Astrophysics},
     year = 2026,
     note = {submitted}
}

@ARTICLE{Shi.2026b,
       author = {{Shi}, Yanlong and {Hu}, Qingru and {Xu}, Zhenghao and {Lin}, Douglas N.~C. and {Murray}, Norman},
        title = "{Formation of black hole stars via star--black hole collisions}",
      journal = {arXiv e-prints},
         year = 2026,
        month = aug,
          eid = {arXiv:2608.27596},
        pages = {arXiv:2608.27596},
          doi = {10.48550/arXiv.2608.27596},
archivePrefix = {arXiv},
       eprint = {2608.27596},
 primaryClass = {astro-ph.HE},
       adsurl = {https://harvard.edu}
}

@ARTICLE{Kapahtia.2027,
       author = {{Kapahtia}, Akanksha and {Nelson}, Dylan and {Pillepich}, Annalisa and {Smith}, Matthew C. and {Anirudh}, Ravishankar and {Saha}, Bipradeep and {Rohr}, Eric and {Klessen}, Ralf S.},
        title = "{Large-scale metal enrichment by reionization-era dwarf galaxies in the VESTRAL simulation}",
      journal = {arXiv e-prints},
         year = 2026,
        month = dec,
          eid = {arXiv:2612.17543},
        pages = {arXiv:2612.17543},
archivePrefix = {arXiv},
       eprint = {2612.17543},
 primaryClass = {astro-ph.GA},
       adsurl = {https://scixplorer.org/abs/2026arXiv261217543K}
}

@ARTICLE{Noh.2014,
       author = {{Noh}, Yookyung and {McQuinn}, Matthew},
        title = "{A physical understanding of how reionization suppresses accretion onto dwarf halos}",
      journal = {MNRAS},
         year = 2014,
        month = oct,
       volume = {444},
       number = {1},
        pages = {503-514},
          doi = {10.1093/mnras/stu1412},
archivePrefix = {arXiv},
       eprint = {1401.0737},
 primaryClass = {astro-ph.CO},
       adsurl = {https://harvard.edu}
}

@ARTICLE{Menon.2026,
       author = {{Menon}, Shyam H. and {Smith}, Aaron},
        title = "{Ly{\ensuremath{\alpha}} Radiation Pressure in Dense Star Clusters: Implications for Star Formation and Winds at Cosmic Dawn}",
      journal = {ApJ},
         year = 2026,
        month = nov,
       volume = {1011},
       number = {2},
          eid = {201},
        pages = {201},
          doi = {10.3847/1538-4357/aeaed6},
archivePrefix = {arXiv},
       eprint = {2605.13982},
 primaryClass = {astro-ph.GA},
       adsurl = {https://scixplorer.org/abs/2026ApJ..1011..201M}
}

@article{Nelson.2019, 
year = {2019}, 
title = {{The IllustrisTNG simulations: public data release}}, 
author = {Nelson, D. and Springel, V. and Pillepich, A. and Rodriguez-Gomez, V. and Torrey, P. and Genel, S. and Vogelsberger, M. and Pakmor, R. and Marinacci, F. and Weinberger, R. and Kelley, L. and Lovell, M. and Diemer, B. and Hernquist, L.}, 
journal = {Computational Astrophysics and Cosmology}, 
doi = {10.1186/s40668-019-0028-x}, 
eprint = {1812.05609}, 
pages = {2}, 
number = {1}, 
volume = {6}, 
language = {English}
}

@article{Calura.2025, 
year = {2025}, 
title = {{SIEGE III: The formation of dense stellar clusters in sub-parsec resolution cosmological simulations with individual star feedback}}, 
author = {Calura, F. and Pascale, R. and Agertz, O. and Andersson, E. and Lacchin, E. and Lupi, A. and Meneghetti, M. and Nipoti, C. and Ragagnin, A. and Rosdahl, J. and Vanzella, E. and Vesperini, E. and Zanella, A.}, 
journal = {Astronomy \& Astrophysics}, 
issn = {0004-6361}, 
doi = {10.1051/0004-6361/202452876}, 
eprint = {2411.02502}, 
pages = {A207}, 
volume = {698}
}

@ARTICLE{Luo.2026,
       author = {{Luo}, Jianyuan and {Jiang}, Fangzhou and {Liang}, Jinning and {Kalita}, Boris S. and {Zhao}, Pinsong and {Shangguan}, Jinyi and {Jin}, Bingcheng and {Gao}, Zeyu and {Wang}, Weichen and {Ho}, Luis C. and et al.},
        title = "{Ubiquitous nuclear disks and bars embedded in massive galaxies in the cosmic morning}",
      journal = {arXiv},
         year = 2026,
        month = sep,
          eid = {arXiv:2609.27460},
        pages = {arXiv:2609.27460},
          doi = {10.48550/arXiv.2609.27460},
archivePrefix = {arXiv},
       eprint = {2609.27460},
 primaryClass = {astro-ph.GA},
       adsurl = {https://scixplorer.org/abs/2026arXiv260927460L}
}

@article{Smith.2026Imladris, 
year = {2026}, 
title = {{Imladris: a detailed and flexible model for galaxy simulations with individual stars}}, 
author = {Smith, Matthew C}, 
journal = {MNRAS}, 
issn = {0035-8711}, 
doi = {10.1093/mnras/stag959}, 
eprint = {2604.00100}, 
pages = {stag959}, 
number = {3}, 
volume = {549}
}

@article{Kwak.2026b, 
year = {2026}, 
title = {{SMUGGLE-Ring: Evolutionary link between nuclear star cluster and nuclear disk}}, 
author = {Kwak, SungWon and Schultheis, Mathias and Minchev, Ivan and Chiappini, Cristina and Kim, Woong-Tae and Baek, Seungwon and Marinacci, Federico and Vogelsberger, Mark and Sales, Laura V. and Li, Hui and al., et}, 
journal = {A\&A}, 
doi = {10.1051/0004-6361/202661268}, 
eprint = {2606.05157}, 
pages = {L25}, 
volume = {712}
}

@article{Khan.2026, 
year = {2026}, 
title = {{Formation of a Nuclear Star Cluster through the Inspiral of Globular Clusters: A Case Study of the Dwarf Elliptical Galaxy UGC 7346}}, 
author = {Khan, Ismael and Khan, Fazeel Mahmood and Macciò, Andrea V. and Holley-Bockelmann, Kelly and Berczik, Peter}, 
journal = {ApJ}, 
doi = {10.3847/1538-4357/ae6fb7}, 
eprint = {2605.19428}, 
pages = {9}, 
number = {1}, 
volume = {1005}
}

@article{Spengler.2017, 
year = {2017}, 
title = {{Virgo Redux: The Masses and Stellar Content of Nuclei in Early-type Galaxies from Multiband Photometry and Spectroscopy}}, 
author = {Spengler, Chelsea and C\textasciicircumoté, Patrick and Roediger, Joel and Ferrarese, Laura and Sánchez-Janssen, Rub́en and Toloba, Elisa and Liu, Yiqing and Guhathakurta, Puragra and Cuillandre, Jean-Charles and Gwyn, Stephen and al., et}, 
journal = {ApJ}, 
doi = {10.3847/1538-4357/aa8a78}, 
eprint = {1709.00406}, 
pages = {55}, 
number = {1}, 
volume = {849}
}

@article{Kwak.2026a, 
year = {2026}, 
title = {{The SMUGGLE-Ring project: Bar and bulge effects on nuclear disk and ring formation}}, 
author = {Kwak, SungWon and Marinacci, Federico and Steinmetz, Matthias and Minchev, Ivan and Chiappini, Cristina and Schultheis, Mathias and Kim, Woong-Tae and Vogelsberger, Mark and Sales, Laura V. and Li, Hui and al., et}, 
journal = {A\&A}, 
doi = {10.1051/0004-6361/202659829}, 
eprint = {2603.12379}, 
pages = {A295}, 
volume = {711}
}

@article{Baggen.2024, 
year = {2024}, 
title = {{The Small Sizes and High Implied Densities of ``Little Red Dots'' with Balmer Breaks Could Explain Their Broad Emission Lines without an Active Galactic Nucleus}}, 
author = {Baggen, Josephine F.\textbackslashtextasciitildeW. and Dokkum, Pieter van and Brammer, Gabriel and Graaff, Anna de and Franx, Marijn and Greene, Jenny and Labbé, Ivo and Leja, Joel and Maseda, Michael V. and Nelson, Erica J. and al., et}, 
journal = {ApJL}, 
doi = {10.3847/2041-8213/ad90b8}, 
eprint = {2408.07745}, 
pages = {L13}, 
number = {1}, 
volume = {977}
}

@article{Boecker.2023, 
year = {2023}, 
title = {{The origin of stars in the inner 500 parsecs in TNG50 galaxies}}, 
author = {Boecker, Alina and Neumayer, Nadine and Pillepich, Annalisa and Frankel, Neige and Ramesh, Rahul and Leaman, Ryan and Hernquist, Lars}, 
journal = {MNRAS}, 
doi = {10.1093/mnras/stac3759}, 
eprint = {2301.11942}, 
pages = {5202--5235}, 
number = {4}, 
volume = {519}
}

@article{Saglia.2010, 
year = {2010}, 
title = {{The old and heavy bulge of M 31 . I. Kinematics and stellar populations}}, 
author = {Saglia, R.\textbackslashtextasciitildeP. and Fabricius, M. and Bender, R. and Montalto, M. and Lee, C.-H. and Riffeser, A. and Seitz, S. and Morganti, L. and Gerhard, O. and Hopp, U.}, 
journal = {A\&A}, 
doi = {10.1051/0004-6361/200912805}, 
eprint = {0910.5590}, 
pages = {A61}, 
volume = {509}
}

@article{Asplund.2009, 
year = {2009}, 
title = {{The Chemical Composition of the Sun}}, 
author = {Asplund, Martin and Grevesse, Nicolas and Sauval, A. Jacques and Scott, Pat}, 
journal = {ARA\&A}, 
doi = {10.1146/annurev.astro.46.060407.145222}, 
eprint = {0909.0948}, 
pages = {481--522}, 
number = {1}, 
volume = {47}
}

@article{Kacharov.2018, 
year = {2018}, 
title = {{Stellar populations and star formation histories of the nuclear star clusters in six nearby galaxies}}, 
author = {Kacharov, Nikolay and Neumayer, Nadine and Seth, Anil C. and Cappellari, Michele and McDermid, Richard and Walcher, C. Jakob and Böker, Torsten}, 
journal = {MNRAS}, 
doi = {10.1093/mnras/sty1985}, 
eprint = {1807.08765}, 
pages = {1973--1998}, 
number = {2}, 
volume = {480}
}

@article{Carniani.2024, 
year = {2024}, 
title = {{Spectroscopic confirmation of two luminous galaxies at a redshift of 14}}, 
author = {Carniani, Stefano and Hainline, Kevin and D'Eugenio, Francesco and Eisenstein, Daniel J. and Jakobsen, Peter and Witstok, Joris and Johnson, Benjamin D. and Chevallard, Jacopo and Maiolino, Roberto and Helton, Jakob M. and al., et}, 
journal = {Nature}, 
doi = {10.1038/s41586-024-07860-9}, 
eprint = {2405.18485}, 
pages = {318--322}, 
number = {8029}, 
volume = {633}
}

@article{Baggen.2023, 
year = {2023}, 
title = {{Sizes and Mass Profiles of Candidate Massive Galaxies Discovered by JWST at 7 < z < 9: Evidence for Very Early Formation of the Central 100 pc of Present-day Ellipticals}}, 
author = {Baggen, Josephine F.\textbackslashtextasciitildeW. and Dokkum, Pieter van and Labbé, Ivo and Brammer, Gabriel and Miller, Tim B. and Bezanson, Rachel and Leja, Joel and Wang, Bingjie and Whitaker, Katherine E. and Suess, Katherine A. and al., et}, 
journal = {ApJL}, 
doi = {10.3847/2041-8213/acf5ef}, 
eprint = {2305.17162}, 
pages = {L12}, 
number = {1}, 
volume = {955}
}

@article{Garcia.2025, 
year = {2025}, 
title = {{Seeding Cores: A Pathway for Nuclear Star Clusters from Bound Star Clusters in the First Billion Years}}, 
author = {Garcia, Fred Angelo Batan and Ricotti, Massimo and Sugimura, Kazuyuki}, 
journal = {The Open Journal of Astrophysics}, 
doi = {10.33232/001c.145064}, 
eprint = {2503.08779}, 
pages = {146}, 
volume = {8}
}

@article{Nguyen.2022, 
year = {2022}, 
title = {{PARSEC V2.0: Stellar tracks and isochrones of low- and intermediate-mass stars with rotation}}, 
author = {Nguyen, C.\textbackslashtextasciitildeT. and Costa, G. and Girardi, L. and Volpato, G. and Bressan, A. and Chen, Y. and Marigo, P. and Fu, X. and Goudfrooij, P.}, 
journal = {A\&A}, 
doi = {10.1051/0004-6361/202244166}, 
eprint = {2207.08642}, 
pages = {A126}, 
volume = {665}
}

@article{Brown.2018, 
year = {2018}, 
title = {{Nuclear Star Clusters in Cosmological Simulations}}, 
author = {Brown, Gillen and Gnedin, Oleg Y. and Li, Hui}, 
journal = {ApJ}, 
doi = {10.3847/1538-4357/aad595}, 
eprint = {1804.09819}, 
pages = {94}, 
number = {1}, 
volume = {864}
}

@article{Neumayer.2020, 
year = {2020}, 
title = {{Nuclear star clusters}}, 
author = {Neumayer, Nadine and Seth, Anil and Böker, Torsten}, 
journal = {A\&ARv}, 
doi = {10.1007/s00159-020-00125-0}, 
eprint = {2001.03626}, 
pages = {4}, 
number = {1}, 
volume = {28}
}

@article{Cameron.2023, 
year = {2023}, 
title = {{Nitrogen enhancements 440 Myr after the big bang: supersolar N/O, a tidal disruption event, or a dense stellar cluster in GN-z11?}}, 
author = {Cameron, Alex J. and Katz, Harley and Rey, Martin P. and Saxena, Aayush}, 
journal = {MNRAS}, 
doi = {10.1093/mnras/stad1579}, 
eprint = {2302.10142}, 
pages = {3516--3525}, 
number = {3}, 
volume = {523}
}

@article{Nguyen.2018, 
year = {2018}, 
title = {{Nearby Early-type Galactic Nuclei at High Resolution: Dynamical Black Hole and Nuclear Star Cluster Mass Measurements}}, 
author = {Nguyen, Dieu D. and Seth, Anil C. and Neumayer, Nadine and Kamann, Sebastian and Voggel, Karina T. and Cappellari, Michele and Picotti, Arianna and Nguyen, Phuong M. and Böker, Torsten and Debattista, Victor and al., et}, 
journal = {ApJ}, 
doi = {10.3847/1538-4357/aabe28}, 
eprint = {1711.04314}, 
pages = {118}, 
number = {2}, 
volume = {858}
}

@article{Charbonnel.2023, 
year = {2023}, 
title = {{N-enhancement in GN-z11: First evidence for supermassive stars nucleosynthesis in proto-globular clusters-like conditions at high redshift?}}, 
author = {Charbonnel, C. and Schaerer, D. and Prantzos, N. and Ramírez-Galeano, L. and Fragos, T. and Kuruvanthodi, A. and Marques-Chaves, R. and Gieles, M.}, 
journal = {A\&A}, 
doi = {10.1051/0004-6361/202346410}, 
eprint = {2303.07955}, 
pages = {L7}, 
volume = {673}
}

@article{NoguerasLara.2022, 
year = {2022}, 
title = {{Kinematic data rebuild the nuclear star cluster as the most metal-rich region of the Galaxy}}, 
author = {Nogueras-Lara and F.}, 
journal = {A\&A}, 
doi = {10.1051/0004-6361/202244411}, 
eprint = {2208.13218}, 
pages = {A72}, 
volume = {666}
}

@article{Isobe.2023, 
year = {2023}, 
title = {{JWST Identification of Extremely Low C/N Galaxies with [N/O] \$\textbackslashgtrsim\$ 0.5 at z 6-10 Evidencing the Early CNO-cycle Enrichment and a Connection with Globular Cluster Formation}}, 
author = {Isobe, Yuki and Ouchi, Masami and Tominaga, Nozomu and Watanabe, Kuria and Nakajima, Kimihiko and Umeda, Hiroya and Yajima, Hidenobu and Harikane, Yuichi and Fukushima, Hajime and Xu, Yi and al., et}, 
journal = {ApJ}, 
doi = {10.3847/1538-4357/ad09be}, 
eprint = {2307.00710}, 
pages = {100}, 
number = {2}, 
volume = {959}
}

@article{Bailin.2019, 
year = {2019}, 
title = {{Globular Cluster Intrinsic Iron Abundance Spreads. I. Catalog}}, 
author = {Bailin, Jeremy}, 
journal = {ApJS}, 
doi = {10.3847/1538-4365/ab4812}, 
eprint = {1909.11731}, 
pages = {5}, 
number = {1}, 
volume = {245}
}

@article{PortegiesZwart.2004, 
year = {2004}, 
title = {{Formation of massive black holes through runaway collisions in dense young star clusters}}, 
author = {{Portegies Zwart}, S.~F. and {Baumgardt}, H. and {Hut}, P. and {Makino}, J. and {McMillan}, S.~L.~W.},
journal = {Nature}, 
doi = {10.1038/nature02448}, 
eprint = {astro-ph/0402622}, 
pages = {724--726}, 
number = {6984}, 
volume = {428}
}

@article{Mowla.2024, 
year = {2024}, 
title = {{Formation of a low-mass galaxy from star clusters in a 600-million-year-old Universe}}, 
author = {Mowla, Lamiya and Iyer, Kartheik and Asada, Yoshihisa and Desprez, Guillaume and Tan, Vivian Yun Yan and Martis, Nicholas and Sarrouh, Ghassan and Strait, Victoria and Abraham, Roberto and Bradǎc, Maru\textbackslashvsa and al., et}, 
journal = {Nature}, 
doi = {10.1038/s41586-024-08293-0}, 
eprint = {2402.08696}, 
pages = {332--336}, 
number = {8042}, 
volume = {636}
}

@article{Jo.2026, 
year = {2026}, 
title = {{Evolution of Nuclear Star Cluster in Dwarf Galaxy through Mergers and In Situ Star Formation}}, 
author = {Jo, Yongseok and Jung, Minyong and Bryan, Greg L. and Kim, Seoyoung and Kim, Ji-hoon and Lee, Ahram}, 
journal = {ApJ}, 
doi = {10.3847/1538-4357/ae50fd}, 
eprint = {2603.18242}, 
pages = {103}, 
number = {1}, 
volume = {1005}
}

@article{Gray.2025, 
year = {2025}, 
title = {{EDGE: a new model for nuclear star cluster formation in dwarf galaxies}}, 
author = {Gray, Emily I. and Read, Justin I. and Taylor, Ethan and Orkney, Matthew D.\textbackslashtextasciitildeA. and Rey, Martin P. and Yates, Robert M. and Kim, Stacy Y. and Noël, Noelia E.\textbackslashtextasciitildeD. and Agertz, Oscar and Andersson, Eric P. and al., et}, 
journal = {MNRAS}, 
doi = {10.1093/mnras/staf521}, 
eprint = {2405.19286}, 
pages = {1167--1179}, 
number = {2}, 
volume = {539}
}

@article{Springel.2010, 
year = {2010}, 
title = {{E pur si muove: Galilean-invariant cosmological hydrodynamical simulations on a moving mesh}}, 
author = {Springel, Volker}, 
journal = {MNRAS}, 
doi = {10.1111/j.1365-2966.2009.15715.x}, 
eprint = {0901.4107}, 
pages = {791--851}, 
number = {2}, 
volume = {401}
}

@article{Antonini.2012, 
year = {2012}, 
title = {{Dissipationless Formation and Evolution of the Milky Way Nuclear Star Cluster}}, 
author = {Antonini, Fabio and Capuzzo-Dolcetta, Roberto and Mastrobuono-Battisti, Alessandra and Merritt, David}, 
journal = {ApJ}, 
doi = {10.1088/0004-637x/750/2/111}, 
eprint = {1110.5937}, 
pages = {111}, 
number = {2}, 
volume = {750}
}

@article{Gieles.2018, 
year = {2018}, 
title = {{Concurrent formation of supermassive stars and globular clusters: implications for early self-enrichment}}, 
author = {Gieles, Mark and Charbonnel, Corinne and Krause, Martin G.\textbackslashtextasciitildeH. and Hénault-Brunet, Vincent and Agertz, Oscar and Lamers, Henny J.\textbackslashtextasciitildeG.\textbackslashtextasciitildeL.\textbackslashtextasciitildeM. and Bastian, Nathan and Gualandris, Alessia and Zocchi, Alice and Petts, James A.}, 
journal = {MNRAS}, 
doi = {10.1093/mnras/sty1059}, 
eprint = {1804.04682}, 
pages = {2461--2479}, 
number = {2}, 
volume = {478}
}

@article{Adamo.2024, 
year = {2024}, 
title = {{Bound star clusters observed in a lensed galaxy 460 Myr after the Big Bang}}, 
author = {Adamo, Angela and Bradley, Larry D. and Vanzella, Eros and Claeyssens, Adélaïde and Welch, Brian and Diego, Jose M. and Mahler, Guillaume and Oguri, Masamune and Sharon, Keren and Abdurro'uf and al., et}, 
journal = {Nature}, 
doi = {10.1038/s41586-024-07703-7}, 
eprint = {2401.03224}, 
pages = {513--516}, 
number = {8025}, 
volume = {632}
}

@article{Naidu.2026, 
year = {2026}, 
title = {{A Cosmic Miracle: A Remarkably Luminous Galaxy at zspec = 14.44 Confirmed with JWST}}, 
author = {Naidu, Rohan P. and Oesch, Pascal A. and Brammer, Gabriel and Weibel, Andrea and Li, Yijia and Matthee, Jorryt and Chisolm, John and Pollock, Clara L. and Heintz, Kasper E. and Johnson, Benjamin D. and al., et}, 
journal = {The Open Journal of Astrophysics}, 
doi = {10.33232/001c.156033}, 
eprint = {2505.11263}, 
pages = {56033}, 
volume = {9}
}

@article{Baumgardt.2018, 
year = {2018}, 
title = {{A catalogue of masses, structural parameters, and velocity dispersion profiles of 112 Milky Way globular clusters}}, 
author = {Baumgardt, H. and Hilker, M.}, 
journal = {MNRAS}, 
doi = {10.1093/mnras/sty1057}, 
eprint = {1804.08359}, 
pages = {1520--1557}, 
number = {2}, 
volume = {478}
}

@article{Springel.2001, 
year = {2001}, 
title = {{Populating a cluster of galaxies - I. Results at z=0}}, 
author = {Springel, Volker and White, Simon D.\textbackslashtextasciitildeM. and Tormen, Giuseppe and Kauffmann, Guinevere}, 
journal = {MNRAS}, 
doi = {10.1046/j.1365-8711.2001.04912.x}, 
eprint = {astro-ph/0012055}, 
pages = {726--750}, 
number = {3}, 
volume = {328}
}

@article{Kroupa.2001, 
year = {2001}, 
title = {{On the variation of the initial mass function}}, 
author = {Kroupa, Pavel}, 
journal = {MNRAS}, 
doi = {10.1046/j.1365-8711.2001.04022.x}, 
eprint = {astro-ph/0009005}, 
pages = {231--246}, 
number = {2}, 
volume = {322}
}

@book{Sersic.1968, 
year = {1968}, 
title = {{Atlas de Galaxias Australes}}, 
author = {Sersic, Jose Luis}
}

@article{Harris.1996, 
year = {1996}, 
title = {{A Catalog of Parameters for Globular Clusters in the Milky Way}}, 
author = {{Harris}, W.~E.},
journal = {AJ}, 
doi = {10.1086/118116}, 
pages = {1487}, 
volume = {112}
}

@article{Senchyna.2024, 
year = {2024}, 
title = {{GN-z11 in Context: Possible Signatures of Globular Cluster Precursors at Redshift 10}}, 
author = {Senchyna, Peter and Plat, Adele and Stark, Daniel P. and Rudie, Gwen C. and Berg, Danielle and Charlot, Stéphane and James, Bethan L. and Mingozzi, Matilde}, 
journal = {ApJ}, 
issn = {0004-637X}, 
doi = {10.3847/1538-4357/ad235e}, 
eprint = {2303.04179}, 
pages = {92}, 
number = {1}, 
volume = {966}
}

@article{Brown.2021, 
year = {2021}, 
title = {{Radii of young star clusters in nearby galaxies}}, 
author = {Brown, Gillen and Gnedin, Oleg Y.}, 
journal = {MNRAS}, 
doi = {10.1093/mnras/stab2907}, 
eprint = {2106.12420}, 
pages = {5935--5953}, 
number = {4}, 
volume = {508}
}

@article{Vanzella.2023, 
year = {2023}, 
title = {{JWST/NIRCam Probes Young Star Clusters in the Reionization Era Sunrise Arc}}, 
author = {Vanzella, Eros and Claeyssens, Adélaïde and Welch, Brian and Adamo, Angela and Coe, Dan and Diego, Jose M. and Mahler, Guillaume and Khullar, Gourav and Kokorev, Vasily and Oguri, Masamune and al., et}, 
journal = {ApJ}, 
doi = {10.3847/1538-4357/acb59a}, 
eprint = {2211.09839}, 
pages = {53}, 
number = {1}, 
volume = {945}
}

@article{Messa.2026, 
year = {2026}, 
title = {{JWST spectroscopic confirmation of the Cosmic Gems arc at z = 9.625: Insights into the small-scale structure of a post-burst system}}, 
author = {Messa, M. and Vanzella, E. and Loiacono, F. and Adamo, A. and Oguri, M. and Sharon, K. and Bradley, L.\textbackslashtextasciitildeD. and Christensen, L. and Claeyssens, A. and Richard, J. and al., et}, 
journal = {A\&A}, 
doi = {10.1051/0004-6361/202556574}, 
eprint = {2507.18705}, 
pages = {A173}, 
volume = {705}
}

@article{Vanzella.2022, 
year = {2022}, 
title = {{High star cluster formation efficiency in the strongly lensed Sunburst Lyman-continuum galaxy at z = 2.37}}, 
author = {Vanzella, E. and Castellano, M. and Bergamini, P. and Meneghetti, M. and Zanella, A. and Calura, F. and Caminha, G.\textbackslashtextasciitildeB. and Rosati, P. and Cupani, G. and Městrić, U. and al., et}, 
journal = {A\&A}, 
doi = {10.1051/0004-6361/202141590}, 
eprint = {2106.10280}, 
pages = {A2}, 
volume = {659}
}

@article{Dekel.2014, 
year = {2014}, 
title = {{Wet disc contraction to galactic blue nuggets and quenching to red nuggets}}, 
author = {Dekel, A. and Burkert, A.}, 
journal = {MNRAS}, 
doi = {10.1093/mnras/stt2331}, 
eprint = {1310.1074}, 
pages = {1870--1879}, 
number = {2}, 
volume = {438}
}

@article{Grudic.2019, 
year = {2019}, 
title = {{The maximum stellar surface density due to the failure of stellar feedback}}, 
author = {Grudić, Michael Y. and Hopkins, Philip F. and Quataert, Eliot and Murray, Norman}, 
journal = {MNRAS}, 
doi = {10.1093/mnras/sty3386}, 
eprint = {1804.04137}, 
pages = {5548--5553}, 
number = {4}, 
volume = {483}
}

@article{Norris.2014, 
year = {2014}, 
title = {{The AIMSS Project - I. Bridging the star cluster-galaxy divide}}, 
author = {Norris, Mark A. and Kannappan, Sheila J. and Forbes, Duncan A. and Romanowsky, Aaron J. and Brodie, Jean P. and Faifer, Favio Raúl and Huxor, Avon and Maraston, Claudia and Moffett, Amanda J. and Penny, Samantha J. and al., et}, 
journal = {MNRAS}, 
doi = {10.1093/mnras/stu1186}, 
eprint = {1406.6065}, 
pages = {1151--1172}, 
number = {2}, 
volume = {443}
}

@article{Crocker.2018, 
year = {2018}, 
title = {{Radiation pressure limits on the star formation efficiency and surface density of compact stellar systems}}, 
author = {Crocker, Roland M. and Krumholz, Mark R. and Thompson, Todd A. and Baumgardt, Holger and Mackey, Dougal}, 
journal = {MNRAS}, 
doi = {10.1093/mnras/sty2659}, 
eprint = {1808.01726}, 
pages = {4895--4906}, 
number = {4}, 
volume = {481}
}

@article{Cameron.2011, 
year = {2011}, 
title = {{On the Estimation of Confidence Intervals for Binomial Population Proportions in Astronomy: The Simplicity and Superiority of the Bayesian Approach}}, 
author = {Cameron, Ewan}, 
journal = {PASA}, 
doi = {10.1071/as10046}, 
eprint = {1012.0566}, 
pages = {128--139}, 
number = {2}, 
volume = {28}
}

@article{Vanzella.2020, 
year = {2020}, 
title = {{Ionizing the intergalactic medium by star clusters: the first empirical evidence}}, 
author = {Vanzella, E. and Caminha, G.\textbackslashtextasciitildeB. and Calura, F. and Cupani, G. and Meneghetti, M. and Castellano, M. and Rosati, P. and Mercurio, A. and Sani, E. and Grillo, C. and al., et}, 
journal = {MNRAS}, 
doi = {10.1093/mnras/stz2286}, 
eprint = {1904.07941}, 
pages = {1093--1103}, 
number = {1}, 
volume = {491}
}

@article{Hopkins.2010, 
year = {2010}, 
title = {{A maximum stellar surface density in dense stellar systems}}, 
author = {Hopkins, Philip F. and Murray, Norman and Quataert, Eliot and Thompson, Todd A.}, 
journal = {MNRAS}, 
doi = {10.1111/j.1745-3933.2009.00777.x}, 
eprint = {0908.4088}, 
pages = {L19--L23}, 
number = {1}, 
volume = {401}
}

@article{Partmann.2025, 
year = {2025}, 
title = {{The importance of nuclear star clusters for massive black hole growth and nuclear star formation in simulated low-mass galaxies}}, 
author = {Partmann, Christian and Naab, Thorsten and Lahén, Natalia and Rantala, Antti and Hirschmann, Michaela and Hislop, Jessica M and Petersson, Jonathan and Johansson, Peter H}, 
journal = {MNRAS}, 
issn = {0035-8711}, 
doi = {10.1093/mnras/staf002}, 
pages = {956--977}, 
number = {2}, 
volume = {537}
}

@article{Nakane.2026, 
year = {2026}, 
title = {{VENUS: A Strongly Lensed Clumpy Galaxy at z \$\textbackslashsim\$ 11-12 Behind the Galaxy Cluster MACS J0257.1-2325}}, 
author = {Nakane, Minami and Kokorev, Vasily and Fujimoto, Seiji and Ouchi, Masami and McLeod, Derek J. and Golubchik, Miriam and Oguri, Masamune and Zitrin, Adi and Bondestam, Cecilia and Donnan, Callum T. and al., et}, 
journal = {ApJ}, 
doi = {10.3847/1538-4357/ae8d09}, 
eprint = {2511.14483}, 
pages = {237}, 
number = {2}, 
volume = {1010}
}

@article{Abdurrouf.2026, 
year = {2026}, 
title = {{Spatially Resolved Physical Properties of Young Star Clusters and Star-forming Clumps in the Brightest z > 6 Galaxy, the Strongly Lensed Cosmic Spear at z = 6.2}}, 
author = {Abdurro'uf and Coe, Dan and Resseguier, Tom and Murphy, Calla and Xu, Xinfeng and Adamo, Angela and Roy, Namrata and Henry, Alaina and Kokorev, Vasily and Brammer, Gabriel and al., et}, 
journal = {ApJ}, 
doi = {10.3847/1538-4357/aeab99}, 
eprint = {2512.08054}, 
pages = {167}, 
number = {2}, 
volume = {1011}
}

@article{vanDonkelaar.2024, 
year = {2024}, 
title = {{Stellar cluster formation in a Milky Way-sized galaxy at z > 4 - II. A hybrid formation scenario for the nuclear star cluster and its connection to the nuclear stellar ring}}, 
author = {{van Donkelaar}, F. and {Mayer}, L. and {Capelo}, P.~R. and {Tamfal}, T. and {Quinn}, T.~R. and {Madau}, P.},
journal = {MNRAS}, 
doi = {10.1093/mnras/stae804}, 
eprint = {2303.12828}, 
pages = {4104--4116}, 
number = {4}, 
volume = {529}
}

@article{Prole.2026, 
year = {2026}, 
title = {{SEEDZ: Rapid Galaxy Assembly as a Pathway to Supermassive Stars, Dense Stellar Environments and Massive Black Hole Seeds}}, 
author = {Prole, Lewis R. and Regan, John A. and Mehta, Daxal and Nandal, Devesh and Pakmor, Rüdiger and Beckmann, Ricarda S. and Tremmel, Michael and Haehnelt, Martin G. and Glover, Simon C.\textbackslashtextasciitildeO. and Klessen, Ralf S. and al., et}, 
journal = {arXiv e-prints}, 
doi = {10.48550/arxiv.2606.27427}, 
eprint = {2606.27427}, 
pages = {arXiv:2606.27427}
}

@article{Wang.2024, 
year = {2024}, 
title = {{RUBIES: Evolved Stellar Populations with Extended Formation Histories at z \textbackslashensuremath∼ 7-8 in Candidate Massive Galaxies Identified with JWST/NIRSpec}}, 
author = {Wang, Bingjie and Leja, Joel and Graaff, Anna de and Brammer, Gabriel B. and Weibel, Andrea and Dokkum, Pieter van and Baggen, Josephine F.\textbackslashtextasciitildeW. and Suess, Katherine A. and Greene, Jenny E. and Bezanson, Rachel and al., et}, 
journal = {ApJ Letters}, 
doi = {10.3847/2041-8213/ad55f7}, 
eprint = {2405.01473}, 
pages = {L13}, 
number = {1}, 
volume = {969}
}

@article{Sureda.2026, 
year = {2026}, 
title = {{LYRA: The formation and growth of nuclear star clusters in dwarf galaxies}}, 
author = {Sureda, Joaquin and Fattahi, Azadeh and Bose, Sownak and Lyubenova, Mariya and Doppel, Jessica E. and Gutcke, Thales and Fahrion, Katja and Pakmor, Rüdiger}, 
journal = {arXiv e-prints}, 
doi = {10.48550/arxiv.2609.38179}, 
eprint = {2609.38179}, 
pages = {arXiv:2609.38179}
}

@article{Rantala.2024, 
year = {2024}, 
title = {{FROST-CLUSTERS - I. Hierarchical star cluster assembly boosts intermediate-mass black hole formation}}, 
author = {Rantala, Antti and Naab, Thorsten and Lahén, Natalia}, 
journal = {MNRAS}, 
doi = {10.1093/mnras/stae1413}, 
eprint = {2403.10602}, 
pages = {3770--3799}, 
number = {3}, 
volume = {531}
}

@article{Dekel.2026, 
year = {2026}, 
title = {{From Feedback-free Star Clusters to Little Red Dots via Compaction}}, 
author = {Dekel, Avishai and Chowdhury, Dhruba Dutta and Lapiner, Sharon and Yao, Zhiyuan and Gilbaum, Shmuel and Ceverino, Daniel and Primack, Joel and Somerville, Rachel and Teyssier, Romain}, 
journal = {ApJ}, 
doi = {10.3847/1538-4357/aea145}, 
eprint = {2511.07578}, 
pages = {208}, 
number = {2}, 
volume = {1010}
}

@article{Chen.2026, 
year = {2026}, 
title = {{Feedback-free star formation in clusters within a galaxy simulated at high resolution in cosmic dawn}}, 
author = {Chen, Hou-Zun and Li, Zhaozhou and Dekel, Avishai and Yao, Zhiyuan and Mandelker, Nir and Kang, Xi}, 
journal = {MNRAS}, 
doi = {10.1093/mnras/stag1214}, 
eprint = {2606.12605}, 
pages = {stag1214}, 
number = {2}, 
volume = {550}
}

@article{Dekel.2023, 
year = {2023}, 
title = {{Efficient formation of massive galaxies at cosmic dawn by feedback-free starbursts}}, 
author = {Dekel, Avishai and Sarkar, Kartick C. and Birnboim, Yuval and Mandelker, Nir and Li, Zhaozhou}, 
journal = {MNRAS}, 
doi = {10.1093/mnras/stad1557}, 
eprint = {2303.04827}, 
pages = {3201--3218}, 
number = {3}, 
volume = {523}
}

@article{vanDonkelaar.2026, 
year = {2026}, 
title = {{Cosmic wallflowers: the circumgalactic origins of isolated ultra-compact star clusters at z > 7}}, 
author = {Donkelaar, Floor van and Mayer, Lucio and Capelo, Pedro R. and Sijacki, Debora and Adamo, Angela}, 
journal = {MNRAS}, 
doi = {10.1093/mnras/stag792}, 
eprint = {2601.05333}, 
pages = {stag792}, 
number = {4}, 
volume = {548}
}

@article{Schodel.2020, 
year = {2020}, 
title = {{The Milky Way's nuclear star cluster: Old, metal-rich, and cuspy. Structure and star formation history from deep imaging}}, 
author = {{Sch{\"o}del}, R. and {Nogueras-Lara}, F. and {Gallego-Cano}, E. and {Shahzamanian}, B. and {Gallego-Calvente}, A.~T. and {Gardini}, A.},
journal = {Astronomy and Astrophysics}, 
doi = {10.1051/0004-6361/201936688}, 
eprint = {2007.15950}, 
pages = {A102}, 
volume = {641}
}

@article{Sameie.2023, 
year = {2023}, 
title = {{Formation of proto-globular cluster candidates in cosmological simulations of dwarf galaxies at z > 4}}, 
author = {Sameie, Omid and Boylan-Kolchin, Michael and Hopkins, Philip F. and Wetzel, Andrew and Ma, Xiangcheng and Bullock, James S. and El-Badry, Kareem and Quataert, Eliot and Samuel, Jenna and Schauer, Anna T.\textbackslashtextasciitildeP. and al., et}, 
journal = {MNRAS}, 
doi = {10.1093/mnras/stad1071}, 
eprint = {2204.00638}, 
pages = {1800--1813}, 
number = {2}, 
volume = {522}
}

@article{Zolotov.2015, 
year = {2015}, 
title = {{Compaction and quenching of high-z galaxies in cosmological simulations: blue and red nuggets}}, 
author = {Zolotov, Adi and Dekel, Avishai and Mandelker, Nir and Tweed, Dylan and Inoue, Shigeki and DeGraf, Colin and Ceverino, Daniel and Primack, Joel R. and Barro, Guillermo and Faber, Sandra M.}, 
journal = {MNRAS}, 
doi = {10.1093/mnras/stv740}, 
eprint = {1412.4783}, 
pages = {2327--2353}, 
number = {3}, 
volume = {450}
}

@article{Smith.2027, 
year = {2026}, 
title = {{Multiphase supernova-driven galactic outflows in the first billion years: insights from the star-by-star VESTRAL simulations}}, 
author = {Smith, Matthew C. and Nelson, Dylan and Pillepich, Annalisa and Rohr, Eric and Saha, Bipradeep and Anirudh, Ravishankar and Kurinchi-Vendhan, Shalini and Kapahtia, Akanksha and Byrohl, Chris and Jacob, Kiara}, 
journal = {arXiv e-prints}, 
doi = {10.48550/arxiv.2612.08200}, 
eprint = {2612.08200}, 
pages = {arXiv:2612.08200}
}

@article{Nelson.2027a, 
year = {2026}, 
title = {{VESTRAL: resolved ISM, sub-parsec, star-by-star cosmological simulations of high-redshift galaxy formation}}, 
author = {Nelson, Dylan and Smith, Matthew C and Pillepich, Annalisa and Anirudh, Ravishankar and Saha, Bipradeep and Rohr, Eric and Kurinchi-Vendhan, Shalini and Kapahtia, Akanksha and Byrohl, Chris and Jacob, Kiara and Kordt, Aron and Glover, Simon C O and Klessen, Ralf}, 
journal = {arXiv}, 
doi = {10.48550/arxiv.2612.06398}, 
eprint = {2612.06398}, 
url = {Nelson.2027a}, 
pages = {arXiv:2612.06398}
}

@article{Kurinchi-Vendhan.2027, 
year = {2026}, 
title = {{On growing massive black holes in VESTRAL: insights from high-z galaxy formation simulations with a resolved interstellar medium}}, 
author = {Kurinchi-Vendhan, Shalini and Pillepich, Annalisa and Nelson, Dylan and Smith, Matthew C. and Jacob, Kiara and Glover, Simon C. O. and Klessen, Ralf and Matteo, Tiziana Di}, 
journal = {arXiv e-prints}, 
doi = {10.48550/arxiv.2612.14071}, 
eprint = {2612.14071}, 
pages = {arXiv:2612.14071}
}

@article{Saha.2027, 
year = {2026}, 
title = {{Following the blast: the impact of resolved supernovae on the ISM of high-redshift galaxies in the VESTRAL simulations}}, 
author = {Saha, Bipradeep and Pillepich, Annalisa and Smith, Matthew C. and Nelson, Dylan and Anirudh, Ravishankar and Kapahtia, Akanksha and Glover, Simon C. O. and Klessen, Ralf S.}, 
journal = {arXiv e-prints}, 
doi = {10.48550/arxiv.2612.15649}, 
eprint = {2612.15649}, 
pages = {arXiv:2612.15649}
}

@article{Anirudh.2027, 
year = {2026}, 
title = {{Early disc galaxies with episodic and efficient star formation at z > 5.5 in the VESTRAL simulations}}, 
author = {Anirudh, Ravishankar and Pillepich, Annalisa and Nelson, Dylan and Smith, Matthew C. and Saha, Bipradeep and Kapahtia, Akanksha and Rohr, Eric and Graaff, Anna de and Klessen, Ralf S.}, 
journal = {arXiv e-prints}, 
doi = {10.48550/arxiv.2612.11909}, 
eprint = {2612.11909}, 
pages = {arXiv:2612.11909}
}

@article{Shi.2026, 
year = {2026}, 
title = {{The In Situ Growth of Stellar-mass “Light” Seed Black Holes in Nuclear Star Clusters}}, 
author = {Shi, Yanlong and Murray, Norman}, 
journal = {ApJ}, 
issn = {0004-637X}, 
doi = {10.3847/1538-4357/ae6efb}, 
eprint = {2603.10581}, 
pages = {108}, 
number = {1}, 
volume = {1004}
}

@article{Shin.2026, 
year = {2026}, 
title = {{The MandelZoom project – II. The impact of stellar feedback on black hole accretion through an α-disc in dwarf galaxies with a resolved interstellar medium}}, 
author = {Shin, Eun-jin and Smith, Matthew C and Sijacki, Debora and Bourne, Martin A and Koudmani, Sophie}, 
journal = {MNRAS}, 
issn = {0035-8711}, 
doi = {10.1093/mnras/stag580}, 
eprint = {2510.23548}, 
pages = {stag580}, 
number = {1}, 
volume = {548}
}

@article{Shin.2025, 
year = {2025}, 
title = {{The MandelZoom project I: modelling black hole accretion through an α-disc in dwarf galaxies with a resolved interstellar medium}}, 
author = {Shin, Eun-jin and Sijacki, Debora and Smith, Matthew C and Bourne, Martin A and Koudmani, Sophie}, 
journal = {MNRAS}, 
issn = {0035-8711}, 
doi = {10.1093/mnras/staf1786}, 
eprint = {2504.18384}, 
pages = {2467--2492}, 
number = {2}, 
volume = {544}
}

@article{Williams.2025, 
year = {2025}, 
title = {{ΛCDM Star Clusters at Cosmic Dawn: Stellar Densities, Environment, and Equilibrium}}, 
author = {Williams, Claire E. and Naoz, Smadar and Lake, William and Burkhart, Blakesley and Marinacci, Federico and Vogelsberger, Mark and Yoshida, Naoki and Menon, Shyam H. and Chen, Avi and Adamo, Angela}, 
journal = {ApJ}, 
doi = {10.3847/1538-4357/adf19d}, 
eprint = {2502.17561}, 
pages = {135}, 
number = {2}, 
volume = {990}
}

@article{Partmann.2026, 
year = {2026}, 
title = {{The coupled evolution of nuclear star clusters and intermediate-mass black holes in a dwarf-galaxy merger}}, 
author = {Partmann, Christian and Somerville, Rachel S. and Hirschmann, Michaela and Rantala, Antti and Lahén, Natalia}, 
journal = {arXiv e-prints}, 
doi = {10.48550/arxiv.2610.38767}, 
eprint = {2610.38767}, 
pages = {arXiv:2610.38767}
}

@article{Thompson.2026, 
year = {2026}, 
title = {{Star clusters at cosmic dawn I: the emergence of the initial cluster mass function}}, 
author = {Thompson, Fred S. and Devriendt, Julien and Slyz, Adrianne and Kimm, Taysun and Kang, Cheonsu}, 
journal = {arXiv e-prints}, 
doi = {10.48550/arxiv.2610.32497}, 
eprint = {2610.32497}, 
pages = {arXiv:2610.32497}
}

@article{Mayer.2025, 
year = {2025}, 
title = {{In Situ Formation of Star Clusters at z > 7 via Galactic Disk Fragmentation: Shedding Light on Ultracompact Clusters and Overmassive Black Holes Seen by JWST}}, 
author = {Mayer, Lucio and Donkelaar, Floor van and Messa, Matteo and Capelo, Pedro R. and Adamo, Angela}, 
journal = {ApJ Letters}, 
doi = {10.3847/2041-8213/adadfe}, 
eprint = {2411.00670}, 
pages = {L28}, 
number = {2}, 
volume = {981}
}

@article{Baker.2025, 
year = {2025}, 
title = {{A core in a star-forming disc as evidence of inside-out growth in the early Universe}}, 
author = {Baker, William M. and Tacchella, Sandro and Johnson, Benjamin D. and Nelson, Erica and Suess, Katherine A. and D'Eugenio, Francesco and Curti, Mirko and Graaff, Anna de and Ji, Zhiyuan and Maiolino, Roberto and Robertson, Brant and Scholtz, Jan and Alberts, Stacey and Arribas, Santiago and Boyett, Kristan and Bunker, Andrew J. and Carniani, Stefano and Charlot, Stephane and Chen, Zuyi and Chevallard, Jacopo and Curtis-Lake, Emma and Danhaive, A. Lola and DeCoursey, Christa and Egami, Eiichi and Eisenstein, Daniel J. and Endsley, Ryan and Hausen, Ryan and Helton, Jakob M. and Kumari, Nimisha and Looser, Tobias J. and Maseda, Michael V. and Puskás, Dávid and Rieke, Marcia and Sandles, Lester and Sun, Fengwu and Übler, Hannah and Williams, Christina C. and Willmer, Christopher N. A. and Witstok, Joris}, 
journal = {Nature Astronomy}, 
doi = {10.1038/s41550-024-02384-8}, 
eprint = {2306.02472}, 
pages = {141--154}, 
volume = {9}
}

@article{Chatzikos.2023, 
year = {2023}, 
title = {{The 2023 Release of Cloudy}}, 
author = {Chatzikos, M. and Bianchi, S. and Camilloni, F. and Chakraborty, P. and Gunasekera, C.\textbackslashtextasciitildeM. and Guzmán, F. and Milby, J.\textbackslashtextasciitildeS. and Sarkar, A. and Shaw, G. and Hoof, P.\textbackslashtextasciitildeA.\textbackslashtextasciitildeM. van and al., et}, 
journal = {Rev. Mex. Astron. Astrofis.}, 
doi = {10.22201/ia.01851101p.2023.59.02.12}, 
eprint = {2308.06396}, 
pages = {327--343}, 
volume = {59}
}

@article{RemyRuyer.2014, 
year = {2014}, 
title = {{Gas-to-dust mass ratios in local galaxies over a 2 dex metallicity range}}, 
author = {Rémy-Ruyer, A. and Madden, S.\textbackslashtextasciitildeC. and Galliano, F. and Galametz, M. and Takeuchi, T.\textbackslashtextasciitildeT. and Asano, R.\textbackslashtextasciitildeS. and Zhukovska, S. and Lebouteiller, V. and Cormier, D. and Jones, A. and al., et}, 
journal = {A\&A}, 
doi = {10.1051/0004-6361/201322803}, 
eprint = {1312.3442}, 
pages = {A31}, 
volume = {563}
}

@article{Costa.2025, 
year = {2025}, 
title = {{Evolutionary tracks, ejecta, and ionizing photons from intermediate-mass to very massive stars with PARSEC}}, 
author = {Costa, G. and Shepherd, K.\textbackslashtextasciitildeG. and Bressan, A. and Addari, F. and Chen, Y. and Fu, X. and Volpato, G. and Nguyen, C.\textbackslashtextasciitildeT. and Girardi, L. and Marigo, P. and al., et}, 
journal = {A\&A}, 
doi = {10.1051/0004-6361/202452573}, 
eprint = {2501.12917}, 
pages = {A193}, 
volume = {694}
}

@article{Tacchella.2016b, 
year = {2016}, 
title = {{Evolution of density profiles in high-z galaxies: compaction and quenching inside-out}}, 
author = {Tacchella, Sandro and Dekel, Avishai and Carollo, C. Marcella and Ceverino, Daniel and DeGraf, Colin and Lapiner, Sharon and Mandelker, Nir and Primack, Joel R.}, 
journal = {MNRAS}, 
doi = {10.1093/mnras/stw303}, 
eprint = {1509.00017}, 
pages = {242--263}, 
number = {1}, 
volume = {458}
}

@book{Spitzer.1987, 
year = {1987}, 
title = {{Dynamical evolution of globular clusters}}, 
author = {Spitzer, Lyman}
}

@article{Gardner.2023, 
year = {2023}, 
title = {{The James Webb Space Telescope Mission}}, 
author = {Gardner, Jonathan P. and Mather, John C. and Abbott, Randy and Abell, James S. and Abernathy, Mark and Abney, Faith E. and Abraham, John G. and Abraham, Roberto and Abul-Huda, Yasin M. and Acton, Scott and Adams, Cynthia K. and Adams, Evan and Adler, David S. and Adriaensen, Maarten and Aguilar, Jonathan Albert and Ahmed, Mansoor and Ahmed, Nasif S. and Ahmed, Tanjira and Albat, Rüdeger and Albert, Loïc and Alberts, Stacey and Aldridge, David and Allen, Mary Marsha and Allen, Shaune S. and Altenburg, Martin and Altunc, Serhat and Alvarez, Jose Lorenzo and Álvarez-Márquez, Javier and Oliveira, Catarina Alves de and Ambrose, Leslie L. and Anandakrishnan, Satya M. and Andersen, Gregory C. and Anderson, Harry James and Anderson, Jay and Anderson, Kristen and Anderson, Sara M. and Aprea, Julio and Archer, Benita J. and Arenberg, Jonathan W. and Argyriou, Ioannis and Arribas, Santiago and Artigau, Étienne and Arvai, Amanda Rose and Atcheson, Paul and Atkinson, Charles B. and Averbukh, Jesse and Aymergen, Cagatay and Bacinski, John J. and Baggett, Wayne E. and Bagnasco, Giorgio and Baker, Lynn L. and Balzano, Vicki Ann and Banks, Kimberly A. and Baran, David A. and Barker, Elizabeth A. and Barrett, Larry K. and Barringer, Bruce O. and Barto, Allison and Bast, William and Baudoz, Pierre and Baum, Stefi and Beatty, Thomas G. and Beaulieu, Mathilde and Bechtold, Kathryn and Beck, Tracy and Beddard, Megan M. and Beichman, Charles and Bellagama, Larry and Bely, Pierre and Berger, Timothy W. and Bergeron, Louis E. and Bernier, Antoine-Darveau and Bertch, Maria D. and Beskow, Charlotte and Betz, Laura E. and Biagetti, Carl P. and Birkmann, Stephan and Bjorklund, Kurt F. and Blackwood, James D. and Blazek, Ronald Paul and Blossfeld, Stephen and Bluth, Marcel and Boccaletti, Anthony and Jr, Martin E. Boegner and Bohlin, Ralph C. and Boia, John Joseph and Böker, Torsten and Bonaventura, N. and Bond, Nicholas A. and Bosley, Kari Ann and Boucarut, Rene A. and Bouchet, Patrice and Bouwman, Jeroen and Bower, Gary and Bowers, Ariel S. and Bowers, Charles W. and Boyce, Leslye A. and Boyer, Christine T. and Boyer, Martha L. and Boyer, Michael and Boyer, Robert and Bradley, Larry D. and Brady, Gregory R. and Brandl, Bernhard R. and Brannen, Judith L. and Breda, David and Bremmer, Harold G. and Brennan, David and Bresnahan, Pamela A. and Bright, Stacey N. and Broiles, Brian J. and Bromenschenkel, Asa and Brooks, Brian H. and Brooks, Keira J. and Brown, Bob and Brown, Bruce and Brown, Thomas M. and Bruce, Barry W. and Bryson, Jonathan G. and Bujanda, Edwin D. and Bullock, Blake M. and Bunker, A. J. and Bureo, Rafael and Burt, Irving J. and Bush, James Aaron and Bushouse, Howard A. and Bussman, Marie C. and Cabaud, Olivier and Cale, Steven and Calhoon, Charles D. and Calvani, Humberto and Canipe, Alicia M. and Caputo, Francis M. and Cara, Mihai and Carey, Larkin and Case, Michael Eli and Cesari, Thaddeus and Cetorelli, Lee D. and Chance, Don R. and Chandler, Lynn and Chaney, Dave and Chapman, George N. and Charlot, S. and Chayer, Pierre and Cheezum, Jeffrey I. and Chen, Bin and Chen, Christine H. and Cherinka, Brian and Chichester, Sarah C. and Chilton, Zachary S. and Chittiraibalan, Dharini and Clampin, Mark and Clark, Charles R. and Clark, Kerry W. and Clark, Stephanie M. and Claybrooks, Edward E. and Cleveland, Keith A. and Cohen, Andrew L. and Cohen, Lester M. and Colón, Knicole D. and Coleman, Benee L. and Colina, Luis and Comber, Brian J. and Comeau, Thomas M. and Comer, Thomas and Reis, Alain Conde and Connolly, Dennis C. and Conroy, Kyle E. and Contos, Adam R. and Contreras, James and Cook, Neil J. and Cooper, James L. and Cooper, Rachel Aviva and Correia, Michael F. and Correnti, Matteo and Cossou, Christophe and Costanza, Brian F. and Coulais, Alain and Cox, Colin R. and Coyle, Ray T. and Cracraft, Misty M. and Crew, Keith A. and Curtis, Gary J. and Cusveller, Bianca and Maciel, Cleyciane Da Costa and Dailey, Christopher T. and Daugeron, Frédéric and Davidson, Greg S. and Davies, James E. and Davis, Katherine Anne and Davis, Michael S. and Day, Ratna and Chambure, Daniel de and Jong, Pauline de and Marchi, Guido De and Dean, Bruce H. and Decker, John E. and Delisa, Amy S. and Dell, Lawrence C. and Dellagatta, Gail and Dembinska, Franciszka and Demosthenes, Sandor and Dencheva, Nadezhda M. and Deneu, Philippe and DePriest, William W. and Deschenes, Jeremy and Dethienne, Nathalie and Detre, Örs Hunor and Diaz, Rosa Izela and Dicken, Daniel and DiFelice, Audrey S. and Dillman, Matthew and Disharoon, Maureen O. and Dixon, William V. and Doggett, Jesse B. and Dominguez, Keisha L. and Donaldson, Thomas S. and Doria-Warner, Cristina M. and Santos, Tony Dos and Doty, Heather and Jr, Robert E. Douglas, and Doyon, René and Dressler, Alan and Driggers, Jennifer and Driggers, Phillip A. and Dunn, Jamie L. and DuPrie, Kimberly C. and Dupuis, Jean and Durning, John and Dutta, Sanghamitra B. and Earl, Nicholas M. and Eccleston, Paul and Ecobichon, Pascal and Egami, Eiichi and Ehrenwinkler, Ralf and Eisenhamer, Jonathan D. and Eisenhower, Michael and Eisenstein, Daniel J. and Hamel, Zaky El and Elie, Michelle L. and Elliott, James and Elliott, Kyle Wesley and Engesser, Michael and Espinoza, Néstor and Etienne, Odessa and Etxaluze, Mireya and Evans, Leah and Fabreguettes, Luce and Falcolini, Massimo and Falini, Patrick R. and Fatig, Curtis and Feeney, Matthew and Feinberg, Lee D. and Fels, Raymond and Ferdous, Nazma and Ferguson, Henry C. and Ferrarese, Laura and Ferreira, Marie-Héléne and Ferruit, Pierre and Ferry, Malcolm and Filippazzo, Joseph Charles and Firre, Daniel and Fix, Mees and Flagey, Nicolas and Flanagan, Kathryn A. and Fleming, Scott W. and Florian, Michael and Flynn, James R. and Foiadelli, Luca and Fontaine, Mark R. and Fontanella, Erin Marie and Forshay, Peter Randolph and Fortner, Elizabeth A. and Fox, Ori D. and Framarini, Alexandro P. and Francisco, John I. and Franck, Randy and Franx, Marijn and Franz, David E. and Friedman, Scott D. and Friend, Katheryn E. and Frost, James R. and Fu, Henry and Fullerton, Alexander W. and Gaillard, Lionel and Galkin, Sergey and Gallagher, Ben and Galyer, Anthony D. and Marín, Macarena García and Gardner, Lisa E. and Garland, Dennis and Garrett, Bruce Albert and Gasman, Danny and Gáspár, András and Gastaud, René and Gaudreau, Daniel and Gauthier, Peter Timothy and Geers, Vincent and Geithner, Paul H. and Gennaro, Mario and Gerber, John and Gereau, John C. and Giampaoli, Robert and Giardino, Giovanna and Gibbons, Paul C. and Gilbert, Karoline and Gilman, Larry and Girard, Julien H. and Giuliano, Mark E. and Gkountis, Konstantinos and Glasse, Alistair and Glassmire, Kirk Zachary and Glauser, Adrian Michael and Glazer, Stuart D. and Goldberg, Joshua and Golimowski, David A. and Gonzaga, Shireen P. and Gordon, Karl D. and Gordon, Shawn J. and Goudfrooij, Paul and Gough, Michael J. and Graham, Adrian J. and Grau, Christopher M. and Green, Joel David and Greene, Gretchen R. and Greene, Thomas P. and Greenfield, Perry E. and Greenhouse, Matthew A. and Greve, Thomas R. and Greville, Edgar M. and Grimaldi, Stefano and Groe, Frank E. and Groebner, Andrew and Grumm, David M. and Grundy, Timothy and Güdel, Manuel and Guillard, Pierre and Guldalian, John and Gunn, Christopher A. and Gurule, Anthony and Gutman, Irvin Meyer and Guy, Paul D. and Guyot, Benjamin and Hack, Warren J. and Haderlein, Peter and Hagan, James B. and Hagedorn, Andria and Hainline, Kevin and Haley, Craig and Hami, Maryam and Hamilton, Forrest Clifford and Hammann, Jeffrey and Hammel, Heidi B. and Hanley, Christopher J. and Hansen, Carl August and Hardy, Bruce and Harnisch, Bernd and Harr, Michael Hunter and Harris, Pamela and Hart, Jessica Ann and Hartig, George F. and Hasan, Hashima and Hashim, Kathleen Marie and Hashimoto, Ryan and Haskins, Sujee J. and Hawkins, Robert Edward and Hayden, Brian and Hayden, William L. and Healy, Mike and Hecht, Karen and Heeg, Vince J. and Hejal, Reem and Helm, Kristopher A. and Hengemihle, Nicholas J. and Henning, Thomas and Henry, Alaina and Henry, Ronald L. and Henshaw, Katherine and Hernandez, Scarlin and Herrington, Donald C. and Heske, Astrid and Hesman, Brigette Emily and Hickey, David L. and Hilbert, Bryan N. and Hines, Dean C. and Hinz, Michael R. and Hirsch, Michael and Hitcho, Robert S. and Hodapp, Klaus and Hodge, Philip E. and Hoffman, Melissa and Holfeltz, Sherie T. and Holler, Bryan Jason and Hoppa, Jennifer Rose and Horner, Scott and Howard, Joseph M. and Howard, Richard J. and Huber, Jean M. and Hunkeler, Joseph S. and Hunter, Alexander and Hunter, David Gavin and Hurd, Spencer W. and Hurst, Brendan J. and Hutchings, John B. and Hylan, Jason E. and Ignat, Luminita Ilinca and Illingworth, Garth and Irish, Sandra M. and III, John C. Isaacs and Jr, Wallace C. Jackson and Jaffe, Daniel T. and Jahic, Jasmin and Jahromi, Amir and Jakobsen, Peter and James, Bryan and James, John C. and James, LeAndrea Rae and Jamieson, William Brian and Jandra, Raymond D. and Jayawardhana, Ray and Jedrzejewski, Robert and Jeffers, Basil S. and Jensen, Peter and Joanne, Egges and Johns, Alan T. and Johnson, Carl A. and Johnson, Eric L. and Johnson, Patricia and Johnson, Phillip Stephen and Johnson, Thomas K. and Johnson, Timothy W. and Johnstone, Doug and Jollet, Delphine and Jones, Danny P. and Jones, Gregory S. and Jones, Olivia C. and Jones, Ronald A. and Jones, Vicki and Jordan, Ian J. and Jordan, Margaret E. and Jue, Reginald and Jurkowski, Mark H. and Justis, Grant and Justtanont, Kay and Kaleida, Catherine C. and Kalirai, Jason S. and Kalmanson, Phillip Cabrales and Kaltenegger, Lisa and Kammerer, Jens and Kan, Samuel K. and Kanarek, Graham Childs and Kao, Shaw-Hong and Karakla, Diane M. and Karl, Hermann and Kassin, Susan A. and Kauffman, David D. and Kavanagh, Patrick and Kelley, Leigh L. and Kelly, Douglas M. and Kendrew, Sarah and Kennedy, Herbert V. and Kenny, Deborah A. and Keski-Kuha, Ritva A. and Keyes, Charles D. and Khan, Ali and Kidwell, Richard C. and Kimble, Randy A. and King, James S. and King, Richard C. and Kinzel, Wayne M. and Kirk, Jeffrey R. and Kirkpatrick, Marc E. and Klaassen, Pamela and Klingemann, Lana and Klintworth, Paul U. and Knapp, Bryan Adam and Knight, Scott and Knollenberg, Perry J. and Knutsen, Daniel Mark and Koehler, Robert and Koekemoer, Anton M. and Kofler, Earl T. and Kontson, Vicki L. and Kovacs, Aiden Rose and Kozhurina-Platais, Vera and Krause, Oliver and Kriss, Gerard A. and Krist, John and Kristoffersen, Monica R. and Krogel, Claudia and Krueger, Anthony P. and Kulp, Bernard A. and Kumari, Nimisha and Kwan, Sandy W. and Kyprianou, Mark and Labador, Aurora Gadiano and Labiano, Álvaro and Lafrenière, David and Lagage, Pierre-Olivier and Laidler, Victoria G. and Laine, Benoit and Laird, Simon and Lajoie, Charles-Philippe and Lallo, Matthew D. and Lam, May Yen and LaMassa, Stephanie Marie and Lambros, Scott D. and Lampenfield, Richard Joseph and Lander, Matthew Ed and Langston, James Hutton and Larson, Kirsten and Larson, Melora and LaVerghetta, Robert Joseph and Law, David R. and Lawrence, Jon F. and Lee, David W. and Lee, Janice and Lee, Yat-Ning Paul and Leisenring, Jarron and Leveille, Michael Dunlap and Levenson, Nancy A. and Levi, Joshua S. and Levine, Marie B. and Lewis, Dan and Lewis, Jake and Lewis, Nikole and Libralato, Mattia and Lidon, Norbert and Liebrecht, Paula Louisa and Lightsey, Paul and Lilly, Simon and Lim, Frederick C. and Lim, Pey Lian and Ling, Sai-Kwong and Link, Lisa J. and Link, Miranda Nicole and Lipinski, Jamie L. and Liu, XiaoLi and Lo, Amy S. and Lobmeyer, Lynette and Logue, Ryan M. and Long, Chris A. and Long, Douglas R. and Long, Ilana D. and Long, Knox S. and López-Caniego, Marcos and Lotz, Jennifer M. and Love-Pruitt, Jennifer M. and Lubskiy, Michael and Luers, Edward B. and Luetgens, Robert A. and Luevano, Annetta J. and Lui, Sarah Marie G. Flores and III, James M. Lund and Lundquist, Ray A. and Lunine, Jonathan and Lützgendorf, Nora and Lynch, Richard J. and MacDonald, Alex J. and MacDonald, Kenneth and Macias, Matthew J. and Macklis, Keith I. and Maghami, Peiman and Maharaja, Rishabh Y. and Maiolino, Roberto and Makrygiannis, Konstantinos G. and Malla, Sunita Giri and Malumuth, Eliot M. and Manjavacas, Elena and Marini, Andrea and Marrione, Amanda and Marston, Anthony and Martel, André R and Martin, Didier and Martin, Peter G. and Martinez, Kristin L. and Maschmann, Marc and Masci, Gregory L. and Masetti, Margaret E. and Maszkiewicz, Michael and Matthews, Gary and Matuskey, Jacob E. and McBrayer, Glen A. and McCarthy, Donald W. and McCaughrean, Mark J. and McClare, Leslie A. and McClare, Michael D. and McCloskey, John C. and McClurg, Taylore D. and McCoy, Martin and McElwain, Michael W. and McGregor, Roy D. and McGuffey, Douglas B. and McKay, Andrew G. and McKenzie, William K. and McLean, Brian and McMaster, Matthew and McNeil, Warren and Meester, Wim De and Mehalick, Kimberly L. and Meixner, Margaret and Meléndez, Marcio and Menzel, Michael P. and Menzel, Michael T. and Merz, Matthew and Mesterharm, David D. and Meyer, Michael R. and Meyett, Michele L. and Meza, Luis E. and Midwinter, Calvin and Milam, Stefanie N. and Miller, Jay Todd and Miller, William C. and Miskey, Cherie L. and Misselt, Karl and Mitchell, Eileen P. and Mohan, Martin and Montoya, Emily E. and Moran, Michael J. and Morishita, Takahiro and Moro-Martín, Amaya and Morrison, Debra L. and Morrison, Jane and Morse, Ernie C. and Moschos, Michael and Moseley, S. H. and Mosier, Gary E. and Mosner, Peter and Mountain, Matt and Muckenthaler, Jason S. and Mueller, Donald G. and Mueller, Migo and Muhiem, Daniella and Mühlmann, Prisca and Mullally, Susan Elizabeth and Mullen, Stephanie M. and Munger, Alan J and Murphy, Jess and Murray, Katherine T. and Muzerolle, James C. and Mycroft, Matthew and Myers, Andrew and Myers, Carey R. and Myers, Fred Richard R. and Myers, Richard and Myrick, Kaila and IV, Adrian F. Nagle, and Nayak, Omnarayani and Naylor, Bret and Neff, Susan G. and Nelan, Edmund P. and Nella, John and Nguyen, Duy Tuong and Nguyen, Michael N. and Nickson, Bryony and Nidhiry, John Joseph and Niedner, Malcolm B. and Nieto-Santisteban, Maria and Nikolov, Nikolay K. and Nishisaka, Mary Ann and Noriega-Crespo, Alberto and Nota, Antonella and O’Mara, Robyn C. and Oboryshko, Michael and O’Brien, Marcus B. and Ochs, William R. and Offenberg, Joel D. and Ogle, Patrick Michael and Ohl, Raymond G. and Olmsted, Joseph Hamden and Osborne, Shannon Barbara and O’Shaughnessy, Brian Patrick and Östlin, Göran and O’Sullivan, Brian and Otor, O. Justin and Ottens, Richard and Ouellette, Nathalie N.-Q. and Outlaw, Daria J. and Owens, Beverly A. and Pacifici, Camilla and Page, James Christophe and Paranilam, James G. and Park, Sang and Parrish, Keith A. and Paschal, Laura and Patapis, Polychronis and Patel, Jignasha and Patrick, Keith and Jr, Robert A. Pattishall and Paul, Douglas William and Paul, Shirley J. and Pauly, Tyler Andrew and Pavlovsky, Cheryl M. and Peña-Guerrero, Maria and Pedder, Andrew H. and Peek, Matthew Weldon and Pelham, Patricia A. and Penanen, Konstantin and Perriello, Beth A. and Perrin, Marshall D. and Perrine, Richard F. and Perrygo, Chuck and Peslier, Muriel and Petach, Michael and Peterson, Karla A. and Pfarr, Tom and Pierson, James M. and Pietraszkiewicz, Martin and Pilchen, Guy and Pipher, Judy L. and Pirzkal, Norbert and Pitman, Joseph T. and Player, Danielle M. and Plesha, Rachel and Plitzke, Anja and Pohner, John A. and Poletis, Karyn Konstantin and Pollizzi, Joseph A. and Polster, Ethan and Pontius, James T. and Pontoppidan, Klaus and Porges, Susana C. and Potter, Gregg D. and Prescott, Stephen and Proffitt, Charles R. and Pueyo, Laurent and Neira, Irma Aracely Quispe and Radich, Armando and Rager, Reiko T. and Rameau, Julien and Ramey, Deborah D. and Alarcon, Rafael Ramos and Rampini, Riccardo and Rapp, Robert and Rashford, Robert A. and Rauscher, Bernard J. and Ravindranath, Swara and Rawle, Timothy and Rawlings, Tynika N. and Ray, Tom and Regan, Michael W. and Rehm, Brian and Rehm, Kenneth D. and Reid, Neill and Reis, Carl A. and Renk, Florian and Reoch, Tom B. and Ressler, Michael and Rest, Armin W. and Reynolds, Paul J. and Richon, Joel G. and Richon, Karen V. and Ridgaway, Michael and Riedel, Adric Richard and Rieke, George H. and Rieke, Marcia J. and Rifelli, Richard E. and Rigby, Jane R. and Riggs, Catherine S. and Ringel, Nancy J. and Ritchie, Christine E. and Rix, Hans-Walter and Robberto, Massimo and Robinson, Gregory L. and Robinson, Michael S. and Robinson, Orion and Rock, Frank W. and Rodriguez, David R. and Pino, Bruno Rodríguez del and Roellig, Thomas and Rohrbach, Scott O. and Roman, Anthony J. and Romelfanger, Frederick J. and Jr, Felipe P. Romo and Rosales, Jose J. and Rose, Perry and Roteliuk, Anthony F. and Roth, Marc N. and Rothwell, Braden Quinn and Rouzaud, Sylvain and Rowe, Jason and Rowlands, Neil and Roy, Arpita and Royer, Pierre and Rui, Chunlei and Rumler, Peter and Rumpl, William and Russ, Melissa L. and Ryan, Michael B. and Ryan, Richard M. and Saad, Karl and Sabata, Modhumita and Sabatino, Rick and Sabbi, Elena and Sabelhaus, Phillip A. and Sabia, Stephen and Sahu, Kailash C. and Saif, Babak N. and Salvignol, Jean-Christophe and Samara-Ratna, Piyal and Samuelson, Bridget S. and Sanders, Felicia A. and Sappington, Bradley and Sargent, B. A. and Sauer, Arne and Savadkin, Bruce J. and Sawicki, Marcin and Schappell, Tina M. and Scheffer, Caroline and Scheithauer, Silvia and Scherer, Ron and Schiff, Conrad and Schlawin, Everett and Schmeitzky, Olivier and Schmitz, Tyler S. and Schmude, Donald J. and Schneider, Analyn and Schreiber, Jürgen and Schroeven-Deceuninck, Hilde and Schultz, John J. and Schwab, Ryan and Schwartz, Curtis H. and Scoccimarro, Dario and Scott, John F. and Scott, Michelle B. and Seaton, Bonita L. and Seely, Bruce S. and Seery, Bernard and Seidleck, Mark and Sembach, Kenneth and Shanahan, Clare Elizabeth and Shaughnessy, Bryan and Shaw, Richard A. and Shay, Christopher Michael and Sheehan, Even and Sheth, Kartik and Shih, Hsin-Yi and Shivaei, Irene and Siegel, Noah and Sienkiewicz, Matthew G. and Simmons, Debra D. and Simon, Bernard P. and Sirianni, Marco and Sivaramakrishnan, Anand and Slade, Jeffrey E. and Sloan, G. C. and Slocum, Christine E. and Slowinski, Steven E. and Smith, Corbett T. and Smith, Eric P. and Smith, Erin C. and Smith, Koby and Smith, Robert and Smith, Stephanie J. and Smolik, John L. and Soderblom, David R. and Sohn, Sangmo Tony and Sokol, Jeff and Sonneborn, George and Sontag, Christopher D. and Sooy, Peter R. and Soummer, Remi and Southwood, Dana M. and Spain, Kay and Sparmo, Joseph and Speer, David T. and Spencer, Richard and Sprofera, Joseph D. and Stallcup, Scott S. and Stanley, Marcia K. and Stansberry, John A. and Stark, Christopher C. and Starr, Carl W. and Stassi, Diane Y. and Steck, Jane A. and Steeley, Christine D. and Stephens, Matthew A. and Stephenson, Ralph J. and Stewart, Alphonso C. and Stiavelli, Massimo and Jr, Hervey Stockman and Strada, Paolo and Straughn, Amber N. and Streetman, Scott and Strickland, David Kendal and Strobele, Jingping F. and Stuhlinger, Martin and Stys, Jeffrey Edward and Such, Miguel and Sukhatme, Kalyani and Sullivan, Joseph F. and Sullivan, Pamela C. and Sumner, Sandra M. and Sun, Fengwu and Sunnquist, Benjamin Dale and Swade, Daryl Allen and Swam, Michael S. and Swenton, Diane F. and Swoish, Robby A. and Litten, Oi In Tam and Tamas, Laszlo and Tao, Andrew and Taylor, David K. and Taylor, Joanna M. and Plate, Maurice te and Tea, Mason Van and Teague, Kelly K. and Telfer, Randal C. and Temim, Tea and Texter, Scott C. and Thatte, Deepashri G. and Thompson, Christopher Lee and Thompson, Linda M. and Thomson, Shaun R. and Thronson, Harley and Tierney, C. M. and Tikkanen, Tuomo and Tinnin, Lee and Tippet, William Thomas and Todd, Connor William and Tran, Hien D. and Trauger, John and Trejo, Edwin Gregorio and Truong, Justin Hoang Vinh and Tsukamoto, Christine L. and Tufail, Yasir and Tumlinson, Jason and Tustain, Samuel and Tyra, Harrison and Ubeda, Leonardo and Underwood, Kelli and Uzzo, Michael A. and Vaclavik, Steven and Valenduc, Frida and Valenti, Jeff A. and Campen, Julie Van and Wetering, Inge van de and Marel, Roeland P. Van Der and Haarlem, Remy van and Vandenbussche, Bart and Dishoeck, Ewine F. van and Vanterpool, Dona D. and Vernoy, Michael R. and Costas, Maria Begoña Vila and Volk, Kevin and Voorzaat, Piet and Voyton, Mark F. and Vydra, Ekaterina and Waddy, Darryl J. and Waelkens, Christoffel and Wahlgren, Glenn Michael and Jr, Frederick E. Walker and Wander, Michel and Warfield, Christine K. and Warner, Gerald and Wasiak, Francis C. and Wasiak, Matthew F. and Wehner, James and Weiler, Kevin R. and Weilert, Mark and Weiss, Stanley B. and Wells, Martyn and Welty, Alan D. and Wheate, Lauren and Wheeler, Thomas P. and White, Christy L. and Whitehouse, Paul and Whiteleather, Jennifer Margaret and Whitman, William Russell and Williams, Christina C. and Willmer, Christopher N. A. and Willott, Chris J. and Willoughby, Scott P. and Wilson, Andrew and Wilson, Debra and Wilson, Donna V. and Windhorst, Rogier and Wislowski, Emily Christine and Wolfe, David J. and Wolfe, Michael A. and Wolff, Schuyler and Wondel, Amancio and Woo, Cindy and Woods, Robert T. and Worden, Elaine and Workman, William and Wright, Gillian S. and Wu, Carl and Wu, Chi-Rai and Wun, Dakin D. and Wymer, Kristen B. and Yadetie, Thomas and Yan, Isabelle C. and Yang, Keith C. and Yates, Kayla L. and Yeager, Christopher R. and Yerger, Ethan John and Young, Erick T. and Young, Gary and Yu, Gene and Yu, Susan and Zak, Dean S. and Zeidler, Peter and Zepp, Robert and Zhou, Julia and Zincke, Christian A. and Zonak, Stephanie and Zondag, Elisabeth}, 
journal = {Publications of the Astronomical Society of the Pacific}, 
issn = {0004-6280}, 
doi = {10.1088/1538-3873/acd1b5}, 
eprint = {2304.04869}, 
pages = {068001}, 
number = {1048}, 
volume = {135}
}

@article{Murray.2010f1n, 
year = {2010}, 
title = {{The Disruption of Giant Molecular Clouds by Radiation Pressure \& the Efficiency of Star Formation in Galaxies}}, 
author = {Murray, Norman and Quataert, Eliot and Thompson, Todd A.}, 
journal = {ApJ}, 
doi = {10.1088/0004-637x/709/1/191}, 
eprint = {0906.5358}, 
pages = {191--209}, 
number = {1}, 
volume = {709}
}

@article{Vink.2001, 
year = {2001}, 
title = {{Mass-loss predictions for O and B stars as a function of metallicity}}, 
author = {{Vink}, J.~S. and {de Koter}, A. and {Lamers}, H.~J.~G.~L.~M.},
journal = {\aap}, 
doi = {10.1051/0004-6361:20010127}, 
eprint = {astro-ph/0101509}, 
pages = {574--588}, 
volume = {369}
}

@article{Okamoto.2008, 
year = {2008}, 
title = {{Mass loss of galaxies due to an ultraviolet background}}, 
author = {Okamoto, Takashi and Gao, Liang and Theuns, Tom}, 
journal = {MNRAS}, 
doi = {10.1111/j.1365-2966.2008.13830.x}, 
eprint = {0806.0378}, 
pages = {920--928}, 
number = {3}, 
volume = {390}
}

@article{Gnedin.2000, 
year = {2000}, 
title = {{Effect of Reionization on Structure Formation in the Universe}}, 
author = {Gnedin, Nickolay, Y.}, 
journal = {ApJ}, 
doi = {10.1086/317042}, 
eprint = {astro-ph/0002151}, 
pages = {535--541}, 
number = {2}, 
volume = {542}
}

@article{Faucher-Giguère.2020, 
year = {2020}, 
title = {{A cosmic UV/X-ray background model update}}, 
author = {Faucher-Giguère, Claude-André}, 
journal = {MNRAS}, 
doi = {10.1093/mnras/staa302}, 
eprint = {1903.08657}, 
pages = {1614--1632}, 
number = {2}, 
volume = {493}
}

@article{Krumholz.2009, 
year = {2009}, 
title = {{The Dynamics of Radiation-pressure-dominated H II Regions}}, 
author = {Krumholz, Mark R. and Matzner, Christopher D.}, 
journal = {ApJ}, 
doi = {10.1088/0004-637x/703/2/1352}, 
eprint = {0906.4343}, 
pages = {1352--1362}, 
number = {2}, 
volume = {703}
}

@article{Skinner.2015, 
year = {2015}, 
title = {{Numerical Simulations of Turbulent Molecular Clouds Regulated by Reprocessed Radiation Feedback from Nascent Super Star Clusters}}, 
author = {Skinner, M. Aaron and Ostriker, Eve C.}, 
journal = {ApJ}, 
doi = {10.1088/0004-637x/809/2/187}, 
eprint = {1507.06366}, 
pages = {187}, 
number = {2}, 
volume = {809}
}

@article{Lancaster.2021, 
year = {2021}, 
title = {{Efficiently Cooled Stellar Wind Bubbles in Turbulent Clouds. I. Fractal Theory and Application to Star-forming Clouds}}, 
author = {Lancaster, Lachlan and Ostriker, Eve C. and Kim, Jeong-Gyu and Kim, Chang-Goo}, 
journal = {ApJ}, 
doi = {10.3847/1538-4357/abf8ab}, 
eprint = {2104.07691}, 
pages = {89}, 
number = {2}, 
volume = {914}
}

@article{Donnan.2026, 
year = {2026}, 
title = {{Spectroscopic Confirmation of a Large and Luminous Galaxy with Weak Emission Lines at z = 13.53}}, 
author = {Donnan, Callum T. and McLeod, Derek J. and McLure, Ross J. and Dunlop, James S. and Cullen, Fergus and Dickinson, Mark and Haro, Pablo Arrabal and Taylor, Anthony J. and Bondestam, Cecilia and Liu, Feng-Yuan and Arellano-Córdova, Karla Z. and Barrufet, Laia and Begley, Ryan and Carnall, Adam C. and Golawska, Hanna and Leung, Ho-Hin and Scholte, Dirk and Stanton, Thomas M.}, 
journal = {ApJ}, 
issn = {0004-637X}, 
doi = {10.3847/1538-4357/ae5c05}, 
pages = {134}, 
number = {2}, 
volume = {1002}
}

%%%%%%%%%%%%%%%%%%%%%%%%%%%%%%%%%%%%%%%%%%%%%%%%%%

%%%%%%%%%%%%%%%%% APPENDICES %%%%%%%%%%%%%%%%%%%%%

\appendix

\section{The VESTRAL galaxy population beyond the centrals of the zoom targets}
\label{app:sample}

Each VESTRAL zoom-in region contains, besides its target halo and hence central galaxy, many other central and satellite galaxies. In this paper, we focus on all VESTRAL central galaxies with stellar mass $\geq 10^4$\MSUN, so long as they are not contaminated (Section~\ref{sec:methods_selection}), and on their progenitors, irrespective of their central or satellite status (Section~\ref{sec:results_history}), down to $\geq 10^2$\MSUN.

The eight redshifts of our stacks, $z=5.5$, 6.5, 7.5, 8.5, 10, 11.5, 13 and 15, correspond to cosmic times of about 1040, 840, 700, 590, 470, 390, 330 and 270\MYR and to snapshots 397, 348, 305, 267, 216, 172, 134 and 88: each is about 20 per cent older than the previous one ($\Delta\log t\simeq0.08$\,dex). A sample restricted to the main progenitors of the 40 galaxies of $z=5.5$ would provide at most $40\times8=320$ entries; our stacks contain 363, because the number of central galaxies peaks at $z\sim7.5$--8.5, when the zooms contain more than twice as many centrals as at $z=5.5$, most of which later merge with, or become satellites of, the main progenitors.

Table~\ref{tab:sample} lists, for each zoom, the number of galaxies of our sample at each of the eight redshifts of the stacks, the number of nucleated ones and the resolution level used, together with the halo and stellar masses of the target galaxy at $z=5.5$. The two most massive zooms, h1958 and h5072, contribute 251 of the 363 galaxies, mostly at L14, and hence dominate the low-mass end of all the stacked statistics; the least massive zooms contribute only their target galaxy and, at most, one neighbour.

The dark-matter-free stellar systems excluded from our sample (Section~\ref{sec:methods_selection}) have stellar masses equal to their total masses, of $10^{3}$--$2\times10^{4}$\MSUN, and stellar half-mass radii of 0.06--3.4\PC: they are compact star clusters, with no dark-matter halo, that are the centrals of their own small FoF groups. They are found at $z\leq10$, mostly at $z=6.5$--8.5, in seven of the eleven zooms, and none of them would be classified as nucleated. 

\begin{table*}
\centering
\caption{\textbf{The VESTRAL galaxy sample.} For each zoom-in region: total mass of the target halo, \Mtwoc, and stellar mass of its central galaxy, \Mstars, at $z=5.5$; then, at each of the eight redshifts of our stacks, the number of central, uncontaminated galaxies with \Mstars$\geq10^4$\MSUN and bound dark matter (Section~\ref{sec:methods_selection}), the number of nucleated ones in parentheses, and the adopted resolution level. Last columns: totals over all redshifts, and number of secure NSCs.}
\label{tab:sample}
\footnotesize\setlength{\tabcolsep}{3pt}
\begin{tabular}{lcc|cccccccc|cc}
\hline
Zoom & $\log M_{\rm 200c}$ & $\log M_{\rm stars}$ & \multicolumn{8}{c|}{$N_{\rm gal}$ ($N_{\rm NSC}$)$_{\rm level}$ at $z=$} & $N_{\rm gal}$ ($N_{\rm NSC}$) & $N_{\rm NSC,secure}$\\
 & [M$_\odot$] & [M$_\odot$] & 5.5 & 6.5 & 7.5 & 8.5 & 10 & 11.5 & 13 & 15 & & \\
\hline
h1958 & 10.10 & 8.65 & 15 (6)$_{14}$ & 22 (7)$_{14}$ & 38 (13)$_{14}$ & 39 (12)$_{14}$ & 26 (11)$_{14}$ & 11 (7)$_{15}$ & 6 (2)$_{15}$ & 6 (4)$_{15}$ & 163 (62) & 38\\
h5072 & 10.04 & 8.47 & 7 (4)$_{14}$ & 15 (5)$_{14}$ & 17 (9)$_{14}$ & 20 (6)$_{14}$ & 9 (2)$_{15}$ & 10 (3)$_{15}$ & 9 (2)$_{15}$ & 1 (0)$_{16}$ & 88 (31) & 19\\
h15581 & 9.58 & 7.46 & 4 (3)$_{15}$ & 5 (3)$_{15}$ & 7 (5)$_{15}$ & 6 (5)$_{15}$ & 4 (3)$_{15}$ & 2 (1)$_{16}$ & 1 (1)$_{16}$ & -- & 29 (21) & 14\\
h23908 & 9.53 & 7.72 & 3 (3)$_{15}$ & 4 (2)$_{15}$ & 3 (3)$_{15}$ & 5 (3)$_{15}$ & 3 (1)$_{15}$ & 2 (1)$_{15}$ & 1 (0)$_{16}$ & 1 (1)$_{16}$ & 22 (14) & 6\\
h31619 & 9.02 & 7.08 & 4 (3)$_{15}$ & 4 (2)$_{15}$ & 5 (4)$_{15}$ & 5 (1)$_{15}$ & 2 (2)$_{15}$ & 1 (0)$_{16}$ & -- & -- & 21 (12) & 8\\
h73172 & 9.09 & 7.65 & 2 (1)$_{15}$ & 3 (2)$_{15}$ & 4 (3)$_{15}$ & 5 (1)$_{15}$ & -- & 1 (0)$_{16}$ & -- & -- & 15 (7) & 2\\
h219612 & 8.68 & 6.69 & 1 (0)$_{16}$ & 1 (0)$_{16}$ & 1 (1)$_{16}$ & 1 (0)$_{16}$ & 1 (0)$_{16}$ & 2 (0)$_{16}$ & 1 (1)$_{16}$ & -- & 8 (2) & 1\\
h311384 & 8.54 & 6.35 & 1 (1)$_{16}$ & 1 (1)$_{16}$ & 1 (1)$_{16}$ & 1 (0)$_{16}$ & 1 (1)$_{16}$ & -- & 1 (0)$_{16}$ & -- & 6 (4) & 3\\
h446076 & 8.18 & 5.35 & 1 (1)$_{16}$ & 1 (1)$_{16}$ & 1 (0)$_{16}$ & -- & -- & -- & -- & -- & 3 (2) & 1\\
h539722 & 8.37 & 5.58 & 1 (0)$_{16}$ & 1 (1)$_{16}$ & 1 (1)$_{16}$ & 1 (1)$_{16}$ & 1 (0)$_{16}$ & 1 (0)$_{16}$ & -- & -- & 6 (3) & 3\\
h844537 & 8.03 & 4.95 & 1 (0)$_{16}$ & -- & 1 (0)$_{16}$ & -- & -- & -- & -- & -- & 2 (0) & 0\\
\hline
All & & & 40 (22) & 57 (24) & 79 (40) & 83 (29) & 47 (20) & 30 (12) & 19 (6) & 8 (5) & 363 (158) & 95\\
\hline
\end{tabular}
\end{table*}

\section{Details and robustness of the NSC identification}
\label{app:robustness}

\paragraph*{Profiles and fits.} The profiles of Section~\ref{sec:methods_nucleated} have logarithmically spaced radial bins between 1\PC and 1\KPC: 100 bins between 1 and 20\PC and 101 between 20 and 1000\PC, i.e. about 60--80 bins per dex. We fit only the bins above a minimum surface density of 0.1\MSUNPC, by minimising the residuals in $\log\Sigma$, with equally weighted bins, and allow the S\'ersic indices to vary between 0.3 and 8. 
The profiles are stored together with the fits and with the number of star particles in each bin, so that all the profiles shown in this paper are those that we fit.

\paragraph*{Thresholds of the classification.} The nine conditions of Section~\ref{sec:methods_nucleated} are implemented as follows.
\begin{enumerate}
    \item Both the single and the double S\'ersic fits exist and have converged.
    \item The best-fit \Reone and $n_1$ do not lie on the bounds of the fit. We do not require the inner normalisation $\Sigma_{\rm e,1}$ to be unbound, because it is expected to reach its bound when the fitted range covers the inner component only partially.
    \item The Bayesian information criterion favours the double over the single S\'ersic model by \dBIC$\equiv {\rm BIC}_{\rm single} - {\rm BIC}_{\rm double} > 10$, which penalises the three additional parameters.
    \item \Reone$< 50$\PC, the maximum size of NSCs in the local Universe \citep{Neumayer.2020}.
    \item \Retwo/\Reone$> 3$, so that the inner component does not merely describe a second view of the same structure.
    \item The profiles of the two components cross within the fitted range, from inner to outer dominance; the outermost such crossing defines \rNSC.
    \item The inner component exceeds the outer one in at least 10 of the fitted radial bins.
    \item The outer component exceeds the inner one in at least 30 of the fitted radial bins.
    \item The S\'ersic index of the outer component is not at the lower bound of the fit, $n_2>0.3$.
\end{enumerate}

\paragraph*{Motivations.} These choices and limits are motivated as follows.  A double S\'ersic profile can be statistically preferred over a single one without describing a nucleus embedded in a host. This happens, in particular, when one of the two components is supported by only a handful of radial bins: either the inner component describes a few central points, or the outer one describes a few points in the outskirts, close to the minimum surface density of the fit, so that the inner component in fact describes the whole galaxy. Conditions 7 and 8 reject such decompositions. Their thresholds differ because the two components play different roles: nuclei are compact and, at face value, can dominate only the innermost few parsecs of the profile, whereas a host galaxy must be supported over a substantial range of radii. Both thresholds are expressed in fitted bins, i.e. they quantify the amount of data supporting each component, and hence depend on the adopted binning and on the minimum surface density of the fit, which preferentially removes bins in the outskirts. Similarly, outer components with a S\'ersic index at the lower bound of the fit (condition 9) typically describe a floor of scattered particles at large radii rather than a host galaxy. Condition 6 ensures that every nucleated galaxy hosts an NSC of well-defined extent, and condition 4 that the inner component is actually compact. 

We have inspected by eye the profiles and decompositions of all the galaxies of our sample and of a subset of the snapshots along the main progenitor branches: this inspection guided the choice of the conditions above, including the adopted threshold values, and returns a pure and rather complete classification. In the final implementation, of the 363 instances of the stack sample, our algorithm returns 158 nucleated galaxies (95 secure and 63 tentative) and 205 non-nucleated ones.

\paragraph*{Secure and tentative NSCs.} An NSC is tentative if any of the following holds: \Reone is smaller than the innermost fitted radius, i.e. the half-mass radius of the inner component lies where there are no data ($<1$\PC) and its parameters are extrapolated; \Retwo is at a bound of the fit; $n_2$ is at the upper bound of the fit; or the profiles of the two components cross more than once from inner to outer dominance. All other NSCs are secure. These flags quantify how well the decomposition is constrained and do not change the classification. At L16, where the stellar softening is $\lesssim0.06$\PC, inner components with \Reone below 1\PC are nonetheless resolved, with \Reone of several, and mostly more than ten, stellar gravitational softening lengths. The 2 of the 3 tentative NSCs at L16 that are tentative only for this reason (stack sample) are hence tentative because of the fitted range rather than because of the resolution, and could be considered secure. 
%At L14 and L15, instead, such inner components are smaller than the stellar softening, and the tentative label stands.

\paragraph*{Inspections.} Upon visual inspection, 15 of the nucleated galaxies (10 secure and 5 tentative, i.e. about 9 per cent) should not have been classified as such. In these cases, the two S\'ersic components are not distinct in shape: their sum shows no real shoulder, i.e. no flattening of the profile where the inner component gives way to the outer one, and the resulting NSCs are unusually extended ($r_{\rm NSC} \simeq 20$--$40$\,pc). These are almost exclusively low-mass hosts (13 out of 15 with $M_* < 10^5\,\rm M_\odot$) with nearly single power-law profiles. A more refined analysis of the distinctness of the two components, e.g. a condition on the presence of a shoulder in the logarithmic slope of the total profile, could alleviate these cases in future work.

Among the algorithmically non-nucleated galaxies, we would instead have classified 16 (about 8 per cent) as nucleated. These are preferentially more massive hosts (9 out of 16 with $M_* \geq 10^{5.5}\,\rm M_\odot$), where a compact cusp or core within a few parsecs sits clearly above a disc-like plateau and the double S\'ersic fit is strongly preferred ($\Delta{\rm BIC} \sim 20$--$150$), but where the inner S\'ersic size or index lands at the edge of the allowed range (12 out of 16 cases) or the inner component dominates too few radial bins. A further 85 profiles (51 nucleated, mostly tentative, and 34 non-nucleated) remain ambiguous by eye: typically, noisy power laws in hosts with $M_* \lesssim 10^5\,\rm M_\odot$ or central excesses confined to the innermost 1--2\,pc and supported by only a few radial bins.

We confirm that the two types of misclassifications largely compensate each other in number: correcting them would change the number of nucleated galaxies from 158 to 159 and, at $z=5.5$ (one false positive and one false negative), would leave the nucleated fraction unchanged. Our results on the occurrence of NSCs are therefore robust against the residual impurity and incompleteness of the classification.

\section{Measured quantities: definitions and alternatives}
\label{app:definitions}

\begin{table*}
\centering
\caption{\textbf{Quantities measured for VESTRAL NSCs and their hosts.} All quantities are measured around the \textsc{subfind} position of the galaxy, on the \textsc{subfind}-bound stars, in the projection along the $z$ axis of the simulation box where projected. Unless stated otherwise, the size and mass of an NSC are \rNSC and \MNSC, and its birth is the start of its first nucleated stretch of at least 20\MYR.}
\label{tab:quantities}
\small
\begin{tabular}{p{3.6cm}p{2.3cm}p{10.4cm}}
\hline
Quantity & Symbol & Definition\\
\hline
\multicolumn{3}{l}{\textit{Centre}}\\
Galaxy centre & -- & \textsc{subfind} position, i.e. most bound particle\\
\multicolumn{3}{l}{}\\    % empty line between the sets of quantities
\multicolumn{3}{l}{\textit{NSC sizes}}\\
Crossing radius & \rNSC & outermost radius at which the inner and outer S\'ersic components cross, from inner to outer dominance\\
Effective radius & \Reone & projected half-mass radius of the inner S\'ersic component\\
3D half-mass radius & \rhalf & 3D half-mass radius of the stars within a sphere of radius \rNSC\\
\multicolumn{3}{l}{}\\    % empty line between the sets of quantities
\multicolumn{3}{l}{\textit{NSC masses and surface densities}}\\
NSC mass & \MNSC & mass of the stars within a 3D sphere of radius \rNSC (``3D mass'' in Figs.~\ref{fig:jwst} and \ref{fig:jwst_radius})\\
Projected particle mass & $2M_{\rm 2D}(<R_{\rm e,1})$ & twice the projected stellar mass within \Reone, after subtracting the outer S\'ersic component$^{a}$ (``$2\times$2D mass'')\\
S\'ersic mass & $M_{\rm Sersic,1}$ & total mass of the inner S\'ersic component, i.e. integral to infinity of its best-fit projected profile (``S\'ersic total'')\\
Effective surface density & \SigmaE & $M_{\rm 2D}(<R_{\rm e,1})/(\pi R_{\rm e,1}^2)$; for the other half-mass pairings, $M/(2\pi R^2)$; for \rNSC, the mean surface density within it, $M_{\rm NSC}/(\pi r_{\rm NSC}^2)$\\
\multicolumn{3}{l}{}\\    % empty line between the sets of quantities
\multicolumn{3}{l}{\textit{NSC stellar populations and contents} (stars within \rNSC, at least 10 star particles)}\\
Stellar ages & -- & mass-weighted median and 5th, 16th, 84th, 95th percentiles\\
Iron abundance & [Fe/H] & as ages; relative to \citet{Asplund.2009}, $\log_{10}(N_{\rm Fe}/N_{\rm H})_\odot=7.50-12$; full snapshots only\\
Spreads & -- & half of the 16th--84th percentile ranges of ages and [Fe/H]$^{b}$\\
NSC--host offsets & -- & NSC median minus host median; host = bound stars outside \rNSC (at least 10 star particles)\\
Stellar contents & -- & initial (birth) stellar mass; surviving massive stars, white dwarfs, neutron stars, stellar-mass black holes\\
\multicolumn{3}{l}{}\\    % empty line between the sets of quantities
\multicolumn{3}{l}{\textit{Hosts}}\\
Stellar mass & \Mstars & total \textsc{subfind}-bound stellar mass, no aperture\\
Stellar half-mass radius & $r_{1/2,\star}$ & 3D half-mass radius of the \textsc{subfind}-bound stars\\
Halo mass & \Mtwoc & total mass of the host FoF group within $R_{\rm 200c}$, the radius enclosing a mean density of 200 times the critical density\\
Virial temperature & \Tvir & $\mu m_{\rm p} G M_{\rm 200c}/(2 k_{\rm B} R_{\rm 200c})$, with $\mu = 1.22$ (neutral primordial gas)\\
\multicolumn{3}{l}{}\\    % empty line between the sets of quantities
\multicolumn{3}{l}{\textit{Histories} (along the main progenitor branches)}\\
Host formation & -- & first star of the galaxy; also first snapshot with \Mstars$\geq10^3$\MSUN\\
First identification & -- & first nucleated snapshot\\
NSC birth & -- & start of the first stretch of $\geq20$\MYR nucleated at every snapshot\\
%Assembly time & -- & time after which the projected stellar mass within \rNSC($z=5.5$) stays above half of its value at $z=5.5$\\
\hline
\multicolumn{3}{p{16.9cm}}{\footnotesize $^{a}$ \Reone is a half-mass radius: half of the projected mass of the inner component lies within it, so that twice the particle mass within \Reone estimates the total mass of the NSC, as the total masses quoted by observers together with their effective radii. The factor of 2 moves these NSCs along the mass axis only: their surface density, $2M_{\rm 2D}(<R_{\rm e,1})/(2\pi R_{\rm e,1}^2)$, is unaffected by it. This pairing of size and mass is the most appropriate for the comparison with observations.}\\
\multicolumn{3}{p{16.9cm}}{\footnotesize $^{b}$ For NSCs whose lower [Fe/H] percentile falls on iron-free stars, the [Fe/H] spread cannot be measured: these are shown as lower limits.}\\
\end{tabular}
\end{table*}

Table~\ref{tab:quantities} lists all the quantities that we measure for the NSCs and their hosts, at every snapshot at which they are classified, and along the main progenitor branches of the galaxies.

\paragraph*{Centres.} To test our fiducial centre, we have also measured, for all galaxies at all snapshots, two stellar centres: the mass-weighted centre of the 32 most bound star particles, and the centre returned by a shrinking-sphere algorithm on the bound stars, started from the \textsc{subfind} position and stopped when the sphere contains 1 per cent of the stars. For the target galaxies at $z=5.5$, the three centres agree to within $\sim0.4$\PC,i.e. within the innermost fitted radius, in 18 of the 23 zoom-in simulations that we have tested (11 haloes at up to three resolution levels), and in general to within a few tenths of a parsec for all galaxies sampled by more than ten star particles, with a floor that scales with resolution.

The centre is less well defined during mergers and other galaxy-wide events, when the profiles measured around the \textsc{subfind} position can show transient central dips (Appendix~\ref{app:trees}), and in a few disturbed galaxies of $10^5$--$10^{6.5}$\MSUN in stars. The most extreme case is the target galaxy of h539722 at L16: from $z\simeq7$ onwards, its nucleus, compact and well defined at earlier times, becomes a separate \textsc{subfind} object on an orbit of tens of parsecs around the centre of its host, so that the galaxy is not classified as nucleated at $z=5.5$ (Fig.~\ref{fig:profiles}). A recentring of the profile would not solve this case without following the branch of the NSC itself: the cluster is identified by \textsc{subfind} as a separate subhalo, whose stars are therefore not included in the profile of the host. We therefore keep the \textsc{subfind} position as our fiducial centre, and use the stellar centres only as diagnostics.

\paragraph*{Sizes and masses.} There is no unique way to assign a size and a mass to a stellar component that is embedded in a more extended one. Typically, \Reone$<$\rhalf$<$\rNSC. The fiducial, 3D mass eases the comparison with the properties of the host galaxies and haloes, which are also measured in 3D. The particle-based mass within \Reone agrees with it with a median ratio of 0.97. The total mass of the inner S\'ersic component agrees with the particle-based one for secure NSCs (median ratio of 1.0), but exceeds it by a median factor of 4 for tentative NSCs, and of $\sim30$ when \Reone$<0.5$\PC, as the model then places mass in extrapolated wings that the profile does not constrain.

\begin{figure*}
\centering
\includegraphics[width=0.24\textwidth]{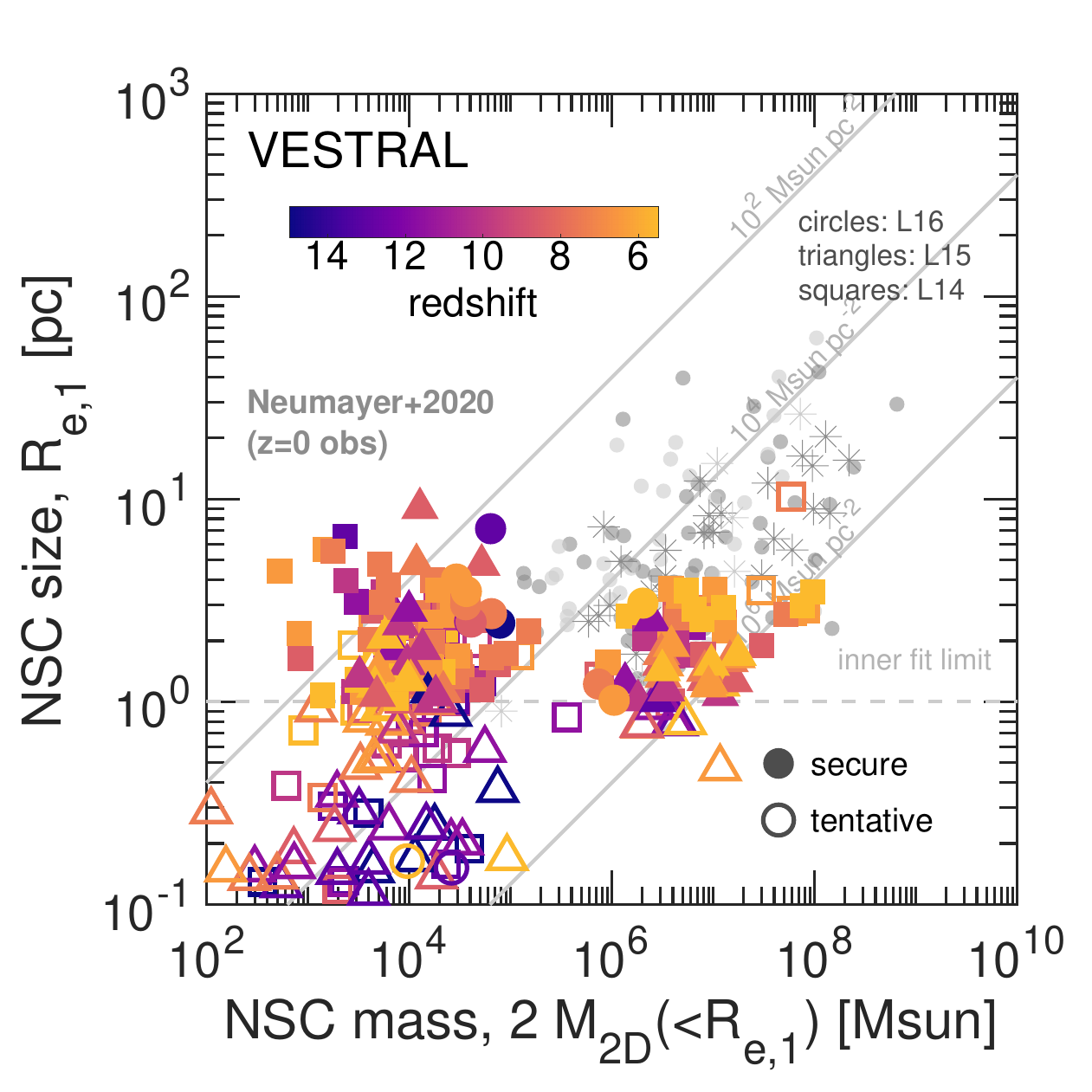}
\includegraphics[width=0.24\textwidth]{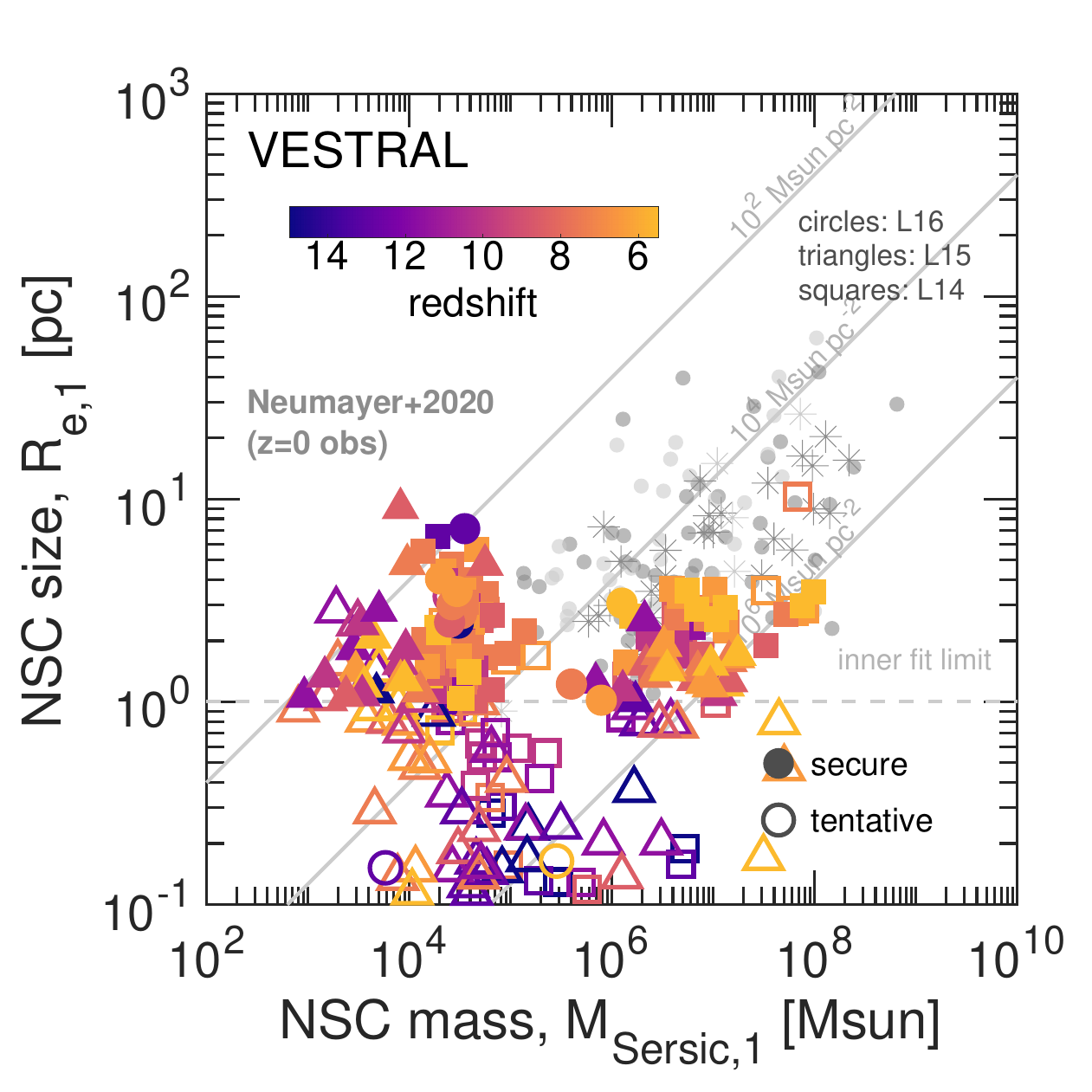}
\includegraphics[width=0.24\textwidth]{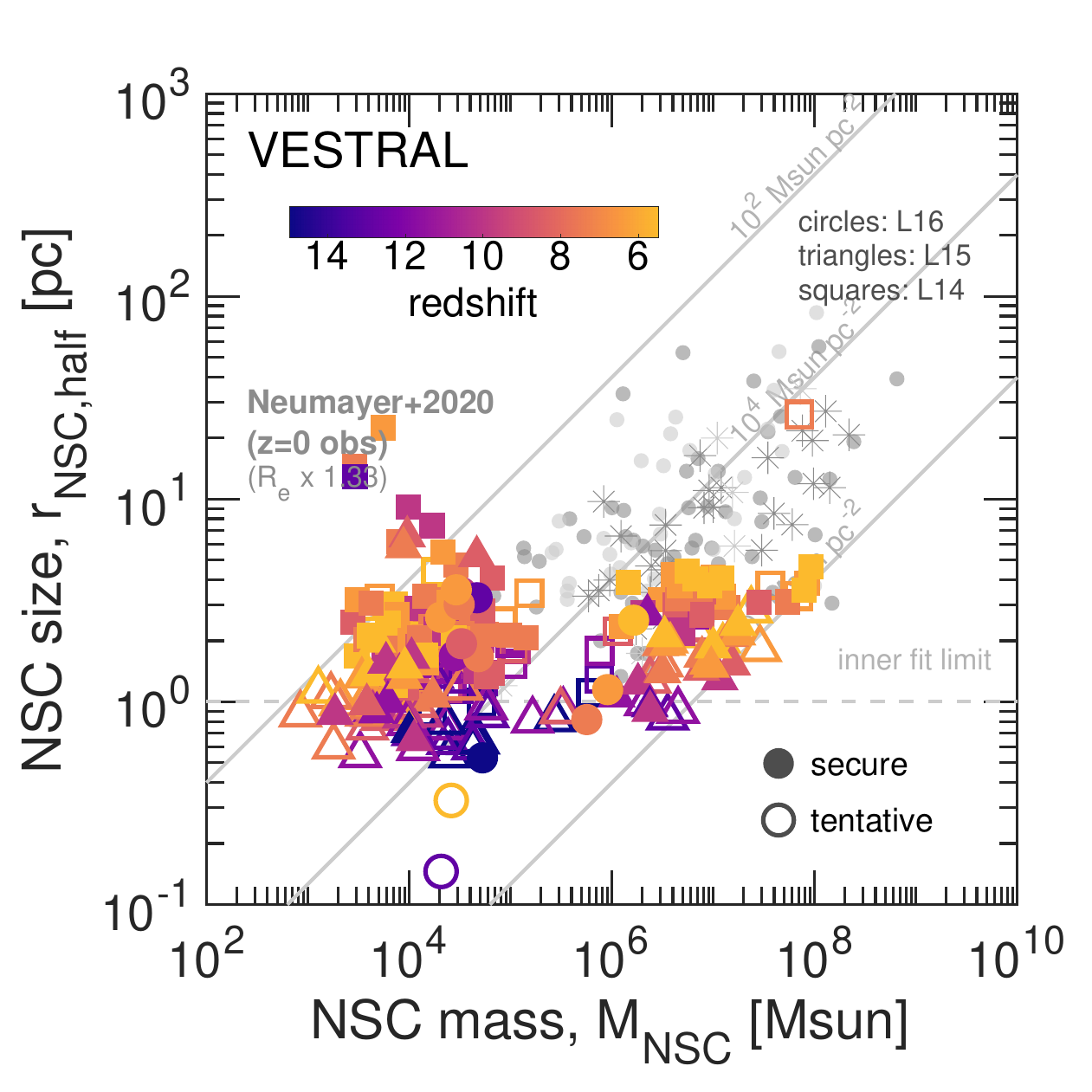}
\includegraphics[width=0.24\textwidth]{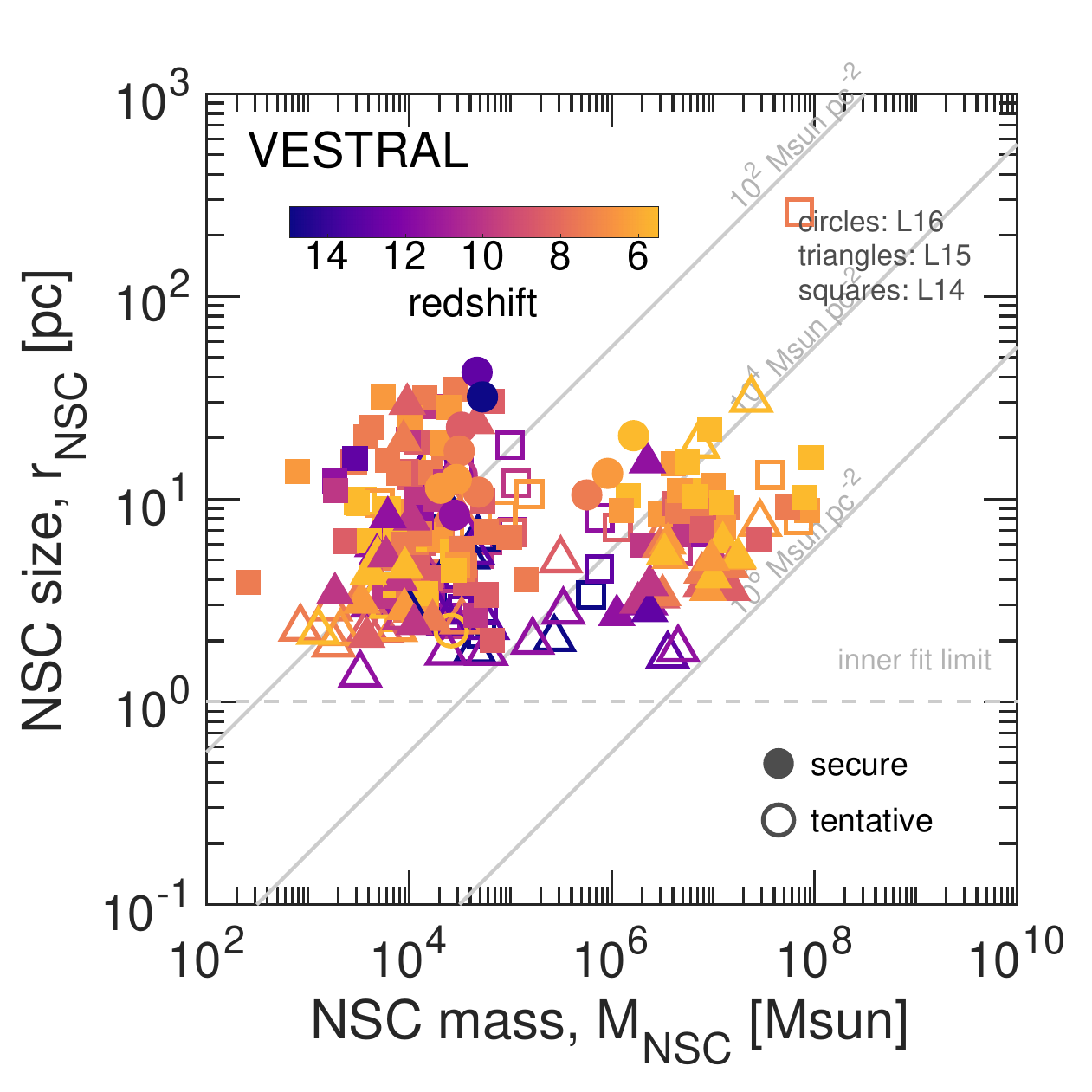}
\caption{\textbf{The two groups of VESTRAL NSCs are present for all our definitions of size and mass and at each resolution level: NSC sizes are of $\sim1$--3\PC for the half-mass radii and of a few to 20\PC for the crossing radius.}
We show the size--mass plane of VESTRAL NSCs at the eight redshifts of our stacks, $z=5.5$--15, from all available resolution levels (so that the same galaxy may appear more than once), for the four pairings of our size and mass definitions (Section~\ref{sec:methods_props}, Table~\ref{tab:quantities}). From left to right: projected effective radius of the inner S\'ersic component, \Reone, vs. twice the particle-based stellar mass within it, $2\,M_{\rm 2D}(<R_{\rm e,1})$, measured after subtracting the outer component -- the pairing best suited to the comparison with observations; \Reone vs. the total mass of the inner S\'ersic component; 3D half-mass radius of the stars within \rNSC, \rhalf, vs. the fiducial NSC mass \MNSC, i.e. the stellar mass within the 3D sphere of radius \rNSC; and \rNSC vs. \MNSC. Colours denote redshift; symbol shapes the resolution level (see legends); filled (open) symbols secure (tentative) NSCs. Grey symbols denote the $z=0$ NSCs of \citet{Neumayer.2020}, in the third panel converted to 3D sizes as $R_{\rm e}/0.75$; no observational comparison is possible for \rNSC, which is not a half-mass radius. Grey solid lines mark constant surface densities; the horizontal dashed line in the last panel marks the innermost radius of the S\'ersic fits of the VESTRAL profiles. One NSC, for which the particle-based mass within \Reone is not positive, is not shown in the first panel.}
\label{fig:app_alldefs_sizes}
\end{figure*}

\begin{figure*}
\centering
\includegraphics[width=0.24\textwidth]{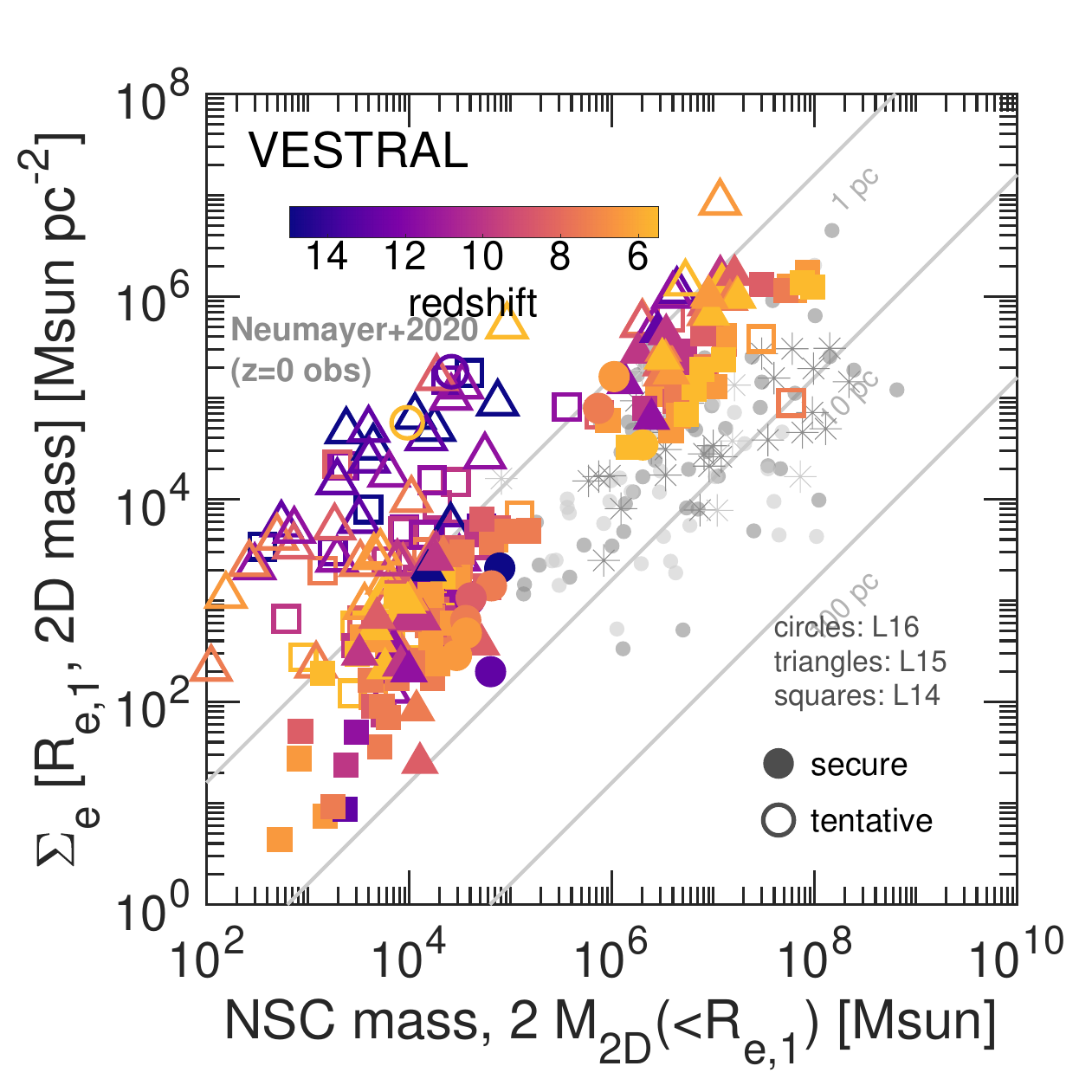}
\includegraphics[width=0.24\textwidth]{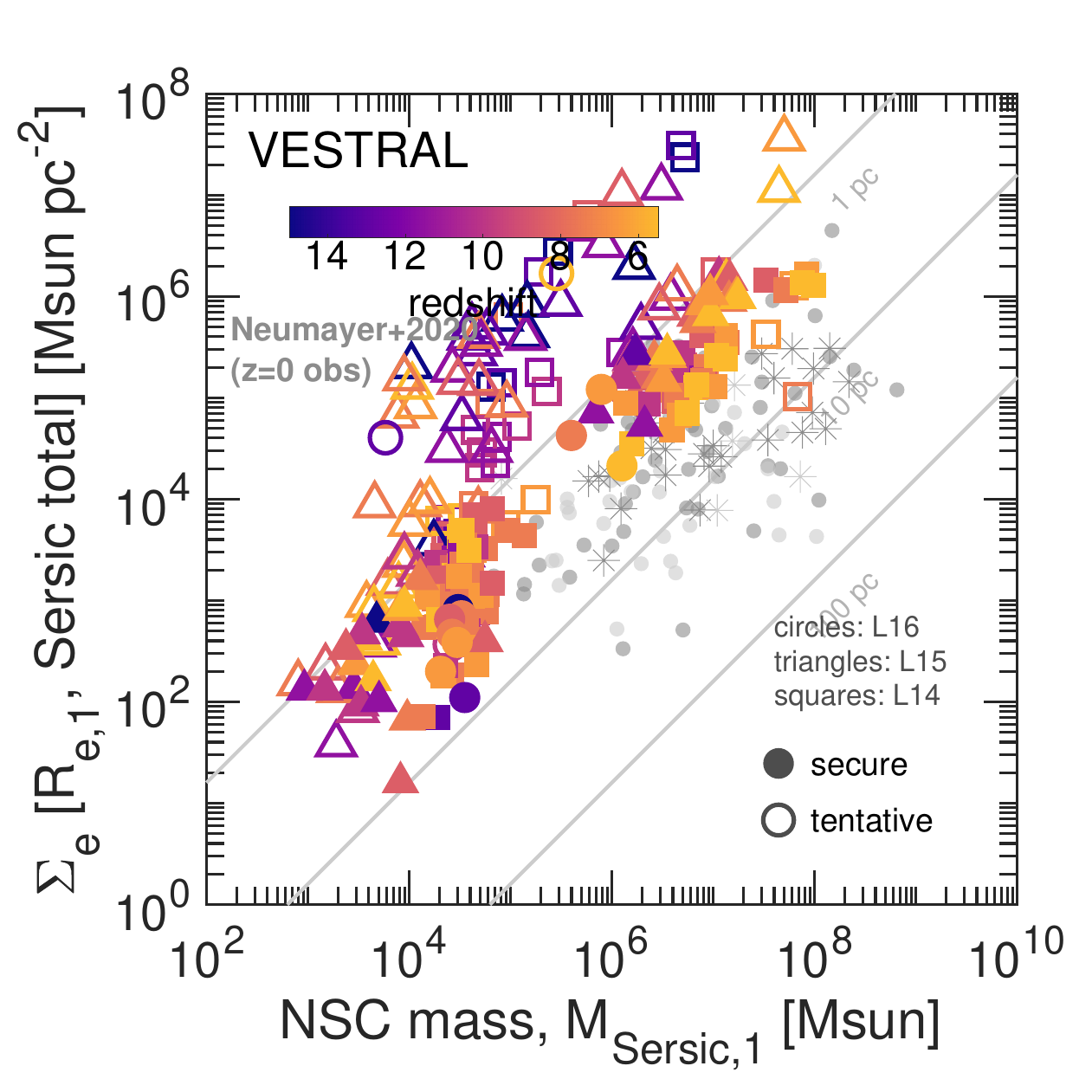}
\includegraphics[width=0.24\textwidth]{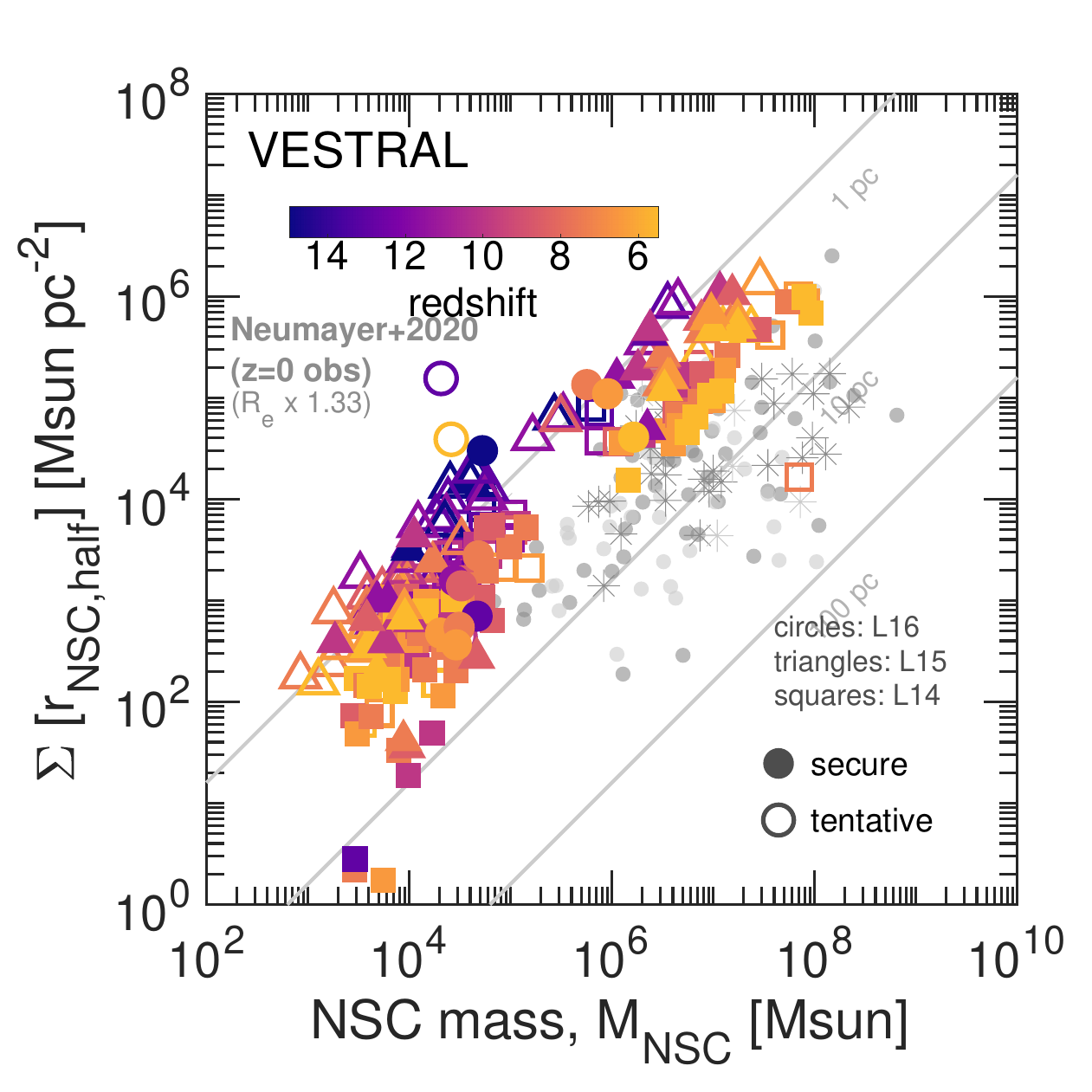}
\includegraphics[width=0.24\textwidth]{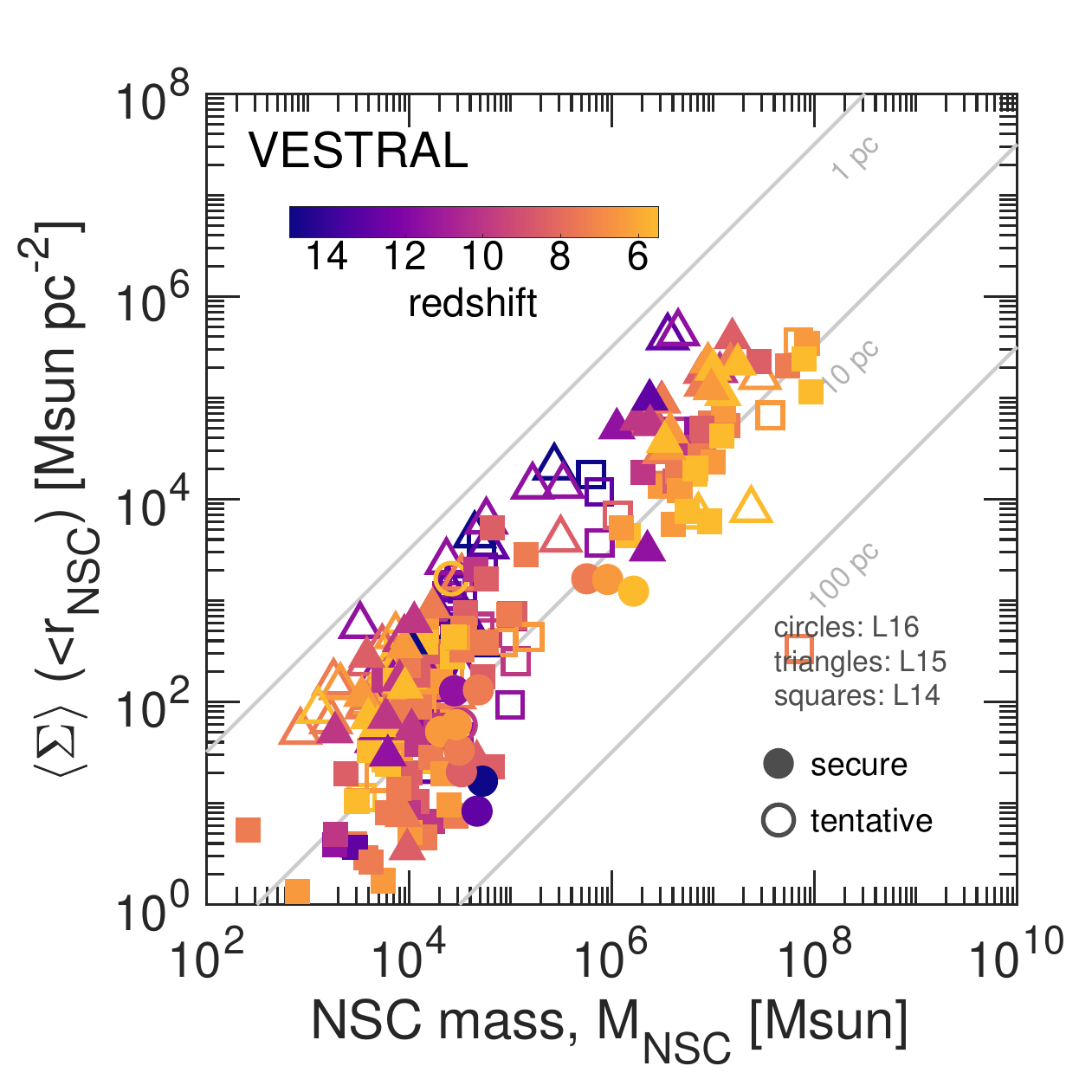}
\caption{\textbf{For all definitions of size and mass, the massive VESTRAL NSCs are denser than the $z=0$ NSCs of the same mass; the highest surface densities, of $10^7$--$10^8$\MSUNPC, come only from the extrapolated inner S\'ersic profiles.}
We plot the surface density--mass plane of VESTRAL NSCs as in Fig.~\ref{fig:app_alldefs_sizes} (all available resolution levels, at the redshifts of our stacks) for the same four pairings of size and mass as in Fig.~\ref{fig:app_alldefs_sizes}, from left to right: \SigmaE$=M_{\rm 2D}(<R_{\rm e,1})/(\pi R_{\rm e,1}^2)$ vs. $2\,M_{\rm 2D}(<R_{\rm e,1})$; $M_{\rm Sersic}/(2\pi R_{\rm e,1}^2)$ vs. the total mass of the inner S\'ersic component; $M_{\rm NSC}/(2\pi r_{\rm NSC,half}^2)$ vs. \MNSC; and the mean surface density within the crossing radius, $M_{\rm NSC}/(\pi r_{\rm NSC}^2)$, vs. \MNSC. Symbols, colours and grey $z=0$ NSCs as in Fig.~\ref{fig:app_alldefs_sizes}; in the third panel, the $z=0$ surface densities are those for $r_{\rm half,3D}=R_{\rm e}/0.75$. Grey solid lines mark constant radii.}
\label{fig:app_alldefs_sigmas}
\end{figure*}

In the main text, we characterise the structure of the NSCs with all four pairings of our sizes and masses at once (Figs.~\ref{fig:jwst} and \ref{fig:jwst_radius}). Here we show each of them separately, in the size--mass (Fig.~\ref{fig:app_alldefs_sizes}) and surface density--mass (Fig.~\ref{fig:app_alldefs_sigmas}) planes: \Reone with twice the particle-based stellar mass within it and with the total mass of the inner S\'ersic component; the 3D half-mass radius \rhalf with the fiducial mass \MNSC; and the crossing radius \rNSC with \MNSC. 

The masses of the inner S\'ersic components agree with the particle-based ones for secure NSCs, but exceed them for tentative NSCs and for the most compact components (\Reone$<0.5$\PC), which therefore show the highest surface densities in this pairing. 

The two groups of NSCs of Section~\ref{sec:results_demographics} are present for all definitions. Within the massive group, sizes grow with mass for all of them; within the low-mass group, a correlation appears only when the mass is measured within the size itself. 

Finally, for all definitions based on half-mass radii, about one fifth of the secure NSCs exceed the maximum stellar surface density observed in local dense stellar systems. The mean surface densities within \rNSC are lower, because \rNSC lies in the outskirts of the inner component (typically at about four times \Reone), and only a few NSCs (two secure) exceed that value; this quantity is however not directly comparable with the observed maximum, which is defined with half-mass radii.

\paragraph*{Birth times.} Along the main progenitor branch of each galaxy (see Appendix~\ref{app:trees}), we define two birth times of its NSC: the time of first identification, i.e. the first snapshot at which the galaxy is classified as nucleated (either secure or tentative), and the persistent birth time, i.e. the first snapshot from which the galaxy remains nucleated in all classified snapshots for at least 20\MYR; snapshots at which the galaxy cannot be classified are skipped. The persistence requirement on the NSC birth filters out the flickering of the classification from one snapshot to the next, which arises from noisy profiles, especially at early times and in low-mass galaxies. 20\MYR are several times the spacing of our snapshots, and longer than the time over which the first supernovae and the prompt expulsion of the gas from a newly formed cluster act ($\lesssim10$\MYR), so that the nucleus must survive the feedback of its own first stars; they are short compared with the time spanned by the main progenitor branches, of several hundred Myr, and hence limit the precision of the birth times to at most 20\MYR. This requirement is conservative: it may select against real nuclei whose classification flickers, but it also delays the birth of others. 

%Because a classification-based birth time can be affected by noise, we also measure the assembly time of the nucleus, which does not depend on the classification at all: it is the analogue, for the nucleus, of the half-mass formation time commonly used for haloes and galaxies.

\section{Stellar-based merger trees and history tools}
\label{app:trees}

To follow galaxies and their nuclei through time, we construct our own stellar-based merger trees, i.e. trees that link \textsc{subfind} objects across snapshots through their star particles, whose unique identifiers are preserved throughout the simulations (Section~\ref{sec:methods_sims}).

Starting from each galaxy of our sample at $z=5.5$, at every snapshot, full or mini, the star particles bound to the descendant are searched for at the previous snapshot, and the main progenitor is the \textsc{subfind} object that contains the largest number of them. We have verified that weighting the particles by mass returns the same main progenitors at essentially all snapshots. 

When a galaxy is temporarily missed by \textsc{subfind}, the link is carried over for up to three snapshots. Secondary progenitors, i.e. other objects that contribute at least 1 per cent of the stars of the descendant, are identified at every snapshot but not followed back in time; we classify them as genuine mergers, exchanges of stars, or fragments of the main progenitor that \textsc{subfind} temporarily splits. 
At every step, we store diagnostics of the link, i.e. the fraction of the stars of the descendant that are found at the previous snapshot and the fraction of these that are in the main progenitor, together with the links based on the mass and on the innermost stars, and we flag main progenitors that are contaminated by low-resolution dark matter (Section~\ref{sec:results_history}). 
%In the same way, we construct descendant trees, which follow each galaxy forward in time, from any snapshot to the end of the simulations. % \tbd{descendant trees: one sentence on the main-descendant rule once the descendant-branch analysis is in}

Along the main progenitor branches, we then measure at every snapshot: the stellar surface density profile of the main progenitor and its single and double S\'ersic fits, exactly as in Section~\ref{sec:fitting}; the classification of Section~\ref{sec:methods_nucleated}, applied snapshot by snapshot, with no information on the past or future of the galaxy; and the NSC properties of Section~\ref{sec:methods_props}, the stellar populations only at full snapshots. From these, we derive the birth times of the NSCs and the assembly times of their nuclei (Section~\ref{sec:methods_props}), and the maps of the stellar surface density profiles vs. time of Fig.~\ref{fig:profiles_histories}.

\paragraph*{Limits of the classification along the branches.} Classifying each snapshot on its own shows where two-component fits to noisy profiles break down. In low-mass galaxies and at early times, the central few parsecs contain only a handful of star particles, and the classification flickers at all resolution levels. During mergers, the centre can be ill defined and an incoming galaxy can be fitted as the inner component (Appendix~\ref{app:definitions}); together with miscentring, starburst-driven expansion, wandering clumps and tidal heating, this can also produce the central dips seen in some histories. 
In some massive galaxies, the inner component also absorbs a shoulder that grows around the core, so that \rNSC increases with time (e.g. h31619, better described by three components). Finally, a few dense cores are missed, e.g. in h539722, whose nucleus orbits off-centre (Section~\ref{sec:results_presentation}).

\section{Considerations on numerical resolution}
\label{app:resolution}

The resolution of VESTRAL is what makes the study of NSCs possible (Section~\ref{sec:disc_robustness}). Here we show that the nucleated fractions are converged above $\sim10^5$\MSUN in stars at all levels, and from $\sim10^4$\MSUN at L15 and L16, and that the sizes of the NSCs do not scale with the stellar gravitational softening. We do not expect them to a priori: the sizes of stellar systems result from many concurrent physical processes (Section~\ref{sec:results_props_struct}). Still, the smallest NSCs at L14 and L15 levels have sizes comparable to the stellar softening length, so we test this explicitly by comparing the sizes of NSCs of similar mass, and of the same NSCs, across resolution levels. 

\begin{figure}
\centering
\includegraphics[width=0.4\textwidth, trim=0 20 0 0, clip]{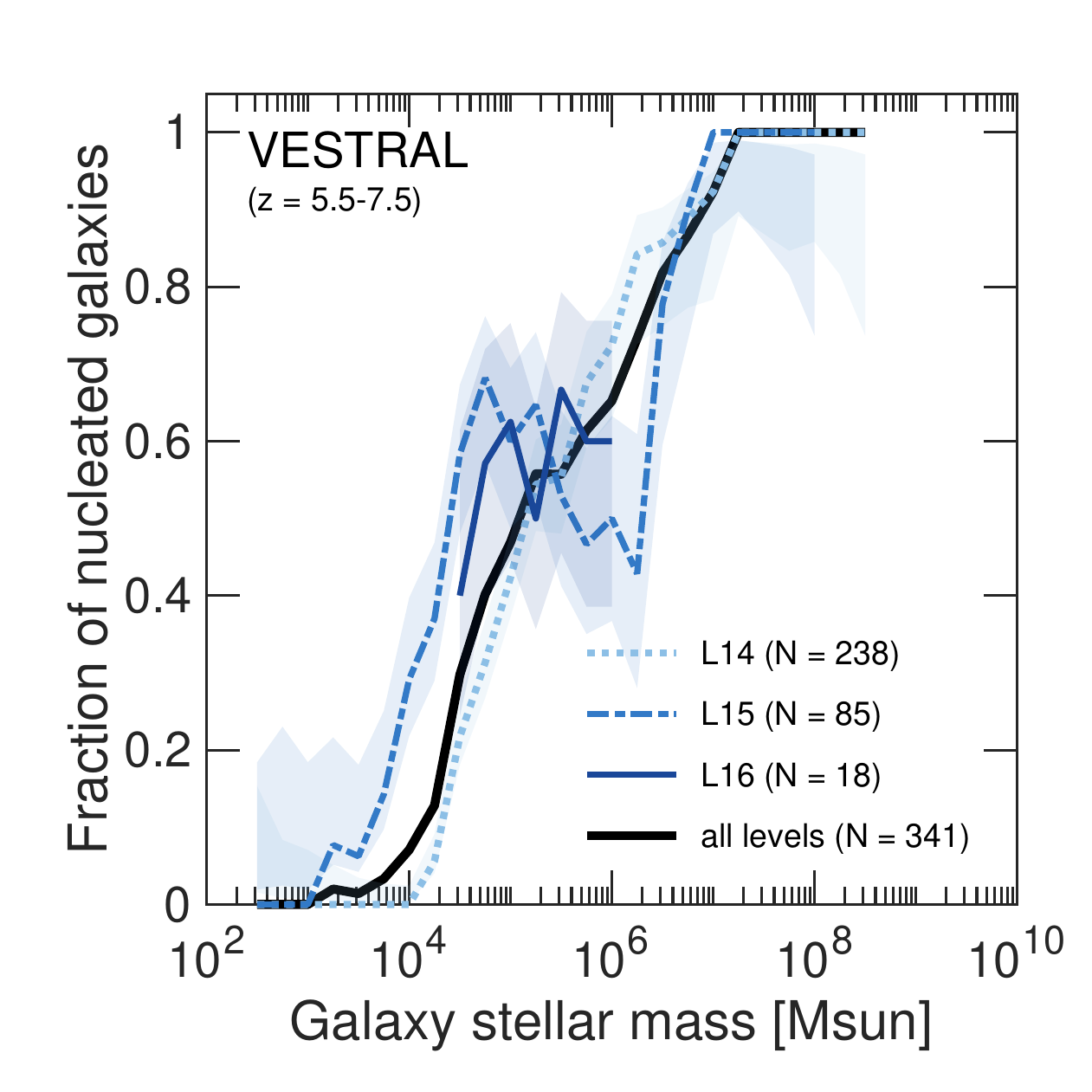}
\includegraphics[width=0.4\textwidth]{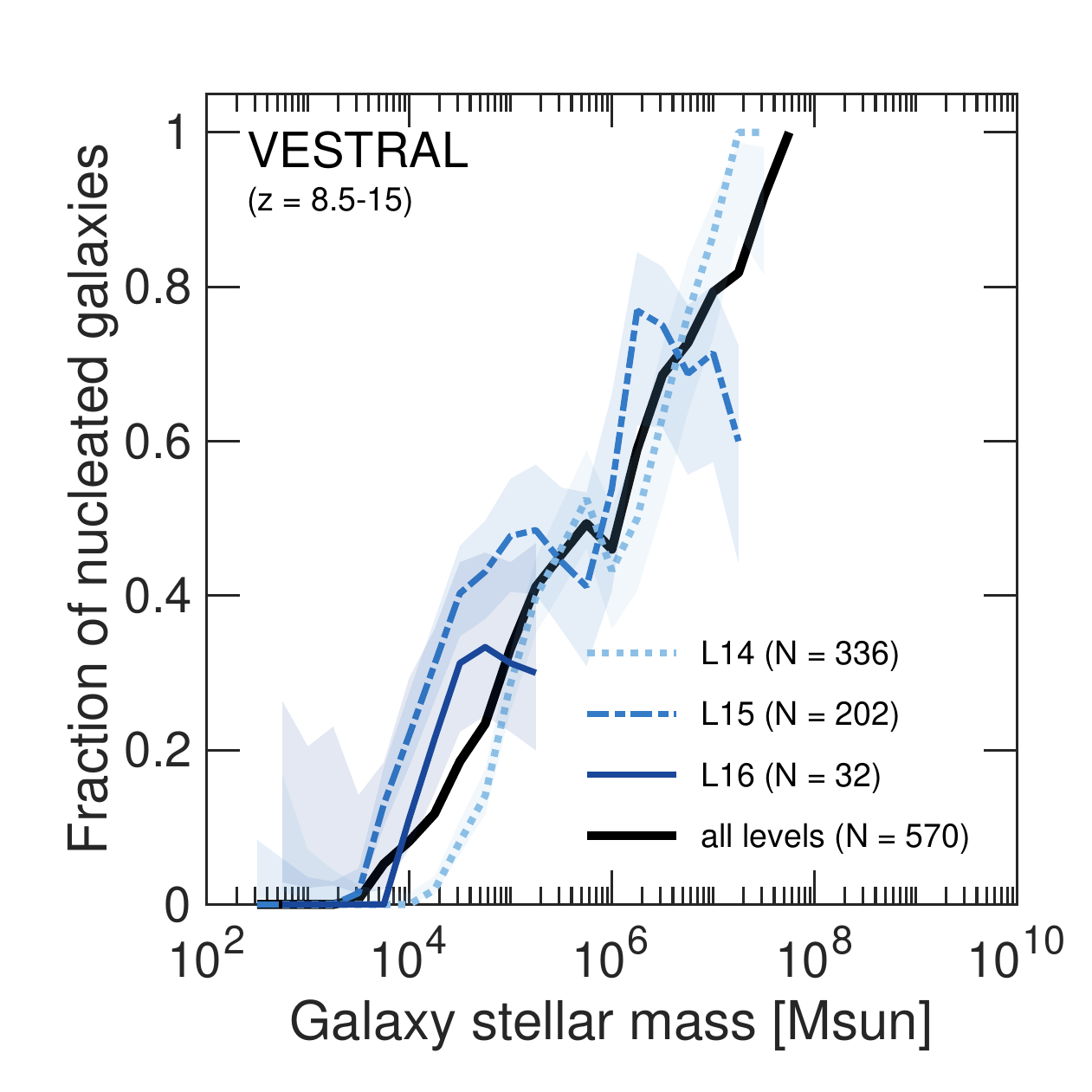}
\caption{\textbf{The nucleated fraction of VESTRAL galaxies is consistent across resolution levels for galaxies with stellar mass above $\sim10^5$\MSUN, and between L15 and L16 down to $\sim10^4$\MSUN.} We report the fraction of nucleated galaxies (secure and tentative NSCs) vs. galaxy stellar mass, separately for the galaxies simulated at L14 (dotted), L15 (dash-dotted) and L16 (solid), using all the resolution levels available for each zoom-in region and snapshot, so that the same regions enter at more than one level, and for all of them together (thick black), at $z=5.5$--7.5 (top) and $z=8.5$--15 (bottom). Fractions are computed in sliding windows of 1\,dex, with at least five galaxies each, so adjacent points are not independent; bands denote the 16th--84th percentiles of the binomial posterior. Numbers in the legends: galaxies per level. Here we inspect all galaxies with stellar mass larger than $10^2$\MSUN. L14 returns fewer nuclei in galaxies smaller than $\sim10^5$\MSUN in stars.}
\label{fig:nucfrac_res}
\end{figure}

\paragraph*{Nucleated fractions at different resolution levels.} Fig.~\ref{fig:nucfrac_res} compares the nucleated fractions of galaxies simulated at different resolution levels. For this test, we use all the resolution levels available for each zoom-in region and snapshot, rather than the best one only, so that the same regions enter at more than one level. 

For galaxies with stellar mass above \Mstars$\sim10^5$\MSUN, the three levels return consistent nucleated fractions, at all redshifts. Below, L14 returns systematically fewer nucleated galaxies than L15: at L14, galaxies of $10^{4-5}$\MSUN are sampled by fewer than $\sim500$ star particles, too few for the central parsecs of their profiles to be fitted reliably. Increasing the resolution beyond L15 does not return more nuclei: L16 galaxies are not nucleated more often than L15 galaxies of the same mass, within the small numbers. Below $\sim10^4$\MSUN, galaxies are essentially never nucleated at any level, even though at L16 a galaxy of $10^{3.5}$\MSUN is sampled by as many star particles ($\sim1000$) as a nucleated galaxy of $10^{4.4}$\MSUN at L15. Crucially, the lower edge of the nucleated fraction at $\sim10^4$\MSUN is hence not a matter of particle number, but reflects the compactness of the smallest galaxies (Sections~\ref{sec:results_demographics} and \ref{sec:disc_physics}). Because about half of the galaxies of $10^{4-5}$\MSUN of our fiducial stack sample are simulated at L14 (Table~\ref{tab:sample}), the nucleated fractions of Fig.~\ref{fig:demographics} at these masses are likely underestimated.

\begin{figure*}
\centering
\includegraphics[width=0.44\textwidth, trim=0 15 0 0, clip]{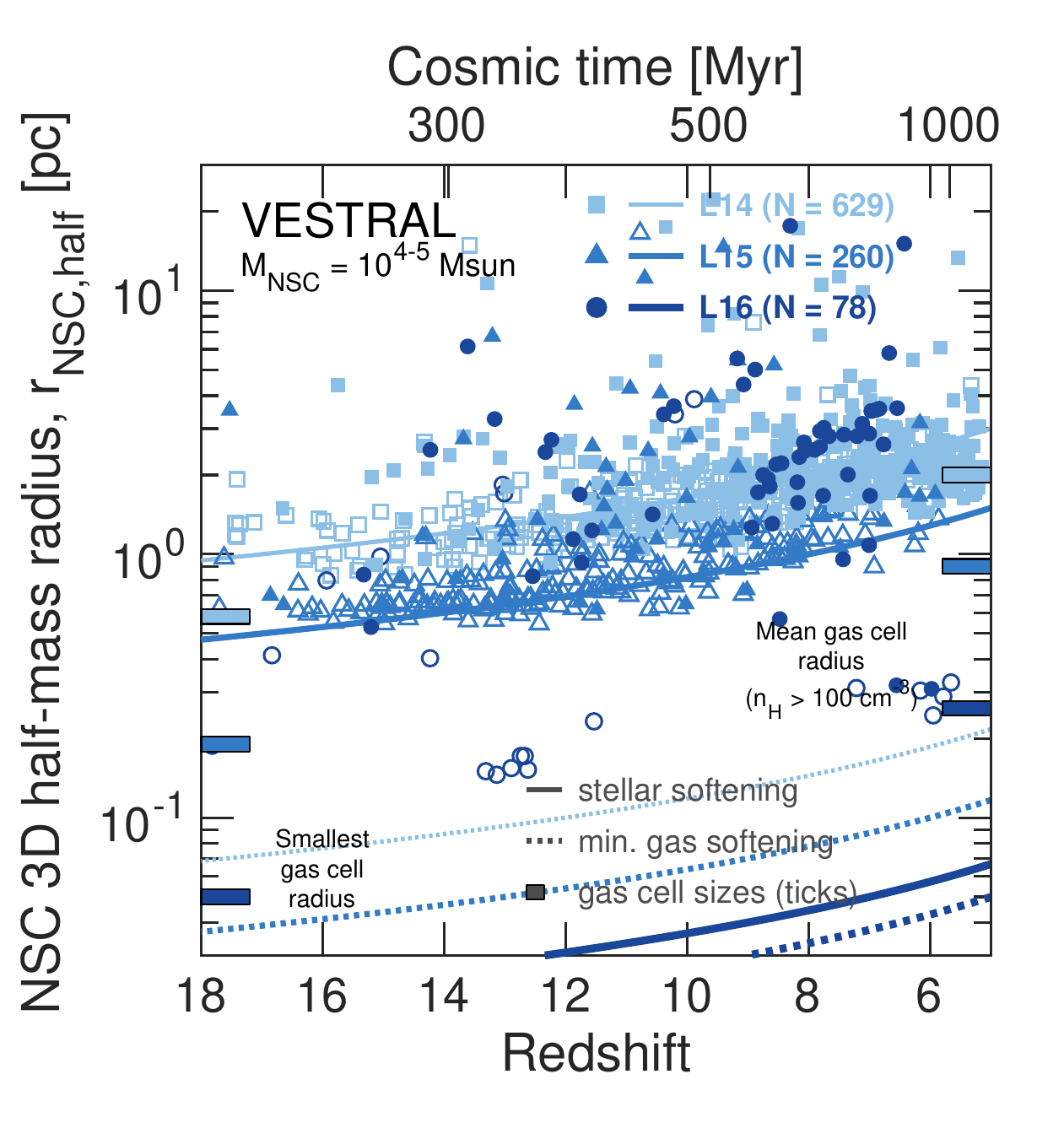}
\includegraphics[width=0.44\textwidth, trim=0 15 0 0, clip]{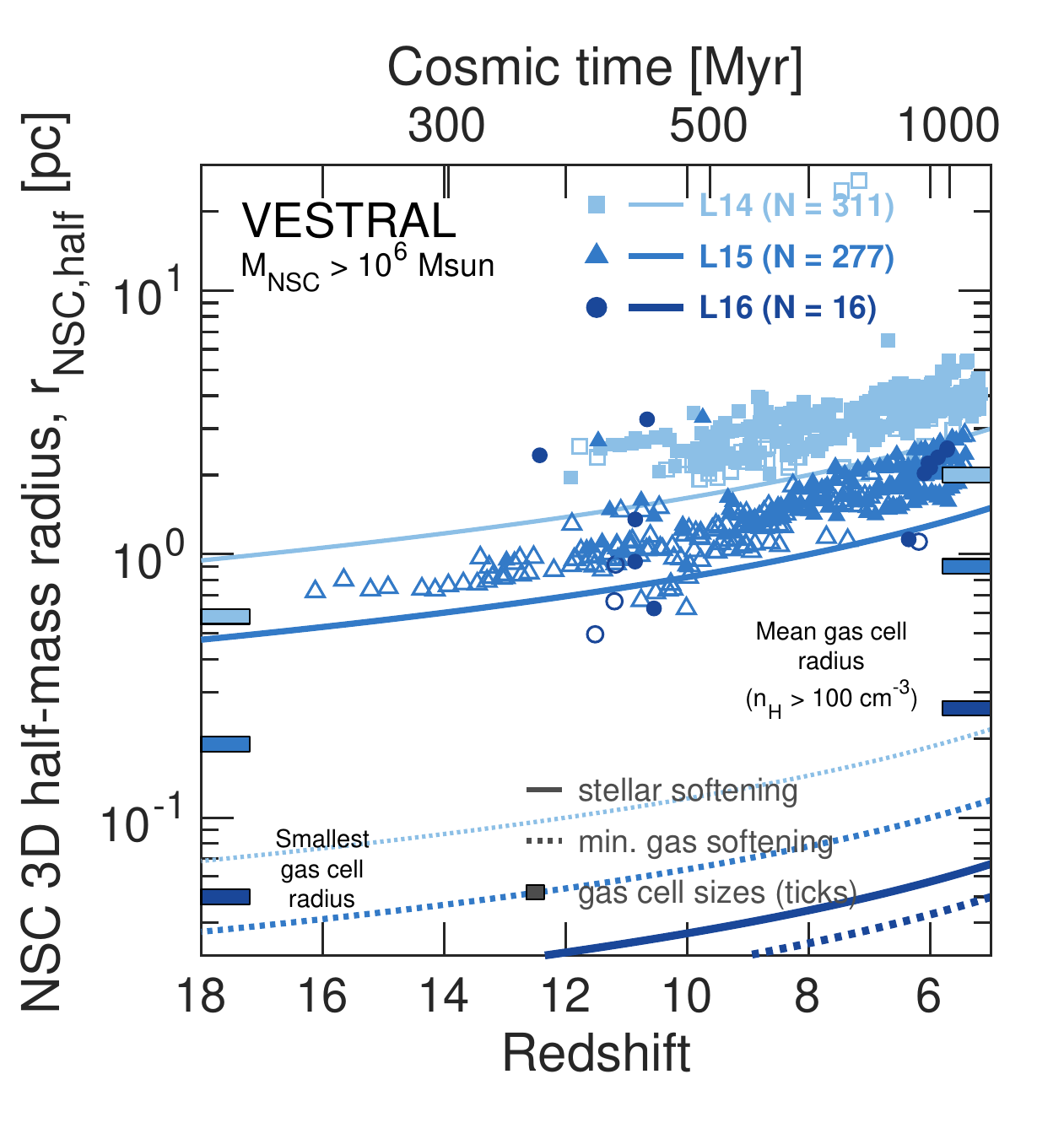}\\[-2mm]
\includegraphics[width=0.44\textwidth, trim=0 0 0 15, clip]{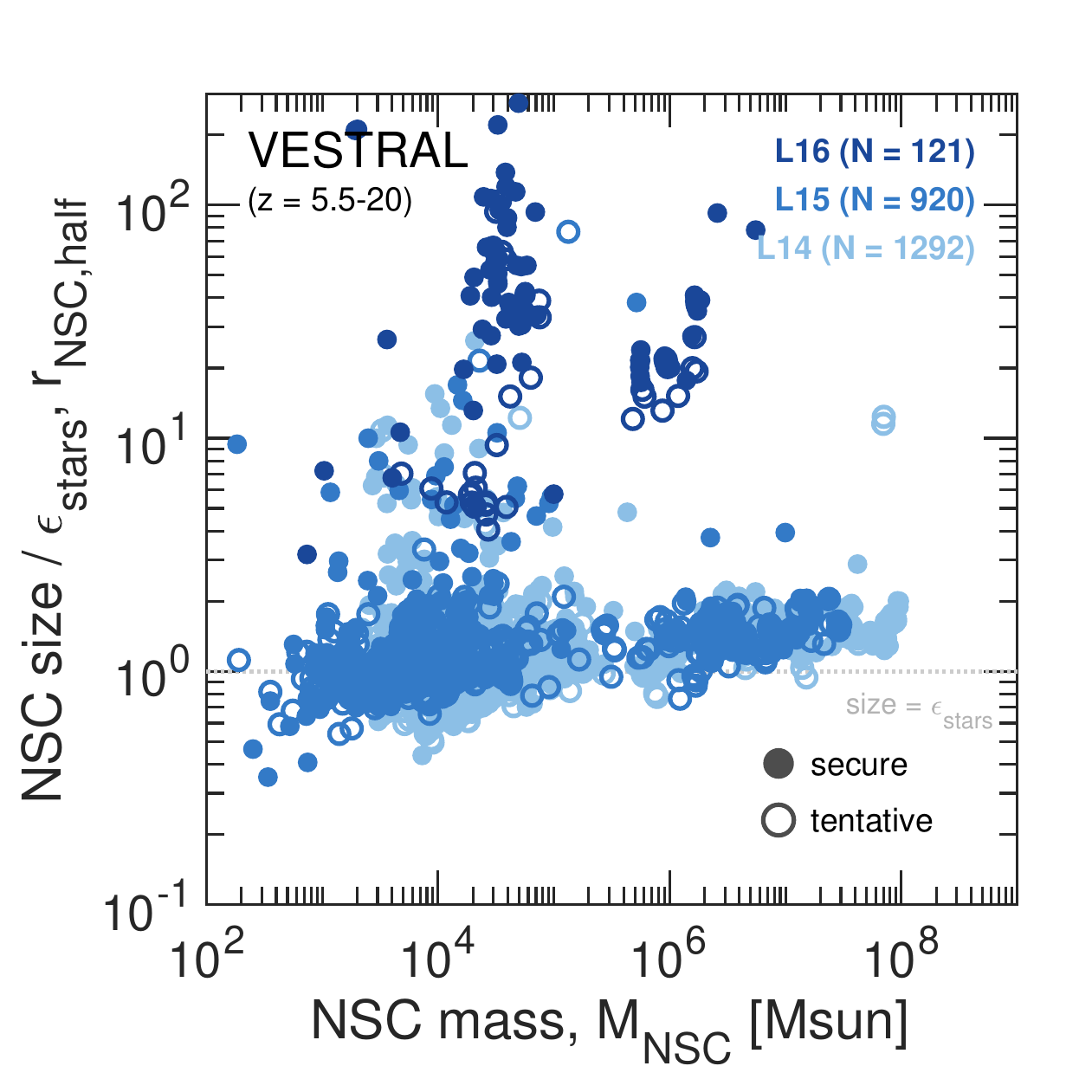}
\includegraphics[width=0.44\textwidth, trim=0 0 0 15, clip]{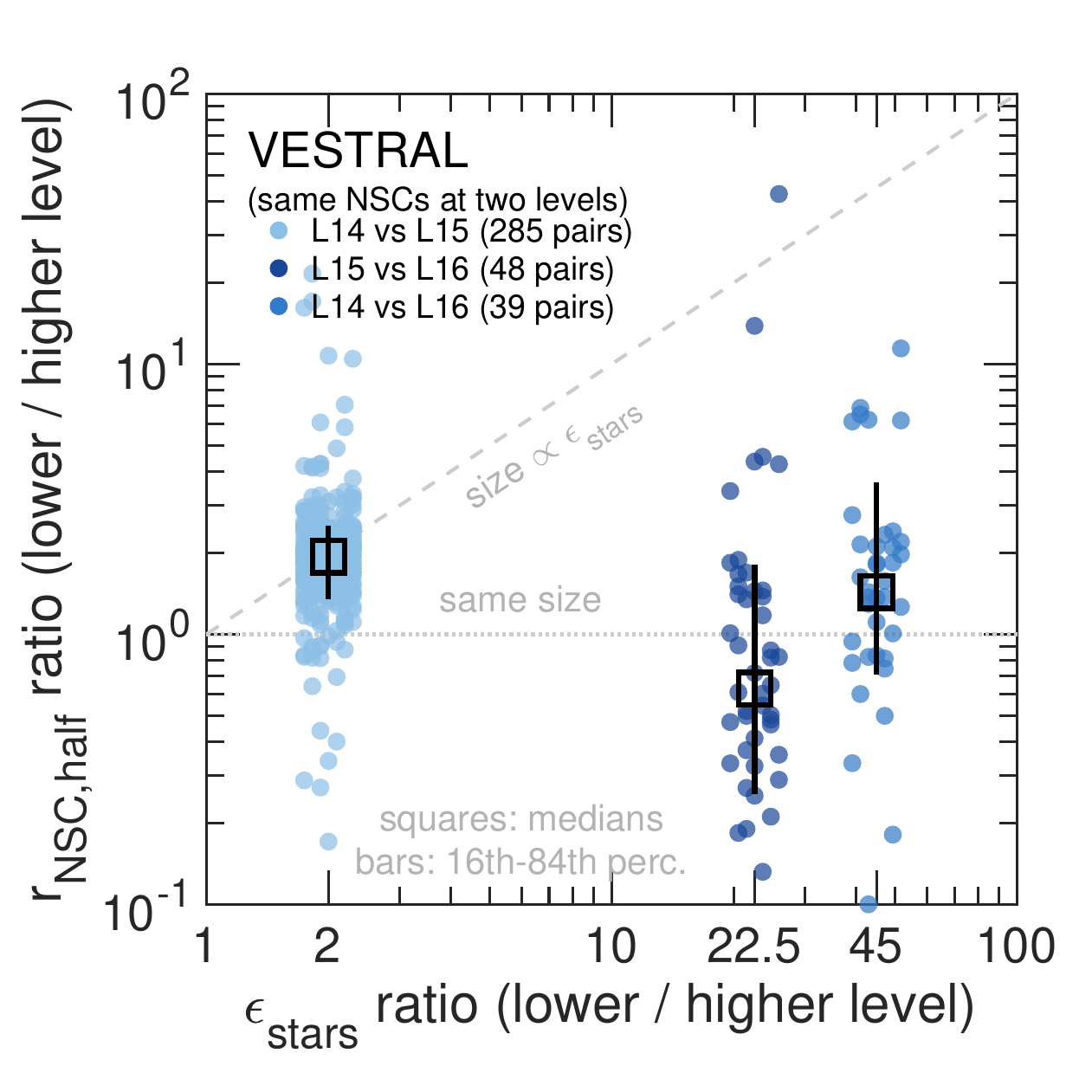}
\caption{\textbf{NSC sizes do not follow the numerical resolution: they are comparable to the stellar softening at L14 and L15, but tens of times larger at L16, and of $\sim1$--3\PC at all levels.} From L14 to L15, the sizes of the same NSCs roughly halve, as the softening; from L15 to L16, they do not shrink, despite a stellar softening 22.5 times smaller. In the top row, we show the 3D half-mass radius of the NSCs, $r_{\rm NSC,half}$, vs. redshift, for NSCs of $10^{4-5}$\MSUN (left) and above $10^6$\MSUN (right), from light to dark blue (squares, triangles and circles) for L14, L15 and L16, slightly displaced randomly around their redshift for clarity. Solid (dotted) curves mark the stellar (minimum gas) gravitational softening of each level, thicker at better resolution; ticks mark the radius of the smallest gas cells (left) and the mean radius of the gas cells at $n_{\rm H} > 100$\,cm$^{-3}$ (right) of each level (Table~\ref{tab:resolution}).
In the bottom left, we quantify the NSC sizes in units of the stellar softening at its redshift, $\epsilon_{\rm stars}(z) = \epsilon_{\rm c}/(1+z)$, vs. NSC mass; the dotted line marks a size equal to the softening. In the bottom right, we show the ratio of the sizes of the same (``matched'') NSCs at two levels (lower over higher) vs. the ratio of their stellar softenings, i.e. 2 (L14 vs. L15), 22.5 (L15 vs. L16) and 45 (L14 vs. L16); squares and bars denote medians and 16th--84th percentiles. If sizes scaled with the softening, the points would lie on the dashed, diagonal line; if they were independent of it, on the dotted one.
All panels show the NSCs of all levels at all snapshots at $z = 5.5$--20, so that consecutive snapshots of the same NSC are not independent; filled (open) symbols denote secure (tentative) NSCs.}
\label{fig:sizes_res}
\end{figure*}

\paragraph*{NSC sizes and numerical resolution.} The sizes of VESTRAL NSCs are not set by the numerical resolution. We test this with all the NSCs of all levels at all snapshots at $z = 5.5$--20, against the gravitational softening of the stars and of the gas and the sizes of the gas cells (Table~\ref{tab:resolution}; Fig.~\ref{fig:sizes_res}).

At L14 and L15, NSC sizes are comparable to the stellar softening of their level (Fig.~\ref{fig:sizes_res}, bottom left): they pile up at 1--2 times the softening at all NSC masses, with medians of about 1 and 1.5 times the softening for the low-mass and the massive NSCs, respectively, and are also comparable to the gas cells of the dense ISM at these levels (Fig.~\ref{fig:sizes_res}, top). At L16, instead, where the stellar softening is 22.5 times smaller than at L15 and the gas cells of the dense ISM are 3--4 times smaller, the NSCs are $5-200$ times larger than the softening values (see also bottom left), with sizes of $\sim1$--3\PC, comparable to those at L14 (top panels): the NSCs are resolved by tens of softening lengths and several gas cells, and their sizes are hence not set by either.

We test these comparisons also by ``matching'' the NSCs across resolution levels, by finding analogues by position and stellar mass. The same NSCs simulated at two levels, i.e. nucleated at both levels in the same zoom-in region and snapshot, confirm this (Fig.~\ref{fig:sizes_res}, bottom right): between L14 and L15, their sizes decrease by a median factor of $\sim2$ (285 pairs), as the softening, whereas between L15 and L16 they do not shrink, and if anything grow, and between L14 and L16 they decrease by a factor of only 1.5 (39 pairs), for a softening 45 times smaller. NSC sizes of $\sim1$--3\PC hence appear to be physical, i.e. set by the formation of the NSCs; at L14 and L15, where the 3D half-mass radii are close to the resolution, they are uncertain by up to a factor of $\sim2$.

%\bsp	% typesetting comment
\label{lastpage}
\end{document}